\pdfoutput=1
\newif\iffinal
\finaltrue            

\iffinal
\documentclass{article}
\usepackage{geometry}
\else
\documentclass{article}
\usepackage[top=0.5in,bottom=0.5in,left=0.5in,right=0.5in, paperwidth=7.5in,paperheight=30in]{geometry}
\fi

\usepackage{cite}
\usepackage{diagbox}
\usepackage{amsmath}
\usepackage{amssymb}
\usepackage{amsthm}
\usepackage{enumitem}
\usepackage{soul}
\usepackage{mathtools}
\usepackage{longtable}
\usepackage{algorithm}
\usepackage{algpseudocode}
\algrenewcommand{\algorithmiccomment}[1]{  // Comment: #1}
\usepackage{stmaryrd}
\usepackage{color}
\usepackage{textcomp}
\usepackage{verbatim}
\usepackage{tabularx}
\usepackage{amsfonts}
\usepackage{euscript}

\usepackage{ifpdf}
\ifpdf
\usepackage{graphicx}
\else
\usepackage{epsfig}
\fi

\DeclareSymbolFont{AMSb}{U}{msb}{m}{n}
\DeclareSymbolFont{AMSa}{U}{msa}{m}{n}
\DeclareSymbolFontAlphabet{\mathbb}{AMSb}
\DeclareSymbolFontAlphabet{\mathba}{AMSa}
\DeclareSymbolFont{AMSc}{U}{msc}{m}{n}
\DeclareSymbolFontAlphabet{\mathbc}{AMSc}

\renewcommand{\qedsymbol}{\rule{0.6em}{0.6em}}

\newcommand{\lllcompact}{\langle\llbracket}
\newcommand{\rrrcompact}{\rrbracket\rangle}

\makeatletter
\renewenvironment{proof}[1][Proof]{%
  \par\medskip\noindent\textbf{#1:}\ \ignorespaces
}{%
  \par\hfill$\qedsymbol$\par\medskip
}
\makeatother

\newtheorem{lemma}{Lemma}
\newtheorem{theorem}{Theorem}
\newtheorem{prop}{Proposition}

\newtheorem{defn}{Definition}
\newtheorem{obs}{Observation}

\newtheorem{invariant}{Invariant}
\newtheorem{corollary}{Corollary}

\newcommand{\circzero}{\text{\textcircled{0}}}
\newcommand{\circone}{\text{\textcircled{1}}}

\newcommand{\circsim}{\mathrel{\vbox{\offinterlineskip\halign{\hfil##\hfil\cr
  \raise0.15ex\hbox{$\scriptscriptstyle\circ$}\cr
  \noalign{\vskip0.2ex}
  $\sim$\cr}}}}

\DeclareRobustCommand{\lb}{\ifmmode\lbrack\else\symbol{91}\fi} 
\DeclareRobustCommand{\rb}{\ifmmode\rbrack\else\symbol{93}\fi} 

\newcommand{\voidmyhereline}[1][]{}

\iffinal
  \newcommand{\myhereline}[1][]{}
\else
  \newcommand{\myhereline}[1][]{%
    \par\noindent
    \if\relax\detokenize{#1}\relax
      \hrulefill\,%
      \raisebox{-0.4ex}{HERE---HERE---HERE}%
      \,\hrulefill
      \par
    \else
      \noindent
      \begin{tabular*}{\textwidth}{@{}|@{}c@{}|@{}}
        \multicolumn{1}{|c|}{%
          \hrulefill\,%
          \raisebox{-0.4ex}{HERE---HERE---HERE}%
          \,\hrulefill
        } \\
        \multicolumn{1}{|p{\dimexpr\textwidth-2\arrayrulewidth\relax}|}{%
          \begin{quote}
          \setlength{\rightskip}{1.5em plus 1em}
          \textbf{TODO:} #1
          \end{quote}
        } \\
        \multicolumn{1}{|c|}{%
          \hrulefill\,%
          \raisebox{-0.4ex}{HERE---HERE---HERE}%
          \,\hrulefill
        }
      \end{tabular*}
      \par
    \fi
  }
\fi

\iffinal
\usepackage{nameref}
\else
\usepackage{hyperref}
\fi
\providecommand{\texorpdfstring}[2]{#1}
\providecommand{\href}[2]{#2}

\author{David Serena, PhD\\CogNueva, Inc.}

\title{Self-Encoding Interactive-Handshake Languages on Single-Tape Universal
Nondeterministic Machines: 16-Atom Boolean Independence, Tight
$\mathrm{NP}$/$\mathrm{DP}$-Completeness, and Zero-Loss Transfer of the
$2\cos(\pi/7)$ Time--Space Lower Bound}
\date{December 18, 2026}

\begin{document}
\maketitle

\begin{abstract}
We construct and analyze a parameterized family of self-encoding
interactive-handshake languages $\EuScript{L}^{\delta, j}_{\eta, K}$ (and
symmetric differences $\Delta^{(j)}_{\eta, K} := \EuScript{L}^{0, j}_{\eta, K}
\triangle \EuScript{L}^{1, j}_{\eta, K}$, with $\delta, j \in \{0, 1\}$,
$\eta \ge \eta_0$, and fixed reset cap $K \ge 0$) decided by a single-tape
universal nondeterministic Turing machine (\texttt{UNTM-L(2)-D}$_{\delta, j}$)
across two architectural run regimes: Regime~I (fixed $\rho = 2$,
$\Phi_{\mathrm{ALL}}(\ell) = \ell^\eta$) and Regime~II (scaling
$\rho(\ell) = \ell^\eta$, $\Phi_{\mathrm{ALL}}(\ell) = \ell^{\eta^2}$), both
equipped with stationary spin-to-reject target $\Phi_{\mathrm{spin}}(\ell) =
\ell^{\eta^\eta}$ ($\eta^\eta$ a fixed constant of the language).

We prove five unconditional results: (1)~concrete single-tape overlapped
realization featuring head-following \texttt{ADJ\_COPY} timers with exact
$t$-isolation, in-place pre-flip \texttt{SDMC\_HALVE\_IN\_PLACE}, zero-failure
non-minimized Kleene self-encoding (Modules~1--5) in reduced alphabet
$\Sigma_{\mathrm{GEN}}$ requiring no post-hoc \texttt{OTAPE-GEN} syntax check,
Format~B RFC~1951 canonical Huffman transition parity for the $t$-bit (distinct
from the complete prefix-free \texttt{SELFWRITE} code decoding composite
$\tilde{s}_k = s_k \oplus t_k$), one-level resolution of the Infinite-Descent
Collapse-to-$\emptyset$ Theorem, and lockstep disclosed \texttt{B\_STICKY} +
balanced \texttt{XOR} verdicts inside $\mathrm{NP}$; (2)~exact 16-atom Boolean
independence across $(\delta, j) \in \{0, 1\}^2$ (permanently refuting
set-theoretic coincidence) paired with the sharp Run-Swap Involution dichotomy
under symmetric verbatim $\rho = 2$; (3)~lock-free, polylog-time logspace
bit-computable quasilinear $\mathrm{NP}$-completeness of
$\EuScript{L}^{\delta, j}_{\eta, K}$ and $\mathrm{DP}$-completeness of
$\Delta^{(j)}_{\eta, K}$; (4)~zero-loss transfer of Williams's
$2\cos(\pi/7) \approx 1.8019$ deterministic time--space lower bound (and full
sublinear-space curve $c_1(s)$, $0 \le s < 1$) to
$\EuScript{L}^{\delta, j}_{\eta, K}$ and the $4^{1/3} \approx 1.5874$
nondeterministic time--space bound to $\Delta^{(j)}_{\eta, K}$, clearing
Relativization, Algebrization, and Natural Proofs for $s < 1$; and
(5)~a comprehensive meta-complexity limitation audit ($\eta = 2$ finite
collapse, $\eta = 3$ Knife-Edge Dichotomy, Dual Catch-22 Closure, Weighted
Halving-Tax and Conservation Trichotomy, $d$-Cancellation, and explicit
$\mathrm{TQBF}$/$\widetilde{\mathrm{TQBF}}$ barrier refutation) isolating the
open decider-side compression hypothesis $(\star_k)$ under which
$\EuScript{L}^{\delta, j}_{\eta, K} \in \mathrm{NP} \setminus \mathrm{P}$ and
hence both $\mathrm{P} \neq \mathrm{NP}$ and $\mathrm{P} \neq \mathrm{PSPACE}$
follow. {\bf Both $(\star_k)$ and $\mathrm{P} \neq \mathrm{NP}$ remain open}.
\end{abstract}

\section{Introduction, Historical Motivation, and Main Results}
\label{sec:introduction}

Universal Turing Machines provide a canonical bridge between concrete
automata-theoretic encodings and structural complexity theory \cite{CP, HU, MS}.
Extending the classical Universal Deterministic Turing Machine (UDTM) to a
Universal Nondeterministic Turing Machine (UNTM) preserves language recognition
while separating the deterministic and nondeterministic time-complexity
hierarchies. In this work we construct and analyze a single-tape universal
nondeterministic driver, \texttt{UNTM-L(2)-D}$_{\delta, j}$, that couples
Kleene self-encoding, head-following overlapped adjacency timers, intrinsic
transition-parity masking, an interactive ternary-to-binary handshake protocol
with Shannon one-time-pad secrecy \cite{Shannon1949, Schneier1996}, and a
fixed-$K$ pre-flip SDMC-halving sticky bifurcation under balanced \texttt{XOR}.

\subsection{Main Contributions: The Five Unconditional Propositions}
\label{sec:main-contributions}

For fixed parameters $\eta \ge \eta_0$, $\delta \in \{0, 1\}$, $j \in \{0, 1\}$,
and constant bifurcation-reset cap $K \ge 0$ (where $K = 0$ is the unbifurcated
baseline and fixed $K \ge 1$ is the native-$\exists$ halved-bifurcation
protocol), \texttt{UNTM-L(2)-D}$_{\delta, j}$ decides a parameterized family of
languages $\EuScript{L}^{\delta, j}_{\eta, K}$ and symmetric differences
$\Delta^{(j)}_{\eta, K} := \EuScript{L}^{0, j}_{\eta, K} \triangle
\EuScript{L}^{1, j}_{\eta, K}$ across two architectural MACRO-run regimes:
\textbf{Regime~I} (fixed $\rho = 2$, ALL-timer target
$\Phi_{\mathrm{ALL}}(\ell) = \ell^\eta$) and \textbf{Regime~II} (scaling
$\rho(\ell) = \ell^\eta$, $\Phi_{\mathrm{ALL}}(\ell) = \ell^{\eta^2}$), both
standardized to stationary spin-to-reject target
$\Phi_{\mathrm{spin}}(\ell) = \ell^{\eta^\eta}$ (with $\eta^\eta$ a fixed
constant baked into finite control). We establish five unconditional
propositions:

\begin{enumerate}[leftmargin=*]
\item \textbf{Proposition~1 (Single-Tape Overlapped Architecture, Faithful
  Self-Encoding, and Intrinsic Format~B Parity ---
  Sections~\ref{sec:overlapped-and-vtapes}--\ref{sec:top-level-pseudocode},
  \ref{sec:semantic-isolation}, and Appendix~\ref{app:format-b-huffman}):}
  We construct \texttt{UNTM-L(2)-D}$_{\delta, j}$ on a single real tape using
  alphabet-expanded \texttt{OTAPES}, head-following \texttt{ADJ\_COPY} timers
  obeying exact $t$-isolation (Invariant~\ref{inv:t-isolation}), in-place
  pre-flip \texttt{SDMC\_HALVE\_IN\_PLACE} ($\Theta(a)$ steps), zero-failure
  non-minimized Kleene Modules~1--5 surjecting onto $\mathcal{I}(U_\delta, a)$
  in reduced alphabet $\Sigma_{\mathrm{GEN}}$ (retiring post-hoc
  \texttt{OTAPE-GEN} syntax checking and \texttt{NONDET\_BUFFER} total order),
  a dedicated Format~B RFC~1951 wildcard-compressed canonical Huffman code
  \cite{SchwartzKallick1964, Deutsch1996RFC1951} generating the $t$-bit via
  closed-form Thue--Morse parity (distinct from Section~\ref{sec:codewords-s}'s
  complete code decoding the composite self-write bit
  $\tilde{s}_k = s_k \oplus t_k$), one-level base-case resolution of the
  Infinite-Descent Collapse-to-$\emptyset$ Theorem, and disclosed
  \texttt{B\_STICKY} + balanced \texttt{XOR} verdict pinning, achieving
  unconditional membership $\EuScript{L}^{\delta, j}_{\eta, K} \in \mathrm{NP}$
  for $\eta \ge \eta_0^{\mathrm{I}} \in \{6, 7, 9\}$ (Regime~I) and
  $\eta \ge \eta_0^{\mathrm{II}} \in \{3, 4\}$ (Regime~II).
\item \textbf{Proposition~2 (16-Atom Boolean Independence and Exact Run-Swap
  Involution Dichotomy --- Section~\ref{sec:nontriviality}):}
  We prove pre-arm $O(\ell^3)$ invariance across $(\delta, j)$, permanently
  retire earlier coincidence claims by proving all $2^4 = 16$ Boolean Venn
  atoms over $(\delta, j) \in \{0, 1\}^2$ are infinite, establish the sharp
  Run-Swap Involution converse (exact $j$-collapse under symmetric verbatim
  $\rho = 2$ while $\delta$-separation persists), and prove mutual quasilinear
  complexity equivalence across all four parameter pairs.
\item \textbf{Proposition~3 (Lock-Free Tight $\mathrm{NP}$- and
  $\mathrm{DP}$-Completeness --- Section~\ref{sec:np-completeness}):}
  Retiring external $\omega$-semantic locks, we prove via padding-protected
  $\vec{\tau}$-harvesting, Table~\ref{tab:selector-traversals} dual-$c$
  pinning, and polylog-time logspace on-the-fly bit-computability
  (Lemma~\ref{lem:kleene-bit-computable}) that
  $\EuScript{L}^{\delta, j}_{\eta, K}$ is unconditionally quasilinearly
  $\mathrm{NP}$-complete and $\Delta^{(j)}_{\eta, K}$ is unconditionally
  quasilinearly $\mathrm{DP}$-complete \cite{PapadimitriouYannakakis1984} in
  both regimes.
\item \textbf{Proposition~4 (Zero-Loss Transfer of the $2\cos(\pi/7)$
  Time--Space Lower Bound --- Section~\ref{sec:time-space}):}
  By polylog-time logspace bit-computable transfer
  \cite{vanMelkebeekRaz2005, vanMelkebeek2007}, Williams's record
  $2\cos(\pi/7) \approx 1.8019$ deterministic time--space bound
  \cite{Williams2008} and the full sublinear-space curve $c_1(s)$
  ($0 \le s < 1$, bounded below by $c^{(2)}(s) = \frac{-s + \sqrt{s^2+8}}{2}$
  \cite{LiptonViglas1999, Fortnow2000, FLvMV2005}) transfer with zero exponent
  loss to $\EuScript{L}^{\delta, j}_{\eta, K}$ (and the $4^{1/3} \approx 1.5874$
  $\mathrm{NTISP}$ bound \cite{Williams2013} transfers to
  $\Delta^{(j)}_{\eta, K}$), clearing Relativization \cite{BGS1975},
  Algebrization \cite{AaronsonWigderson2009}, and Natural Proofs
  \cite{RazborovRudich1997} for $s < 1$ while directly instantiating the
  Buss--Williams optimality ceiling \cite{BussWilliams2015}.
\item \textbf{Proposition~5 (Meta-Complexity Phase Transitions, Conservation
  Laws, and the Open $(\star_k)$ Frontier ---
  Sections~\ref{sec:nonmod-consultation}--\ref{sec:barrier-audit}):}
  We establish unconditional $\eta = 2$ finite collapse, the $\eta = 3$
  Knife-Edge Dichotomy (vs.\ Kuroda~\cite{Kuroda1964} and
  Ladner~\cite{Ladner1975}), the Dual Catch-22 Closure ($O(1)$ vs.\ $\omega(1)$
  LHS timer dichotomy including inverse-Ackermann scaling $\ell^{\alpha(\ell)}$),
  the Weighted Halving-Tax Inequality and Halving--Quantifier Conservation
  Trichotomy, the $d$-Cancellation Obstruction, the Ladner Collapse Converse
  and Kolmogorov compressibility / $(\star_k^{\mathrm{Kolm}})$ equivalence
  audit, and an explicit refutation of open Decider-Side Compression
  Hypothesis~$(\star_k)$ relative to both $\mathrm{TQBF}$ and
  $\widetilde{\mathrm{TQBF}}$ for $\epsilon < 1/2$, while proving cleanly that
  $(\star_k)$ on unrestricted-space standard DTMs implies
  $\EuScript{L}^{\delta, j}_{\eta, K} \in \mathrm{NP} \setminus \mathrm{P}$ and
  hence both $\mathrm{P} \neq \mathrm{NP}$ and $\mathrm{P} \neq \mathrm{PSPACE}$.
\end{enumerate}

\subsection{Historical Motivation (Choice Kernels) and AI-Assistance Disclosure}
\label{sec:choice-kernel-ai}

The interactive architecture developed here grew out of the author's 1990s
investigation of \emph{Choice Kernels}---program-generated defective static
certificates intended to probe nondeterministic computation trees. Static
certificates lacked the interactive bifurcation and one-time-pad parity
structure needed to enforce global witness entanglement. Revisiting the problem
in 2026 led to the ternary-to-binary colored-covering handshake, single-tape
overlapped adjacency timers, faithful Kleene self-encoding, and the exact
structural and time--space lower-bound analysis established in
Propositions~1--5. Rather than printing a monolithic state diagram of
\texttt{UNTM-L(2)-D}, we provide modular \texttt{algorithmic} specifications
(with white-box extraction and reduction machines housed in
Appendix~\ref{app:reduction-machines}) sufficient for complete verification and
subsequent mechanical formalization.

\paragraph{AI-Assistance Disclosure.}
The core machine architecture, interactive handshake protocol, and research
program were conceived by the author (D.~Serena). Large-language-model
assistants \cite{grokassist-2026, gemini-2026, copilot-lean-2026,
animates-ios-2026} were used transparently during drafting for technical
auditing, counterexample verification, complexity-barrier checking, citation
consolidation, and expository refinement; all mathematical claims, proofs, and
the honest delineation of open problems remain the sole responsibility of the
author.

\section{Basic Definitions}

We recall both the \cite{CP} formalism below in Definitions~\ref{dtm}
and~\ref{ntm} and the slightly modified \cite{HU}
Definition~\ref{reasonable:TM}. We will utilize the latter \cite{HU}-like
definition in the paper. In Section~\ref{merge} we untangle the two definitions
side-by-side and settle on Definition~\ref{reasonable:TM}. Note that a generic
Turing Machine may be referred to, as is common in the literature, as a TM. The
definition utilized herein does not differ in substance from the standard
literature in any way that affects logical correctness; however, we do demand a
robust handshake protocol from a deterministic machine, $X$, involving various
tape movements and a signaling mechanism therein. This does {\bf not} affect
the correctness of the proof or the TM definition at all. As always, the
fundamental aspect is that the Turing Machine {\bf must} be a decider for the
proofs and for the construction.

\subsection{Definition of ``Symbol''}
\label{sec:symbol}

This nomenclature may seem trivial, but it is an important distinction in the
paper because the term ``cell'' in the next Section~\ref{sec:cell},
``\nameref{sec:cell},'' differs.

\begin{defn}[Symbol]
\label{defn:symbol}
A {\bf symbol} is a single-character member $s \in \Sigma$ of an alphabet
$\Sigma$, with length $\lvert s \rvert = 1$.
\end{defn}

\subsection{Definition of ``Cell''}
\label{sec:cell}

Again a basic concept of the term ``cell;'' however, the paper demands
precision in nomenclature. Section~\ref{sec:sdv-sdmc-chain-adjacency},
``\nameref{sec:sdv-sdmc-chain-adjacency},'' explains the importance of this
clarification. If ``$a$'' appears in a sentence it will be quoted for clarity.
If it appears in a mathematical expression it will not be quoted (i.e., $a^2$).

\begin{defn}[Cell]
\label{defn:cell}
A {\bf cell} is a multi-symbol string $s \in \Sigma^*$ of length
$a = \lvert s \rvert > 1$.
\end{defn}

Often ``$a$'' will be used to denote the variable ``$a$'' in the paper where it
appears in the text. In the encoding Section~\ref{sec:cefre-encoding} it is
unary $1$'s of size ``$a$'', \texttt{SDMC\_SIZE\_A} in that section,
``\nameref{sec:cefre-encoding}.''

\begin{lemma}[Adjacent cell copy cost]
\label{lem:cell-copy}
Let $C$ and $C'$ be two adjacent cells, each of length $a > 1$ in the sense of
Definition~\ref{defn:cell}. On the single-tape universal machine of this paper,
the number of steps required to copy the contents of $C$ into $C'$ (overwriting
$C'$) is $\Theta(a^2)$.
\end{lemma}
\begin{proof}
The alphabet is finite. The two cells occupy contiguous blocks of ``$a$''
symbols each.

\emph{Upper bound.}
For $i = 1, \dots, a$:
scan from the left end of $C$ to the $i$-th symbol of $C$ ($O(a)$ steps),
remember that symbol in the finite-state control,
move the head a distance of at most $2a$ to the corresponding position in $C'$
and write the symbol ($O(a)$ steps), and
return the head to the left end of $C$ ($O(a)$ steps).
Each of the ``$a$'' symbols therefore costs $O(a)$ steps, for a total of
$O(a^2)$ steps.

\emph{Lower bound.}
Any single-tape Turing machine that copies a block of length ``$a$'' into a
disjoint adjacent block of length ``$a$'' requires $\Omega(a^2)$ steps in the
worst case. This follows from the standard crossing-sequence argument: the head
must transport $\Omega(a)$ bits of information across the boundary between the
two cells, and each crossing can carry only a constant amount of information
(the finite state). Hence at least $\Omega(a)$ crossings are required, and each
crossing costs $\Omega(a)$ steps on average, giving the quadratic lower bound.

Consequently the cost is $\Theta(a^2)$.
\end{proof}

\subsection{Deterministic Turing Machine (DTM)}

\begin{defn}
\label{dtm}
A {\bf Deterministic Turing Machine (DTM)}, $M$, is a quadruple
$\equiv (K, \Sigma, \delta, s)$. $K$ is a finite set of states. $s \in K$ is an
{\it initial state}. $\Sigma$ is a finite set of symbols.\footnote{In
Sections~\ref{sec:symbol} and~\ref{sec:cell}, the term ``symbol'' or
``character'' will be interpreted as single symbols in the TM tape. The term
``cell'' will refer to the SFLC and the cells of
Section~\ref{sec:sdv-sdmc-chain-adjacency}, which in this paper will be of
length $a = \mathrm{SDMC\_SIZE\_A}$.} (Blank) $b$, (First Symbol)
$\triangleright \in \Sigma$. $\delta$ is the transition function. It is a map
$\delta : (K \times \Sigma) \rightarrow K \times \Sigma \times
(\{\leftarrow, \rightarrow, -\} \cup \{\text{``halt''}, \text{``yes''}, \text{``no''}\})$.

There are four\footnote{Sometimes three; see Definition~\ref{reasonable:TM}.}
possible outcomes with respect to the run of $M$ on string $w$. $M(w) = v$
meaning the program was run and a $halt$ state was encountered yielding the
output string $v$. $M(w) = \text{``yes''}$ implies that $M$ was run on input
string $w$ and the result was accept or ``yes.'' $M(w) = \text{``no''}$ implies
that $M$ was run on input string $w$ and the result was reject or ``no.''
$M(w) = \nearrow$ indicates that the Turing Machine $M$ will never halt
(\cite{CP}, pp.~19--20). The ``yields''\footnote{This differs from the
``yields'' functionality expressed in \cite{CP}.} relationship is a function
which demonstrates the set of states the system can enter. The expression
$(q, \sigma, u) \xrightarrow{M, k} (q', \sigma', u')$ is equivalent to the
statement that state $(q, \sigma, u)$ ``yields'' configuration
$(q', \sigma', u')$ in $k \in \mathbf{Z}^{+,0}$ Turing Machine steps, where
$(q, \sigma, u), (q', \sigma', u') \in K \times \Sigma \times
(\{\leftarrow, \rightarrow, -\} \cup \{\text{``halt''}, \text{``yes''},
\text{``no''}\})$.\footnote{Note that this Definition~\ref{dtm} is similar to
but not identical to Definition~\ref{reasonable:TM}; they are considered
equivalent in the literature with minor differences for both the NTM and DTM
definitions. The functions ``halt'', ``yes'', ``no'' are machine directives and
not related to the internal states $K$ as in conventional definitions. In terms
of running a DTM program on a Universal Turing Machine the internal state can
be represented by head position; however, $\{\text{``halt''}, \text{``yes''},
\text{``no''}\}$ direct the simulator to take an action independent of the
simulated state context $K$ (particularly apparent in the Nondeterministic
case). Typically one of the actions $(\{\leftarrow, \rightarrow, -\} \cup
\{\text{``halt''}, \text{``yes''}, \text{``no''}\})$ is on the simulated input
string and thus is extrinsic to the simulated code. ``halt'' may be dropped
from Definitions~\ref{dtm} and~\ref{ntm}---as in
Definition~\ref{reasonable:TM}.}\cite{CP}
\end{defn}

\subsection{Nondeterministic Turing Machine (NTM)}

Qualitatively, the NTM computation is a tree structure. If any branch returns
an accepting result, the NTM returns accept independent of whether any of the
other branches return reject or continue to run forever.\footnote{The set $F$
should thus be treated as machine actions, not as a state internal to a
deterministic computation.}

\begin{center}
\ifpdf
  \IfFileExists{n-tree.pdf_t}{\begin{picture}(0,0)%
\includegraphics{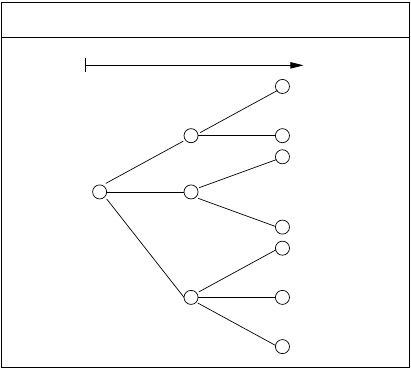}%
\end{picture}%
\setlength{\unitlength}{2960sp}%
\begin{picture}(4374,3924)(64,-3073)
\put(226,539){\makebox(0,0)[lb]{\smash{\fontsize{12}{14.4}\usefont{T1}{ptm}{m}{n}{\color[rgb]{0,0,0}Nondeterministic Computation Tree}%
}}}
\end{picture}%
}{\fbox{\parbox{0.62\textwidth}{\centering\vspace{0.4cm}\textit{Figure: Nondeterministic Computation Tree (\texttt{n-tree.pdf\_t})}\vspace{0.4cm}}}}
\else
  \IfFileExists{n-tree.pstex_t}{\begin{picture}(0,0)%
\includegraphics{n-tree.pstex}%
\end{picture}%
\setlength{\unitlength}{2960sp}%
\begin{picture}(4374,3924)(64,-3073)
\put(226,539){\makebox(0,0)[lb]{\smash{\fontsize{12}{14.4}\usefont{T1}{ptm}{m}{n}{\color[rgb]{0,0,0}Nondeterministic Computation Tree}%
}}}
\end{picture}%
}{\fbox{\parbox{0.62\textwidth}{\centering\vspace{0.4cm}\textit{Figure: Nondeterministic Computation Tree (\texttt{n-tree.pstex\_t})}\vspace{0.4cm}}}}
\fi
\end{center}

\begin{defn}
\label{ntm}
A {\bf Nondeterministic Turing Machine (NTM)}, $N$, is a quadruple
$\equiv (K, \Sigma, \Delta, s)$. The definitions of $K, \Sigma,$ and $s$ are
the same as in Definition~\ref{dtm}. However, $\Delta$, in lieu of $\delta$, is
a relation, not a map:
\[
\Delta \subseteq (K \times \Sigma) \rightarrow K \times \Sigma \times
[\{\leftarrow, \rightarrow, -\} \cup \{\text{``halt''}, \text{``yes''},
\text{``no''}\}].\footnotemark
\]
\end{defn}
\footnotetext{$\subset$ is used in \cite{CP}; however, one may utilize
$\subseteq$. Furthermore, we consider $\Delta$ a pair $(A, B) \in
\bigl((K \times \Sigma),\; K \times \Sigma \times [\{\leftarrow, \rightarrow,
-\} \cup \{\text{``halt''}, \text{``yes''}, \text{``no''}\}]\bigr)$ in the
discussion. In addition, the ``halt'' state will be dropped for a decision
machine in Section~\ref{HU:like}.}

\subsection{\cite{HU}-like Definition of NTM and DTM}
\label{HU:like}

\begin{defn}
\label{reasonable:TM}
A {\bf Turing Machine} (Deterministic Turing Machine, DTM) is a 7-tuple
$M = \langle Q, \Gamma, b, \Sigma, \delta, q_0, F \rangle$ where:
\begin{itemize}
\item $Q$ is a finite set of states.
\item $\Gamma$ is a finite set of tape alphabet symbols.\footnote{Later in the
  encoding sections, we allow $L, R, -$ as alphabet symbols. This is not part
  of the definition, but is a function of a specific encoding of a program $M$.}
\item $b \in \Gamma$ is the blank symbol.
\item $\Sigma \subseteq \Gamma \setminus \{b\}$ is the set of input symbols.
\item $\lambda \in \Gamma$ where $\lambda$ is the empty string. This acts as a
  ``wild card'' matching all symbols in $\Gamma$---see
  Section~\ref{sec:cefre-encoding}.
\item $\delta : Q \times \Gamma \rightarrow Q \times \Gamma \times \{L, R, -\}$
  is a partial function called the transition function, where $L$ is left shift,
  $R$ is right shift, and ``$-$'' is stationary.\footnote{Stationary is dropped
  from the verbatim \cite{HU} definition. It is useful, however, for blank,
  $\lambda$, and single-character inputs. $\lambda$ is as usual the empty
  string, which proves useful without loss of generality for
  Section~\ref{sec:cefre-encoding}.}
\item $q_0 \in Q$ is the initial state.
\item $F \subseteq Q$ is the set of final (accepting or rejecting) states. Pure
  final states are dropped in this definition. $F = \mathcal{A} \cup
  \mathcal{R}$, with $\mathcal{A}$ the accepting states and $\mathcal{R}$ the
  rejecting states, $\mathcal{A} \cap \mathcal{R} = \emptyset$.
\end{itemize}

A Nondeterministic Turing Machine (NTM) is obtained by replacing $\delta$ with
a transition relation
$\Delta \subseteq (Q \setminus F \times \Gamma) \times (Q \times \Gamma \times
\{L, R, -\})$.\footnote{We refer to $(Q \setminus F \times \Gamma)$ as the
first component and $(Q \times \Gamma \times \{L, R, -\})$ as the second
component of a pair in $\Delta$. The empty symbol $\lambda$ in the first
component matches any tape symbol, whereas $\lambda$ in the second component
performs no write.}
\end{defn}

Read/write permissions, ternary-to-binary branching, and compact notation for
$\Delta$ play a central role in this paper and its proofs. With
$\lambda \in \Gamma$ adjoined as a zero-length shorthand, transitions partition
into four classes:

\[
\begin{aligned}
\alpha_{\mathrm{YesReadYesWrite}} &\in (Q \setminus F \times \Gamma \setminus \{\lambda\}) \times (Q \times \Gamma \setminus \{\lambda\} \times \{L, R, -\}), \\
\alpha_{\mathrm{NoReadYesWrite}}  &\in (Q \setminus F \times \{\lambda\}) \times (Q \times \Gamma \setminus \{\lambda\} \times \{L, R, -\}),\footnotemark \\
\alpha_{\mathrm{YesReadNoWrite}}  &\in (Q \setminus F \times \Gamma \setminus \{\lambda\}) \times (Q \times \{\lambda\} \times \{L, R, -\}), \\
\alpha_{\mathrm{NoReadNoWrite}}   &\in (Q \setminus F \times \{\lambda\}) \times (Q \times \{\lambda\} \times \{L, R, -\}).
\end{aligned}
\]

\footnotetext{A ``blind'' write.}
Explicitly:
\begin{itemize}[nosep]
\item $\alpha_{\mathrm{YesReadYesWrite}}$ reads a single non-empty symbol from
  $\Gamma \setminus \{\lambda\}$ and writes a single non-empty symbol from
  $\Gamma \setminus \{\lambda\}$.
\item $\alpha_{\mathrm{NoReadYesWrite}}$ reads nothing ($\lambda$) and writes a
  single non-empty symbol from $\Gamma \setminus \{\lambda\}$.
\item $\alpha_{\mathrm{YesReadNoWrite}}$ reads a single non-empty symbol from
  $\Gamma \setminus \{\lambda\}$ and writes nothing ($\lambda$).
\item $\alpha_{\mathrm{NoReadNoWrite}}$ reads nothing ($\lambda$) and writes
  nothing ($\lambda$).
\end{itemize}

Furthermore, adjoining $\lambda$ to $\Gamma$ is purely a shorthand for a more
compressed encoding that avoids an excessive number of rows in $\Delta$.

Unless otherwise stated, moves $\{L, R\}$ are allowed; they are precluded on
nondeterministic triggers when we show that a single reserved destination
state~$0$ together with a three-slot \texttt{NONDET\_BUFFER}
(Section~\ref{sec:cefre-encoding}) suffices for both binary and ternary
branching while preserving time-order analysis. When \texttt{NONDET\_BUFFER} is
present, the encoded machine preloads three successor states into positional
slots $(S_1, S_2, S_3)$ (no global sorting is required) and invokes
nondeterminism exclusively by transitioning to the reserved destination
state~$0$, whereupon the universal simulator selects an index into that buffer.
Without \texttt{NONDET\_BUFFER}, a single nondeterministic source would not
suffice and multiple distinct transitions in $\Delta$ would be required.

Read/write permissions and controlled buffer mutability (writing into
\texttt{PROTOCOL\_BUFFER} and exchanging \texttt{NONDET\_BUFFER}) enable the
interactive handshake protocol and self-encoding machinery underlying the five
unconditional propositions proved in this paper, while strict polynomial timer
truncation (\texttt{OTAPE-TIMEALL}) ensures decidability and avoids
halting-problem undecidability pitfalls.

\subsection{Merging the Two Definitions for Turing Machines}
\label{merge}
Definition~\ref{reasonable:TM}, from \cite{HU}, replaces Definitions~\ref{dtm}
and~\ref{ntm} \cite{CP} for the rest of the paper. The machine is a decider:
the directive ``halt'' is not a transition. Acceptance and rejection are
membership in $F$. The table uses four columns. $\mathrm{Early}$ is the symbol
in Definitions~\ref{dtm} and~\ref{ntm}. $\mathrm{Later}$ is the symbol in
Definition~\ref{reasonable:TM}. $\mathrm{Rule}$ is the substitution.
$\mathrm{Difference}$ records what is dropped or narrowed. To convert a
formula, replace each $\mathrm{Early}$ symbol by the $\mathrm{Later}$ symbol in
the same row, then apply the $\mathrm{Rule}$.

\begin{center}
\renewcommand{\arraystretch}{1.25}
\begin{tabularx}{\linewidth}{|>{\raggedright\arraybackslash}p{0.12\linewidth}|>{\raggedright\arraybackslash}p{0.16\linewidth}|>{\raggedright\arraybackslash}X|>{\raggedright\arraybackslash}X|}
\hline
Early \cite{CP} & Later/Modified \cite{HU} & Rule & Difference \\
\hline
$K$ & $Q$ & Rename the state set. & None. Both are finite. \\
\hline
$s$ & $q_0$ & The initial state $s$ is written $q_0$, and $q_0\in Q$. & None. \\
\hline
$\Sigma$ & $\Gamma$ and $\Sigma$ & Split the alphabet. $\Gamma$ is the tape alphabet. $\Sigma\subseteq\Gamma\setminus\{b\}$ is the input alphabet. $\lambda\in \Gamma$. Length of $\lambda$ is zero. & \textbf{Changed.} The \cite{CP} $\Sigma$ held the blank and the endmarker. The later/modified $\Sigma$ does not. Without loss of generality, furthermore, $\Gamma$ and hence $\Sigma$ is always defined to contain the empty string symbol of length zero: $\lambda$.\\
\hline
$b$ & $b\in\Gamma$ & Keep the name. Remove $b$ from the input alphabet. & \textbf{Changed in type.} Blank is a tape symbol, not an input symbol. \\
\hline
$\triangleright$ & none & Delete the endmarker from the machine tuple. & \textbf{Dropped.} It is not a component of Definition~\ref{reasonable:TM}.\footnote{As an information point only, the marks $\rhd\rhd$ in an arbitrary machine encoding are delimiters, not this endmarker.} \\
\hline
$\leftarrow,\rightarrow,-$ & $L,R,-$ & A left move is written $L$. A right move is written $R$. A stationary move remains $-$. & Stationary is retained. It is not in the verbatim definition of \cite{HU}. \\
\hline
$\delta$ & $\delta$ & The domain $K\times\Sigma$ becomes $Q\times\Gamma$. The codomain loses the directives. The image lies in $Q\times\Gamma\times\{L,R,-\}$. & \textbf{Changed.} Partial function, read on the tape alphabet. \\
\hline
``halt'' & none & Delete the directive. & \textbf{Dropped.} A decider does not return an output string $v$. \\
\hline
``yes'', ``no'' & $F\subseteq Q$ & Accept and reject are states in $F$, not transition directives. Partition $F$ only if reject must be distinct. & \textbf{Changed.} An unpartitioned $F$ accepts. Section~\ref{sec:cefre-encoding} partitions into accept and reject states.  $F=\mathcal{A}\cup\mathcal{R}$, with $\mathcal{A}$ the accepting states and $\mathcal{R}$ the rejecting states, $\mathcal{A}\cap\mathcal{R}=\emptyset$. \\
\hline
$M(w)=v$ & none & Delete. & \textbf{Dropped} with ``halt''. \\
\hline
$M(w)=\nearrow$ & no transition into $F$ & The path never enters $F$. & Same fact, stated with $F$. \\
\hline
$\Delta\subseteq(K\times\Sigma)\rightarrow\cdots$ & $\Delta\subseteq(Q\setminus F\times\Gamma)\times(Q\times\Gamma\times\{L,R,-\})$ & Replace the arrow by a product of pairs. Restrict the first component to nonfinal states. & \textbf{Changed.} A relation, not a map. The product form is the one used below. \\
\hline
\end{tabularx}
\end{center}

A deterministic machine is the special case in which each pair in
$Q \setminus F \times \Gamma$ has at most one image under $\Delta$. The
encoding that follows is the encoding of this later tuple, for both the
relation and the partial function. The blank $b$ is not an end-of-tape symbol.
In Definitions~\ref{dtm} and~\ref{ntm} the left end of the used tape, for the
encoding, is the first symbol $b$, which the table drops from the machine
tuple. Definition~\ref{reasonable:TM} puts $b$ in $\Gamma$ and keeps it out of
$\Sigma$, so a transition may read $b$ and may write $b$. The machine is
writable on the blank. In the encoding sections
(Section~\ref{sec:cefre-encoding} and Section~\ref{sec:codewords-s}), raw
blanks $b$ are escaped by the two-symbol sequence \texttt{$\_\,\_$} so they never
interfere with tape-edge detection; specifically, \texttt{OTAPE-GEN} and the
witness suffix on \texttt{OTAPE-XSIM} operate over the reduced CEFRE/Huffman
alphabet $\Sigma_{\mathrm{GEN}}$ (with \texttt{v} and raw $b$ absent), while
\texttt{OTAPE-INPUT-SFLC} and \texttt{OTAPE-SELFWRITE(0/1)} retain the full
SFLC alphabet.

\subsection{Trivially There Exists a Total Order of States in a Basic Encoding}
\label{sec:to-basic}

A basic encoding such as the one of Section~\ref{sec:cefre-encoding},
``\nameref{sec:cefre-encoding},'' supplies a simple total order on states
directly from the order of appearance of the state tokens inside the
\texttt{STATE\_SECTION}. It is preferable to use this total order over the
orders constructed.

\begin{lemma}[Total order from \texttt{STATE\_SECTION}]
\label{lem:total-order-state-section}
\hfill\\
Let $\langle M \rangle$ be a basic encoding that contains a
\textup{\texttt{STATE\_SECTION}}. Write the state tokens that appear in that section, in
the order they are written, as $q_1, q_2, \dots, q_r$. The relation
\[
q_i \le_{\mathrm{STATE}} q_j \iff i \le j
\]
is a total order on the set of states that appear in the
\textup{\texttt{STATE\_SECTION}}.
\end{lemma}

\begin{proof}
The \texttt{STATE\_SECTION} is a finite contiguous block of the encoding. Its
state tokens therefore form a finite sequence $q_1, q_2, \dots, q_r$ in which
each token occupies a unique position. Define $q_i \le_{\mathrm{STATE}} q_j$
precisely when the position index of $q_i$ is at most the position index of
$q_j$. Reflexivity holds because every index satisfies $i \le i$. Antisymmetry
holds because distinct tokens occupy distinct positions, so $i \le j$ and
$j \le i$ force $i = j$ and therefore $q_i = q_j$. Transitivity is inherited
from the total order on the indices $\{1, \dots, r\}$. Every pair of tokens is
comparable because every pair of indices is comparable. Hence
$\le_{\mathrm{STATE}}$ is a total order on the states that appear in the
\texttt{STATE\_SECTION}.

The order $\le_{\mathrm{STATE}}$ is available as soon as a CEFRE encoding is
written and serves as a static structural property of \texttt{STATE\_SECTION}
alone. Note two deliberate decouplings used throughout the paper: (i)~total
order on runtime \texttt{NONDET\_BUFFER} triples $(S_1, S_2, S_3)$ is
\textbf{retired} (the three slots are exchanged positionally without sorting),
and (ii)~the intrinsic canonical state order $\prec_U$ underlying the Format~B
transition Huffman code of Appendix~\ref{app:format-b-huffman} is determined by
transition-graph rigidity ($\mathrm{Aut}(U_\delta) = \{\mathrm{id}\}$)
independently of the arbitrary \texttt{STATE\_SECTION} permutation $\sigma_Q$
emitted onto \texttt{OTAPE-GEN}.
\end{proof}

\subsection{Total Order in $\Delta$ Implies a Total Order States Potentially Minus Final States: $F$}

\begin{lemma}
\label{lem:total-order-Q}
A total order on \(\Delta\) induces a total order on the states that appear in \(\Delta\), as a source or as a destination. This holds for \(\Delta\) of Definitions~\ref{dtm} and~\ref{ntm} and for \(\Delta\) of Definition~\ref{reasonable:TM}. A final state that is never a destination does not appear in \(\Delta\), and the order on \(\Delta\) does not place it.\footnote{This is the degenerate case where the start state and final state are coincident and will be ignored herein.}
\end{lemma}

\begin{proof}
Write a pair of \(\Delta\) as \((A,B)\), with \(A\) the source and \(B\) the destination, in either definition. In Definitions~\ref{dtm} and~\ref{ntm} the source state lies in \(K\) and the destination state lies in \(K\). In Definition~\ref{reasonable:TM} the source state lies in \(Q\setminus F\) and the destination state lies in \(Q\). In both cases the state is the first component of the pair it belongs to.

Let \(\preceq\) be a total order on \(\Delta\). Let \(S\) be the set of states that occur in some pair of \(\Delta\), whether as the state of a source or as the state of a destination. For \(q,q'\in S\) write \(q\le_S q'\) when the \(\preceq\)-least pair in which \(q\) occurs precedes, or equals, the \(\preceq\)-least pair in which \(q'\) occurs. Reflexivity is immediate. If \(q\le_S q'\) and \(q'\le_S q\), the two states share the same least pair, so \(q=q'\). Transitivity follows from transitivity of \(\preceq\) on those least pairs. Any two states of \(S\) are comparable, because any two pairs are. Hence \(\le_S\) is a total order on \(S\).

The order reaches only \(S\). A state that is the source of no pair and the destination of no pair is not in \(S\). Under Definition~\ref{reasonable:TM} a final state is never a source, since the domain of \(\Delta\) is \((Q\setminus F)\times\Gamma\). If that final state is also never a destination, it is not in \(S\), and \(\preceq\) does not place it among the states. The same holds under Definitions~\ref{dtm} and~\ref{ntm} for any state of \(K\) that occurs in no pair. Such a state is ordered by a separate convention, or left unordered. The implication of the lemma is only for the states that \(\Delta\) mentions. \cite{grokassist-2026}
\end{proof}

Later in the Sections defining {\em fixed reasonable encodings} I will make reference to a total order on $\Delta$ this implication of Lemma~\ref{lem:total-order-Q} is implicit and the cited exception with respect to final states is trivially overcome by adding transition(s) to $\Delta$. For simplification, I will therefore assume that a total order on $\Delta$ implies a total order on $Q$ in the following work.

\subsection{Equivalence Relation for First Element of \texorpdfstring{$\Delta$}{Delta}}
\label{equiv}

\begin{defn}
\label{eqrel}
An {\bf equivalence relation} on a set $X$ is a binary relation $\sim$ on $X$
that is reflexive, symmetric, and transitive. For all $x, y, z \in X$:
$x \sim x$; if $x \sim y$ then $y \sim x$; and if $x \sim y$ and $y \sim z$
then $x \sim z$.
\end{defn}

\begin{defn}
\label{eqclass}
Let $\sim$ be an equivalence relation on a set $X$, as in
Definition~\ref{eqrel}. For $x \in X$, the {\bf equivalence class} of $x$ is
the set of every element of $X$ related to $x$:
\[
\overline{x} = \left\{ y \in X \;\middle\vert\; y \sim x \right\}.
\]
Elements of one equivalence class are related to each other, and to no element
outside that class.
\end{defn}

Note the following definition is nonstandard~\cite{munkres2000topology}:

\begin{defn}
\label{indexset}
An {\bf index set} for a set $X$ is a set $J$ together with a bijection
$J \to X$. The elements of $J$ are the indices.\footnote{\label{nonstandard}The
definition of an index set given in Definition~\ref{indexset} of the present
document is nonstandard. In the classical foundations of set theory and
topology an index set $I$ is simply the domain of an arbitrary function
$A : I \to \mathcal{S}$ (where $\mathcal{S}$ is any collection of mathematical
objects, most often a collection of sets), so that the indexed family is
written $(A_i)_{i \in I}$; the function $A$ is not required to be injective,
surjective, or bijective, and repetitions of objects under distinct indices are
expressly permitted. Equivalently, an indexed family of subsets of a fixed
ambient set $X$ is a map $I \to \mathcal{P}(X)$, and the only structural
requirement on $I$ is that it be a set; bijectivity onto $X$ itself is neither
demanded nor typical, as is readily seen in the standard constructions of
arbitrary unions, intersections, and Cartesian products. The present usage,
which forces a bijection $J \to X$ with $J \subseteq \mathbb{N}_0$, therefore
collapses the distinction between an indexing and an enumeration and is not the
notion appearing in the literature cited below~\cite{munkres2000topology}.}
\end{defn}

In this paper the index set of an equivalence class is a subset of
$\{0, 1, 2, \ldots\}$, and $\lvert J \rvert = \lvert X \rvert$.

Now, following Definition~\ref{reasonable:TM}, to simply express the idea of
nondeterminism, define the equivalence relation $\alpha \circsim \beta$, where
$\alpha, \beta \in \Delta$ and $\alpha \circsim \beta$ if the first element is
equal, namely for $\alpha = (A, B) \in \Delta$ and $\beta = (C, D) \in \Delta$,
so ``$\circsim$'' is defined as $A = C \iff \alpha \circsim \beta$. This is
based on equality of a portion of the transition map $\Delta$ (or any ordered
pair, taking the first element); hence it is symmetric, reflexive, and
transitive.

Define the equivalence class
\[
\overline{\alpha} = \left\{ \beta \in \Delta \;\big\vert\; \beta \circsim \alpha \;\text{where}\; \alpha \in \Delta \right\},
\]
which can be ordered with an index set
$I(\overline{\alpha}) \subseteq \{0, 1, 2, \ldots, \lvert \Delta \rvert - 1\} = I(\Delta)$
with an assumed TM $M = \langle Q, \Gamma, b, \Sigma, \delta, q_0, F \rangle$.\footnote{The
index set in the context of Section~\ref{sec:cefre-encoding} can be considered
a selector on the list of \texttt{TRANSITION\_SECTION} entries, labeled with
$0$-starting index (not written on the tape). This is a nonstandard definition
of the index set as noted in footnote~\ref{nonstandard}.}
The cardinality $\lvert I(\overline{\alpha}) \rvert$ is exactly the number of
nondeterministic branches for a given state/symbol pair in
$(Q \setminus F \times \Gamma)$. By Definition~\ref{indexset}, applying this to
$\overline{\alpha}$ yields a bijection $I(\overline{\alpha}) \to
\overline{\alpha}$ with $\lvert I(\overline{\alpha}) \rvert =
\lvert \overline{\alpha} \rvert$.

Thus for $\alpha \in \Delta$, each state/symbol combination may have zero or
more appropriate nondeterministic branches. This is the fundamental difference
between an NTM and a DTM, motivating NTM transition valency.

\subsection{NTM Transition Valency}
\label{sec:ntm-valency}

\begin{defn}
Define the {\bf transition valency} of a given Nondeterministic Turing Machine
$N$, denoted $\mathrm{Val}(N)$, as
\[
\mathrm{Val}(N) = \max \left\{ \lvert I(\overline{\alpha}) \rvert \;\Big\vert\;
\overline{\alpha} = \left\{ \beta \in \Delta \;\vert\; \beta \circsim \alpha
\;\text{where}\; \alpha \in \Delta \right\} \right\}.
\]
\end{defn}

A Deterministic Turing Machine is then a Nondeterministic Turing Machine $N$
with transition valency at most $1$:
\[
\mathrm{Val}(N) \le 1 \iff N \;\text{is a Deterministic Turing Machine}.
\]
An NTM-Val1 is the deterministic case: it may carry a \texttt{NONDET\_BUFFER}
field in the compact enhanced fixed reasonable encoding of
Section~\ref{sec:cefre-encoding}, but it never employs the reserved destination
special state $0$ (not to be confused with the starting state $q_0$).
Deterministic machines, and therefore NTM-Val1 machines, never contain state
$0$ as a destination. This is the encoding used for the deterministic writer
$X$ in the handshake protocol of Section~\ref{sec:handshake-protocol}.

The constructions of Section~\ref{sec:zero-nondet-buffer} show that both binary
and ternary branching can be realized with zero nondeterministic transitions in
$\Delta$, by reserving state $0$ exclusively as a destination and mediating all
choice through the three-slot \texttt{NONDET\_BUFFER}. The order analysis of
these machines is deferred to the Star algorithm of Section~\ref{simulation}.

\subsection{Definition of NTM-Val2}
\label{NTM-V2}

\begin{defn}
\label{defn:NTM-Val2}
An {\bf NTM-Val2} is an NTM in the sense of Definition~\ref{reasonable:TM}
whose transition relation $\Delta$ is a partial function (zero nondeterministic
transitions). The machine carries a three-slot \texttt{NONDET\_BUFFER} as
defined in Section~\ref{sec:cefre-encoding}. Exactly one of the three slots is
a duplicate of another. State $0$ appears only as a destination (the second
component of a pair in $\Delta$); it never appears as a source state. Upon
entry to the reserved destination state $0$, the simulator selects one of the
three buffer slots and transfers control to the state written there, as
formalized in Section~\ref{sec:zero-nondet-buffer}. All other transitions are
ordinary deterministic members of $\Delta$.
\end{defn}

The single duplicate in the buffer realizes binary branching. Without the
buffer the same branching would require multiple distinct transitions from a
source state; the reserved destination state $0$ and the buffer eliminate that
requirement. The order analysis is given by the Star algorithm of
Section~\ref{simulation}.

\subsection{The NTM-Val3}
\label{sec:val3-s3}

\begin{defn}
\label{defn:NTM-Val3}
An {\bf NTM-Val3} is an NTM in the sense of Definition~\ref{reasonable:TM}
whose transition relation $\Delta$ is a partial function (zero nondeterministic
transitions). The machine carries a three-slot \texttt{NONDET\_BUFFER} as
defined in Section~\ref{sec:cefre-encoding}. The three slots contain pairwise
distinct states; a duplicate produces a spin-to-reject. State $0$ appears only
as a destination (the second component of a pair in $\Delta$); it never appears
as a source state. Upon entry to the reserved destination state $0$, the
simulator selects one of the three buffer slots and transfers control to the
state written there, as formalized in Section~\ref{sec:zero-nondet-buffer}. All
other transitions are ordinary deterministic members of $\Delta$.
\end{defn}

The three pairwise-distinct buffer entries $(S_1, S_2, S_3)$ realize ternary
branching in their runtime positional order (no sorting by
\texttt{STATE\_SECTION} order is required). The order analysis is given by the
Star algorithm of Section~\ref{simulation}.

\subsection{Zero Nondeterministic Transitions Suffice in the Encoding, with a Reserved State \texorpdfstring{$0$}{0}: Bifurcation and Trifurcation via the \texttt{NONDET\_BUFFER}}
\label{sec:zero-nondet-buffer}

When running a program description of the type described in
Section~\ref{sec:cefre-encoding}, the constructions that follow show that zero
nondeterministic transitions, together with a reserved state number $0$ and a
fixed \texttt{NONDET\_BUFFER}, are sufficient for both binary and ternary
branching.

State $0$ is reserved for the remainder of the paper for this purpose. It is
not to be confused with the starting state $q_0$. In every encoding of the
compact enhanced fixed reasonable form of Section~\ref{sec:cefre-encoding},
state $0$ appears only as a destination (the second component of a pair in
$\Delta$). There is never a transition in $\Delta$ whose source state is $0$.
The \texttt{NONDET\_BUFFER} is always present and is filled with exactly three
state fields. For an NTM-Val2 one of the three fields is a duplicate; for an
NTM-Val3 the three fields are pairwise distinct. Total order on
\texttt{NONDET\_BUFFER} is \textbf{retired}: the three slots $(S_1, S_2, S_3)$
are populated in their runtime encounter order and exchanged verbatim in
positional order during the handshake protocol
(Lemma~\ref{lem:total-order-state-section} remains a static structural property
of \texttt{STATE\_SECTION} only).

The buffer holds the list of successor states. The nondeterministic simulator
(\texttt{UNTM-L(2)-D}) merely selects an index into that list and transfers
control to the corresponding state when the simulated machine enters the
reserved state $0$. All other transitions are ordinary deterministic members of
$\Delta$. Without the buffer the same branching would require multiple distinct
transitions from the source state. Because the buffer is finite, any finite
subset of its slots may be named by a finite-state mechanism.

\begin{theorem}
\label{thm:zero-nondet-all}
Let $N$ be an NTM-Val2 or an NTM-Val3 in the sense of
Definitions~\ref{defn:NTM-Val2} and~\ref{defn:NTM-Val3}. There exists an
encoding of $N$ in which the transition relation $\Delta$ is a partial function
(zero nondeterministic transitions) and the \textup{\texttt{NONDET\_BUFFER}} contains
three state fields, such that every computation path of $N$ that uses
nondeterminism does so only by selecting one of the three buffer slots upon
entry to the reserved state $0$ and transferring control to the state written
in that slot. All other transitions are deterministic.
\end{theorem}

\begin{proof}
Reserve state~$0$ as the unique pure destination trigger (never a source
state). Whenever the original machine executes a nondeterministic step, load
its (at most three) destination states into the three positional slots
$(S_1, S_2, S_3)$ of \texttt{NONDET\_BUFFER} in runtime order (using a
duplicate when the original valency is two, or a dedicated 1-step forwarding
clone under Priority~1 non-minimized \texttt{NTM-Val3} normal form), and
replace the original nondeterministic transition by a deterministic transition
that writes nothing, does not move, and enters state~$0$.

A nondeterministic step of the simulator consists of the following sequence:
\begin{enumerate}
\item The simulated machine enters state $0$.
\item The simulator nondeterministically selects an index $i \in \{0, 1, 2\}$.
\item It copies the state occupying slot $i$ of the \texttt{NONDET\_BUFFER}
  into the current-state register.
\item It continues from that state by ordinary deterministic transitions of
  $\Delta$.
\end{enumerate}
Because every pair in the new relation $\Delta$ has a unique image, the only
branching that occurs is the choice of $i$. The simulation therefore realizes
every path of the original machine, and no nondeterministic transition remains
in $\Delta$.
\end{proof}

\paragraph{Pseudo-code for the full-buffer (ALL) case.}
The following fragment is executed by the universal simulator whenever the
simulated machine enters the reserved state $0$. The buffer is assumed already
filled.

\begin{algorithmic}[1]
\If{current state is the reserved state $0$}
  \State nondeterministically select index $i \in \{0, 1, 2\}$
  \State copy \texttt{NONDET\_BUFFER}[$i$] into the current-state register
  \State resume ordinary deterministic simulation
\Else
  \State apply the unique deterministic transition of $\Delta$
\EndIf
\end{algorithmic}

The same fragment serves both the binary and ternary cases; only the presence
or absence of a duplicate in the buffer changes.

\begin{lemma}[General finite-subset selection]
\label{lem:buffer-subset}
Let the \textup{\texttt{NONDET\_BUFFER}} contain three state fields. Let
$S \subseteq \{0, 1, 2\}$ be any nonempty subset that can be named by a
finite-state mechanism of the simulator (the mechanism is not required to be
the handshake protocol). Upon entry to the reserved state $0$ the simulator may
restrict its nondeterministic choice to the slots indexed by $S$ and transfer
control to the state written in the chosen slot. The resulting machine still
recognizes the same language, and $\Delta$ remains a partial function.
\end{lemma}

\begin{proof}
The set $S$ is finite and is computed by a finite-state transducer before the
choice. The simulator simply replaces the unrestricted selection
$i \in \{0, 1, 2\}$ by the restricted selection $i \in S$. Every path that was
possible under the full buffer remains possible under a suitable choice of $S$,
and no new paths are introduced. Determinism of $\Delta$ is unchanged.
\end{proof}

The handshake protocol of Section~\ref{sec:handshake-protocol} supplies one
concrete instance of the finite-state mechanism of
Lemma~\ref{lem:buffer-subset}. In that protocol the values $c$ and $\gamma$
together name a two-element subset of the buffer slots, while the hidden
nondeterministic bit $\tau$ selects exactly one element of that subset. The
following lemma records the instance; a short synopsis of the protocol appears
after the statement.

\begin{lemma}[Handshake-protocol instance]
\label{lem:handshake-subset}
In the handshake protocol of Section~\ref{sec:handshake-protocol}, the pair
$(c, \gamma)$ names a two-element subset $S \subseteq \{0, 1, 2\}$ of the
\textup{\texttt{NONDET\_BUFFER}} slots, and the hidden nondeterministic value $\tau$
selects exactly one index $i \in S$. Upon entry to the reserved state $0$ the
simulator transfers control to the state written in slot $i$. The resulting
selection is a special case of Lemma~\ref{lem:buffer-subset}.
\end{lemma}

\begin{proof}
By the protocol, $c$ and $\gamma$ are written into finite-state registers
before the simulated machine enters state $0$. Those two values determine a
unique two-element set $S$. The bit $\tau$ is chosen nondeterministically by
the simulator and is not visible to the deterministic writer. The simulator
therefore executes the restricted selection of Lemma~\ref{lem:buffer-subset}
with this particular $S$. The rest of the claim follows from that lemma.
\end{proof}

\paragraph{Synopsis of the handshake selection.}
\hfill\\
The challenger writes a triple of states into the \texttt{NONDET\_BUFFER}. The
values $c$ and $\gamma$ (visible to both parties) designate two of the three
slots. The simulator then chooses $\tau \in \{0, 1\}$ and takes the
corresponding slot of the designated pair. The writer never observes $\tau$.

\paragraph{Pseudo-code for the subset case.}
The following fragment is the trivial implementation of
Lemma~\ref{lem:buffer-subset}. The finite-state mechanism that computes the
nonempty set $S$ is left unspecified; the handshake instance of
Lemma~\ref{lem:handshake-subset} is one possible mechanism.

\begin{algorithmic}[1]
\If{current state is the reserved state $0$}
  \State compute nonempty $S \subseteq \{0, 1, 2\}$ by the finite-state mechanism
  \State nondeterministically select index $i \in S$
  \State copy \texttt{NONDET\_BUFFER}[$i$] into the current-state register
  \State resume ordinary deterministic simulation
\Else
  \State apply the unique deterministic transition of $\Delta$
\EndIf
\end{algorithmic}

In all encodings of the paper the same two fragments are used. For an NTM-Val3
the three buffer entries must be pairwise distinct; a duplicate produces a
spin-to-reject.

\section{Ordered Two-Color Coverings and the Bit Reduction}
\label{sec:ordered-coverings}

\subsection{A Partially Related Problem Statement}

Let $h \ge 2$ states be given in a known positional order
$A_0 < A_1 < \cdots < A_{h-1}$. A covering assigns each state one of two
colors, written as bits $p_0, p_1, \ldots, p_{h-1} \in \{0, 1\}$, where $0$ is
YES-T-color and $1$ is NO-T-color.\footnote{Here $p_i$ is a bit {\bf not} a
prime; it is clear from context in this paper.} There are $2^h$ such coverings.
The monochromatic coverings are the two constant strings $\mathbf{0}$ and
$\mathbf{1}$.

The order does not by itself reduce the count below $2^h$. What reduces the
count is the encoding imposed on top of the order: a linear map
\[
\varphi : \{0, 1\}^h \to \{0, 1\}^{h-2}
\]
that is equivariant under complement,
\[
\varphi(p \oplus \mathbf{1}) = \varphi(p) \oplus \mathbf{1},\footnotemark
\]
\footnotetext{The symbol $\oplus$ denotes bitwise exclusive or (XOR).}
and that sends the two constant strings to the two constant strings of the
shorter code. The coordinates of $\varphi$ are parity functionals of odd
weight, exactly as with multiple cumulative parities for $h = 8$. Because each
functional has odd weight, flipping every input bit flips every output bit, and
the two monochromatic coverings are the unique preimages of the two constant
output strings.

This section presents an intuition that was at first not readily apparent: that
ejection of monochromatic states buys uncertainty, yet above $h = 3$ there is
no appreciable gain. After exploring up to $h = 8$, these tables established
that a trifurcation ($h = 3$) with ejection of monochromatic states suffices,
while providing clean parity symmetries facilitating XOR operations in the
handshake protocol where Shannon's one-time pad theorem applies.

\subsection{The Counts}
\label{sec:counts}

Write $N_{\mathrm{ex}} = 2^h - 2$ and $N_{\mathrm{in}} = 2^h$. The raw encoding
charges one state per covering and $\lceil \log_2 N \rceil$ bits. The ordered
encoding, equivariant under complement, distinguishes $2^{h-2}$ states and
records each in $h - 2$ bits, whether or not the monochromatic pair is
retained.\footnote{The ordered columns agree on both sides of the table. The
two monochromatic coverings are ejected from the state count, but the
complement-equivariant map sends them to the two constant codes, and that
distinction is carried by the residual parity bit rather than by additional
states. Excluding them therefore removes no ordered state and adds no ordered
bit. The parity is the slot they occupy.}

\begin{center}
\begin{tabular}{c|cc|cc|cc|cc}
 & \multicolumn{4}{c|}{excluded} & \multicolumn{4}{c}{included} \\
$h$ & \multicolumn{2}{c}{raw} & \multicolumn{2}{c|}{ordered} & \multicolumn{2}{c}{raw} & \multicolumn{2}{c}{ordered} \\
 & states & bits & states & bits & states & bits & states & bits \\
\hline
2 & 2 & 1 & 1 & 0 & 4 & 2 & 1 & 0 \\
3 & 6 & 3 & 2 & 1 & 8 & 3 & 2 & 1 \\
4 & 14 & 4 & 4 & 2 & 16 & 4 & 4 & 2 \\
5 & 30 & 5 & 8 & 3 & 32 & 5 & 8 & 3 \\
6 & 62 & 6 & 16 & 4 & 64 & 6 & 16 & 4 \\
7 & 126 & 7 & 32 & 5 & 128 & 7 & 32 & 5 \\
8 & 254 & 8 & 64 & 6 & 256 & 8 & 64 & 6 \\
9 & 510 & 9 & 128 & 7 & 512 & 9 & 128 & 7 \\
\end{tabular}
\end{center}

The formulas are
\begin{align*}
N_{\mathrm{ex}} &= 2^h - 2, &
N_{\mathrm{in}} &= 2^h,\\
\text{raw states} &= N, &
\text{raw bits} &= \lceil \log_2 N \rceil,\\
\text{ordered states} &= 2^{h-2}, &
\text{ordered bits} &= h - 2.
\end{align*}
The ordered state count is $2^{h-2}$ in both columns because the
complement-equivariant map sends the two constant strings to the two constant
codes: retaining or ejecting them changes neither the number of states
distinguished nor the bits used. For $h = 8$ the ordered encoding uses $64$
states and $6$ bits, as in the valency-$8$ construction. For $h \ge 4$ the
ordered bit count lies strictly below the raw floor of the excluded case.

The ejection of the two monochromatic coverings frees no bit:
$\lceil \log_2(2^h - 2) \rceil = h$ for $h \ge 2$. The reduction from $h$ bits
to $h - 2$ bits is a lossy compression under the positional order, not a saving
from the ejection. The single residual bit is the parity of the tree color. No
second subliminal bit arises from removing the constants.

\subsection{Why the Order of States Matters -- and Reduces the Number of Bits Required for an Information Theoretic Decision}

Without an order, the $h$ bits are an unstructured string and no bit can be
dropped. With an order, the positions are canonical, so a parity functional has
a well-defined support. Complement equivariance then forces every retained
functional to have odd weight, and the two constant strings become the unique
vectors that every odd-weight functional evaluates to the same constant.
Ejecting them costs nothing further: they are already the kernel of the
distinction the code makes. The residual freedom after the $h - 2$ bits is one
bit, realized as the parity of the tree color, as in the valency-$8$
construction.

\subsection{Worked Example, \texorpdfstring{$h=4$}{h=4}}

The states are $S < T < U < V$, bits $p_0 p_1 p_2 p_3$. The raw covering uses
$h = 4$ bits. The ordered encoding uses
\[
h - 2 = 2
\]
bits, by the formula of Section~\ref{sec:counts}. As a naive first attempt,
consider the two-bit code
\begin{align*}
b_0 &= p_0 \oplus p_1 \oplus p_2,\\
b_1 &= p_0 \oplus p_3.
\end{align*}
Here $b_0$ has odd weight~$3$ (flipping under complementation), whereas $b_1$
has \emph{even} weight~$2$ (remaining invariant under complementation, as seen
by comparing $0001 \mapsto 01$ and $1110 \mapsto 01$ in the table below). The
reduction for $h = 4$ is:
\begin{align*}
N_{\mathrm{ex}} &= 2^4 - 2 = 14, & \text{raw bits} &= \lceil \log_2 14 \rceil = 4, & \text{ordered bits} &= 2,\\
N_{\mathrm{in}} &= 2^4 = 16, & \text{raw bits} &= 4, & \text{ordered bits} &= 2.
\end{align*}
The ordered state count is $2^{h-2} = 4$ in both cases.

The sixteen coverings, the reduced bits in binary, and the count:
\begin{center}
\begin{tabular}{c|c|c|c|c}
covering & reduced bits & $b_0$ & $b_1$ & note \\
\hline
0000 & 00 & 0 & 0 & monochromatic, ejected \\
0001 & 01 & 0 & 1 & \\
0010 & 11 & 1 & 1 & \\
0011 & 10 & 1 & 0 & \\
0100 & 11 & 1 & 1 & \\
0101 & 10 & 1 & 0 & \\
0110 & 00 & 0 & 0 & \\
0111 & 01 & 0 & 1 & \\
1000 & 11 & 1 & 1 & \\
1001 & 10 & 1 & 0 & \\
1010 & 00 & 0 & 0 & \\
1011 & 01 & 0 & 1 & \\
1100 & 10 & 1 & 0 & \\
1101 & 11 & 1 & 1 & \\
1110 & 01 & 0 & 1 & \\
1111 & 11 & 1 & 1 & monochromatic, ejected \\
\end{tabular}
\end{center}

Because $b_1$ has even weight, this naive pair fails full complement
equivariance; Section~\ref{sec:flip-symmetry} immediately repairs $b_1$ by
enforcing odd weight on every coordinate functional.

\subsection{Flip Symmetry across Pascal's Triangle}
\label{sec:flip-symmetry}

The formulas of the preceding example do not complement the code when the
covering is complemented: $b_1 = p_0 \oplus p_3$ has even weight, so it is
fixed by the global flip. The corrected code gives both bits odd weight:
\begin{align*}
b_0 &= p_0 \oplus p_1 \oplus p_2,\\
b_1 &= p_0 \oplus p_1 \oplus p_3.
\end{align*}
Each functional has weight $3$. Consequently
\[
\varphi(p \oplus 1111) = \varphi(p) \oplus 11,
\]
and the weight-$k$ covering is sent to the weight-$(4 - k)$ covering, the
opposite side of Pascal's triangle.

\begin{center}
\begin{tabular}{c|c|c|c|c}
covering & wt & reduced & complement & complement reduced \\
\hline
0000 & 0 & 00 & 1111 & 11 \\
0001 & 1 & 01 & 1110 & 10 \\
0010 & 1 & 10 & 1101 & 01 \\
0011 & 2 & 11 & 1100 & 00 \\
0100 & 1 & 11 & 1011 & 00 \\
0101 & 2 & 10 & 1010 & 01 \\
0110 & 2 & 01 & 1001 & 10 \\
0111 & 3 & 00 & 1000 & 11 \\
1000 & 1 & 11 & 0111 & 00 \\
1001 & 2 & 10 & 0110 & 01 \\
1010 & 2 & 01 & 0101 & 10 \\
1011 & 3 & 00 & 0100 & 11 \\
1100 & 2 & 00 & 0011 & 11 \\
1101 & 3 & 01 & 0010 & 10 \\
1110 & 3 & 10 & 0001 & 01 \\
1111 & 4 & 11 & 0000 & 00 \\
\end{tabular}
\end{center}

In every row the reduced bits of the complement are the reduced bits
exclusive-ored with $11$, and the weights sum to $4$.

The general rule: a coordinate functional flips under the global complement if
and only if its weight is odd. For the ordered encoding of $h$ bits into
$h - 2$ bits, choose $h - 2$ subsets each of odd cardinality. Then
\[
\varphi(p \oplus \mathbf{1}_h) = \varphi(p) \oplus \mathbf{1}_{h-2},
\]
and weight $k$ is carried to weight $h - k$.

\subsection{Worked Example, \texorpdfstring{$h=3$}{h=3}}

For this paper this is the most important example, as we utilize the NTM-Val3
with only {\bf one} three-way trifurcation and a \texttt{NONDET\_BUFFER} (as
described in Section~\ref{sec:cefre-encoding}). The three exchanged positional
\texttt{NONDET\_BUFFER} slots are indexed $(S_1, S_2, S_3)$ (written $S, T, U$
below; global sorting of \texttt{NONDET\_BUFFER} is retired). Write
$p = p_0 p_1 p_2$ for the triple of color bits; $p$ is not a prime here, and
the two uses are clear by context. The raw covering uses $h = 3$ bits. The
ordered encoding uses
\[
h - 2 = 1
\]
bit. The one-bit code is
\[
b_0 = p_0 \oplus p_1 \oplus p_2,
\]
of weight $3$, hence odd, so the map is complement-equivariant by the general
rule of Section~\ref{sec:flip-symmetry}.\footnote{After ejection of the
monochromatic triples, when we have an indexed triple of variables or states,
the parity of the system expresses all we need without ambiguity.} The
reduction for $h = 3$:
\begin{align*}
N_{\mathrm{ex}} &= 2^3 - 2 = 6, & \text{raw bits} &= \lceil \log_2 6 \rceil = 3, & \text{ordered bits} &= 1,\\
N_{\mathrm{in}} &= 2^3 = 8, & \text{raw bits} &= 3, & \text{ordered bits} &= 1.
\end{align*}
The ordered state count is $2^{h-2} = 2$ in both cases.

\begin{lemma}
\label{lem:h3-equivariant}
For $h = 3$, the ordered encoding $b_0 = p_0 \oplus p_1 \oplus p_2$ is
complement-equivariant:
\[
\varphi(p \oplus 111) = \varphi(p) \oplus 1.
\]
After ejection of the monochromatic coverings $000$ and $111$, exactly one bit
remains. That bit is the subliminal channel, and it is also the full expression
of the ordered encoding: it distinguishes the six remaining coverings up to
complement. There is no second bit.
\end{lemma}

\begin{proof}
The functional $b_0 = p_0 \oplus p_1 \oplus p_2$ has weight $3$, which is odd.
By the general rule of Section~\ref{sec:flip-symmetry}, a coordinate functional
flips under the global complement if and only if its weight is odd. Hence
\[
\varphi(p \oplus 111) = b_0(p \oplus 111) = b_0(p) \oplus 1 = \varphi(p) \oplus 1.
\]
The six remaining coverings map to two codes, $0$ and $1$. The map does not
distinguish which of the three weight-$1$ coverings was seen, nor which of the
three weight-$2$. It distinguishes only the parity. One bit carries the
subliminal channel and expresses every ordered possibility the construction
retains. A second bit is not produced by the ejection and is not available.
\end{proof}

The eight coverings, the reduced bit, and the complements:
\begin{center}
\begin{tabular}{c|c|c|c|c}
covering & wt & reduced & complement & complement reduced \\
\hline
000 & 0 & 0 & 111 & 1 \\
001 & 1 & 1 & 110 & 0 \\
010 & 1 & 1 & 101 & 0 \\
011 & 2 & 0 & 100 & 1 \\
100 & 1 & 1 & 011 & 0 \\
101 & 2 & 0 & 010 & 1 \\
110 & 2 & 0 & 001 & 1 \\
111 & 3 & 1 & 000 & 0 \\
\end{tabular}
\end{center}
Complementing a covering flips the single reduced bit, and the weights sum to
$3$. The two constant coverings, weight $0$ and weight $3$, are the ejected
monochromatic pair. Six coverings remain, recorded in $h - 2 = 1$ bit, against
the raw floor of $3$.

\subsection{Subliminal Bits by \texorpdfstring{$h$}{h}}
\label{sec:subliminal-bits}

The ordered encoding uses $\max(h - 2, 0)$ bits. For $h \ge 2$ the meaningful
content after ejecting the monochromatic pair is
$\lceil \log_2(2^h - 2) \rceil$ bits. The subliminal count is the difference:
\[
\text{subliminal}(h) = \lceil \log_2(2^h - 2) \rceil - \max(h - 2, 0),
\qquad h \ge 2.
\]
This gives $1$ for $h = 2$ and $2$ for $h \ge 3$. One bit is reserved for the
residual parity of the tree color; the remainder is the free channel. For
$h = 2$ the single subliminal bit is the message itself, so the free channel is
$0$ (zero).\footnote{We use the parlance of subliminal channels because of the
richness of the academic literature---for example one-time pads and their
security---yielding information-theoretic intuition for how positional order of
colored states reduces the bits needed to represent a path in a decision tree.}
Again, this section lays out the intuition for why trifurcation and trinary
trees with ejection of monochromatic states suffice.

\begin{center}
\begin{tabular}{c|c|c|c|c}
$h$ & unordered bits & ordered bits & subliminal bits & free channel \\
\hline
0 & 0 & 0 & 0 & 0 \\
1 & 1 & 0 & 1 & 0 \\
2 & 2 & 0 & 1 & 0 \\
3 & 3 & 1 & 2 & 1 \\
4 & 4 & 2 & 2 & 1 \\
5 & 5 & 3 & 2 & 1 \\
6 & 6 & 4 & 2 & 1 \\
7 & 7 & 5 & 2 & 1 \\
8 & 8 & 6 & 2 & 1 \\
9 & 9 & 7 & 2 & 1 \\
\end{tabular}
\end{center}

For $h = 2$ the subliminal bit is the message: two non-monochromatic coverings,
one bit, no free channel. For $h \ge 3$ the ordering frees two bits. One is the
parity, as in the valency-$8$ construction. The other is the free subliminal
bit. For $h = 8$ this is the reduction from $8$ raw bits to $6$ ordered bits.

\section{The Handshake Protocol}
\label{sec:handshake-protocol}

This handshake protocol is the heart of the construction required to understand
the language family $\EuScript{L}^{\delta, j}_{\eta, K}$ and symmetric
differences $\Delta^{(j)}_{\eta, K}$. The protocol is a two-party interaction
between the nondeterministic challenger (\texttt{UNTM-L(2)-D}$_{\delta, j}$)
and the deterministic writer ($X$ --- an interpreted NTM-Val1 machine). All
protocol writes by $X$ are confined to \texttt{OTAPE-XSIM} (the overlapped work
tape for the interpreted DTM $X$), and \texttt{ZIP} explicitly skips both
\texttt{PROTOCOL\_BUFFER} and \texttt{NONDET\_BUFFER} on \texttt{OTAPE-MSIM}.
THERE IS ONLY ONE REAL TAPE IN THIS CONSTRUCTION (all logical tapes are
alphabet-expanded \texttt{OTAPES} per Section~\ref{sec:overlapped-and-vtapes}).
Total order on \texttt{NONDET\_BUFFER} is \textbf{retired}: at each state-$0$
visit, the three distinct successor states $(S_1, S_2, S_3)$ are exchanged
verbatim in their runtime scan order (positional slots $A, B, C$ corresponding
to indices $1, 2, 3$ in Table~\ref{tab:selector-traversals}). The traverse bit
$\tau \in \{0, 1\}$ is chosen nondeterministically via native existential
nondeterminism ($\exists$) by \texttt{UNTM-L(2)-D}$_{\delta, j}$ and remains
fully hidden from the DTM until the subsequent round. The raw bit $s \in \{0, 1\}$
is written by $X$ into \texttt{SELFWRITE\_FIELD}, while the outer driver XORs
$s$ with its live Format~B transition-parity bit $t \in \{0, 1\}$
(Appendix~\ref{app:format-b-huffman}) to obtain the actual composite self-write
bit $\tilde{s} = s \oplus t$. The symbols decoded from $\tilde{s}$ onto the
active \texttt{OTAPE-SELFWRITE} tape are encoded by the complete prefix-free
codewords of Section~\ref{sec:codewords-s}; those codewords are part of the
language definition (Definition~\ref{defn:LX}).

On \texttt{OTAPE-XSIM} the interpreted machine $X$, running on
$\lllcompact X \rrrcompact \lllcompact M \rrrcompact \omega^{(r)}$, is
deterministic. The single faithful self-encoding $\lllcompact M \rrrcompact \in
\mathcal{I}(U_\delta, a)$ together with the Run-$r$ suffix $\omega^{(r)}$
resides on \texttt{OTAPE-GEN}, and \texttt{OTAPE-XSIM} receives the exact
initialized \texttt{OTAPE-MSIM} image as its suffix. The \texttt{NONDET\_BUFFER}
inside the encoding of $X$ is a handshake-protocol field only: the challenger
loads $X$'s\\ expanded/contracted \texttt{NONDET\_BUFFER} with the unordered
positional triple $(S_1, S_2, S_3)$ directly from \texttt{OTAPE-MSIM}, and $X$
selects $(c, \gamma)$ strictly as a function of that provided positional order.
Accessing reserved state~$0$ is the end-of-round signal for $M$, not a native
nondeterministic transition of $X$. An attempted left move that would leave
\texttt{OTAPE-XSIM} is not a fault; it is the signal that the current odd round
is complete and that \texttt{UNTM-L(2)-D}$_{\delta, j}$ may now read
\texttt{PROTOCOL\_BUFFER}. The driver fills the requisite reply fields
(\texttt{J\_SUB\_I} and, for fixed $K \ge 1$, the disclosed 1-bit
\texttt{B\_STICKY} field) and returns control to $X$. The precise mechanics of
this exchange are given in Section~\ref{sec:protocol-control-transfer}.

The admissible coloring is denoted
$\gamma = (A, B, C) \in \{0, 1\}^3 \setminus \{000, 111\}$ (with the two
monochromatic coverings ejected). Its parity is
$\mathrm{parity} = A \oplus B \oplus C$. Table~\ref{tab:selector-traversals}
specifies how the selector pair $(c, \mathrm{parity})$ and coloring $\gamma$
map to a two-element subset of the exchanged positional \texttt{NONDET\_BUFFER}
slots $(A, B, C) = (S_1, S_2, S_3)$ (indices $1, 2, 3$). Note that the
signaling left movement on \texttt{OTAPE-XSIM} against the left-end delimiter
$b$ triggers a no-operation and hands control back to the outer driver without
overwriting $b$.

\begin{table}[H]
\centering
\caption{Selector pairs $(c, \mathrm{parity})$ and the implied $\tau$-traversals over positional \texttt{NONDET\_BUFFER} slots $A, B, C$ (indices $1, 2, 3$) for all six admissible non-monochromatic colorings.}
\label{tab:selector-traversals}
\begin{tabular}{|c|c|ccc|l|}
\hline
$c$ & $\mathrm{parity}$ & $A$ & $B$ & $C$ & selection implies $\tau$ traversal of \\
\hline
$0$ & $0$ & $1$ & $1$ & $0$ & traverse $A$ and $C$ (slots $1, 3$) \\
$1$ & $0$ & $1$ & $1$ & $0$ & traverse $B$ and $C$ (slots $2, 3$) \\
\hline
$0$ & $0$ & $1$ & $0$ & $1$ & traverse $A$ and $B$ (slots $1, 2$) \\
$1$ & $0$ & $1$ & $0$ & $1$ & traverse $B$ and $C$ (slots $2, 3$) \\
\hline
$0$ & $0$ & $0$ & $1$ & $1$ & traverse $A$ and $B$ (slots $1, 2$) \\
$1$ & $0$ & $0$ & $1$ & $1$ & traverse $A$ and $C$ (slots $1, 3$) \\
\hline
$1$ & $1$ & $0$ & $0$ & $1$ & traverse $A$ and $C$ (slots $1, 3$) \\
$0$ & $1$ & $0$ & $0$ & $1$ & traverse $B$ and $C$ (slots $2, 3$) \\
\hline
$1$ & $1$ & $0$ & $1$ & $0$ & traverse $A$ and $B$ (slots $1, 2$) \\
$0$ & $1$ & $0$ & $1$ & $0$ & traverse $B$ and $C$ (slots $2, 3$) \\
\hline
$1$ & $1$ & $1$ & $0$ & $0$ & traverse $A$ and $B$ (slots $1, 2$) \\
$0$ & $1$ & $1$ & $0$ & $0$ & traverse $A$ and $C$ (slots $1, 3$) \\
\hline
\end{tabular}
\end{table}

Let the 1-indexed MACRO run be $r \in \{1, 2, \ldots, \rho\}$ ($\rho = 2$ in
Regime~I; $\rho(\ell) = \ell^\eta$ in Regime~II), and set
$\mathrm{mtape\_choice} = (r + 1) \bmod 2$. Here follows the heartbeat of the
handshake protocol (detailed in Algorithm~\ref{alg:handshake-fixedk},
Section~\ref{sec:handshake-pseudocode}):

\begin{description}
\item[Round~0 (NTM --- encoding of $M$ on active \texttt{OTAPE-MSIM}$((r+1)\bmod 2)$).]
The round starts when reserved state~$0$ is accessed during the simulation of
$M$ on \texttt{OTAPE-MSIM}(\texttt{mtape\_choice}), loading $M$'s three
distinct successor states $(S_1, S_2, S_3)$ into \texttt{NONDET\_BUFFER} in
runtime positional order. The driver discloses the initial challenge bit
$J_0^{(r)} = (r + 1 + j) \bmod 2$ (alongside \texttt{B\_STICKY} when $K \ge 1$)
in \texttt{PROTOCOL\_BUFFER} on \texttt{OTAPE-XSIM} and copies the unordered
positional triple $(S_1, S_2, S_3)$ from \texttt{OTAPE-MSIM} into $X$'s
expanded/contracted \texttt{NONDET\_BUFFER} on \texttt{OTAPE-XSIM}. Control is
then transferred to the DTM $X$ on \texttt{OTAPE-XSIM}.

\item[Round~1 (DTM --- encoding of $X$ on \texttt{OTAPE-XSIM}; $(\chi_0, \chi_1)$ committed once).]
Upon receiving $J_0^{(r)}$ (and \texttt{B\_STICKY} when $K \ge 1$) together
with $(S_1, S_2, S_3)$, the DTM commits the two predicted outcomes ONCE and
only ONCE for MACRO run $r$,
\[
\chi_0, \chi_1 \in \{0, 1\},
\]
together with its first bifurcated compact certificate selector $c$, its first
raw self-write bit $s$, and its first admissible non-monochromatic coloring
$\gamma = (A, B, C)$---all placed in $X$'s \texttt{PROTOCOL\_BUFFER} on
\texttt{OTAPE-XSIM}. The end of the commitment is signaled by a left move
attempting to leave \texttt{OTAPE-XSIM}. The pair $(\chi_0, \chi_1)$ is stored
in finite state of \texttt{UNTM-L(2)-D}$_{\delta, j}$ and never changes during
MACRO run~$r$.

\item[Round $2i$ ($i \ge 1$, NTM).]
Prior to resuming \texttt{OTAPE-MSIM}, the driver computes the composite
self-write bit $\tilde{s} = s \oplus t$ (where $t$ is the live Format~B
intrinsic transition parity of Appendix~\ref{app:format-b-huffman}, frozen on
\texttt{OTAPE-XSIM} and $\mathcal{F}_{\mathrm{timer}}$ per
Invariant~\ref{inv:t-isolation}), optionally executes the native-$\exists$
sticky bifurcation trigger with pre-flip \texttt{SDMC\_HALVE\_IN\_PLACE} (when
fixed $K \ge 1$ and $\texttt{b\_sticky} = 0$), draws the hidden traverse bit
$\tau \in \{0, 1\}$ via native $\exists$, updates the successor challenge bit
\[
J_{i+1} \;=\; J_i \oplus c \oplus \tilde{s} \oplus \tau
\;=\; J_i \oplus c \oplus s \oplus t \oplus \tau
\]
(updating the active parity-selected branch accumulator $J_{\alpha_k}$ with
$\alpha_k = t_k \oplus p_{\mathrm{seed}}$ and setting
$J_{\mathrm{last}} = J_{\alpha_k}^{\mathrm{new}}$ when $K \ge 1$ and
$\texttt{b\_sticky} = 1$), feeds $\tilde{s}$ to \texttt{DecodeBit} (gated on
$\texttt{b\_sticky} = 1$ when $K \ge 1$), and injects the Table~1 positional
successor $S_{j_\tau}$ into \texttt{OTAPE-MSIM}. Simulation of $M$ on
\texttt{OTAPE-MSIM}(\texttt{mtape\_choice}) then resumes until either halting
(triggering the MACRO verdict rule of Section~\ref{sec:macro-verdict}) or
reaching the next reserved state-$0$ entry, whereupon $(S_1, S_2, S_3)$ and
$(J_{\mathrm{last}}, \texttt{B\_STICKY})$ are delivered to \texttt{OTAPE-XSIM}.

\item[Round $2i + 1$ ($i \ge 1$, DTM).]
The DTM $X$ reads the delivered $(J_{\mathrm{last}}, \texttt{B\_STICKY})$ and
positional triple $(S_1, S_2, S_3)$, replies with a fresh triple $(c, s, \gamma)$
in \texttt{PROTOCOL\_BUFFER} (without changing $(\chi_0, \chi_1)$), and signals
completion by a leftward off-tape attempt.

\item[Termination.]
Even and odd rounds alternate with $i$ incrementing by~$1$ until
\texttt{OTAPE-MSIM} halts (returning $\mathrm{verdict}_r$ to \texttt{MACRO\_RUN})
or a post-arm fault routes the branch to stationary \texttt{OTAPE-TEMP}
spin-to-reject.
\end{description}

\subsection{Successor Coloring and Challenge Update}
\label{sec:successor-coloring}

Let $\gamma = (A, B, C) \in \{0, 1\}^3 \setminus \{000, 111\}$ be the coloring
transmitted in Round~$2i+1$, with $\mathrm{parity} = A \oplus B \oplus C$. The
outer driver draws a fresh hidden traverse bit $\tau \in \{0, 1\}$ via native
$\exists$ and transitions to the corresponding branch of the positional pair
named by Table~\ref{tab:selector-traversals}. Writing $\tilde{s} = s \oplus t$
for the composite self-write bit, the child/successor challenge bit is
\begin{equation}
\label{eq:handshake-J}
J_{i+1} \;=\; J_i \oplus c \oplus \tilde{s} \oplus \tau
\;=\; J_i \oplus c \oplus s \oplus t \oplus \tau
\end{equation}
(where for fixed $K \ge 1$ and $\texttt{b\_sticky} = 1$, $J_i$ and $J_{i+1}$
denote the pre- and post-update values of the active parity-selected branch
accumulator $J_{\alpha_k}$ with $\alpha_k = t_k \oplus p_{\mathrm{seed}}$, and
$J_{\mathrm{last}} = J_{\alpha_k}^{\mathrm{new}}$ is written into
\texttt{J\_SUB\_I}). Both $J_i$ and $J_{i+1}$ live in the finite-state control
of \texttt{UNTM-L(2)-D}$_{\delta, j}$; only $J_{\mathrm{last}}$ (and
\texttt{B\_STICKY} when $K \ge 1$) is written into \texttt{PROTOCOL\_BUFFER} on
\texttt{OTAPE-XSIM}. Table~\ref{tab:selector-traversals} is structured so that
$c$ and $\mathrm{parity}$ flip under complementation by $111$.

\subsection{Information Available to Each Party}
\label{sec:handshake-knowledge}

\begin{center}
\small
\renewcommand{\arraystretch}{1.15}
\begin{longtable}{|l|p{2.6cm}|p{2.6cm}|p{4.0cm}|}
\hline
\hline
quantity & NTM -- \texttt{UNTM-L(2)-D} & DTM -- $X$ & written to DTM on \texttt{OTAPE-XSIM} and comments \\
 & initial writer & initial reader & \\
\hline
\hline
\endhead
$J_i$ ($J_{\mathrm{last}}$) & in finite state & received & Written into \texttt{J\_SUB\_I} in \texttt{PROTOCOL\_BUFFER} on \texttt{OTAPE-XSIM}. \\
\hline
\texttt{B\_STICKY} ($K \ge 1$) & live sticky bit in finite control & observed in \texttt{PROTOCOL\_BUFFER} & Written alongside $J_{\mathrm{last}}$ before each \texttt{OTAPE-XSIM} turn (ignored by \texttt{ZIP}). \\
\hline
$c, s, \gamma$ & read after reply & chosen & Raw \texttt{OTAPE-XSIM} reply; $s$ is XORed with $t$ to form $\tilde{s} = s \oplus t$. \\
\hline
$t$ & intrinsic Format~B parity (App.~\ref{app:format-b-huffman}) & white-box replayed on \texttt{VIRT\_MSIM} & Frozen on \texttt{OTAPE-XSIM} and $\mathcal{F}_{\mathrm{timer}}$ (Invariant~\ref{inv:t-isolation}). \\
\hline
$\tilde{s} = s \oplus t$ & decoded onto \texttt{OTAPE-SELFWRITE} & targeted via $s = \tilde{s}^{\mathrm{target}} \oplus t$ & Actual composite bit fed to \texttt{DecodeBit} (gated on $\texttt{b\_sticky} = 1$ for $K \ge 1$). \\
\hline
$\tau$ & chosen nondeterministically ($\exists$) by \texttt{UNTM-L(2)-D} and fully hidden from $X$ (Section~\ref{sec:tau-secrecy}) & unknown to $X$ until the subsequent round & In the next round $\tau$ is recovered retroactively by $X$ from $J_{\mathrm{last}}$. \\
\hline
$\chi_0, \chi_1$ & known after Round~1 & committed in Round~1 & \texttt{OTAPE-XSIM} (once per MACRO run; held in finite state). \\
\hline
$J_{i+1}$ & computed by Equation~\eqref{eq:handshake-J} & $\tau$ cannot be guessed (one-time pad); once $J_{i+1}$ is delivered, prior $\tau$ is recovered & Held in finite state of \texttt{UNTM-L(2)-D} and delivered as next \texttt{J\_SUB\_I}. \\
\hline
\hline
\end{longtable}
\addtocounter{table}{-1}
\end{center}

The DTM evaluates the right-hand side of Equation~\eqref{eq:handshake-J} for
both candidate values of $\tau$ before transmitting its reply; the NTM
evaluates it after the branch has been taken. The sole one-time pad remains
$\tau$.

\subsubsection{Perfect Secrecy of the Traverse Bit: \texorpdfstring{$\tau$}{tau}}
\label{sec:tau-secrecy}

Note: although probability theory is invoked below, the underlying result is
purely deterministic. The factor $\tfrac{1}{2}$ is the measure-theoretic
rendering of the counting fact that, for every fixed view, exactly one traverse
bit is consistent with each candidate value of the certificate bit. The
traverse bit $\tau$ acts as a one-time pad on the certificate bit $c$ under the
handshake protocol of Section~\ref{sec:handshake-protocol}.

\begin{defn}
\label{defn:writer-view}
At step $i$, the writer's view consists of $(J_i, \tilde{s}, \gamma)$ (where
$\tilde{s} = s \oplus t$ is the composite self-write bit and $J_i$ denotes the
active branch accumulator $J_{\alpha_k}^{\mathrm{old}}$ when $K \ge 1$ and
$\texttt{b\_sticky} = 1$) together with the exchanged positional
\texttt{NONDET\_BUFFER} triple $(S_1, S_2, S_3)$ and the observed successor
$J_{i+1}$. The traverse bit $\tau$ is not part of the view.
\end{defn}

\begin{theorem}
\label{thm:tau-secrecy}
Let $\tau$ be drawn uniformly from $\{0, 1\}$, independent of $c$, of
$\tilde{s} = s \oplus t$, and of $J_i$, and used once. Then the writer's view
is independent of the certificate bit:
\[
P(c = b \mid J_i, \tilde{s}, \gamma, J_{i+1}) = P(c = b),
\qquad b \in \{0, 1\}.
\]
\end{theorem}

\begin{proof}
From the handshake update of Equation~\eqref{eq:handshake-J},
\[
J_{i+1} = J_i \oplus c \oplus \tilde{s} \oplus \tau,
\qquad\text{so}\qquad
\tau = J_{i+1} \oplus J_i \oplus c \oplus \tilde{s}.
\]
Fix the view $(J_i, \tilde{s}, \gamma, J_{i+1})$. For each candidate value
$b \in \{0, 1\}$ of the certificate bit $c$, there is exactly one traverse bit
that produces the observed successor, namely
\[
\tau_b = J_{i+1} \oplus J_i \oplus b \oplus \tilde{s}.
\]
Since $\tau$ is uniform on $\{0, 1\}$ and independent of $c$,
\[
P(J_{i+1} \mid c = b, J_i, \tilde{s}, \gamma) = P(\tau = \tau_b) = \tfrac{1}{2}.
\]
The two candidate certificate bits are therefore equally likely to have
produced the observation. By Bayes' rule,
\begin{align*}
P(c = b \mid J_i, \tilde{s}, \gamma, J_{i+1})
&= \frac{P(J_{i+1} \mid c = b, J_i, \tilde{s}, \gamma)\, P(c = b)}{P(J_{i+1} \mid J_i, \tilde{s}, \gamma)} \\
&= \frac{\tfrac{1}{2}\, P(c = b)}{\tfrac{1}{2}\, P(c = 0) + \tfrac{1}{2}\, P(c = 1)} \\
&= P(c = b).
\end{align*}
The posterior equals the prior; the view carries no information about $c$.
\end{proof}

\begin{theorem}
\label{thm:tau-equiconsistent}
For every fixed view $(J_i, \tilde{s}, \gamma, J_{i+1})$ and every candidate
certificate bit $b \in \{0, 1\}$, there exists exactly one traverse bit
$\tau_b \in \{0, 1\}$ compatible with Equation~\eqref{eq:handshake-J}.
Consequently the two candidates are equi-consistent: no Boolean predicate of
the view distinguishes $c = 0$ from $c = 1$.
\end{theorem}

\begin{proof}
From Equation~\eqref{eq:handshake-J},
\[
J_{i+1} = J_i \oplus c \oplus \tilde{s} \oplus \tau.
\]
Rearrangement yields the unique solution
\[
\tau_b = J_{i+1} \oplus J_i \oplus b \oplus \tilde{s}
\]
for each $b \in \{0, 1\}$. Exactly one bit of $\{0, 1\}$ satisfies the equation
for a given $b$, and the two solutions differ. No Boolean function of
$(J_i, \tilde{s}, \gamma, J_{i+1})$ can return different values on two
equi-consistent extensions, yielding absolute secrecy from counting alone.
\end{proof}

The hypothesis that $\tau$ is used once is essential: the driver draws a fresh
$\tau$ at each round, hidden from the writer until the subsequent round. This
is Shannon's theorem on perfect secrecy~\cite{Shannon1949} applied to a one-bit
pad (see also~\cite{Schneier1996}).

\subsubsection{Exactly One Bit}
\label{sec:exactly-one-bit}

We use the term self-write to show that the channel inserts exactly one
composite bit $\tilde{s} = s \oplus t$ per active handshake step.

\begin{lemma}
\label{lem:exactly-one-bit}
\hfill\\
At each active step the writer inserts exactly one bit through the channel, and
\texttt{UNTM-L(2)-D}$_{\delta, j}$ recovers exactly one composite bit
$\tilde{s} = s \oplus t \in \{0, 1\}$.
\end{lemma}

\begin{proof}
Fix the step. The driver holds $J_i$, $c$, $t$, and $\tau$, and observes
$J_{i+1}$. Equation~\eqref{eq:handshake-J} rearranges to
\[
\tilde{s} = s \oplus t = J_{i+1} \oplus J_i \oplus c \oplus \tau,
\]
recovering exactly one composite bit $\tilde{s} \in \{0, 1\}$ (and hence one
raw bit $s = \tilde{s} \oplus t$). Fixing $J_i$, $c$, $t$, and $\tau$, the map
$s \mapsto J_i \oplus c \oplus s \oplus t \oplus \tau$ is a bijection on
$\{0, 1\}$. Thus the writer has exactly one free bit of choice per active step,
and the driver recovers exactly that bit.
\end{proof}

\subsubsection{Recovery of the Composite Self-Write Bit}
\label{sec:handshake-recovery}

After the child node is reached, the composite self-write bit decoded onto
\texttt{OTAPE-SELFWRITE} is recovered by
\begin{equation}
\label{eq:handshake-s}
\tilde{s} \;=\; s \oplus t \;=\; J_{i+1} \oplus J_i \oplus c \oplus \tau
\end{equation}
(replacing $J_i$ by the active branch accumulator $J_{\alpha_k}^{\mathrm{old}}$
and $J_{i+1}$ by $J_{\mathrm{last}} = J_{\alpha_k}^{\mathrm{new}}$ when
fixed-$K$ bifurcation is active). Thus $X$ emits raw
$s = \tilde{s}^{\mathrm{target}} \oplus t$ to write
$\tilde{s}^{\mathrm{target}}$ onto \texttt{OTAPE-SELFWRITE}. The pair
$(\chi_0, \chi_1)$ interprets only the MACRO verdict claimed by the
certificate and never enters the coloring $\gamma$ or challenge-bit update.

\subsection{MACRO ``Verdict'' Logic and Master Verdict Identities}
\label{sec:macro-verdict}

Both run regimes are treated uniformly: Regime~I fixes $\rho = 2$ and Regime~II
scales $\rho(\ell) = \ell^\eta$. Let $\mathrm{macro}_r \in \{0, 1\}$ denote
the underlying halting outcome of \texttt{OTAPE-MSIM} on 1-indexed Run~$r$
($1 = \text{accept}$, $0 = \text{reject}$ or one-level base-case exit
$q_{\mathrm{base\_rej}}$). We retain the term ``verdict'' to distinguish
intermediate Boolean outcomes from final machine acceptance.

\begin{itemize}
\item \textbf{Unbifurcated Baseline ($K = 0$):} The NO-T-color indicator at
  terminal round $R_r$ is
  \[
  \mathrm{noT}_r \;:=\; \chi_{\tau_{R_r}}^{(r)} \oplus J_{R_r}^{(r)} \oplus
  \tau_{R_r}^{(r)} \;\in\; \{0\;(\text{YES-T}),\; 1\;(\text{NO-T})\}.
  \]
  In the YES-T-color case ($\mathrm{noT}_r = 0$), a MACRO accept returns
  $\mathrm{verdict}_r = 0$ and a MACRO reject returns $\mathrm{verdict}_r = 1$;
  in the NO-T-color case ($\mathrm{noT}_r = 1$), the logic inverts. Equivalently,
  $\mathrm{verdict}_r = 1 \oplus \mathrm{macro}_r \oplus \mathrm{noT}_r$.
  Substituting Equation~\eqref{eq:handshake-J} at $k = R_r$ cancels
  $\tau_{R_r}^{(r)}$ identically and yields the \textbf{Master Verdict Identity}:
  \begin{equation}
  \label{eq:master-verdict-k0}
  \mathrm{verdict}_r \;=\; 1 \oplus \mathrm{macro}_r \oplus
  \chi_{\tau_{R_r}}^{(r)} \oplus J_{R_r - 1}^{(r)} \oplus c_{R_r}^{(r)} \oplus
  \tilde{s}_{R_r}^{(r)}.
  \end{equation}
\item \textbf{Fixed-$K$ Native-$\exists$ Sticky Bifurcation ($K \ge 1$,
  Balanced \texttt{XOR}):} Requiring $\texttt{b\_sticky} = 1$ and
  $\mathrm{seen}_A = \mathrm{seen}_B = 1$, Branch~$A$ ($\chi_0$-standard)
  evaluates $v_A^{(r)} = 1 \oplus \mathrm{macro}_r \oplus \chi_0^{(r)} \oplus
  J_A \oplus \tau_{\mathrm{last}, A}$, while Branch~$B$ ($\chi_1$-inverted)
  evaluates $v_B^{(r)} = \mathrm{macro}_r \oplus \chi_1^{(r)} \oplus J_B \oplus
  \tau_{\mathrm{last}, B}$. Combining via balanced, short-circuit-free
  \texttt{XOR} ($\mathrm{verdict}_r := v_A^{(r)} \oplus v_B^{(r)}$; unlike
  skewed \texttt{AND} or \texttt{OR}, neither branch can unilaterally freeze
  $\mathrm{verdict}_r$) cancels $\tau_{\mathrm{last}, A}$,
  $\tau_{\mathrm{last}, B}$, and $\mathrm{macro}_r$ identically to yield the
  \textbf{Bifurcated \texttt{XOR} Master Verdict Identity}:
  \begin{equation}
  \label{eq:master-verdict-xor}
  \mathrm{verdict}_r \;=\; 1 \oplus \chi_0^{(r)} \oplus \chi_1^{(r)}
  \oplus \bigl(J_A^{\mathrm{pre}(k_A)} \oplus c_{k_A}^{(r)} \oplus
    \tilde{s}_{k_A}^{(r)}\bigr)
  \oplus \bigl(J_B^{\mathrm{pre}(k_B)} \oplus c_{k_B}^{(r)} \oplus
    \tilde{s}_{k_B}^{(r)}\bigr),
  \end{equation}
  where $k_A, k_B \le R_r$ ($\max(k_A, k_B) = R_r$) are the final active turns
  of Branch~$A$ and Branch~$B$, respectively.
\item {\bf Note:} Reaching a MACRO outcome closes the active
  \texttt{OTAPE-SELFWRITE} segment for Run~$r$ (discarding any unfinished
  proper prefix without modifying already-written SFLC cells).
\end{itemize}

Writing $u_A^{(r)}, u_B^{(r)} \in \{0, 1\}$ for the un-inverted branch verdicts
(so $v_A^{(r)} = u_A^{(r)}$ and $v_B^{(r)} = 1 \oplus u_B^{(r)} = \neg u_B^{(r)}$),
the connective truth table below confirms that \texttt{XOR} (and \texttt{XNOR})
is uniquely balanced and short-circuit-free (whereas \texttt{AND} freezes at $0$
whenever $v_A = 0$ and \texttt{OR} freezes at $1$ whenever $v_A = 1$):

\begin{center}
\small
\renewcommand{\arraystretch}{1.16}
\begin{tabular}{|c|c|c|c|c|c|c|c|}
\hline
$(u_A, u_B)$ & $(v_A, v_B)$ & \texttt{AND} & \texttt{OR} & \textbf{\texttt{XOR}} & \texttt{XNOR} & \texttt{NOT-A} & \texttt{NOT-B} \\
\hline
$(0, 0)$ & $(0, 1)$ & $0$ & $1$ & $\mathbf{1}$ & $0$ & $1$ & $0$ \\
$(0, 1)$ & $(0, 0)$ & $0$ & $0$ & $\mathbf{0}$ & $1$ & $1$ & $1$ \\
$(1, 0)$ & $(1, 1)$ & $1$ & $1$ & $\mathbf{0}$ & $1$ & $0$ & $0$ \\
$(1, 1)$ & $(1, 0)$ & $0$ & $1$ & $\mathbf{1}$ & $0$ & $0$ & $1$ \\
\hline
\textbf{Formula} & $(u_A, \neg u_B)$ & $u_A \land \neg u_B$ & $u_B \to u_A$ & $\mathbf{1}[u_A = u_B]$ & $\mathbf{1}[u_A \neq u_B]$ & $\neg u_A$ & $u_B$ \\
\hline
\end{tabular}
\end{center}

\begin{defn}[Verdicts]
\label{defn:verdicts}
Three verdict levels are distinguished.\footnote{``Verdicts'' distinguish
intermediate run Booleans from final driver acceptance or rejection.}
\begin{itemize}
\item A {\bf LOCAL} (pre-arm) reject is decided deterministically before
  \texttt{OTAPE-TIMEALL} is armed (defining the $(\delta, j, K)$-invariant
  $O(\ell^3)$ rejection set $\mathcal{R}_{\mathrm{pre}}(\eta)$; see
  Section~\ref{sec:init-successive-square} and Lemma~\ref{lem:prearm-invar}).
\item A {\bf MACRO} verdict $\mathrm{verdict}_r \in \{0, 1\}$ is the Boolean
  returned by 1-indexed Run~$r \in \{1, \ldots, \rho\}$ via
  Equation~\eqref{eq:master-verdict-k0} ($K = 0$) or
  Equation~\eqref{eq:master-verdict-xor} ($K \ge 1$).
\item A {\bf FULLMACRO} verdict $v \in \{0, 1\}$ is the unanimity test
  $v = \mathbf{1}[\mathrm{verdict}_1 = \mathrm{verdict}_2 = \cdots =
  \mathrm{verdict}_\rho]$, evaluated after all chained pairwise \texttt{ZIP}
  comparisons succeed (Section~\ref{sec:zip-pseudocode}). The driver accepts if
  and only if final \texttt{SELFWRITE} equality succeeds and
  $v \oplus \delta = 1$.
\end{itemize}
\end{defn}

All LOCAL rejects occur strictly before \texttt{OTAPE-TIMEALL} is armed; every
post-arm fault is routed to stationary \texttt{OTAPE-TEMP} spin-to-reject. The
handshake returns only a Boolean verdict and does not itself terminate the
driver.

\subsection{Closing Remarks on the MACRO Verdict}
\label{sec:macro-verdict-closing}

The \texttt{FULLMACRO} procedure is the sole consumer of each returned MACRO
verdict $\mathrm{verdict}_r \in \{0, 1\}$. The return of any MACRO verdict is
simultaneously the segment-closure signal for the active \texttt{SELFWRITE}
channel, finalizing the SFLC string assembled on
\texttt{OTAPE-SELFWRITE}$((r+1)\bmod 2)$ from the composite bit stream
$\tilde{s}_k = s_k \oplus t_k$ (charged against \texttt{OTAPE-TIMEALL},
Section~\ref{sec:selfwrite-timeall}). Spin-to-reject bypasses ordinary verdict
logic and executes a stationary $\Phi_{\mathrm{spin}}(\ell) = \ell^{\eta^\eta}$
countdown on \texttt{OTAPE-TEMP} (fixed language constant $\eta^\eta$). All
$\rho$ MACRO runs must pass chained \texttt{ZIP}, unanimity \texttt{FULLMACRO},
and final \texttt{SELFWRITE} equality before the final gate $v \oplus \delta = 1$
decides acceptance.

\subsection{Example Trace of the Composite-\texorpdfstring{$\tilde{s}$}{s-tilde} and Disclosed-\texttt{B\_STICKY} \texttt{XOR} Handshake}
\label{sec:handshake-example}

The two five-turn traces below were generated deterministically from the
fixed-$K$ ($K = 2$) native-$\exists$ protocol of
Section~\ref{sec:handshake-pseudocode} (\texttt{HandshakeFixedKNativeNdet})
with $j = 0$ ($J_0^{(1)} = 0$, $J_0^{(2)} = 1$; setting $j = 1$ swaps the
openings to $J_0^{(1)} = 1$ and $J_0^{(2)} = 0$ via
$J_0^{(r)} = (r + 1 + j) \bmod 2$), constant Round-1 commitment
$(\chi_0, \chi_1) = (0, 0)$, composite self-write bit
$\tilde{s}_k = s_k \oplus t_k$, disclosed \texttt{B\_STICKY} triggering at
$k_1^* = k_2^* = 2$ (calling \texttt{SDMC\_HALVE\_IN\_PLACE} prior to each
$0 \to 1$ flip, with runtime \texttt{NONDET\_BUFFER} seeds $p_{\mathrm{seed}}
= 0$ on Run~1 and $p_{\mathrm{seed}} = 1$ on Run~2), active branch
$\alpha_k = t_k \oplus p_{\mathrm{seed}} \in \{0\,(A),\, 1\,(B)\}$, and
balanced \texttt{XOR} verdict $\mathrm{verdict}_r = v_A^{(r)} \oplus v_B^{(r)}$
of Section~\ref{sec:macro-verdict}. Notice that under \texttt{XOR},
$\mathrm{macro}_r \in \{0, 1\}$ cancels identically between standard Branch~$A$
and inverted Branch~$B$, so $(v_A, v_B)$ flips between reject (\texttt{r}) and
accept (\texttt{a}) while $v_A \oplus v_B$ is invariant; Turn~5 of each run
pins $\mathrm{verdict}_1 = \mathrm{verdict}_2 = 0$ (hence $\texttt{FULLMACRO}
= 1$) via $c_5$ regardless of $\tau_5$.

{\scriptsize
\setlength{\tabcolsep}{2.2pt}
\renewcommand{\arraystretch}{1.16}
\begin{longtable}{|c|c|c|c|c|c|c|c|c|c|c|c|p{2.5cm}|}
\hline
rnd & $J_{\mathrm{in}}$ & \texttt{bs} & $\alpha$ & $\gamma$ & $c$ & $s$ & $t$ &
  $\tilde{s}$ & $\tau$ & $J_{\mathrm{last}}$ & slots &
  $(v_A,v_B)\!\to\!v_A\,\oplus\,v_B$ \\
\hline
\endhead
\multicolumn{13}{|l|}{\textbf{MACRO Run 1} ($j=0 \Rightarrow J_0^{(1)}=0$,
  $(\chi_0,\chi_1)=(0,0)$, trigger $k_1^*=2$, $p_{\mathrm{seed}}=0$)} \\
\hline
1 & 0 & 0 & -- & 011 & 1 & 1 & 1 & 0 & 0 & 1 & 1,3 & -- (\texttt{bs}$=0$) \\
2 & 1 & $0\!\to\!1$ & $A$ & 010 & 1 & 1 & 0 & 1 & 1 & 0 & 1,2 &
  -- ($\mathrm{seen}_B=0$) \\
3 & 0 & 1 & $B$ & 100 & 0 & 1 & 1 & 0 & 0 & 1 & 1,3 &
  \texttt{r}:(0,1)/\texttt{a}:(1,0)$\to$1 \\
4 & 1 & 1 & $A$ & 110 & 0 & 1 & 0 & 1 & 1 & 0 & 1,3 &
  \texttt{r}:(0,1)/\texttt{a}:(1,0)$\to$1 \\
5 & 0 & 1 & $B$ & 101 & 1 & 1 & 1 & 0 & 0 & 0 & 2,3 &
  \texttt{r}:(0,0)/\texttt{a}:(1,1)$\to$0 \\
\hline
\multicolumn{13}{|l|}{\textbf{MACRO Run 2} ($j=0 \Rightarrow J_0^{(2)}=1$,
  $(\chi_0,\chi_1)=(0,0)$, trigger $k_2^*=2$, $p_{\mathrm{seed}}=1$)} \\
\hline
1 & 1 & 0 & -- & 100 & 1 & 0 & 1 & 1 & 1 & 0 & 1,2 & -- (\texttt{bs}$=0$) \\
2 & 0 & $0\!\to\!1$ & $B$ & 001 & 0 & 1 & 0 & 1 & 0 & 1 & 2,3 &
  -- ($\mathrm{seen}_A=0$) \\
3 & 1 & 1 & $A$ & 011 & 0 & 0 & 1 & 1 & 1 & 0 & 1,2 &
  \texttt{r}:(0,1)/\texttt{a}:(1,0)$\to$1 \\
4 & 0 & 1 & $B$ & 010 & 0 & 0 & 0 & 0 & 1 & 0 & 2,3 &
  \texttt{r}:(0,1)/\texttt{a}:(1,0)$\to$1 \\
5 & 0 & 1 & $A$ & 110 & 0 & 1 & 1 & 0 & 1 & 1 & 1,3 &
  \texttt{r}:(1,1)/\texttt{a}:(0,0)$\to$0 \\
\hline
\end{longtable}
\addtocounter{table}{-1}
}

Every post-bifurcation row satisfies exact retroactive recovery
$\tau_k = J_{\mathrm{in}, k+1} \oplus J_{\alpha_k}^{\mathrm{pre}} \oplus c_k
\oplus \tilde{s}_k$ across alternating branches (for example, on Run~1 Turn~3
we have $J_B^{\mathrm{pre}} = 1$ from the Turn-2 fork and
$J_{\mathrm{in}, 4} \oplus 1 \oplus 0 \oplus 0 = 1 \oplus 1 = 0 = \tau_3$),
and the terminal rows confirm Equation~\eqref{eq:master-verdict-xor}. (For the
unbifurcated baseline $K = 0$, omit \texttt{bs} and $\alpha$, keep a single
accumulator $J_{i+1} = J_i \oplus c \oplus \tilde{s} \oplus \tau$, and apply
Equation~\eqref{eq:master-verdict-k0}.)

\subsection{Combinatorial Recurrence Relation}
\label{sec:comb-recur-rel}

There are six admissible colorings
$\gamma \in \{0, 1\}^3 \setminus \{000, 111\}$. When a single admissible
coloring $\gamma_0$ is held fixed throughout an entire computation tree and
only the binary tree shape generated by the hidden traverse bit
$\tau \in \{0, 1\}$ varies (with the selector $c$ fixed alongside $\gamma_0$),
the resulting structures with $n$ internal bifurcation nodes are ordinary
ordered binary trees. Their number is the $n$th Catalan number $C_n$, which
satisfies the standard Catalan recurrence~\cite{Knuth:1997:SA}:
\begin{equation}
\label{eq:catalan-recurrence}
C_0 = 1,
\qquad
C_n = \sum_{i=0}^{n-1} C_i\, C_{n-i-1}
\qquad (n \ge 1).
\end{equation}
Define the ordinary generating function
\[
C(z) = \sum_{n=0}^\infty C_n z^n.
\]
Equation~\eqref{eq:catalan-recurrence} translates into $C(z) = 1 + z\,C(z)^2$,
whose unique root analytic at the origin is
\[
C(z) = \frac{1 - \sqrt{1 - 4z}}{2z},
\qquad
C_n = \frac{1}{n + 1}\binom{2n}{n} \;\sim\; \frac{4^n}{\sqrt{\pi}\, n^{3/2}}.
\]

Because there are six pairwise-distinct choices for the fixed admissible
coloring $\gamma_0 \in \{0, 1\}^3 \setminus \{000, 111\}$, the
constant-coloring family of ordered binary bifurcation trees with $n$ internal
nodes has exact cardinality
\begin{equation}
\label{eq:alpha-closed-form}
\alpha(n) = 6\, C_n = \frac{6}{n + 1}\binom{2n}{n}
\;\sim\; \frac{6 \cdot 4^n}{\sqrt{\pi}\, n^{3/2}}
\qquad (n \ge 1).
\end{equation}
Extending this formula to $n = 0$ by setting $\alpha(0) = 6$, the scaled
sequence satisfies
\begin{equation}
\label{eq:alpha-scaled-recurrence}
\alpha(0) = 6,
\qquad
\alpha(n) = \frac{1}{6}\sum_{i=0}^{n-1} \alpha(i)\, \alpha(n-i-1)
\qquad (n \ge 1),
\end{equation}
whose ordinary generating function $T(z) = \sum_{n=0}^\infty \alpha(n) z^n =
6\, C(z)$ obeys $z\,T(z)^2 - 6\,T(z) + 36 = 0$, with analytic solution
$T(z) = 3\bigl(1 - \sqrt{1 - 4z}\bigr)/z$.

The unrestricted handshake protocol of Section~\ref{sec:handshake-protocol} is
richer than this constant-coloring subfamily: at each internal bifurcation node
the writer $X$ chooses a fresh row $(c, \gamma)$ from
Table~\ref{tab:selector-traversals} over the exchanged positional triple
$(S_1, S_2, S_3)$ and writes a raw bit $s \in \{0, 1\}$, yielding the composite
self-write bit $\tilde{s} = s \oplus t \in \{0, 1\}$. Thus $\alpha(n) = 6\,C_n$
embeds inside the fixed-order count $\beta(n) = 12^n C_n$ and the
unordered-buffer count $\beta_{\mathrm{unord}}(n) = 72^n C_n$ of
Sections~\ref{sec:catalan-lower-bound}--\ref{sec:nonconst-gamma}.

\begin{lemma}
\label{lem:s-tightens}
Suppose the composite self-write bit $\tilde{s} = s \oplus t \in \{0, 1\}$ is
treated as unconstrained at each of the $n$ internal bifurcation nodes of a
constant-coloring ordered binary bifurcation tree. Let
$N_{\mathrm{free}\text{-}s}(n)$ denote the number of resulting labeled
candidate trees with $n$ internal nodes. Then each of the $\alpha(n) = 6\,C_n$
constant-coloring trees splits into $2^n$ distinguishable handshake labelings,
so
\[
N_{\mathrm{free}\text{-}s}(n) \;\ge\; 6 \cdot 2^n \cdot C_n
\;=\; \Omega\bigl(8^n\, n^{-3/2}\bigr).
\]
\end{lemma}

\begin{proof}
Fix any one of the $\alpha(n) = 6\,C_n$ ordered binary bifurcation trees with
$n$ internal nodes arising from a constant admissible coloring $\gamma_0$.
Because the handshake update
\[
J_{i+1} \;=\; J_i \oplus c \oplus \tilde{s} \oplus \tau
\;=\; J_i \oplus c \oplus s \oplus t \oplus \tau
\]
is linear over $\mathrm{GF}(2)$ (and similarly on the active branch accumulator
$J_{\alpha_k}$ when fixed-$K$ bifurcation is active), flipping $s$ (hence
$\tilde{s}$) at any internal node flips its successor challenge bit for fixed
$(J_i, c, t, \tau)$. Distinct assignments of $s$-bits across the $n$ internal
nodes therefore induce $2^n$ distinct challenge-bit labelings per tree, giving
\[
N_{\mathrm{free}\text{-}s}(n) \;\ge\; 6 \cdot 2^n \cdot C_n
\;\sim\; \frac{6 \cdot 8^n}{\sqrt{\pi}\, n^{3/2}}
\;=\; \Omega\bigl(8^n\, n^{-3/2}\bigr).
\]
Because the actual protocol constrains $\tilde{s} = s \oplus t$ through the
prefix-free \texttt{SELFWRITE} channel, the paper does not rely on the
unconstrained factor $2^n$; moreover, as established in
Observation~\ref{obs:catch22}, all combinatorial tree counts
($\alpha(n) = 6\,C_n$, $\beta(n) = 12^n C_n$, and unordered-buffer
$\beta_{\mathrm{unord}}(n) = 72^n C_n$) are retired from configuration-space
lower-bound arguments.
\end{proof}

\subsection{Colored Catalan Bounds \texorpdfstring{$12^n C_n$}{12\textasciicircum n Cn} and Unordered \texorpdfstring{$72^n C_n$}{72\textasciicircum n Cn} for the Handshake Protocol}
\label{sec:catalan-lower-bound}

In the updated handshake protocol, total order on \texttt{NONDET\_BUFFER} is
\textbf{retired}: at each internal bifurcation node, the three distinct
successor states $(S_1, S_2, S_3)$ are exchanged verbatim in their runtime scan
order (an arbitrary local permutation $\pi_{\mathrm{buf}} \in S_3$). For any
fixed exchanged slot order, the chosen row
$(c, \gamma) \in \{0, 1\} \times (\{0, 1\}^3 \setminus \{000, 111\})$ from
Table~\ref{tab:selector-traversals} designates a positional pair of two
successors out of $\{1, 2, 3\}$, and $\tau \in \{0, 1\}$ distinguishes the left
and right child. Across all $3! = 6$ local slot permutations, each internal
node admits $6 \times 12 = 72$ local labeled branchings.

\begin{lemma}
\label{lem:catalan-lower-bound}
For every integer $n \ge 1$, the combinatorial space of admissible ordered
binary bifurcation trees with $n$ internal nodes for the handshake protocol of
Section~\ref{sec:handshake-protocol} has cardinality at least
$\beta(n) = 12^n C_n$ for any fixed exchanged slot order, and
$\beta_{\mathrm{unord}}(n) = 72^n C_n$ across all $3! = 6$ local
\texttt{NONDET\_BUFFER} slot permutations:
\[
\alpha(n) \;=\; 6\,C_n \;\le\; \beta(n) \;=\; 12^n C_n
\;\le\; \beta_{\mathrm{unord}}(n) \;=\; 72^n C_n
\;\sim\; \frac{288^n}{\sqrt{\pi}\, n^{3/2}}.
\]
\end{lemma}

\begin{proof}
Let $\mathcal{T}_n$ be the set of all ordered binary trees with $n$ internal
nodes ($\lvert \mathcal{T}_n \rvert = C_n$), let
$\mathcal{R} = \{0, 1\} \times (\{0, 1\}^3 \setminus \{000, 111\})$
($\lvert \mathcal{R} \rvert = 12$), and let $S_3$ be the set of $3! = 6$ local
slot permutations. Ordering the $n$ internal nodes of any $T \in \mathcal{T}_n$
in canonical preorder gives an injective map from
$\mathcal{T}_n \times \mathcal{R}^n$ (size $12^n C_n$, fixed slot order) and
from $\mathcal{T}_n \times (S_3 \times \mathcal{R})^n$ (size $72^n C_n$, all
local slot permutations) into the labeled bifurcation-tree candidate space,
with the constant-coloring family $\alpha(n) = 6\,C_n$ embedding directly
inside both.
\end{proof}

As established in Observation~\ref{obs:catch22}, all three combinatorial tree
counts ($\alpha(n) = 6\,C_n$, $\beta(n) = 12^n C_n$, and
$\beta_{\mathrm{unord}}(n) = 72^n C_n$) are retired from configuration-space
lower-bound arguments.

\subsection{Recurrence for Non-Constant Coloring}
\label{sec:nonconst-gamma}

When the handshake choice $(c, \gamma)$ varies afresh at every internal
bifurcation node for a fixed exchanged slot order ($12$ rows per node),
decomposing at the root yields the colored Catalan recurrence
\begin{equation}
\label{eq:beta12-recurrence}
\beta(0) = 1,
\qquad
\beta(n) = 12 \sum_{i=0}^{n-1} \beta(i)\, \beta(n - i - 1)
\qquad (n \ge 1),
\end{equation}
with generating function $B(z) = 1 + 12z\,B(z)^2 = \bigl(1 - \sqrt{1 - 48z}\bigr)/(24z) = C(12z)$ and closed form
\begin{equation}
\label{eq:beta12-closed-form}
\beta(n) = 12^n C_n = \frac{12^n}{n + 1}\binom{2n}{n}
\;\sim\; \frac{48^n}{\sqrt{\pi}\, n^{3/2}}
\qquad (n \ge 0).
\end{equation}
Allowing all $3! = 6$ local \texttt{NONDET\_BUFFER} slot permutations per node
replaces $12$ by $72$:
\begin{equation}
\label{eq:beta72-recurrence}
\beta_{\mathrm{unord}}(0) = 1,
\qquad
\beta_{\mathrm{unord}}(n) = 72 \sum_{i=0}^{n-1} \beta_{\mathrm{unord}}(i)\,
  \beta_{\mathrm{unord}}(n - i - 1)
\qquad (n \ge 1),
\end{equation}
with $B_{\mathrm{unord}}(z) = 1 + 72z\, B_{\mathrm{unord}}(z)^2 = C(72z)$ and
$\beta_{\mathrm{unord}}(n) = 72^n C_n \sim 288^n / (\sqrt{\pi}\, n^{3/2})$.
If instead the selector rule $c$ is fixed and only $\gamma$ ($6$ choices)
varies per node, the recurrence is
\begin{equation}
\label{eq:beta6-recurrence}
\beta_6(0) = 1,
\qquad
\beta_6(n) = 6 \sum_{i=0}^{n-1} \beta_6(i)\, \beta_6(n - i - 1)
\qquad (n \ge 1),
\end{equation}
with $B_6(z) = C(6z)$ and $\beta_6(n) = 6^n C_n \sim 24^n / (\sqrt{\pi}\, n^{3/2})$.

\paragraph{Terminology remark.}
All three sequences ($6^n C_n$, $12^n C_n$, and $72^n C_n$) are \emph{colored}
(node-labeled) Catalan numbers obeying the quadratic equation
$B(z) = 1 + k z\, B(z)^2$, distinct from the $k$-ary \emph{Fuss--Catalan}
numbers $C_n^{(k)} = \frac{1}{(k-1)n+1}\binom{kn}{n}$ obeying
$F(z) = 1 + z\,F(z)^k$.

\section{Certificate}
\label{certificate}

\begin{defn}
\label{cert}
The {\bf certificate} of a computation is defined as the sequence
\[
\mathrm{cert} = \vec{\kappa} = (\kappa(0), \kappa(1), \cdots, \kappa(\underline{nk}), \cdots),
\]
possibly infinite or finite depending on the run. If the certificate and the
total order on $\Delta$ are provided to a DTM (Lemma~\ref{lem:total-order-Q}), it can simulate an NTM along that
specific path.\footnote{Proof is given in Lemma~\ref{cert:provision:to:DTM}.}
Note that the certificate depends on the program
$p \in \mathrm{\underline{NPr}}(\Gamma, b)$ and the input string
$\omega \in \Sigma^*$, where $\Sigma = \Gamma \setminus \{b\}$.
\end{defn}

\begin{defn}
\label{cert2}
We write $\mathrm{cert}(p, w)$ to denote {\bf a} certificate valid on program
$p$ and input $w$.
\end{defn}

\begin{lemma}
\label{cert:provision:to:DTM}
If the certificate ($\mathrm{cert}$ of Definitions~\ref{cert} and~\ref{cert2})
and the total order of transitions on $\Delta$ are provided to a DTM, it can
simulate an NTM along that specific path.
\end{lemma}

\begin{proof}
Let $N$ be the NTM with transition relation $\Delta$, and let the total order
on $\Delta$ be given. Let $\omega$ be the input and
$\mathrm{cert}(N, \omega) = (\kappa(0), \kappa(1), \ldots)$ be the certificate.
Build a DTM $D$ carrying $N$, the order, and the certificate on its tape. By
induction on $\underline{nk}$, at $\underline{nk} = 0$ both machines start in
$q_0$ on $\omega$. At step $\underline{nk}$, given agreement in state
$t \notin F$ scanning symbol $g$, the equivalence class $\overline{f}$ of
$(t, g)$ is ordered by the total order on $\Delta$ with index set
$I(\overline{f}) = \{0, 1, \ldots, \ell - 1\}$. The entry
$\kappa(\underline{nk}) \in I(\overline{f})$ uniquely names a triple
$(s, h, d)$, which $D$ applies deterministically, matching $N$'s configuration
at step $\underline{nk} + 1$.
\end{proof}

\subsection{Definition of \texttt{SETCERT}}

We define three overloaded forms of \texttt{SETCERT} dispatching on parameter
type:

\begin{defn}
\label{SETCERT0}
For fixed $p \in \mathrm{\underline{NPr}}(\Gamma, b)$ and $w \in \Sigma^*$,
define $\mathrm{SETCERT}(p, w)$ to be the set of all valid certificates for
$p$ on input $w$:
\[
\mathrm{SETCERT}(p, w) \;=\; \bigl\{c \;\big\vert\;
  c \text{ is a valid certificate } \mathrm{cert}(p, w) \text{ for } p
  \text{ on } w\bigr\}.
\]
\end{defn}

\begin{defn}
\label{SETCERT1}
For $Y \subseteq \mathrm{\underline{NPr}}(\Gamma, b)$ and $W \subseteq \Sigma^*$,
define
\[
\mathrm{SETCERT}(Y, W) \;=\; \bigl\{(p, w, \mathrm{SETCERT}(p, w)) \;\big\vert\;
  p \in Y \text{ and } w \in W\bigr\}.
\]
\end{defn}

\begin{defn}
\label{SETCERT2}
For $p \in \mathrm{\underline{NPr}}(\Gamma, b)$ and $W \subseteq \Sigma^*$,
define
\[
\mathrm{SETCERT}(p, W) \;=\; \bigl\{(p, w, \mathrm{SETCERT}(p, w)) \;\big\vert\;
  w \in W\bigr\}.
\]
\end{defn}

\subsection{Certificate Subset Selection as a Sequence}
\label{sec:certificate-subset}

Denote a partial certificate $\mathrm{cert}_S$ where $S$ is a selection index
set: for $S = [0, i]$,
$\mathrm{cert}_{[0, i]} = (\kappa(0), \kappa(1), \ldots, \kappa(i))$. When
$S \subseteq \{0, 1, \ldots\}$, $\mathrm{cert}_S$ selects the entries indexed
by $S$ in natural order.

For the NTM-Val3 of Definition~\ref{defn:NTM-Val3}, the nondeterministic
branches are the entries into reserved state~$0$, whose three pairwise-distinct
successors occupy the exchanged positional triple $(S_1, S_2, S_3)$ (slots
$A, B, C$) in \texttt{NONDET\_BUFFER} (total order requirement on \texttt{NONDET\_BUFFER}
is retired). Excluding the monochromatic masks $000$ and $111$ leaves the six
non-monochromatic masks $\{100, 010, 001, 011, 101, 110\}$, partitioned into
two families of three. A single selector bit $c$ chooses the family while the
coloring $\gamma$ selects the mask inside that family.

\subsection{The Compressed Certificate}

The general index $\kappa(j)$ specializes to a pair of interactive bits
$(c_j, d_j)$ (realized concretely via $(c, \gamma)$ in
Table~\ref{tab:selector-traversals}). In the earlier naive single-outcome form,
for $S = \mathrm{NONDET}$,
\begin{equation}
\label{eqn:cert-k}
\mathrm{cert}_{\mathrm{NONDET}} = \{k_0, k_1, \ldots\},
\end{equation}
where each $k_i \in \{0, 1\}$ is a one-bit selector paired with a single
expected outcome $\chi \in \{0, 1\}$. Positional slot indexing $(S_1, S_2, S_3)$
is exchanged directly in \texttt{NONDET\_BUFFER} on \texttt{OTAPE-XSIM}
(independent of any global state order).

\subsection{The Handshake Protocol with the ``Bifurcated Compressed Certificate''}

The certificate used from this point forward is the {\bf bifurcated compressed
certificate}. Its two predicted outcomes are fixed for the duration of a single
MACRO run; its per-step payload is only a family selector $c$.

\begin{defn}[Bifurcated Compressed Certificate]
\label{defn:bifurcated-cert}
A {\bf bifurcated compressed certificate} consists of:
\begin{itemize}
\item a pair $(\chi_0, \chi_1) \in \{0, 1\}^2$ written once in Round~1 of a
  MACRO run and never altered for the remainder of that run, together with
\item a sequence of family selectors $c_i \in \{0, 1\}$, one per
  nondeterministic state-$0$ entry of $M$ (an NTM-Val3) inside that MACRO run.
  Deterministic steps of $M$ do not advance the index $i$.
\end{itemize}
In the body of the paper the index is dropped and the current selector is
written simply $c$. The pair $(\chi_0, \chi_1)$ is read once by the outer
driver and stored in its finite state for the duration of the run.
\end{defn}

Across $\rho$ successive MACRO runs ($\rho = 2$ in Regime~I;
$\rho(\ell) = \ell^\eta$ in Regime~II), 1-indexed Run~$r$ opens with
$J_0^{(r)} = (r + 1 + j) \bmod 2$. Because $(\chi_0^{(r)}, \chi_1^{(r)})$ is
conditioned on $J_0^{(r)}$, it is committed once in Turn~$1$ of each MACRO run
and remains static throughout that run: in the unbifurcated baseline ($K = 0$),
$\chi_{\tau_{\mathrm{last}}}$ selects the active prediction
(Equation~\eqref{eq:master-verdict-k0}), whereas under fixed-$K$ native-$\exists$
bifurcation ($K \ge 1$), $\chi_0$ governs standard Branch~$A$ and $\chi_1$
governs inverted Branch~$B$, combined via balanced \texttt{XOR}
($\mathrm{verdict}_r = v_A^{(r)} \oplus v_B^{(r)}$,
Equation~\eqref{eq:master-verdict-xor}). This bifurcated compressed certificate
is what is consumed by \texttt{FULLMACRO}.

\section{NTM ``Yields''}

The yields relation of an NTM is not a function. It is the one-step relation of
Definition~\ref{CP:yieldsN}, read in the notation of
Definition~\ref{reasonable:TM}.

\begin{defn}[{\bf Yields}, \cite{CP}]
\label{CP:yieldsD}
A configuration is a triple $(q, w, u)$, with $q \in K$ and
$w, u \in \Sigma^*$. It represents state $q$, tape string $wu$, and the head on
the last symbol of string $w$. (To avoid confusion with later sections where
$w$ is a special padding blank of length one, here $w$ denotes an arbitrary
string in $\Sigma^*$.) Write
\[
(q, w, u) \xrightarrow{M} (q', w', u')
\]
when $w = va$, $\delta(q, a) = (q', b, D)$, and one of the following holds:
\begin{itemize}[nosep]
\item $D = \leftarrow$, $w' = v$, and $u' = bu$;
\item $D = -$, $w' = vb$, and $u' = u$;
\item $D = \rightarrow$, and $u = cx$ for some symbol $c$, with $w' = vbc$ and
  $u' = x$ (if $u$ is empty, $w' = vb\,b$ and $u'$ is empty).
\end{itemize}
The relation $\xrightarrow{M, k}$ is a chain of $k$ such steps, and
$\xrightarrow{M, *}$ is the reflexive transitive closure.
\end{defn}

\begin{defn}[{\bf Nondeterministic yields}, \cite{CP}]
\label{CP:yieldsN}
Let $N = (K, \Sigma, \Delta, s)$ be a nondeterministic Turing machine, so
$\Delta(q, a)$ is a set of triples. A configuration $(q, w, u)$ yields
$(q', w', u')$ in one step, written $(q, w, u) \xrightarrow{N} (q', w', u')$,
when $w = va$ and some triple $(q', b, D) \in \Delta(q, a)$ rebuilds $(w', u')$
by the same three cases as in Definition~\ref{CP:yieldsD}. Each triple is a
separate yield; the $k$-step and star relations are the chain and reflexive
transitive closure.
\end{defn}

The rest of this section uses Definition~\ref{reasonable:TM}. One program step
advances the step counter from $\underline{nk}$ to $\underline{nk} + 1$ (the
underline marks a variable name, not a product). At step $\underline{nk}$, the
machine is in state/symbol pair $(t, g) = A_{\underline{nk}} \in
(Q \setminus F) \times \Gamma$, with equivalence class
\[
\overline{f} = \{\beta \in \Delta \mid \beta \circsim f\}
= \bigl\{(A_{\underline{nk}}, (s_\iota, h_\iota, d_\iota)) \;\big\vert\;
  \iota \in I(\overline{f})\bigr\},
\qquad I(\overline{f}) = \{0, 1, \ldots, \ell - 1\},
\]
where $\ell = \lvert \overline{f} \rvert$.\footnote{The index set is the order
of the rows in \texttt{TRANSITION\_SECTION} (Section~\ref{sec:cefre-encoding}),
and $\ell = \lvert \overline{f} \rvert$.}
Selecting $\iota = \kappa(\underline{nk}) \in I(\overline{f})$ gives the
one-step transition
\[
(t, w, u) \;\xrightarrow[\kappa(\underline{nk})]{N,\, 1}\; (s_\iota, w_\iota, u_\iota),
\]
which is a function only when $\ell = 1$.

\subsection{``I-Yields''}

Fixing the index $\kappa(\underline{nk}) \in I(\overline{\alpha}) =
\{0, 1, \ldots, \ell - 1\}$ selects one edge out of the configuration node at
step $\underline{nk}$:
\[
(r, w, u) \xrightarrow[\kappa(\underline{nk})]{N,\, 1} (r', w', u').
\]
A path of $\underline{nk}$ steps is the $0$-indexed vector
$\vec{\kappa}[j, \underline{nk}] = (\kappa(j), \kappa(j + 1), \ldots,
\kappa(\underline{nk}))$. Iterating the one-step function along
$\vec{\kappa}[0, \underline{nk} - 1]$ yields
\[
(r_0, w_0, u_0) \xrightarrow[\vec{\kappa}[0, \underline{nk} - 1]]{N,\, \underline{nk}} (r', w', u').
\]
A deterministic machine has $\ell = 1$ at every node, so $\kappa(\underline{nk}) = 0$
everywhere and the computation tree devolves to a single path.

\begin{center}
\ifpdf
  \IfFileExists{transition-valency2.pdf_t}{\begin{picture}(0,0)%
\includegraphics{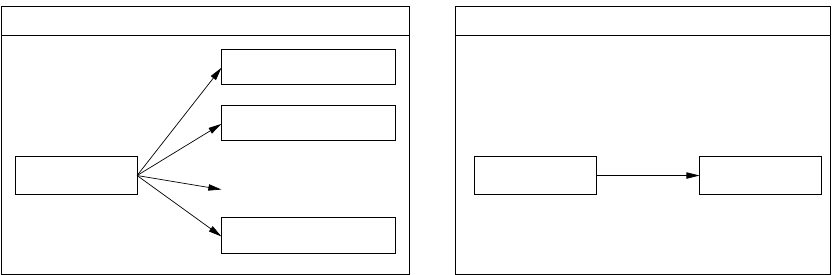}%
\end{picture}%
\setlength{\unitlength}{2960sp}%
\begin{picture}(8874,2922)(439,-2173)
\put(7101,-1311){\makebox(0,0)[lb]{\smash{\fontsize{9}{10.8}\usefont{T1}{ptm}{m}{n}{\color[rgb]{0,0,0}$\kappa(\underline{nk})$}%
}}}
\put(601,479){\makebox(0,0)[lb]{\smash{\fontsize{12}{14.4}\usefont{T1}{ptm}{m}{n}{\color[rgb]{0,0,0}Nondeterministic ``Yields'' Relation}%
}}}
\put(601,139){\makebox(0,0)[lb]{\smash{\fontsize{11}{13.2}\usefont{T1}{ptm}{m}{n}{\color[rgb]{0,0,0}One step}%
}}}
\put(2101,-61){\makebox(0,0)[lb]{\smash{\fontsize{9}{10.8}\usefont{T1}{ptm}{m}{n}{\color[rgb]{0,0,0}$N,1$}%
}}}
\put(2101,-611){\makebox(0,0)[lb]{\smash{\fontsize{9}{10.8}\usefont{T1}{ptm}{m}{n}{\color[rgb]{0,0,0}$N,1$}%
}}}
\put(2101,-1061){\makebox(0,0)[lb]{\smash{\fontsize{9}{10.8}\usefont{T1}{ptm}{m}{n}{\color[rgb]{0,0,0}$N,1$}%
}}}
\put(2101,-1611){\makebox(0,0)[lb]{\smash{\fontsize{9}{10.8}\usefont{T1}{ptm}{m}{n}{\color[rgb]{0,0,0}$N,1$}%
}}}
\put(2951,-1211){\makebox(0,0)[lb]{\smash{\fontsize{9}{10.8}\usefont{T1}{ptm}{m}{n}{\color[rgb]{0,0,0}$\vdots$}%
}}}
\put(751,-1161){\makebox(0,0)[lb]{\smash{\fontsize{9}{10.8}\usefont{T1}{ptm}{m}{n}{\color[rgb]{0,0,0}$(r,w,u)$}%
}}}
\put(2951,-611){\makebox(0,0)[lb]{\smash{\fontsize{9}{10.8}\usefont{T1}{ptm}{m}{n}{\color[rgb]{0,0,0}$(s_1,w_1,u_1)$}%
}}}
\put(2951,-11){\makebox(0,0)[lb]{\smash{\fontsize{9}{10.8}\usefont{T1}{ptm}{m}{n}{\color[rgb]{0,0,0}$(s_0,w_0,u_0)$}%
}}}
\put(601,-2061){\makebox(0,0)[lb]{\smash{\fontsize{9}{10.8}\usefont{T1}{ptm}{m}{n}{\color[rgb]{0,0,0}Index $\iota \in I(\overline{f})$}%
}}}
\put(2951,-1811){\makebox(0,0)[lb]{\smash{\fontsize{9}{10.8}\usefont{T1}{ptm}{m}{n}{\color[rgb]{0,0,0}$(s_{\ell-1},w_{\ell-1},u_{\ell-1})$}%
}}}
\put(5451,479){\makebox(0,0)[lb]{\smash{\fontsize{12}{14.4}\usefont{T1}{ptm}{m}{n}{\color[rgb]{0,0,0}Indexed choice}%
}}}
\put(7101,-961){\makebox(0,0)[lb]{\smash{\fontsize{9}{10.8}\usefont{T1}{ptm}{m}{n}{\color[rgb]{0,0,0}$N,1$}%
}}}
\put(5651,-1161){\makebox(0,0)[lb]{\smash{\fontsize{9}{10.8}\usefont{T1}{ptm}{m}{n}{\color[rgb]{0,0,0}$(r,w,u)$}%
}}}
\put(8051,-1161){\makebox(0,0)[lb]{\smash{\fontsize{9}{10.8}\usefont{T1}{ptm}{m}{n}{\color[rgb]{0,0,0}$(r',w',u')$}%
}}}
\end{picture}%
}{\fbox{\parbox{0.68\textwidth}{\centering\vspace{0.4cm}\textit{Figure: Nondeterministic ``Yields'' Relation and Indexed Choice (\texttt{transition-valency2.pdf\_t})}\vspace{0.4cm}}}}
\else
  \IfFileExists{transition-valency2.pstex_t}{\begin{picture}(0,0)%
\includegraphics{transition-valency2.pstex}%
\end{picture}%
\setlength{\unitlength}{2960sp}%
\begin{picture}(8874,2922)(439,-2173)
\put(7101,-1311){\makebox(0,0)[lb]{\smash{\fontsize{9}{10.8}\usefont{T1}{ptm}{m}{n}{\color[rgb]{0,0,0}$\kappa(\underline{nk})$}%
}}}
\put(601,479){\makebox(0,0)[lb]{\smash{\fontsize{12}{14.4}\usefont{T1}{ptm}{m}{n}{\color[rgb]{0,0,0}Nondeterministic ``Yields'' Relation}%
}}}
\put(601,139){\makebox(0,0)[lb]{\smash{\fontsize{11}{13.2}\usefont{T1}{ptm}{m}{n}{\color[rgb]{0,0,0}One step}%
}}}
\put(2101,-61){\makebox(0,0)[lb]{\smash{\fontsize{9}{10.8}\usefont{T1}{ptm}{m}{n}{\color[rgb]{0,0,0}$N,1$}%
}}}
\put(2101,-611){\makebox(0,0)[lb]{\smash{\fontsize{9}{10.8}\usefont{T1}{ptm}{m}{n}{\color[rgb]{0,0,0}$N,1$}%
}}}
\put(2101,-1061){\makebox(0,0)[lb]{\smash{\fontsize{9}{10.8}\usefont{T1}{ptm}{m}{n}{\color[rgb]{0,0,0}$N,1$}%
}}}
\put(2101,-1611){\makebox(0,0)[lb]{\smash{\fontsize{9}{10.8}\usefont{T1}{ptm}{m}{n}{\color[rgb]{0,0,0}$N,1$}%
}}}
\put(2951,-1211){\makebox(0,0)[lb]{\smash{\fontsize{9}{10.8}\usefont{T1}{ptm}{m}{n}{\color[rgb]{0,0,0}$\vdots$}%
}}}
\put(751,-1161){\makebox(0,0)[lb]{\smash{\fontsize{9}{10.8}\usefont{T1}{ptm}{m}{n}{\color[rgb]{0,0,0}$(r,w,u)$}%
}}}
\put(2951,-611){\makebox(0,0)[lb]{\smash{\fontsize{9}{10.8}\usefont{T1}{ptm}{m}{n}{\color[rgb]{0,0,0}$(s_1,w_1,u_1)$}%
}}}
\put(2951,-11){\makebox(0,0)[lb]{\smash{\fontsize{9}{10.8}\usefont{T1}{ptm}{m}{n}{\color[rgb]{0,0,0}$(s_0,w_0,u_0)$}%
}}}
\put(601,-2061){\makebox(0,0)[lb]{\smash{\fontsize{9}{10.8}\usefont{T1}{ptm}{m}{n}{\color[rgb]{0,0,0}Index $\iota \in I(\overline{f})$}%
}}}
\put(2951,-1811){\makebox(0,0)[lb]{\smash{\fontsize{9}{10.8}\usefont{T1}{ptm}{m}{n}{\color[rgb]{0,0,0}$(s_{\ell-1},w_{\ell-1},u_{\ell-1})$}%
}}}
\put(5451,479){\makebox(0,0)[lb]{\smash{\fontsize{12}{14.4}\usefont{T1}{ptm}{m}{n}{\color[rgb]{0,0,0}Indexed choice}%
}}}
\put(7101,-961){\makebox(0,0)[lb]{\smash{\fontsize{9}{10.8}\usefont{T1}{ptm}{m}{n}{\color[rgb]{0,0,0}$N,1$}%
}}}
\put(5651,-1161){\makebox(0,0)[lb]{\smash{\fontsize{9}{10.8}\usefont{T1}{ptm}{m}{n}{\color[rgb]{0,0,0}$(r,w,u)$}%
}}}
\put(8051,-1161){\makebox(0,0)[lb]{\smash{\fontsize{9}{10.8}\usefont{T1}{ptm}{m}{n}{\color[rgb]{0,0,0}$(r',w',u')$}%
}}}
\end{picture}%
}{\fbox{\parbox{0.68\textwidth}{\centering\vspace{0.4cm}\textit{Figure: Nondeterministic ``Yields'' Relation and Indexed Choice (\texttt{transition-valency2.pstex\_t})}\vspace{0.4cm}}}}
\fi
\end{center}

\subsection{\texorpdfstring{\underline{DPr}$(\Gamma, b)$}{DPr(Gamma, b)}}

\begin{defn}
Define $\mathrm{\underline{DPr}}(\Gamma, b)$ as the set of all DTMs under
Section~\ref{HU:like} expecting an input string in
$\Sigma^* = (\Gamma \setminus \{b\})^*$.
\end{defn}

\subsection{\texorpdfstring{\underline{NPr}$(\Gamma, b)$}{NPr(Gamma, b)}}

\begin{defn}
Define $\mathrm{\underline{NPr}}(\Gamma, b)$ as the set of all NTMs under
Section~\ref{HU:like} expecting an input string in
$\Sigma^* = (\Gamma \setminus \{b\})^*$.
\end{defn}

\section{Universal Turing Machines}
\label{sec:utm-lit}

\begin{center}
\ifpdf
  \IfFileExists{UNTM-UDTM.pdf_t}{\begin{picture}(0,0)%
\includegraphics{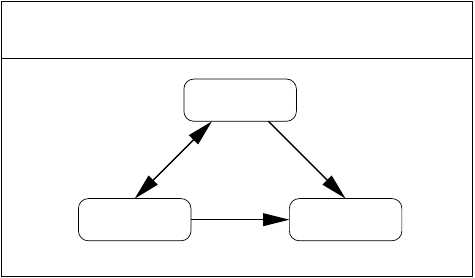}%
\end{picture}%
\setlength{\unitlength}{2960sp}%
\begin{picture}(5049,2949)(514,-2323)
\end{picture}%
}{\fbox{\parbox{0.62\textwidth}{\centering\vspace{0.4cm}\textit{Figure: Bifurcation of Traditional UTM Definition: UDTM vs.\ UNTM (\texttt{UNTM-UDTM.pdf\_t})}\vspace{0.4cm}}}}
\else
  \IfFileExists{UNTM-UDTM.pstex_t}{\begin{picture}(0,0)%
\includegraphics{UNTM-UDTM.pstex}%
\end{picture}%
\setlength{\unitlength}{2960sp}%
\begin{picture}(5049,2949)(514,-2323)
\end{picture}%
}{\fbox{\parbox{0.62\textwidth}{\centering\vspace{0.4cm}\textit{Figure: Bifurcation of Traditional UTM Definition: UDTM vs.\ UNTM (\texttt{UNTM-UDTM.pstex\_t})}\vspace{0.4cm}}}}
\fi
\end{center}

The traditional Universal Turing Machine (UTM) of the literature is a
Deterministic Turing Machine that interprets an encoding of an arbitrary Turing
Machine together with an input string and simulates the computation of that
machine on that input~\cite{CP, HU}. The UTM has no intrinsic nondeterminism
and is identical to what is called here a Universal Deterministic Turing
Machine (UDTM).

A Universal Nondeterministic Turing Machine (UNTM) is a generalization of the
UTM possessing native nondeterminism. A UNTM is a Nondeterministic Turing
Machine that interprets an encoding of an arbitrary Nondeterministic Turing
Machine together with an input string and simulates one branch of the
computation of that machine on that input~\cite{CP}. The simulation is
stepwise: each step of the simulated machine is carried out by a finite number
of steps of the UNTM, and the configuration of the UNTM after those steps
matches the configuration the simulated machine would have reached.

\begin{defn}
\label{defn:udtm-lit}
A {\bf Universal Deterministic Turing Machine} (UDTM) is a DTM $U_D$ that, on
an input consisting of an encoding $\langle M \rangle$ of a DTM $M$ and an
input string $w$, simulates the computation of $M$ on $w$ stepwise~\cite{CP}.
\end{defn}

\begin{defn}
\label{defn:untm-lit}
A {\bf Universal Nondeterministic Turing Machine} (UNTM) is an NTM $U_N$ that,
on an input consisting of an encoding $\langle N \rangle$ of an NTM $N$ and an
input string $w$, simulates one branch of the computation of $N$ on $w$
stepwise~\cite{CP}.
\end{defn}

The languages accepted by the UDTM and the UNTM coincide~\cite{HU}, while the
inclusion of UDTM languages inside UNTM languages is definitional (every DTM is
an NTM whose relation $\Delta$ is a partial function). Fundamental to all
Universal Turing Machines is an encoding scheme supporting stepwise simulation
equivalence.

\section{Overlapped Tapes (``OTAPES'')}
\label{sec:overlapped-and-vtapes}

There is exactly one, AND ONLY ONE, real tape and exactly one, AND ONLY ONE,
real tape head. All ``tapes'' are overlapped tapes: \texttt{OTAPES} (obtained
by a finite expansion of the alphabet; combinatorially large, yet strictly
finite). The \texttt{OTAPES} are defined here so that the virtual head
inventory of Section~\ref{sec:tape-heads} may refer to them uniformly.

\paragraph{Important note regarding multiple tapes:}
There are finitely many \texttt{OTAPES} but ONLY ONE real tape. Overlapped
tapes (\texttt{OTAPES}) arise exclusively through finite alphabet expansion of
$\Gamma$; they are NOT separate physical tapes.

\subsection{Overlapped Tapes (OTAPES) by Finite Alphabet Expansion}
\label{sec:overlapped-tapes}

The base CEFRE alphabet extended by the overlapped-tape construction is
\[
\Gamma = \bigl\{\lambda, b, w, w', v, \text{\textcircled{\textcent}}, \lb, \rb, +, \bot, \top, \_, *, 0, 1, \text{\textcircled{0}}, \text{\textcircled{1}}, \rhd, \sqcup, \$, \diamond, \#, L, R, -\bigr\}.
\]
Section~\ref{sec:codewords-s} specifies the complete prefix-free code decoding
the actual composite self-write bit $\tilde{s}_k = s_k \oplus t_k$ onto
\texttt{OTAPE-SELFWRITE}, whereas the separate intrinsic Format~B canonical
Huffman code over $\Delta_{U_\delta}$ generating the $t$-bit is given in
Appendix~\ref{app:format-b-huffman}.

\begin{defn}[Overlapped tapes]
\label{defn:overlapped-tapes}
An {\bf overlapped tape or OTAPE} is obtained from the tape alphabet $\Gamma$
of Definition~\ref{reasonable:TM} by a finite iterative adjunction of
orthogonal symbols. Set $\Gamma^{(1)} = \Gamma$. For each stage
$i = 1, \dots, k - 1$ choose a nonempty subset
$G_i \subseteq \Gamma^{(i)} \setminus \{b\}$ and a bijection
\[
\varphi_{i+1} : G_{T_{i+1}} \to G_i \times G_i.
\]
Define
\[
\Gamma^{(i+1)} = \bigl(\Gamma^{(i)} \setminus G_i\bigr) \cup G_{T_{i+1}}.
\]
After finitely many stages the alphabet is $\Gamma' = \Gamma^{(k)}$, which
remains finite. The blank $b$ is never chosen into any $G_i$, so it survives as
a single symbol of $\Gamma'$. Each composite symbol of $\Gamma'$ carries, in a
single real-tape cell, a tuple of symbols belonging to several logical tapes
simultaneously. The logical tapes obtained this way are called overlapped tapes
(\textup{\texttt{OTAPES}}).
\end{defn}

The expansion is combinatorial but finite; every real-head step rewriting a
symbol of $\Gamma'$ multiplies the constant factor already present in the
simulation overhead of Sections~\ref{sec:cefre-encoding}--\ref{sec:star-on-lllcompact},
introducing no asymptotic change in time complexity. The simulated head of
Section~\ref{sec:head-type-1} resides on the overlapped simulation tapes of
Section~\ref{sec:color-discipline}.

\subsection{Coexistence on the Single Real Tape}
\label{sec:coexistence}

All \texttt{OTAPES} occupy the same single real tape. Logical symbols on active
simulation and timer tapes are spaced in size-``$a$'' blocks called SDMCs
(Self-Delimiting Modulo Counters), SFLCs (Simple Fixed Length Cells), or SDVs
(Self-Delimiting Values) of Section~\ref{sec:sdv-sdmc-chain-adjacency}.\footnote{A
``cell'' refers to these size-``$a$'' multi-symbol blocks.} The leading symbol
of each SDMC/SFLC block holds the logical tape symbol and ancillary control
marks supporting time accounting.

\subsection{MACRO Runs and OTAPES: OTAPE-SELFWRITE(0),\\ OTAPE-SELFWRITE(1), OTAPE-MSIM(0), OTAPE-MSIM(1), and OTAPE-XSIM}
\label{sec:color-discipline}

The alternating pairs \texttt{OTAPE-MSIM(0/1)} and \texttt{OTAPE-SELFWRITE(0/1)}
(indexed by $(r + 1) \bmod 2$ on 1-indexed Run~$r \in \{1, \ldots, \rho\}$)
support both architectural run regimes analyzed in full in this paper:
\textbf{Regime~I} (fixed $\rho = 2$, $\Phi_{\mathrm{ALL}}(\ell) = \ell^\eta$)
and \textbf{Regime~II} (scaling $\rho(\ell) = \ell^\eta$,
$\Phi_{\mathrm{ALL}}(\ell) = \ell^{\eta^2}$), both standardized to stationary
spin-to-reject target $\Phi_{\mathrm{spin}}(\ell) = \ell^{\eta^\eta}$ (where
$\eta^\eta$ is a fixed constant known in the language definition).

On \texttt{OTAPE-MSIM}$((r+1)\bmod 2)$ the challenger populates the unordered
positional \texttt{NONDET\_BUFFER} triple $(S_1, S_2, S_3)$ for Run~$r$ and
exchanges it verbatim onto \texttt{OTAPE-XSIM}, where the deterministic writer
$X^{(r-1)}$ (NTM-Val1) executes. The driver \texttt{UNTM-L(2)-D}$_{\delta, j}$
enforces decidability via head-following SDMC timers
(Section~\ref{sec:sdv-sdmc-chain-adjacency}), and decodes the composite
self-write stream $\tilde{s}_k = s_k \oplus t_k$ onto
\texttt{OTAPE-SELFWRITE}$((r+1)\bmod 2)$.

\subsection{Special Blank-Symbols (\texorpdfstring{$w$ or $w'$}{w or w'}) Dropping on the Active SELFWRITE Tape}
\label{sec:steg-w-drop}

The actual self-write payload decoded onto \texttt{OTAPE-SELFWRITE} during the
handshake is the composite binary stream $\tilde{s}_k = s_k \oplus t_k$ (XOR of
the raw bit $s_k$ written by $X$ and the intrinsic Format~B parity bit $t_k$ of
Appendix~\ref{app:format-b-huffman}, gated on $\texttt{b\_sticky} = 1$ when
fixed $K \ge 1$). Whenever the decoded codeword represents padding blank $w$ or
$w'$, the symbol is discarded and never written to the active
\texttt{OTAPE-SELFWRITE} tape. The symbol $v$ also cannot be written, and by
the SFLC definition of Section~\ref{sec:sfls}, program encodings never contain
$v$, $w$, or $w'$.

\begin{lemma}
\label{lem:steg-w-drop}
Let the active \textup{\texttt{SELFWRITE}} tape be \textup{\texttt{OTAPE-SELFWRITE}}$(r)$ for
$r \in \{0, 1\}$. The driver \textup{\texttt{UNTM-L(2)-D}}$_{\delta, j}$ feeds the
composite stream $\tilde{s}_k = s_k \oplus t_k$ into \textup{\texttt{DecodeBit}}. On
encountering a padding codeword for $w$ or $w'$, the transducer drops that
symbol and leaves the current cell of \textup{\texttt{OTAPE-SELFWRITE}}$(r)$ untouched.
Consequently, every injection of $w$ or $w'$ consumes \textup{\texttt{OTAPE-TIMEALL}}
ticks without lengthening the string written on \textup{\texttt{OTAPE-SELFWRITE}}$(r)$,
writing no symbol onto\\ \textup{\texttt{OTAPE-SELFWRITE}}$(r)$.
\end{lemma}

\begin{proof}
The only writes performed on \texttt{OTAPE-SELFWRITE}$(r)$ deposit a non-blank
symbol of the self-writing alphabet. By the dropping rule above, an encoding of
$w$ or $w'$ produces no such write, leaving the tape cell unchanged while still
advancing \texttt{OTAPE-TIMEALL} by the transducer cost. Thus the length of the
final string on \texttt{OTAPE-SELFWRITE}$(r)$ is independent of dropped $w$ or
$w'$ symbols, while the number of active handshake rounds is at least $2\ell$ on
the final run (since every codeword in Section~\ref{sec:codewords-s} has length
at least $2$; see Lemma~\ref{lem:selfwrite-length}) and may be strictly larger.
\end{proof}

Thus $2\ell$ (and a fortiori $\ell$) remains a strict lower bound on the number
of active handshake rounds (used both in Lemma~\ref{lem:dual-c-harvest}'s
padding-protected $\vec{\tau}$-harvesting and in the $\eta = 2$ finite-collapse
proof of Proposition~\ref{prop:meta-limitations}, while configuration-space
counting itself is retired under Observation~\ref{obs:catch22}).

\section{Self-Delimiting Values, Counters, Chains, and Adjacency Timers}
\label{sec:sdv-sdmc-chain-adjacency}

The constructions below are the sole arithmetic substrate used across every
tape in the Compact Enhanced Fixed Reasonable Encoding (CEFRE).
\texttt{OTAPE-XSIM}, \texttt{OTAPE-MSIM(0/1)}, and the timer tapes
(\texttt{OTAPE-TIMEALL} and optional \texttt{OTAPE-TIMEM}) are all instances of
these objects.

\subsection{The Binary Number Formats: \texttt{binrep} and \texttt{sdbinrep}}

\begin{defn}[Binary representation (\texttt{binrep})]
\label{defn:binrep}
Let $\mathrm{binrep}(q_i)$ or $\mathrm{binrep}(i)$ be the delimited binary
representation of integer $i$ over the extended binary alphabet
$\{0, 1, \circzero, \circone\} \subset \Sigma$, delimited by ``$\,[$'' and ``$\,]$.'' The
circled symbols \textup{$\circzero$} and \textup{$\circone$} serve as in-place head/match markers
internal to \textup{\texttt{binrep}}.
\end{defn}

The circled digits $\circzero$ and $\circone$ are baked directly into the
alphabet by finite alphabet expansion, identical in mechanism to the virtual
heads of Section~\ref{sec:tape-heads}.

\begin{defn}[Self-delimiting binary representation (\texttt{sdbinrep})]
\label{defn:sdbinrep}
The function \textup{\texttt{sdbinrep}} produces a self-delimiting binary string with
two signatures:
\[
\mathrm{sdbinrep} : \mathbb{N}_0 \to \Sigma^*,
\qquad
\mathrm{sdbinrep} : \mathbb{N}_+ \times \mathbb{N}_0 \to \Sigma^*.\footnotemark
\]
In the one-argument form \textup{$\mathrm{sdbinrep}(y)$}, the binary representation of
$y \in \mathbb{N}_0$ is written MSB-first with no leading zeros (except for
$0$). In the two-argument form \textup{$\mathrm{sdbinrep}(r, y)$}, it is left-padded
with zeros to length exactly $r$ ($r > 1$). Both forms are flanked by matching
delimiters from $\{(_0, (_1, )_0, )_1\} \subset \Sigma$ (encoding one auxiliary
bit), giving length $r + 2$ when $r$ is supplied.
\end{defn}
\footnotetext{With the usual conventions $\mathbb{N}_+ = \{1, 2, \ldots\}$ and
$\mathbb{N}_0 = \{0, 1, 2, \ldots\}$.}

When \texttt{sdbinrep} is used as a type name, a first parameter of ``$a$'' is
assumed.

\subsection{Binrep Matching and Clearing}
\label{sec:binrep-ops} 

\begin{defn}[Binrep field]
A {\bf binrep field} is a bracket pair $[\,\ldots\,]$ whose interior consists
only of the symbols $0$, $1$, \textup{$\circzero$}, or \textup{$\circone$}. Its interior width is
$b_M = O(\log q_{\max})$ (bounded above by the \textup{CEFRE} encoding length
$\mu := \lvert \lllcompact M \rrrcompact \rvert$ defined formally in
Section~\ref{sec:cefre-encoding}).
\end{defn}

Consistent with Definition~\ref{defn:head-type-3} (which maintains exactly
\textbf{two} live \texttt{HEAD-TYPE-CMP} marks whenever two fields are
compared), \texttt{BinrepMatch} and \texttt{BinrepClear} operate as follows:

\begin{algorithmic}[1]
\Procedure{BinrepMatch}{$\psi$, $\xi$}
  \State \Comment{$\psi$ is the binrep of current state $q_i$ in \texttt{STATE\_SECTION}; $\xi$ is the candidate state binrep in \texttt{TRANSITION\_SECTION}.}
  \State Place the two live \texttt{HEAD-TYPE-CMP} marks on the leftmost interior symbols of $\psi$ and $\xi$, respectively.
  \While{neither \texttt{HEAD-TYPE-CMP} mark has reached a closing bracket $]$}
    \State Shuttle the real head between the two \texttt{HEAD-TYPE-CMP} marks to compare the corresponding plain bits of $\psi$ and $\xi$.
    \If{the plain bits disagree}
      \State Clear both \texttt{HEAD-TYPE-CMP} marks;\quad invoke \Call{BinrepClear}{$\psi$, $\xi$};\quad \Return \texttt{false}.
    \EndIf
    \State Circle both matching bits in place ($0 \mapsto \circzero$, $1 \mapsto \circone$) \Statex and advance both \texttt{HEAD-TYPE-CMP} marks one logical symbol rightward.
  \EndWhile
  \State Verify both marks simultaneously reached $]$ (otherwise clear both marks, invoke \Call{BinrepClear}{$\psi$, $\xi$}, and \Return \texttt{false}).
  \State Clear both \texttt{HEAD-TYPE-CMP} marks;\quad \Return \texttt{true}.
\EndProcedure
\end{algorithmic}

\begin{algorithmic}[1]
\Procedure{BinrepClear}{$\psi$, $\xi$}
  \State Walk the real head across the interiors of $\psi$ and $\xi$, restoring every circled digit to its plain bit ($\circzero \mapsto 0$, $\circone \mapsto 1$) and leaving all other symbols unchanged.
\EndProcedure
\end{algorithmic}

\paragraph{Order analysis.}
Let $\mu := \lvert \lllcompact M \rrrcompact \rvert$ denote the logical length
of the CEFRE encoding block (Section~\ref{sec:cefre-encoding}). Each binrep
interior has bit-length $b_M = O(\log q_{\max}) \le O(\mu)$, and $\psi$ and
$\xi$ lie within distance $O(\mu)$ logical cells of each other inside the
encoding block. On single-symbol cells, each of the $b_M$ bit comparisons
performs one round-trip shuttle of length $O(\mu)$, costing
$O(\mu \log q_{\max}) = O(\mu^2)$ real-head steps (and \texttt{BinrepClear}
costs $O(\mu)$ steps). When every logical symbol is expanded into an SFLC cell
of packing width $a$ and charged under \texttt{ADJ\_COPY}, the crossing-sequence
bound scales to $O(a^2 \mu^2)$ universal steps (Lemma~\ref{lem:shuttle}).
Charging \texttt{BinrepMatch} across at most $O(\mu)$ candidate transition rows
recovers the cubic term $O(\mu^3)$ (respectively $O(a^2 \mu^3)$ at width $a$)
of a single simulated step in Lemma~\ref{lem:one-step}.

\subsection{Simple Fixed Length Cell: (SFLC)}
\label{sec:sfls}

\begin{defn}[Simple Fixed Length Cell (SFLC)]
The {\bf simple fixed length cell (SFLC)} consists of a leading symbol
$\mathrm{SFLC\_SYMBOL} \in \Gamma' \setminus \{v, w, w'\}$ followed by $a - 1$
copies of the reserved unused symbol $\mathrm{SFLC\_UNUSED} = v$, forming a
string $s\, v^{a-1}$ of total length $a = \mathrm{SFLC\_LENGTH} =
\mathrm{SDMC\_SIZE\_A}$. A blank $b$ may appear in the leading symbol, but not
$v$, $w$, or $w'$.
\end{defn}

\begin{lemma}[SFLC is self-delimiting]
\label{lem:sflc-self-delimiting}
Every Simple Fixed Length Cell is self-delimiting. A cell of length
$a = \mathrm{SFLC\_LENGTH}$ has the form
\[
s\, v^{a-1},
\]
where the leading symbol $s = \mathrm{SFLC\_SYMBOL}$ belongs to
$\Gamma' \setminus \{b, v, w, w'\}$ (or $b$ when explicitly written by the
driver) and the remaining $a - 1$ symbols are the reserved unused symbol
$v = \mathrm{SFLC\_UNUSED}$. Consequently a left-to-right scan reading $s$
knows that the next $a - 1$ symbols are $v$ and the following symbol begins the
next cell.
\end{lemma}
\begin{proof}
Every SFLC has fixed length $a = \mathrm{SDMC\_SIZE\_A}$, and $v$ is forbidden
as a leading symbol (nor is there any encoding of $v$ in the prefix-free table
of Section~\ref{sec:codewords-s}). Thus $v$ occurs only in the $a - 1$ trailing
positions of an SFLC, making every cell boundary unambiguous.
\end{proof}

The packing width $a$ extracted from $\mathrm{SDMC\_SIZE\_A} = 1^a$ satisfies
$A = 2 \le a < \ell$ (Lemma~\ref{lem:A-equals-2}, Appendix~\ref{app:A-equals-2}).
The successive-squaring setup of Section~\ref{sec:top-level-pseudocode}
executes \texttt{COMPUTE\_T\_PHYS\_BOUNDED} to obtain the quotient
$T_{\mathrm{phys}} = \lfloor \Phi_{\mathrm{ALL}}(\ell) / a^2 \rfloor$
($\Phi_{\mathrm{ALL}}(\ell) = \ell^\eta$ in Regime~I; $\ell^{\eta^2}$ in
Regime~II), writes that quotient as the finished SDMC on \texttt{OTAPE-TEMP},
and copies it onto \texttt{OTAPE-TIMEALL} (and optional \texttt{OTAPE-TIMEM}).

\begin{lemma}[Packing-width bound]
\label{lem:packing-width}
For every well-formed input of length $\ell$ one has $A = 2 \le a < \ell$
(Appendix~\ref{app:A-equals-2}). Moreover, the concrete adjacency timer on
\textup{\texttt{OTAPE-TIMEALL}} is initialized by \textup{\texttt{COMPUTE\_T\_PHYS\_BOUNDED}} to
the quotient $T_{\mathrm{phys}} = \lfloor \Phi_{\mathrm{ALL}}(\ell) / a^2
\rfloor = O(\Phi_{\mathrm{ALL}}(\ell))$ ($\ell^\eta$ in Regime~I;
$\ell^{\eta^2}$ in Regime~II), which fits in an \textup{SDMC} of width $a$. Every
real-head step that writes or advances the decoder on the active
\textup{\texttt{OTAPE-SELFWRITE}} tape is charged to this quotient
(Section~\ref{sec:selfwrite-timeall}).
\end{lemma}
\begin{proof}
\hfill\\
The CEFRE of $X$ (Definition~\ref{defn:CEFRE}) places $\mathrm{SDMC\_SIZE\_A}
= 1^a$ as its third field. \\
\texttt{COMPUTE\_T\_PHYS\_BOUNDED} verifies
$2 \le a < \ell$, successively squares $\ell$ to $\Phi_{\mathrm{ALL}}(\ell)$
while checking the bit-length threshold $a + 2\lceil\log_2 a\rceil$ after every
multiplication (immediate pre-arm reject on overflow), divides by $a^2$, and
installs $T_{\mathrm{phys}} = \lfloor \Phi_{\mathrm{ALL}}(\ell) / a^2 \rfloor =
O(\Phi_{\mathrm{ALL}}(\ell))$ into an SDMC of width $a$ on
\texttt{OTAPE-TIMEALL}, matching Equation~\eqref{eq:timer-bounds}.
\end{proof}

\begin{lemma}[Strict SFLC width]
\label{lem:sflc-width-strict}
The packing width extracted from the CEFRE satisfies $A = 2 \le a < \ell$.
\end{lemma}
\begin{proof}
Immediate from Lemma~\ref{lem:packing-width}, since an SDMC of width $1$ cannot
decrement and reset (Definition~\ref{defn:SDMC}) and $1^a$ is a proper subfield
of the length-$\ell$ CEFRE.
\end{proof}

The entire successive-squaring setup on \texttt{OTAPE-TEMP} runs once before
either timer is armed and is charged to pre-arm setup, never to
\texttt{OTAPE-TIMEALL}.

\subsection{The Self-Delimiting Value (SDV)}
\label{sec:sdv}

\begin{defn}[Self-delimiting value]
\label{defn:SDV}
The {\bf self-delimiting value (SDV)} is the string produced by
$\mathrm{sdbinrep}$ (Definition~\ref{defn:sdbinrep}), flanked by matching
delimiters from $\{(_0, (_1, )_0, )_1\} \subset \Sigma$, of length $r + 2$ when
the width argument $r > 1$ is supplied and $O(\log(y + 2))$ otherwise.
\end{defn}

\begin{defn}[Canonical examples]
\label{defn:sdv-examples}
$\mathrm{sdbinrep}(3, 6) = (_1 1)_0$,
$\mathrm{sdbinrep}(5, 6) = (_0 001)_0$,
$\mathrm{sdbinrep}(6) = (_1 1)_0$.
\end{defn}

\subsection{The Self-Delimiting Modulo Counter (SDMC)}
\label{sec:sdmc}

\begin{defn}[Self-delimiting modulo counter]
\label{defn:SDMC}
An {\bf SDMC} is a pair of \textup{SDV}s of identical length $a = \mathrm{SDMC\_LENGTH}
> 1$ overlapped cell-wise by Definition~\ref{defn:overlapped-tapes}:
\[
\mathrm{sdbinrep}(a, \mathrm{SDMC\_MAX})
\quad\text{and}\quad
\mathrm{sdbinrep}(a, \mathrm{SDMC\_VAL}),
\]
together with an optional leading synchronization symbol from
$\Gamma' \setminus \{v, w, w'\}$ on the leading edge of the block. The present
value satisfies $0 \le \mathrm{SDMC\_VAL} \le \mathrm{SDMC\_MAX}$, and
\textup{SDMC\_VAL} may be initialized to $\mathrm{SDMC\_MAX} - 1$ when used as
a modulo counter. Leading zeros are retained so both overlapped \textup{SDV}s occupy
exactly ``$a$'' bit positions.
\end{defn}

\subsubsection{Operations on the SDMC}
\label{sec:sdmc-operations}

All operations are performed exclusively by the single real head; marks are
virtual symbols carried in $\Gamma'$. Because we operate on Turing machines,
all numeric quantities are represented purely as \textup{binrep} or
\textup{sdbinrep} strings rather than abstract integers.

\begin{enumerate}[nosep]
\item \textup{SDMC\_SET\_MAX}($q$). Sets \textup{SDMC\_MAX} to
  $\mathrm{sdbinrep}(a, q)$, where $a = \mathrm{SDMC\_LENGTH}$ is the unary
  width \textup{SDMC\_SIZE\_A}.
\item \textup{SDMC\_SET\_VAL}($q$) or \textup{SDMC\_SET\_VAL}(). Sets
  \textup{SDMC\_VAL} to $\mathrm{sdbinrep}(a, q)$; without an argument it sets
  \textup{SDMC\_VAL} to $\mathrm{SDMC\_MAX} - 1$.
\item \textup{SDMC\_SET\_BOTH}($q, r$). Sets \textup{SDMC\_MAX} to $q$ and
  \textup{SDMC\_VAL} to $r$ via \textup{SDMC\_SET\_MAX}($q$) and
  \textup{SDMC\_SET\_VAL}($r$).
\item \textup{SDMC\_DEC}. If $\mathrm{SDMC\_VAL} \ge 1$, replace it by
  $\mathrm{SDMC\_VAL} - 1$ and return \texttt{false}. If
  $\mathrm{SDMC\_VAL} = 0$, replace it by $\mathrm{SDMC\_MAX} - 1$ and return
  \texttt{true}. Uses \textup{HEAD-TYPE-SDMCDEC}.
\item \textup{SDMC\_SUB}($q$). Subtract $q \le \mathrm{SDMC\_VAL}$, returning
  \texttt{true} iff underflow wraps to $\mathrm{SDMC\_MAX} - 1$.
\item \textup{SDMC\_CMP}. Compare two SDMCs by walking their
  \textup{SDMC\_MAX} (or payload) fields.
\item \textup{SDMC\_HUE\_SET}(\textup{HUE}). Sets a hue of the SDMC (distinct
  from the coloring $\gamma$ of Section~\ref{sec:handshake-protocol}; unused in
  the present paper).
\item \textup{SDMC\_HEAD\_MARK}($t, \mathrm{LOC}$). Place or clear an OTAPE
  head mark of type $t$ at $0 \le \mathrm{LOC} < a$.
\item \textup{SDMC\_HALVE\_IN\_PLACE}. Shift \textup{SDMC\_VAL} right by~$1$
  bit in place 
\hfill\\
($\mathrm{SDMC\_VAL} \gets \lfloor \mathrm{SDMC\_VAL} / 2 \rfloor$,
  $\Theta(a)$ real-head steps, zero \texttt{ADJ\_COPY}, leaving
  \textup{SDMC\_MAX} untouched and outer parity $t$ frozen inside
  $\mathcal{F}_{\mathrm{timer}}$ per Invariant~\ref{inv:t-isolation}), raising
  \textbf{spin-to-reject} immediately if the shifted value is~$0$
  (Section~\ref{sec:algo-sdmc-halve}).
\end{enumerate}

\noindent Edge case $a = 1$ is precluded by the invariant $a > 1$.

\subsection{Algorithmic Realizations of the SDMC Operations}
\label{sec:sdmc-algorithms}

Each procedure below is performed solely by \texttt{HEAD-TYPE-REAL}. Every SDV
has width $$a = \mathrm{SDMC\_LENGTH}$$, so a single sweep costs $\Theta(a)$
real-head steps. Adjacent cells are assumed unless otherwise noted.

\subsubsection{\texorpdfstring{\textup{SDMC\_SET\_MAX}($q$)}{SDMC\_SET\_MAX(q)}}
\label{sec:algo-sdmc-set-max}

\begin{algorithmic}[1]
\Procedure{\textup{SDMC\_SET\_MAX}}{sdbinrep $q$}
  \State Copy symbol by symbol $q$ into \textup{SDMC\_MAX} in the current cell from an assumed adjacent cell containing $\mathrm{sdbinrep}(a, q)$.
\EndProcedure
\end{algorithmic}

\paragraph{Order analysis.} By Lemma~\ref{lem:cell-copy}, the cost is $\Theta(a^2)$.

\subsubsection{\texorpdfstring{\textup{SDMC\_SET\_VAL}($q$) or \textup{SDMC\_SET\_VAL}()}{SDMC\_SET\_VAL(q) or SDMC\_SET\_VAL()}}
\label{sec:algo-sdmc-set-val}

\begin{algorithmic}[1]
\Procedure{\textup{SDMC\_SET\_VAL}}{sdbinrep $q$}
  \State Copy symbol by symbol $q$ into \textup{SDMC\_VAL} in the current cell from an assumed adjacent cell containing $\mathrm{sdbinrep}(a, q)$.
\EndProcedure
\end{algorithmic}

\paragraph{Order analysis.} By Lemma~\ref{lem:cell-copy}, the cost is $\Theta(a^2)$.

\begin{algorithmic}[1]
\Procedure{\textup{SDMC\_SET\_VAL}}{$\;\!$}
  \State Copy symbol by symbol $\mathrm{SDMC\_MAX} - 1$ from the co-located overlapped track
  \Statex $\mathrm{sdbinrep}(a, \mathrm{SDMC\_MAX})$ into \textup{SDMC\_VAL} inside the current cell (propagating the $-1$ borrow in place).
\EndProcedure
\end{algorithmic}

\paragraph{Order analysis.}
Because \textup{SDMC\_MAX} and \textup{SDMC\_VAL} are overlapped cell-by-cell
inside the same $a$-symbol block (Definition~\ref{defn:SDMC}), an in-place
reset of \textup{SDMC\_VAL} to $\mathrm{SDMC\_MAX} - 1$ requires $O(a)$
real-head steps (matching Section~\ref{sec:algo-sdmc-dec}), or $\Theta(a^2)$
when sourced from a separate adjacent cell by Lemma~\ref{lem:cell-copy}.

\subsubsection{\texorpdfstring{\textup{SDMC\_SET\_BOTH}($q, r$)}{SDMC\_SET\_BOTH(q, r)}}
\label{sec:algo-sdmc-set-max-secondary}

\begin{algorithmic}[1]
\Procedure{\textup{SDMC\_SET\_BOTH}}{sdbinrep $q$, sdbinrep $r$}
  \State Copy symbol by symbol $q$ into \textup{SDMC\_MAX} in the current cell from an assumed adjacent cell containing $\mathrm{sdbinrep}(a, q)$.
  \State Copy symbol by symbol $r$ into \textup{SDMC\_VAL} in the current cell from an assumed adjacent cell containing $\mathrm{sdbinrep}(a, r)$.
\EndProcedure
\end{algorithmic}

\paragraph{Order analysis.} By Lemma~\ref{lem:cell-copy}, the cost is $\Theta(a^2)$.

\subsubsection{\textup{SDMC\_DEC}}
\label{sec:algo-sdmc-dec}

\begin{algorithmic}[1]
\Procedure{$\mathrm{SDMC\_DEC}$}{cell $C$}
  \State Place a \texttt{HEAD-TYPE-SDMCDEC} mark on the unique cell of $C$ holding $\mathrm{SDMC\_VAL}$.
  \State Walk the real head across the ``$a$'' bits of $\mathrm{SDMC\_VAL}$, performing ordinary binary decrement.
  \If{the walk underflows}
    \State Write $\mathrm{SDMC\_MAX} - 1$ into the same ``$a$'' symbols.
    \State Clear \texttt{HEAD-TYPE-SDMCDEC} and \Return \texttt{true}.
  \Else
    \State Clear \texttt{HEAD-TYPE-SDMCDEC} and \Return \texttt{false}.
  \EndIf
\EndProcedure
\end{algorithmic}

\paragraph{Order analysis.}
Because \textup{SDMC\_MAX} and \textup{SDMC\_VAL} are overlapped cell-by-cell
inside the same $a$-symbol block (Definition~\ref{defn:SDMC}), an in-place
binary decrement of \textup{SDMC\_VAL} costs $O(a)$ worst-case ($O(1)$
amortized when the head remains at the LSB on stationary \texttt{OTAPE-TEMP},
Section~\ref{sec:spin-tick-cost}). On the head-following timer chains
\texttt{OTAPE-TIMEALL} and optional \texttt{OTAPE-TIMEM}, the full $\Theta(a^2)$
real-head charge per logical timer tick is enforced by \texttt{ADJ\_COPY}
(Lemma~\ref{lem:cell-copy}) and the stationary oscillation routine of
Lemma~\ref{lem:oscillation-charge}.

\subsubsection{\texorpdfstring{\textup{SDMC\_SUB}(sdbinrep $q$)}{SDMC\_SUB(q)}}
\label{sec:algo-sdmc-sub}

\begin{algorithmic}[1]
\Procedure{SDMC\_SUB}{cell $C$, sdbinrep $q \le \mathrm{SDMC\_VAL}$}
  \State Place \texttt{HEAD-TYPE-SDMCDEC} on $\mathrm{SDMC\_VAL}$ in $C$ and locate the source of $q$ (distance $O(a)$).
  \State Shuttle between $q$ and $\mathrm{SDMC\_VAL}$, subtracting bit by bit with borrow ($a$ shuttles of $O(a)$ steps).
  \If{a borrow remains after the MSB}
    \State Overwrite $\mathrm{SDMC\_VAL}$ with $\mathrm{sdbinrep}(a, \mathrm{SDMC\_MAX} - 1)$; clear mark and \Return \texttt{true}.
  \Else
    \State Clear mark and \Return \texttt{false}.
  \EndIf
\EndProcedure
\end{algorithmic}

\paragraph{Order analysis.} By Lemma~\ref{lem:cell-copy}, the total cost is $\Theta(a^2)$ real-head steps.

\subsubsection{\texorpdfstring{$\mathrm{SDMC\_CMP}$}{SDMC\_CMP}}
\label{sec:algo-sdmc-cmp}

\begin{algorithmic}[1]
\Procedure{SDMC\_CMP}{cells $C_1$, $C_2$}
  \State Place the two \texttt{HEAD-TYPE-CMP} marks on the leading symbols of $\mathrm{SDMC\_MAX}$ in $C_1$ and $C_2$.
  \State Shuttle between the two fields, comparing bit by bit ($a$ shuttles of $O(a)$ steps).
  \State Clear both \texttt{HEAD-TYPE-CMP} marks and \Return \texttt{true} iff every pair of bits matched.
\EndProcedure
\end{algorithmic}

\paragraph{Order analysis.} By Lemma~\ref{lem:cell-copy}, the total cost is $\Theta(a^2)$ real-head steps.

\subsubsection{\texorpdfstring{$\mathrm{ADJ\_COPY}$}{ADJ\_COPY}}
\label{sec:algo-adj-copy}

\begin{algorithmic}[1]
\Procedure{ADJ\_COPY}{source cell $C$, destination cell $C'$}
  \State Place a temporary \texttt{HEAD-TYPE-CMP} mark on the leading symbol of $C$ (adjacent cells of width $a$).
  \For{$i = 1$ \textbf{to} $a$}
    \State Scan from the left end of $C$ to its $i$-th symbol and store it in finite control.
    \State Move at most $2a$ steps to the $i$-th position of $C'$, write the symbol, and return to the left end of $C$.
  \EndFor
  \State Clear the temporary mark.
\EndProcedure
\end{algorithmic}

\paragraph{Order analysis.} By Lemma~\ref{lem:cell-copy}, copying a cell of width $a$ to an adjacent cell costs $\Theta(a^2)$ real-head steps (used by Lemma~\ref{lem:oscillation-charge} and \texttt{TIMER\_STEP}).

\subsubsection{\texorpdfstring{$\mathrm{SDMC\_HUE\_SET}(\mathrm{HUE})$}{SDMC\_HUE\_SET(HUE)}}
\label{sec:algo-sdmc-color-set}

\begin{algorithmic}[1]
\Procedure{SDMC\_HUE\_SET}{cell $C$, hue $\mathrm{HUE} \in \{0, 1\}$}
  \State Position on the overlapped hue symbol of $C$ ($O(a)$ positioning) and rewrite it locally ($O(1)$).
\EndProcedure
\end{algorithmic}

\paragraph{Order analysis.} $O(1)$ once positioned (positioning $O(a)$ charged to caller).

\subsubsection{\texorpdfstring{$\mathrm{SDMC\_HEAD\_MARK}(t)$}{SDMC\_HEAD\_MARK(t)}}
\label{sec:algo-sdmc-head-mark}

\begin{algorithmic}[1]
\Procedure{SDMC\_HEAD\_MARK}{cell $C$, HEAD-TYPE $t$}
  \State Position on the permitted leading symbol of $C$ ($O(a)$ positioning) and write/clear mark $t$ locally ($O(1)$).
\EndProcedure
\end{algorithmic}

\paragraph{Order analysis.} $O(1)$ once positioned (positioning $O(a)$ charged to caller).

\subsubsection{\textup{SDMC\_HALVE\_IN\_PLACE}}
\label{sec:algo-sdmc-halve}

\begin{algorithmic}[1]
\Procedure{SDMC\_HALVE\_IN\_PLACE}{cell $C$}
  \State Place \texttt{HEAD-TYPE-SDMCDEC} on the MSB of \texttt{SDMC\_VAL} in $C$; set $\mathrm{carry} \gets 0$, $\mathrm{nz} \gets 0$.
  \For{$idx \gets a - 1$ \textbf{downto} $0$} \Comment{Single MSB-to-LSB pass; \texttt{SDMC\_MAX} untouched.}
    \State $u \gets \texttt{SDMC\_VAL}[idx]$;\quad $\texttt{SDMC\_VAL}[idx] \gets \mathrm{carry}$.
    \If{$\mathrm{carry} = 1$}
      \State $\mathrm{nz} \gets 1$
    \EndIf
    \State $\mathrm{carry} \gets u$.
  \EndFor
  \State Return real head to left boundary of $C$ and clear \texttt{HEAD-TYPE-SDMCDEC}.
  \If{$\mathrm{nz} = 0$}
    \State \textbf{spin-to-reject} \Comment{Shifted value hit $0$ (Lemma~\ref{lem:weighted-halving-tax}).}
  \EndIf
\EndProcedure
\end{algorithmic}

\paragraph{Order analysis.}
Because \texttt{SDMC\_VAL} occupies a single contiguous $a$-symbol overlapped
track inside $C$, replacing $\texttt{SDMC\_VAL} \gets \lfloor
\texttt{SDMC\_VAL} / 2 \rfloor$ performs one MSB-to-LSB carry-shift pass and
one return sweep inside $C$ with \textbf{zero \texttt{ADJ\_COPY} transfers},
costing exactly $\Theta(a)$ real-head steps. All control states of
\texttt{SDMC\_HALVE\_IN\_PLACE} belong to $\mathcal{F}_{\mathrm{timer}}$
(Invariant~\ref{inv:t-isolation}), leaving outer Format~B parity $t$ strictly
frozen.

\subsubsection{Summary of the bounds.}
\begin{center}
\small
\renewcommand{\arraystretch}{1.15}
\begin{tabularx}{\linewidth}{@{}l|l|>{\raggedright\arraybackslash}X@{}}
operation & head marks used & cost in ``$a$'' \\
\hline
$\mathrm{SDMC\_SET\_MAX}(q)$ & none & $\Theta(a^2)$ \\
$\mathrm{SDMC\_SET\_VAL}(q)$ & none & $\Theta(a^2)$ \\
$\mathrm{SDMC\_SET\_VAL}()$ & none & $O(a)$ in-place ($\Theta(a^2)$ adj.) \\
$\mathrm{SDMC\_SET\_BOTH}(q, r)$ & none & $\Theta(a^2)$ \\
$\mathrm{SDMC\_DEC}$ & HEAD-TYPE-SDMCDEC & $O(a)$ in-place; $\Theta(a^2)$ w/ \texttt{ADJ\_COPY} \\
$\mathrm{SDMC\_SUB}(q)$ & HEAD-TYPE-SDMCDEC & $\Theta(a^2)$ \\
$\mathrm{SDMC\_CMP}$ & HEAD-TYPE-CMP & $\Theta(a^2)$ \\
$\mathrm{ADJ\_COPY}$ & HEAD-TYPE-CMP & $\Theta(a^2)$ \\
$\mathrm{SDMC\_HALVE\_IN\_PLACE}$ & HEAD-TYPE-SDMCDEC & $\Theta(a)$ (zero \texttt{ADJ\_COPY}) \\
$\mathrm{SDMC\_HUE\_SET}(\mathrm{HUE})$ & none & $O(1)$ \\
$\mathrm{SDMC\_HEAD\_MARK}(t)$ & the mark itself & $O(1)$ \\
\end{tabularx}
\end{center}
All adjacent-cell copy, subtraction, and comparison procedures are quadratic in
the packing width by Lemma~\ref{lem:cell-copy}; in-place binary borrow
(\texttt{SDMC\_DEC}) and in-place right-shift halving
(\texttt{SDMC\_HALVE\_IN\_PLACE}) execute in linear $O(a)$ / $\Theta(a)$ steps
inside a single $a$-symbol block.

\subsection{Adjacency Timers on OTAPE-TIMEALL\\ and Optional OTAPE-TIMEM}
\label{sec:sdmc-adjacency-timers}

\begin{defn}[SDMC adjacency]
\label{defn:SDMC_ADJACENCY}
An {\bf SDMC\_ADJACENCY} is a pair of consecutive \textup{SDMC}s $(C, C')$ occupying
adjacent synchronization blocks on the same \textup{OTAPE} so that the real head steps
from the trailing symbol of $C$ to the leading symbol of $C'$ in one step. The
packing width ``$a$'' is always an explicit variable.
\end{defn}

\begin{defn}[Timer tapes and the physical timer value]
\label{defn:timer-tapes}
\hfill\\
\textup{\texttt{OTAPE-TIMEALL}} and optional \textup{\texttt{OTAPE-TIMEM}} are finite chains of
\textup{SDMC}s in which every successive pair forms an \textup{\texttt{SDMC\_ADJACENCY}}:
\begin{itemize}[nosep]
\item \textup{\texttt{OTAPE-TIMEALL}} bounds the execution of \textup{\texttt{UNTM-L(2)-D}} as a
  whole;
\item Optional \textup{\texttt{OTAPE-TIMEM}} bounds the execution of the simulated
  machine $M$ on $\omega^{(r)}$.
\end{itemize}
The logical bound is $\Phi_{\mathrm{ALL}}(\ell)$ ($\ell^\eta$ in Regime~I;
$\ell^{\eta^2}$ in Regime~II), so the physical quotient installed on
\textup{\texttt{OTAPE-TIMEALL}} is
\[
T_{\mathrm{phys}} \;=\; \left\lfloor \frac{\Phi_{\mathrm{ALL}}(\ell)}{a^2}
\right\rfloor \;<\; 2^a.
\]
Each call to \textup{\texttt{SDMC\_DEC}} (with \textup{\texttt{ADJ\_COPY}} or stationary
oscillation) corresponds to one logical timer unit; exhaustion raises
\textbf{spin-to-reject}.
\end{defn}

\begin{invariant}[Exact $t$-Isolation Across \textup{\texttt{ADJ\_COPY}}, \textup{\texttt{SDMC\_HALVE\_IN\_PLACE}}, and \textup{\texttt{OTAPE-XSIM}}]
\label{inv:t-isolation}
Within each \textup{MACRO} run $r$ (resetting $t \gets 0$ at run entry), the outer
driver's Format~B transition-parity accumulator $t \in \{0, 1\}$ updates via
$t \gets t \oplus p_H^{\mathrm{can}}(e)$ (Appendix~\ref{app:format-b-huffman})
\textbf{exclusively} on active outer \textup{\texttt{OTAPE-MSIM}} simulation transitions
($q_{\mathrm{drv}} \notin \mathcal{F}_{\mathrm{timer}}$), and remains strictly
\textbf{frozen} during \textup{\texttt{OTAPE-XSIM}}, \textup{\texttt{OTAPE-SELFWRITE}}, and every
\textup{\texttt{OTAPE-TIMEALL}} maintenance routine in $\mathcal{F}_{\mathrm{timer}}$
(\textup{\texttt{ADJ\_COPY}}, \textup{\texttt{SDMC\_DEC}}, stationary oscillation, and
\textup{\texttt{SDMC\_HALVE\_IN\_PLACE}}).
\end{invariant}

\paragraph{Precise step semantics.}
Every real-head action on a simulation or \texttt{SELFWRITE} tape is classified
as stationary (\texttt{STAT}) or moving (\texttt{MOVE}) and charged via
\texttt{TIMER\_STEP}; only \texttt{OTAPE-TEMP} and \texttt{OTAPE-INPUT} are
exempt.

\subsubsection{Timer Exhaustion as Spin-to-Reject}
\label{sec:timer-exhaustion-spin}

\begin{obs}
\label{obs:timer-spin-needed}
Timer exhaustion on \textup{\texttt{OTAPE-TIMEALL}} is gameable by the interpreted
machine $X$ (which can emit arbitrary padding or stationary steps after arming)
and is therefore uniformly realized as a stationary \textup{\texttt{OTAPE-TEMP}}
\textbf{spin-to-reject} consuming $\Theta(\ell^{\eta^\eta})$ logical ticks
($O(\ell^{\eta^\eta} \cdot \eta^\eta \log \ell)$ real-head steps, where
$\eta^\eta$ is a fixed constant known in the language definition), cleanly
separating post-arm runtime faults from the $(\delta, j, K)$-invariant
$O(\ell^3)$ pre-arm rejection set $\mathcal{R}_{\mathrm{pre}}(\eta)$
(Lemma~\ref{lem:prearm-invar}) while preserving
$\EuScript{L}^{\delta, j}_{\eta, K} \in \mathrm{NP}$.
\end{obs}

The stationary case inside \texttt{TIMER\_STEP} uses the deterministic
oscillation of Lemma~\ref{lem:oscillation-charge}, burning $\Theta(a^2)$
real-head steps per logical decrement.

\begin{algorithmic}[1]
\Procedure{TIMER\_STEP}{current cell $C$, action type $\mathrm{act} \in \{\mathrm{STAT}, \mathrm{MOVE}\}$}
  \If{$\mathrm{act} = \mathrm{STAT}$}
    \State $\mathrm{SDMC\_DEC}(C)$ \Comment{Stationary step; one logical decrement with oscillation.}
    \State Copy to an adjacent cell and back to burn $\Theta(a^2)$ real-head ticks (Section~\ref{app:oscillation-charge}).
  \Else
    \State $\mathrm{SDMC\_DEC}(C)$ \Comment{Moving step consumes one logical unit.}
    \If{$\mathrm{SDMC\_DEC}$ returned \texttt{true}}
      \State $\mathrm{ADJ\_COPY}(C, C')$ \Comment{Wrap-around: copy reset cell to next adjacency cell (Section~\ref{sec:algo-adj-copy}).}
      \State Advance head to $C'$.
    \EndIf
  \EndIf
  \If{the physical timer is exhausted}
    \State \textbf{spin-to-reject}
  \EndIf
\EndProcedure
\end{algorithmic}

\subsubsection{Successive-Squaring Setup on OTAPE-TEMP}
\label{sec:init-successive-square}

\texttt{OTAPE-TEMP} is exempt from \texttt{OTAPE-TIMEALL} and executes
\texttt{COMPUTE\_T\_PHYS\_BOUNDED} once pre-arm (and later hosts the stationary
$\ell^{\eta^\eta}$ spin-to-reject countdown,
Section~\ref{sec:spin-to-reject-driver}). The ALL-timer exponent
$E_{\mathrm{ALL}}$ ($\eta$ in Regime~I; $\eta^2$ in Regime~II) and the
standardized spin exponent $\eta^\eta$ are fixed constants known in the
language definition and baked into finite control. Any intermediate product
exceeding the binary threshold $a + 2\lceil\log_2 a\rceil$ raises an immediate
pre-arm \textbf{LOCAL reject}.

\paragraph{Unary-to-logarithm subroutine.}
\begin{algorithmic}[1]
\Procedure{UNARY\_LOG2}{$a$}
  \State $\mathrm{binaryCounter} \gets 0$;\quad place real head at left end of unary field $1^a$.
  \While{head is inside the unary field}
    \State Increment $\mathrm{binaryCounter}$ (amortized $O(1)$ steps) and advance head one symbol.
  \EndWhile
  \State $\mathrm{log2a} \gets$ bit-length of $\mathrm{binaryCounter}$.
  \If{$a$ is a power of $2$}
    \State $\mathrm{log2a} \gets \mathrm{log2a} - 1$
  \EndIf
  \State Write two copies of $\mathrm{log2a}$ immediately after the unary field;\quad \Return $\mathrm{log2a}$.
\EndProcedure
\end{algorithmic}

\paragraph{Tighter successive-squaring algorithm with immediate pre-arm LOCAL reject.}
\begin{algorithmic}[1]
\Procedure{COMPUTE\_T\_PHYS\_BOUNDED}{$\ell$, $E_{\mathrm{ALL}}$, $a$}
  \State Allocate \texttt{OTAPE-TEMP}; skip to \texttt{SDMC\_SIZE\_A} (if malformed, immediate \textbf{reject}).
  \If{unary $a < A$} \Comment{$A = 2$ (Lemma~\ref{lem:A-equals-2}); requires $2 \le a < \ell$.}
    \State \textbf{reject}
  \EndIf
  \State $\mathrm{log2a} \gets \mathrm{UNARY\_LOG2}(a)$;\quad $\mathrm{threshold} \gets a + 2 \cdot \mathrm{log2a}$.
  \State $\mathrm{log2}\ell \gets \mathrm{UNARY\_LOG2}(\ell)$ \Comment{$\Theta(\ell)$ steps; binary $\ell$ remains on \texttt{OTAPE-TEMP} for spin-to-reject.}
  \If{$\mathrm{log2}\ell > \mathrm{threshold}$}
    \State \textbf{LOCAL reject}
  \EndIf
  \State $\mathrm{result} \gets 1$,\quad $\mathrm{base} \gets \ell$,\quad $\mathrm{exponent} \gets E_{\mathrm{ALL}}$ \Comment{$\eta$ in Regime~I; $\eta^2$ in Regime~II.}
  \State $\mathrm{squares}[0] \gets \mathrm{base}$,\quad $\mathrm{exponents}[0] \gets 1$,\quad $\mathrm{index} \gets 1$.
  \While{$\mathrm{exponents}[\mathrm{index} - 1] < \mathrm{exponent}$}
    \State $\mathrm{base} \gets \mathrm{base} \times \mathrm{base}$
    \If{$\lceil \log_2(\mathrm{base}) \rceil > \mathrm{threshold}$}
      \State \textbf{LOCAL reject}
    \EndIf
    \State $\mathrm{squares}[\mathrm{index}] \gets \mathrm{base}$;\quad $\mathrm{exponents}[\mathrm{index}] \gets 2^{\mathrm{index}}$;\quad $\mathrm{index} \gets \mathrm{index} + 1$.
  \EndWhile
  \State $\mathrm{remaining} \gets \mathrm{exponent}$.
  \While{$\mathrm{remaining} > 0$}
    \State $\mathrm{index} \gets \mathrm{index} - 1$.
    \If{$\mathrm{remaining} \ge \mathrm{exponents}[\mathrm{index}]$}
      \State $\mathrm{remaining} \gets \mathrm{remaining} - \mathrm{exponents}[\mathrm{index}]$;\quad $\mathrm{result} \gets \mathrm{result} \times \mathrm{squares}[\mathrm{index}]$.
      \If{$\lceil \log_2(\mathrm{result}) \rceil > \mathrm{threshold}$}
        \State \textbf{LOCAL reject}
      \EndIf
    \EndIf
    \If{$\mathrm{index} \le 0$}
      \While{$\mathrm{remaining} > 0$}
        \State $\mathrm{result} \gets \mathrm{result} \times \mathrm{base}$
        \If{$\lceil \log_2(\mathrm{result}) \rceil > \mathrm{threshold}$}
          \State \textbf{LOCAL reject}
        \EndIf
        \State $\mathrm{remaining} \gets \mathrm{remaining} - 1$.
      \EndWhile
      \State \textbf{break}
    \EndIf
  \EndWhile
  \State $\mathrm{quotient} \gets \lfloor \mathrm{result} / a^2 \rfloor$.
  \If{$\mathrm{quotient}$ does not fit in one cell of width $a$}
    \State \textbf{LOCAL reject}
  \EndIf
  \State Copy $\mathrm{quotient}$ onto \texttt{OTAPE-TIMEALL} (and optional \texttt{OTAPE-TIMEM}) as \texttt{SDMC\_MAX} and arm the timer.
\EndProcedure
\end{algorithmic}

\paragraph{Detailed cost accounting.}
Summing the geometric multiplication costs across at most
$\lceil \log_2 E_{\mathrm{ALL}} \rceil$ squarings and accumulations yields
$\Theta(\ell + a + (\log_2 \ell)^2 \cdot E_{\mathrm{ALL}}^2)$ real-head steps
for the entire pre-arm setup on \texttt{OTAPE-TEMP}, charged strictly outside
$T_{\mathrm{phys}}$.

\subsection{OTAPE-INPUT-SFLC}
\label{sec:otape-input-sflc}

\texttt{OTAPE-INPUT-SFLC} is the immutable SFLC transcription of
\texttt{OTAPE-INPUT}, created once pre-arm by \texttt{INPUT\_TO\_SFLC\_COPY}
(Section~\ref{sec:input-to-sflc-copy}) at width $a = \mathrm{SDMC\_SIZE\_A}$.
The final equality comparison (performed after the final MACRO run~$\rho$,
where $\rho = 2$ in Regime~I and $\rho(\ell) = \ell^\eta$ in Regime~II) is a
left-to-right SFLC equality test costing $O(a\ell)$ real-head steps; the
one-time $\Theta(\ell^2 a) = O(\ell^3)$ setup copy is part of the
$(\delta, j, K)$-invariant pre-arm phase of Lemma~\ref{lem:prearm-invar}.

\subsubsection{Initial Asymmetric Copy from OTAPE-INPUT to OTAPE-INPUT-SFLC}
\label{sec:input-to-sflc-copy}

\begin{algorithmic}[1]
\Procedure{INPUT\_TO\_SFLC\_COPY}{}
  \State Place real head at left end of \texttt{OTAPE-INPUT}; call \Call{SimpleUnaryExtract}{} (pre-arm \textbf{reject} if $a < 2$).
  \State Copy unary guide $1^a$ onto left end of \texttt{OTAPE-INPUT-SFLC} ($\Theta(a)$ steps).
  \For{$k \gets 1$ \textbf{to} $\ell$} \Comment{Asymmetric expansion of all $\ell$ input symbols into width-$a$ SFLC cells $s\, v^{a-1}$.}
    \State Read $k$-th symbol $s$ on \texttt{OTAPE-INPUT}, write $s\, v^{a-1}$ onto \texttt{OTAPE-INPUT-SFLC}, and advance virtual mark on \texttt{OTAPE-INPUT}.
  \EndFor
\EndProcedure
\end{algorithmic}

\paragraph{Precise cost accounting.}
Each of the $\ell$ round trips spans distance $d_k = \Theta(\ell a)$, giving
exact total pre-arm setup cost $\sum_{k=1}^{\ell}(a + 2 d_k) = \Theta(\ell^2 a)$
real-head steps (matching lower bound $\Omega(\ell^2 a)$ by single-tape
geometry).

\section{Tape Heads: Types, Invariants, Movement, and Local Rejects}
\label{sec:tape-heads}

There is exactly one real tape and one real tape head. Every other head is a
virtual mark carried by $\Gamma'$ (Definition~\ref{defn:overlapped-tapes}),
written and cleared solely by the real head.

\subsection{HEAD-TYPE-REAL --- The Unique Real Head}
\label{sec:head-type-0}

\begin{defn}[Real head]
\label{defn:head-type-0}
The {\bf real head} (\textup{HEAD-TYPE-REAL}) is the single physical head of
the single-tape machine, executing classical actions $\{L, R, -\}$ (all charged
in the time budget, including stationary moves) and manipulating all virtual
marks in $\Gamma'$.
\end{defn}

\subsection{HEAD-TYPE-OTAPE --- Simulated Head on an Overlapped Tape}
\label{sec:head-type-1}

\begin{defn}[Overlapped-tape simulated head]
\label{defn:head-type-1}
A {\bf HEAD-TYPE-OTAPE} mark records the simulated head position on an
overlapped simulation tape (one per simulation tape), sitting on the leading
symbol of the active \textup{SFLC}/\textup{SDMC} cell.
\end{defn}

\begin{invariant}
The \textup{HEAD-TYPE-OTAPE} mark of an overlapped tape always sits on a
leading symbol of the cell belonging to that tape's current configuration.
\end{invariant}

\subsection{HEAD-TYPE-CMP --- SDMC Compare Head}
\label{sec:head-type-3}

\begin{defn}[SDMC compare head]
\label{defn:head-type-3}
A {\bf HEAD-TYPE-CMP} mark sits on a symbol of an \textup{SDMC}, \textup{SFLC}, or \textup{binrep} field
under comparison. Exactly two \textup{HEAD-TYPE-CMP} marks are live during
comparison (Section~\ref{sec:binrep-ops} and Section~\ref{sec:algo-sdmc-cmp}).
\end{defn}

\subsection{HEAD-TYPE-SDMCDEC --- SDMC Decrement and Halving Head}
\label{sec:head-type-5}

\begin{defn}[SDMC decrement head]
\label{defn:head-type-5}
A {\bf HEAD-TYPE-SDMCDEC} mark sits on an \textup{SDMC} cell whose \textup{\texttt{SDMC\_VAL}} is
being updated by \textup{\texttt{SDMC\_DEC}}, \textup{\texttt{SDMC\_SUB}}, or
\textup{\texttt{SDMC\_HALVE\_IN\_PLACE}}. Exactly one such mark is live at any moment.
\end{defn}

\subsection{HEAD-TYPE-SIM-STAR --- Used in the Star (\texorpdfstring{$\star$}{*}) Algorithm}
\label{sec:head-type-sim-star}

\begin{defn}[Simulation head of the Star algorithm]
\label{defn:head-type-sim-star}
\textup{HEAD-TYPE-SIM-STAR} is the unique virtual head mark maintained by the
simulator during macro steps $(\star 0)$--$(\star 5)$
(Section~\ref{sec:star-steps}). The symbol immediately to its right is the
scanned symbol $g$ of the simulated machine.
\end{defn}

On \texttt{OTAPE-MSIM} the mark stays strictly right of $\rhd\rhd$, whereas on
\texttt{OTAPE-XSIM} it may enter $X$'s \texttt{PROTOCOL\_BUFFER}. Therefore,
the main runtime test resides with each handshake round's prefix check
(\texttt{XSIM\_PREFIX\_SFLC\_SYNTAX\_CHECK}), while \texttt{OTAPE-TIMEALL}
catches any malfunction via spin-to-reject.

\section{Overlapped Tapes of the UNTM-L(2)-D}
\label{sec:otapes}

The fixed inventory of overlapped tapes realized in $\Gamma'$ is:

\begin{itemize}[leftmargin=*]
\item \textbf{OTAPE-INPUT.} Holds densely packed input $\lllcompact X^{(0)} \rrrcompact$ (width $1$, exempt from timers; copied once pre-arm to \texttt{OTAPE-INPUT-SFLC}).
\item \textbf{OTAPE-INPUT-SFLC.} Immutable width-$a$ SFLC image of \texttt{OTAPE-INPUT} created pre-arm in $\Theta(\ell^2 a) = O(\ell^3)$ steps; reference for the final $O(a\ell)$ \texttt{SELFWRITE} equality scan after Run~$\rho$.
\item \textbf{OTAPE-GEN.} Holds a single faithful non-minimized self-encoding $\lllcompact M \rrrcompact \in \mathcal{I}(U_\delta, a)$ (generated correct-by-construction via Modules~1--4 in reduced $\Sigma_{\mathrm{GEN}}$, guaranteeing $a' = a$ with \textbf{no post-hoc syntax check}) plus the Run-$r$ suffix $\omega^{(r)} \in \Sigma_{\mathrm{GEN}}^*$, spaced at SFLC width $a$.
\item \textbf{OTAPE-XSIM.} Working tape for all $\rho$ MACRO runs ($\rho = 2$ in Regime~I; $\rho(\ell) = \ell^\eta$ in Regime~II). On 1-indexed Run~$r$, it holds resized $X^{(r-1)}$ concatenated with \textbf{the exact initialized \texttt{OTAPE-MSIM} image} (including populated \texttt{J\_SUB\_I} $= J_0^{(r)}$ and \texttt{B\_STICKY}).
\item \textbf{OTAPE-MSIM(0) and OTAPE-MSIM(1).} Alternating working tapes (indexed by $(r + 1) \bmod 2$) initialized with $\lllcompact M \rrrcompact \omega^{(r)}$ from \texttt{OTAPE-GEN} and \texttt{PROTOCOL\_BUFFER}; \texttt{J\_SUB\_I} $= J_0^{(r)} = (r + 1 + j) \bmod 2$.
\item \textbf{OTAPE-SELFWRITE(0) and OTAPE-SELFWRITE(1).} Alternating width-$a$ SFLC tapes receiving decoded composite bits $\tilde{s}_k = s_k \oplus t_k$ on Run~$r$; Run~$r < \rho$ seeds $X^{(r)}$ on \texttt{OTAPE-XSIM}, and Run~$\rho$ is compared against \texttt{OTAPE-INPUT-SFLC}.
\item \textbf{OTAPE-TIMEALL.} Head-following SDMC-adjacency timer (Definition~\ref{defn:SDMC}) initialized to $T_{\mathrm{phys}} = \lfloor \Phi_{\mathrm{ALL}}(\ell) / a^2 \rfloor$, charging $\Theta(a^2)$ per shift/oscillation tick while keeping outer Format~B parity $t$ frozen inside $\mathcal{F}_{\mathrm{timer}}$ (Invariant~\ref{inv:t-isolation}).
\item \textbf{Optional OTAPE-TIMEM.} Optional SDMC-adjacency timer for \texttt{OTAPE-MSIM(0/1)}.
\item \textbf{OTAPE-TEMP.} Exempt workspace executing pre-arm \texttt{COMPUTE\_T\_PHYS\_BOUNDED} and stationary post-arm spin-to-reject countdown ($\Phi_{\mathrm{spin}}(\ell) = \ell^{\eta^\eta}$, fixed language constant $\eta^\eta$, no $a$ factor).
\end{itemize}

The \texttt{ZIP} comparison is the SFLC equality test of \texttt{OTAPE-MSIM(0)}
against \texttt{OTAPE-MSIM(1)}, explicitly skipping \texttt{PROTOCOL\_BUFFER}
and \texttt{NONDET\_BUFFER} after clearing final state/transition marks.

\subsection{Post-Generation Rejects are Spin-to-Rejects}
\label{sec:post-gen-spin}

Once \texttt{OTAPE-TIMEALL} is armed and \texttt{OTAPE-GEN} begins, every
post-arm fault is routed uniformly to stationary \texttt{OTAPE-TEMP}
\textbf{spin-to-reject} (Definition~\ref{defn:spin-to-reject}).

\begin{obs}
\label{obs:post-gen-spin}
On every post-arm branch, every fault (and every failed \textup{\texttt{ZIP}} or final
\textup{\texttt{SELFWRITE}} scan) routes to stationary \textup{\texttt{OTAPE-TEMP}}
\textbf{spin-to-reject} consuming $\Theta(\ell^{\eta^\eta})$ logical ticks
($O(\ell^{\eta^\eta} \cdot \eta^\eta \log \ell)$ real-head steps, with
$\eta^\eta$ a fixed constant of the language definition and no $a$ factor),
whereas surviving non-spinning branches halt within
$O(a \cdot \Phi_{\mathrm{ALL}}(\ell))$ steps (with Base-Case Resolution~1's
$q_{\mathrm{base\_rej}}$ serving as the sole non-spinning one-level exit on
inner \textup{\texttt{OTAPE-MSIM}} trajectories).
\end{obs}

On any fault, \textup{\texttt{CLEAN\_SQUARE\_SPIN}} installs an SDMC of maximum
$\Phi_{\mathrm{spin}}(\ell) = \ell^{\eta^\eta}$ on \texttt{OTAPE-TEMP}, and
\texttt{SPIN\_TO\_REJECT\_COUNTDOWN} counts it to zero before issuing a hard
reject. The sole non-spinning depth-$0$ reject after arming is the final
ordinary reject of \texttt{UNTM-L(2)-D} when $v \oplus \delta = 0$ after all
$\rho$ runs, \texttt{ZIP}, and final \texttt{SELFWRITE} equality have
succeeded.

\section{Finite-State Assembly of the SELFWRITE Tapes:\\ OTAPE-SELFWRITE(0) and OTAPE-SELFWRITE(1)}
\label{sec:steg-assembly}

The self-writing channel of the handshake feeds the \textbf{composite binary
stream} $\tilde{s}_k = s_k \oplus t_k \in \{0, 1\}$ (XOR of $X$'s raw bit $s_k$
and the outer Format~B transition parity $t_k$ of
Appendix~\ref{app:format-b-huffman}, gated on $\texttt{b\_sticky} = 1$ when
fixed $K \ge 1$) into a hard-wired finite-state transducer \texttt{DecodeBit}
realizing the complete Kraft-sum-1 prefix-free codewords of
Section~\ref{sec:codewords-s}.

\begin{enumerate}[nosep]
\item At the start of each MACRO run the transducer resets to its unique
  initial state.
\item On each active handshake round, \texttt{UNTM-L(2)-D} computes
  $\tilde{s}_k = s_k \oplus t_k$ and feeds $\tilde{s}_k$ to \texttt{DecodeBit}.
\item Padding codewords $c(w) = 01$ and $c(w') = 10$ are recognized and
  discarded without emitting any cell onto \texttt{OTAPE-SELFWRITE}.
\item Whenever the accumulated prefix matches a non-padding codeword
  $c(\sigma)$ ($\sigma \in \Gamma_s \setminus \{w, w'\}$), the transducer emits
  one width-$a$ SFLC cell $\sigma\, v^{a-1}$ onto
  \texttt{OTAPE-SELFWRITE}$((r+1)\bmod 2)$ (emitting $c(b) = 00$ mid-encoding
  writes a raw blank delimiter that fails\\
 \texttt{SELFWRITE\_SFLC\_SYNTAX\_CHECK}
  and final equality).
\item Raw binary bits never occupy either \texttt{SELFWRITE} tape; on valid
  encoding streams (over $\Sigma_{\mathrm{GEN}}$), a terminating SFLC $b$ is
  appended only by \texttt{UNTM-L(2)-D} upon segment closure or tape clearing.
\end{enumerate}

When \texttt{HandshakeFixedKNativeNdet} (Algorithm~\ref{alg:handshake-fixedk},
Section~\ref{sec:handshake-pseudocode}) closes a segment on MACRO termination,
\texttt{CloseSegment} discards any unfinished proper prefix without modifying
already-written SFLC cells (by Kraft completeness of
Section~\ref{sec:codewords-s}, every finite binary buffer is a codeword or
proper prefix), and the segment is terminated with an SFLC $b$ leading symbol.
After the final run~$\rho$, \texttt{OTAPE-SELFWRITE}$((\rho + 1)\bmod 2)$ is
compared by ordinary SFLC equality against \texttt{OTAPE-INPUT-SFLC}.

\section{The Compact Enhanced Fixed Reasonable Encoding}
\label{sec:cefre-encoding}

This section defines the single encoding used in this paper: the Compact
Enhanced Fixed Reasonable Encoding (CEFRE). By Section~\ref{sec:steg-w-drop}
(Lemma~\ref{lem:steg-w-drop}), the symbols $w$, $w'$, and $v$ never appear in
any program encoding, and raw blank $b$ never appears inside the encoding
block; a blank read in \texttt{TRANSITION\_SECTION} is represented by the
two-symbol escape ``\texttt{$\_\,\_$}''. On \texttt{OTAPE-GEN} and the witness
suffix of \texttt{OTAPE-XSIM}, encodings live in the reduced CEFRE/Huffman
alphabet $\Sigma_{\mathrm{GEN}} = \Sigma_{\mathrm{Huff}} \setminus
\{\texttt{v}, \texttt{b}\}$ (Section~\ref{sec:codewords-s}).

The sole numeric parameter embedded in the program encoding is the unary string
\[
\mathrm{SDMC\_SIZE\_A} = 1^a,
\]
where $a = \mathrm{SDMC\_LENGTH}$ obeys $A = 2 \le a < \ell$
(Definition~\ref{defn:SDMC}, Section~\ref{sec:sfls},
Lemmas~\ref{lem:packing-width}, \ref{lem:sflc-width-strict},
and~\ref{lem:A-equals-2}), with $\ell = \lvert \lllcompact X^{(0)} \rrrcompact
\rvert$.

The machine described by a CEFRE is an NTM-Val1, NTM-Val2, or NTM-Val3.
NTM-Val1 is the deterministic machine appearing on the $X$ side of the
handshake. NTM-Val2 and NTM-Val3 each possess reserved destination state~$0$
(never a source state, distinct from $q_0$). In all three cases
\texttt{NONDET\_BUFFER} is an \textbf{unordered positional triple}
$(S_1, S_2, S_3)$ exchanged verbatim during the handshake (total order requirement on
\texttt{NONDET\_BUFFER} is retired). The field \texttt{PROTOCOL\_BUFFER} is
present in every encoding, whether or not the machine uses it.

\paragraph{Important point (\texttt{ZIP} exemption).}
\hfill\\
Initial placeholder contents of \texttt{PROTOCOL\_BUFFER} and
\texttt{NONDET\_BUFFER} do not matter provided delimiters and field widths are
valid. By Section~\ref{sec:zip-pseudocode}, \texttt{ZIP} explicitly
\textbf{ignores} both \texttt{PROTOCOL\_BUFFER} and \texttt{NONDET\_BUFFER}
(after clearing final state and transition marks), so toggling
\texttt{J\_SUB\_I} $= J_0^{(r)} = (r + 1 + j) \bmod 2$ and \texttt{B\_STICKY}
across MACRO runs requires zero state-header analysis in \texttt{ZIP}.

\begin{defn}[Compact Enhanced Fixed Reasonable Encoding]
\label{defn:CEFRE}
A \textup{Compact Enhanced Fixed Reasonable Encoding (CEFRE)} of a machine
$M = \langle Q, \Gamma, b, \Sigma, \Delta, q_0, F \rangle$
(Definition~\ref{reasonable:TM}) is a finite string $\lllcompact M \rrrcompact$
over the expanded alphabet $\Gamma'$:
\begin{center}
\scriptsize
\text{\textup{\textcircled{\textcent}}}\;$\mathrm{PROTOCOL\_BUFFER}\;\$\;\mathrm{SDMC\_SIZE\_A}\;\$\;\mathrm{NONDET\_BUFFER}\;\$\;\mathrm{STATE\_SECTION}\;\$\;\mathrm{TRANSITION\_SECTION}\;\$\rhd\rhd.$
\end{center}
All fields are present; none is optional. The terminal digraph $\rhd\rhd$
occurs once at nesting level~$1$ and twice at nesting level~$2$ (on
\texttt{OTAPE-XSIM}). Raw blank $b$ never appears inside the encoding (escaped
as \texttt{$\_\,\_$}). The individual fields are:
\begin{itemize}
\item \textup{PROTOCOL\_BUFFER} has the form
\begin{equation}
\label{PROTOCOL:BUFFER}
\$\; \mathrm{J\_SUB\_I} \;\$\; \mathrm{B\_STICKY} \;\$\; \mathrm{GAMMA}\; \$\;
\mathrm{CERT}\; \$\; \mathrm{SELFWRITE\_FIELD}\;\$\; \mathrm{CHI0}\;\$ \;
\mathrm{CHI1}\;\!\$
\end{equation}
All fields are specified in Section~\ref{sec:handshake-protocol} (for the
unbifurcated baseline $K = 0$, \textup{\texttt{B\_STICKY}} is fixed at $0$ or omitted):
\begin{itemize}
\item \textup{\texttt{J\_SUB\_I}} holds the startup polarity $j \in \{0, 1\}$ (and
  per-run opening $J_0^{(r)} = (r + 1 + j) \bmod 2$), then the live delivered
  challenge bit $J_{\mathrm{last}} \in \{0, 1\}$;
\item \textup{\texttt{B\_STICKY}} (for fixed $K \ge 1$) holds the live sticky
  bifurcation bit $\texttt{b\_sticky} \in \{0, 1\}$, written by the driver
  alongside \textup{\texttt{J\_SUB\_I}} before each \textup{\texttt{OTAPE-XSIM}} turn to give $X$
  lockstep regime awareness;
\item \textup{\texttt{GAMMA}} is the admissible non-monochromatic coloring
  $\gamma = (A, B, C) \in \{0, 1\}^3 \setminus \{000, 111\}$;
\item \textup{\texttt{CERT}} is the bifurcated compact certificate selector
  $c \in \{0, 1\}$;
\item \textup{\texttt{SELFWRITE\_FIELD}} holds the raw bit $s_k \in \{0, 1\}$ written by
  $X$, which the outer driver XORs with its Format~B parity $t_k$
  (Appendix~\ref{app:format-b-huffman}) to feed the actual composite self-write
  bit $\tilde{s}_k = s_k \oplus t_k$ to \textup{\texttt{DecodeBit}};
\item \textup{\texttt{CHI0}} and \textup{\texttt{CHI1}} are the two values
  $\chi_0, \chi_1 \in \{0, 1\}$ committed once in Round~1 by $X$.
\end{itemize}
The driver writes \textup{\texttt{J\_SUB\_I}} and \textup{\texttt{B\_STICKY}} prior to each odd
round; the deterministic writer $X$ reads them and writes its reply fields
(\textup{\texttt{GAMMA}}, \textup{\texttt{CERT}}, \textup{\texttt{SELFWRITE\_FIELD}}, plus Turn-1
\textup{\texttt{CHI0}}, \textup{\texttt{CHI1}}) before signaling end-of-round. Once committed in
Round~1, $(\chi_0, \chi_1)$ reside in finite state for the remainder of the
\textup{MACRO} run.

\item \textup{\texttt{SDMC\_SIZE\_A}} $= 1^a$. Unary representation of the packing width
  of an \textup{SDMC} / \textup{SFLC} cell on the real Turing Machine tape.

\item \textup{\texttt{NONDET\_BUFFER}} stores three pure state fields (by
  Theorem~\ref{thm:buffer-triple-suffices}; unused for native branching in
  NTM-Val1, carrying one duplicate in NTM-Val2, and three pairwise-distinct
  states in NTM-Val3). Entry to reserved state~$0$ triggers buffer selection.
  With $q_{\underline{mq}} = \max Q$, the three-slot layout is
  \begin{equation}
  \label{eq:NONDET:BUFFER}
  \mathrm{binrep}(q_{\underline{mq}} + 1)
  \diamond
  \mathrm{binrep}(q_{\underline{mq}} + 1)
  \diamond
  \mathrm{binrep}(q_{\underline{mq}} + 1)
  \diamond.
  \end{equation}
  Because transitions into state~$0$ neither write nor move, no blank escape or
  direction symbol appears inside \textup{\texttt{NONDET\_BUFFER}}. Any trailing padding
  between the final $\diamond$ and $\$$ is ignored.

\item \textup{\texttt{STATE\_SECTION}} is the concatenation
\begin{center}
  \textup{\textcent INITIAL\_STATE \textcent FINAL\_STATES \textcent OTHER\_STATES \textcent},
\end{center}
  with \textup{FINAL\_STATES} partitioned as
  \textup{\#ACCEPTING\_STATES\#REJECTING\_STATES\#}.\\ Each token is
  $\mathrm{binrep}(q_i)T$ with $T \in \{*, \sqcup\}$; exactly one token carries
  $*$ (the active state, initially \textup{INITIAL\_STATE}).

\item \textup{TRANSITION\_SECTION} lists transition rows of the form
  \[
  \diamond\; \mathrm{binrep}(q_i) \diamond g \diamond \mathrm{binrep}(q_j)
  \diamond h \diamond d \diamond p \;\diamond,
  \]
  where $p \in \{+, \bot, \top\}$ (always $p = +$ under zero
  nondeterministic transitions in $\Delta$).

\item The terminator $\rhd\rhd$ closes the encoding block (occurring twice at
  nesting level~$2$ on \texttt{OTAPE-XSIM}).
\end{itemize}
\end{defn}

By Theorems~\ref{thm:zero-nondet-val2}, \ref{thm:zero-nondet-val3},
and~\ref{thm:buffer-triple-suffices}, \texttt{NONDET\_BUFFER} stores only pure
state fields; when the encoded machine is the deterministic writer $X$, it is
used by the handshake protocol to receive the positional triple
$(S_1, S_2, S_3)$ from \texttt{OTAPE-MSIM}. Writing
$\mu = \lvert \lllcompact M \rrrcompact \rvert$ and $q_{\max} = \max Q_M$, the
total CEFRE length satisfies
\[
\mu = O\bigl(a + \lvert Q_M \rvert \cdot \lvert \Gamma \rvert \cdot \log q_{\max}\bigr).
\]

\section{Zero Nondeterministic Transitions Suffice with Special Destination State \texorpdfstring{$0$}{0} and the \texttt{NONDET\_BUFFER}}
\label{sec:one-source}

The constructions of Section~\ref{sec:zero-nondet-buffer} realize both binary
and ternary branching with zero nondeterministic transitions in $\Delta$,
reserving state~$0$ exclusively as a destination mediating selection from the
three-slot \texttt{NONDET\_BUFFER}.

\begin{theorem}
\label{thm:zero-nondet-val2}
Let $N$ be an NTM recognizing $\EuScript{L}$. There exists an \textup{NTM-Val2} $N'$
recognizing $\EuScript{L}$ whose transition relation $\Delta'$ is a partial
function (zero nondeterministic transitions), carrying a three-slot
\textup{\texttt{NONDET\_BUFFER}} in which one slot is a duplicate and state~$0$ appears
only as a destination.
\end{theorem}

\begin{proof}
Replace every original binary nondeterministic branch of $N$ by a deterministic
transition writing the two successor states (plus one duplicate) into
\texttt{NONDET\_BUFFER} and entering reserved state~$0$ without writing or
moving; upon entry to state~$0$, the simulator selects a slot and transfers
control to that state. All remaining transitions are deterministic, preserving
the recognized language.
\end{proof}

\begin{theorem}
\label{thm:zero-nondet-val3}
Let $N$ be an \textup{NTM-Val3} recognizing $\EuScript{L}$. There exists a machine $N'$
whose transition relation $\Delta'$ is a partial function (zero
nondeterministic transitions) and whose three-slot \textup{\texttt{NONDET\_BUFFER}}
contains three pairwise-distinct states, with state~$0$ appearing only as a
destination.
\end{theorem}

\begin{proof}
By Definition~\ref{defn:NTM-Val3}, $\Delta$ is already a partial function and
each ternary choice writes three pairwise-distinct destinations into
\texttt{NONDET\_BUFFER} before entering reserved state~$0$, where the simulator
selects an index $i \in \{0, 1, 2\}$.
\end{proof}

\begin{theorem}
\label{thm:buffer-triple-suffices}
For both \textup{NTM-Val2} and \textup{NTM-Val3} it suffices for \textup{\texttt{NONDET\_BUFFER}} to store
only pure state fields (corresponding to destination triples $(q_k, \lambda, -)$);
write and direction symbols are omitted. \textup{NTM-Val1} never invokes reserved
state~$0$.
\end{theorem}

\begin{proof}
Every transition entering reserved state~$0$ neither writes nor moves
(Section~\ref{sec:zero-nondet-buffer}), so every successor triple leaving
state~$0$ has the form $(q_k, \lambda, -)$ and is completely determined by
$q_k$.
\end{proof}

The encoding of Section~\ref{sec:cefre-encoding} therefore uses this uniform
three-slot \texttt{NONDET\_BUFFER} layout, exchanged positionally as
$(S_1, S_2, S_3)$ without global sorting (and populated with pairwise-distinct
forwarding clones for binary choices under Priority~1 non-minimized
\texttt{NTM-Val3} normal form).

\section{The Star Algorithm on the Compact Enhanced Fixed Reasonable Encoding}
\label{sec:star-on-lllcompact}

The simulation step advancing one configuration of an encoded machine is the
Star algorithm: \texttt{STARSTEP-DET} for deterministic $X^{(r-1)}$ on
\texttt{OTAPE-XSIM}, and \texttt{STARSTEP-NDET} for nondeterministic $M$ on
\texttt{OTAPE-MSIM(0/1)}.

\subsection{Preliminaries and Invariants}
\label{sec:star-prelim}

The encoding occupies a fixed block of width-$a$ SFLC cells matching
Definition~\ref{defn:CEFRE}, with transition rows
$$\diamond\, \mathrm{binrep}(q_i) \diamond g \diamond \mathrm{binrep}(q_j)
\diamond h \diamond d \diamond p \,\diamond$$ ($p = +$). Raw blank $b$ is
never written by a simulated program (escaped on reads as \texttt{$\_\,\_$}),
though \texttt{UNTM-L(2)-D} itself may write $b$ when clearing or closing
tapes. Every simulation step begins by scanning from the leftmost cell for
\texttt{HEAD-TYPE-SIM-STAR} (Definition~\ref{defn:head-type-sim-star}),
maintaining two commit invariants: (1)~exactly one state token in
\texttt{STATE\_SECTION} carries $*$, and (2)~no circled digit remains on any
binrep field touched by \texttt{BinrepMatch}/\texttt{BinrepClear}.

State~$0$ is a reserved destination only. On a UDTM (\texttt{OTAPE-XSIM}),
entry to state~$0$ is a spin-to-reject, even if the program has rewritten
itself. On \texttt{OTAPE-MSIM}, entry to state~$0$ activates
\texttt{NONDET\_BUFFER}, with \texttt{UNTM-L(2)-D} selecting the single slot
determined by the handshake triple $(c, \gamma, \tau)$. On reaching a final
state (including the one-level base-case exit $q_{\mathrm{base\_rej}}$),
\texttt{STARSTEP-NDET} clears all state and transition marks so that
\texttt{ZIP} succeeds while skipping \texttt{PROTOCOL\_BUFFER} and
\texttt{NONDET\_BUFFER}, and returns the MACRO outcome Boolean ($1 =
\text{accept}$, $0 = \text{reject}$) to the driver. This is in sharp contrast
with the \texttt{OTAPE-XSIM} tape, which terminates each odd round via a
leftward off-tape signal rather than entering a final state.

\subsection{The Macro Steps}
\label{sec:star-steps}

\begin{itemize}[leftmargin=*]
\item[$(\star 0)$] \textbf{Locate current state and scanned symbol.} Scan from
  the leftmost cell for \texttt{HEAD-TYPE-SIM-STAR} (with \texttt{UNTM-L(2)-D}
  permitting controlled writes into \texttt{PROTOCOL\_BUFFER} on
  \texttt{OTAPE-XSIM}); read symbol $g$ immediately to its right (raw blank $b$
  if missing, matched against \texttt{$\_\,\_$}). Locate the unique $*$-tagged
  state $q_i$ in \texttt{STATE\_SECTION}. If $q_i \in F$, clear state and
  transition marks (on \texttt{OTAPE-MSIM}) and return the MACRO outcome;
  otherwise circle $\mathrm{binrep}(q_i)$.
\item[$(\star 1)$] \textbf{Match a transition row.} Set $\psi := \mathrm{binrep}(q_i)$,
  scan \texttt{TRANSITION\_SECTION} for an untagged row matching $g$ with
  candidate state binrep $\xi$, and invoke \texttt{BinrepMatch}$(\psi, \xi)$
  (Section~\ref{sec:binrep-ops}); if no row matches, trigger
  \textbf{spin-to-reject}. Record $q_j$, $h$, and $d$.
\item[$(\star 2)$] \textbf{Tag admitted row.} Mark the admitted row with $*$.
\item[$(\star 3)$] \textbf{Commit vs.\ buffer activation.} Ignore vestigial
  $p$. If $q_j \neq 0$, proceed to $(\star 4)$. If $q_j = 0$: on a UDTM,
  \textbf{spin-to-reject}; on \texttt{OTAPE-MSIM}, transfer control via the
  handshake-selected slot of \texttt{NONDET\_BUFFER}, retag
  \texttt{STATE\_SECTION}, and complete the step.
\item[$(\star 4)$] \textbf{Commit ordinary successor.} Clear circled digits on
  $q_j$. If $h$ is \texttt{$\_\,\_$}, \textbf{spin-to-reject}. Write $h$ under
  \texttt{HEAD-TYPE-SIM-STAR}, shift the mark according to $d \in \{L, R, -\}$,
  and retag $q_j$ in \texttt{STATE\_SECTION}.
\item[$(\star 5)$] \textbf{Advance timer and parity accumulator.} Decrement the
  head-following \texttt{OTAPE-TIMEALL} adjacency timer via
  \texttt{TIMER\_STEP} (raising \textbf{spin-to-reject} on exhaustion) and, on
  active \texttt{OTAPE-MSIM} transitions $e$ outside $\mathcal{F}_{\mathrm{timer}}$,
  update the outer Format~B parity accumulator
  $t \gets t \oplus p_H^{\mathrm{can}}(e)$ (Appendix~\ref{app:format-b-huffman},
  Invariant~\ref{inv:t-isolation}). Loop to $(\star 0)$.
\end{itemize}

\subsection{CEFRE-Specific Constraints}
\label{sec:star-differences}

(1)~\texttt{PROTOCOL\_BUFFER} is always present and writable by $X$ only under
\texttt{UNTM-L(2)-D} on \texttt{OTAPE-XSIM};
(2)~a left landing across $\rhd\rhd$ is rediscovered from the leftmost cell on
step $(\star 0)$;
(3)~vestigial $p = +$ is verified syntactically pre-arm and ignored during
$(\star 0)$--$(\star 5)$;
(4)~raw blank $b$ is read via escape \texttt{$\_\,\_$} (double underscore) and never written by a
simulated program.

\subsection{Relation to the Driver}
\label{sec:star-driver}

The driver \texttt{UNTM-L(2)-D}$_{\delta, j}$
(Section~\ref{sec:top-level-pseudocode}) invokes \texttt{STARSTEP-DET} on
\texttt{OTAPE-XSIM} and \texttt{STARSTEP-NDET} on \texttt{OTAPE-MSIM(0/1)}.
Limited reads/writes adjudicated by \texttt{UNTM-L(2)-D} allow $X$ to inspect
the exchanged \texttt{NONDET\_BUFFER} and write reply fields in
\texttt{PROTOCOL\_BUFFER} without garbling the prefix checked by
\texttt{XSIM\_PREFIX\_SFLC\_SYNTAX\_CHECK}.

\subsection{Pseudocode: Deterministic Star Step}
\label{sec:star-pseudocode-det}

\begin{algorithmic}[1]
\Procedure{STARSTEP-DET}{}
  \State Pre-condition: well-formed NTM-Val1 CEFRE encoding on \texttt{OTAPE-XSIM}; one state token tagged with $*$.
  \State $(\star 0)$ Scan from leftmost cell for \texttt{HEAD-TYPE-SIM-STAR}; set $g$ to the symbol to its right ($b$ if missing). If $q_i \in F$, raise \textbf{spin-to-reject} (odd rounds terminate strictly via leftward off-tape signal). Circle $\mathrm{binrep}(q_i)$.
  \State $(\star 1)$ Scan for the first untagged row matching $g$ (escape \texttt{$\_\,\_$} when blank) and match $\mathrm{binrep}(q_i)$ against $\xi$ via \texttt{BinrepMatch}; if none, \textbf{spin-to-reject}.
  \State $(\star 2)$ Tag admitted row;\quad $(\star 3)$ if $q_j = 0$, \textbf{spin-to-reject}.
  \State $(\star 4)$ If $h$ is \texttt{$\_\,\_$}, \textbf{spin-to-reject}; else write $h$, move \texttt{HEAD-TYPE-SIM-STAR} by $d$, and retag $q_j$.
  \State $(\star 5)$ Advance \texttt{OTAPE-TIMEALL} via \texttt{TIMER\_STEP} ($t$ strictly frozen per Invariant~\ref{inv:t-isolation}); return to $(\star 0)$.
\EndProcedure
\end{algorithmic}

\subsection{Pseudocode: Nondeterministic Star Step}
\label{sec:star-pseudocode-ndet}

\begin{algorithmic}[1]
\Procedure{STARSTEP-NDET}{}
  \State Pre-condition: well-formed NTM-Val3 CEFRE encoding on \texttt{OTAPE-MSIM}; one state token tagged with $*$; three-slot \texttt{NONDET\_BUFFER} populated.
  \State $(\star 0)$ Scan from leftmost cell for \texttt{HEAD-TYPE-SIM-STAR}; set $g$ to the symbol to its right (raw blank $b$ if escaped). If $q_i$ is final (including the one-level base-case exit $q_{\mathrm{base\_rej}} \in \mathcal{R}_M$), \textbf{clear all state marks and transition marks} (so \texttt{ZIP} matches while skipping \texttt{PROTOCOL\_BUFFER} and \texttt{NONDET\_BUFFER}) and return the MACRO outcome ($1$ for accept, $0$ for reject). Circle $\mathrm{binrep}(q_i)$.
  \State $(\star 1)$ Scan for the first untagged row matching $g$ and invoke \texttt{BinrepMatch}; if none, \textbf{spin-to-reject}.
  \State $(\star 2)$ Tag admitted row;\quad $(\star 3)$ if $q_j = 0$, transfer control to the handshake-selected slot of \texttt{NONDET\_BUFFER}, retag \texttt{STATE\_SECTION}, and return to $(\star 0)$.
  \State $(\star 4)$ Ordinary commit: if $h$ is \texttt{$\_\,\_$}, \textbf{spin-to-reject}; else write $h$, move \texttt{HEAD-TYPE-SIM-STAR} by $d$, and retag $q_j$.
  \State $(\star 5)$ Decrement the head-following \texttt{OTAPE-TIMEALL} adjacency timer and update the outer Format~B parity accumulator $t \gets t \oplus p_H^{\mathrm{can}}(e)$ (Appendix~\ref{app:format-b-huffman}) on every active \texttt{OTAPE-MSIM} transition $e$ outside $\mathcal{F}_{\mathrm{timer}}$ (Invariant~\ref{inv:t-isolation}). Return to $(\star 0)$.
\EndProcedure
\end{algorithmic}

\section{Nondeterministic Simulation Steps and\\ Their Complexity}
\label{simulation}

The procedures \texttt{STARSTEP-DET} and \texttt{STARSTEP-NDET} of
Section~\ref{sec:star-on-lllcompact} are the sole primitives advancing
simulated configurations inside every MACRO run. Both are deterministic along
any fixed path, with nondeterministic branching confined to single-slot buffer
selection at state~$0$ inside $(\star 3)$ of \texttt{STARSTEP-NDET} via
$(c, \gamma, \tau)$.

\section{Nondeterministic Complexity of the Star (\texorpdfstring{$\star$}{*}) Algorithm Simulation Step}
\label{nondetcomplexsim}

Let $M$ recognize $\EuScript{L}$ on input $\omega$ of length
$n = \lvert \omega \rvert$, with $\mu = \lvert \lllcompact M \rrrcompact \rvert$
and logical path length $\operatorname{steps}(M, \omega)$. Packing width
$a = \mathrm{SDMC\_SIZE\_A}$ is kept explicit throughout. Write $E_a(s)$ for
the real-cell span of the work area after $s$ logical steps of $M$.

\begin{lemma}
\label{lem:ex-length}
$E_a(s) = O\bigl(a(n + s)\bigr)$.
\end{lemma}
\begin{proof}
Each logical work-area symbol occupies an SFLC cell of width $a$; after $s$
moves, $O(n + s)$ logical symbols occupy $O(a(n + s))$ real cells.
\end{proof}

\begin{lemma}
\label{lem:shuttle}
\hfill\\
A single-tape comparison of a binrep field against a candidate state witness
(\textup{\texttt{BinrepMatch}}), or its clearing (\textup{\texttt{BinrepClear}}), costs
$O(a^2 \mu^2)$ universal steps when every logical symbol occupies an SFLC cell
of width $a$.
\end{lemma}
\begin{proof}
Each of the $O(\mu)$ logical bits traverses an $O(a \mu)$-cell distance across
the encoding block under \texttt{ADJ\_COPY}, yielding $O(a^2 \mu^2)$ universal
steps by Lemma~\ref{lem:cell-copy}.
\end{proof}

\begin{lemma}
\label{lem:one-step}
After $s$ steps of $M$, the $s$-th simulated step costs
\[
O\bigl(a^2 \mu^3 + a(n + s)\bigr)
\]
universal steps.
\end{lemma}
\begin{proof}
Step $(\star 0)$ scans distance $O(E_a(s) + a\mu) = O(a(n + s + \mu))$. Step
$(\star 1)$ invokes \texttt{BinrepMatch} ($O(a^2 \mu^2)$ by
Lemma~\ref{lem:shuttle}) across at most $O(\mu)$ rows, contributing
$O(a^2 \mu^3)$. Steps $(\star 2)$--$(\star 4)$ cost $O(a)$, and $(\star 5)$
charges $\Theta(a^2)$ via Lemma~\ref{lem:oscillation-charge}.
\end{proof}

\begin{theorem}
\label{thm:sim-overhead}
One path of the Star algorithm simulates $\operatorname{steps}(M, \omega)$
steps of $M$ on $\omega$ in
\begin{equation}
\label{eq:sim-overhead}
O\bigl(a^2 \operatorname{steps}(M, \omega)\, \mu^3
  + a\, \operatorname{steps}(M, \omega)\, (n + \operatorname{steps}(M, \omega))\bigr)
\end{equation}
universal steps. If $\operatorname{steps}(M, \omega) = O(\mathcal{H})$, this
bound is $O(a^2 \mathcal{H} \mu^3 + a \mathcal{H}(n + \mathcal{H}))$.
\end{theorem}
\begin{proof}
Summing Lemma~\ref{lem:one-step}'s per-step bound
$c(a^2 \mu^3 + a(n + s))$ over $s = 1, \ldots, \operatorname{steps}(M, \omega)$
yields Equation~\eqref{eq:sim-overhead} directly.
\end{proof}

\section{Pseudocode for the Handshake Protocol}
\label{sec:handshake-pseudocode}

Algorithm~\ref{alg:handshake-fixedk} (\texttt{HandshakeFixedKNativeNdet}) is
the complete drop-in handshake procedure called sequentially from
\texttt{MACRO\_RUN}, supporting both the unbifurcated baseline ($K = 0$) and
fixed-$K$ native-$\exists$ halved sticky bifurcation ($K \ge 1$) with disclosed
\texttt{B\_STICKY}, pre-flip \texttt{SDMC\_HALVE\_IN\_PLACE}, composite
$\tilde{s}_k = s_k \oplus t_k$, unordered positional \texttt{NONDET\_BUFFER}
exchange, and balanced \texttt{XOR} verdicts. Notice that the challenge update
is always computed prior to resuming \texttt{OTAPE-MSIM} and prior to any
termination verdict check, and the round counter $k_{\mathrm{rnd}}$ is kept
distinct from startup polarity $j \in \{0, 1\}$.

\begin{algorithm}[H]
\caption{Drop-In Fixed-$K$ Native-Nondeterminism \texttt{Handshake}
  ($K = 0$ Baseline and Fixed $K \ge 1$ Halved \texttt{B\_STICKY} + \texttt{XOR})}
\label{alg:handshake-fixedk}
\begin{algorithmic}[1]
\Procedure{HandshakeFixedKNativeNdet}{$k_{\mathrm{rnd}}, r, j, K$}
  \If{$k_{\mathrm{rnd}} = 0$} \Comment{Round~0: Run entry on \texttt{OTAPE-MSIM}.}
    \State $J_{\mathrm{last}} \gets (r + 1 + j) \bmod 2$;\quad reset outer Format~B parity $t \gets 0$.
    \If{$K \ge 1$ \textbf{and} $r \le K$}
      \State $\texttt{b\_sticky} \gets 0$;\quad $\mathrm{seen}_A \gets 0$;\quad $\mathrm{seen}_B \gets 0$.
    \ElsIf{$K \ge 1$}
      \State $J_A \gets J_{\mathrm{last}}$;\quad $J_B \gets J_{\mathrm{last}}$;\quad $\mathrm{seen}_A \gets 0$;\quad $\mathrm{seen}_B \gets 0$;\quad $\mathrm{need\_seed} \gets 1$.
    \EndIf
    \State Simulate \texttt{OTAPE-MSIM}$((r+1)\bmod 2)$ via \texttt{STARSTEP-NDET} (updating $t \gets t \oplus p_H^{\mathrm{can}}(e)$ outside $\mathcal{F}_{\mathrm{timer}}$) until halt or first state-$0$ entry (halt before state~$0 \implies$ \textbf{spin-to-reject}).
    \State Copy unordered triple $B_{\mathrm{cur}} = (S_1, S_2, S_3)$ to $X$'s resized \texttt{NONDET\_BUFFER} on \texttt{OTAPE-XSIM}.
    \If{$K \ge 1$ \textbf{and} $\texttt{b\_sticky} = 1$ \textbf{and} $\mathrm{need\_seed} = 1$}
      \State $p_{\mathrm{seed}} \gets \mathrm{OrderParity}(B_{\mathrm{cur}})$;\quad $\mathrm{need\_seed} \gets 0$.
    \EndIf
    \State Write $\texttt{J\_SUB\_I} \gets J_{\mathrm{last}}$ (and $\texttt{B\_STICKY} \gets \texttt{b\_sticky}$ if $K \ge 1$) into \texttt{PROTOCOL\_BUFFER};\quad \Return \texttt{not\_done}.
  \EndIf
  \If{$k_{\mathrm{rnd}}$ is odd} \Comment{Odd half-round: \texttt{OTAPE-XSIM} turn $k = (k_{\mathrm{rnd}} + 1)/2$ ($t$ frozen).}
    \State Simulate $X^{(r-1)}$ on \texttt{OTAPE-XSIM} via \texttt{STARSTEP-DET} until leftward off-tape exit; run \texttt{XSIM\_PREFIX\_SFLC\_SYNTAX\_CHECK}.
    \State Read $(c_k, s_k, \gamma_k)$ from \texttt{PROTOCOL\_BUFFER} (and $(\chi_0, \chi_1)$ if $k = 1$);\quad compute composite bit $\tilde{s}_k \gets s_k \oplus t$.
    \If{$K \ge 1$ \textbf{and} $\texttt{b\_sticky} = 0$}
      \State Choose $\mathrm{trig}_k \in \{0, 1\}$ via native existential nondeterminism ($\exists$).
      \If{$\mathrm{trig}_k = 1$}
        \State \Call{SDMC\_HALVE\_IN\_PLACE}{} \Comment{Pre-flip right-shift inside $\mathcal{F}_{\mathrm{timer}}$ (Section~\ref{sec:algo-sdmc-halve}).}
        \State $\texttt{b\_sticky} \gets 1$;\quad $p_{\mathrm{seed}} \gets \mathrm{OrderParity}(B_{\mathrm{cur}})$;\quad $J_A \gets J_{\mathrm{last}}$;\quad $J_B \gets J_{\mathrm{last}}$;\quad $\mathrm{seen}_A \gets 0$;\quad $\mathrm{seen}_B \gets 0$.
      \EndIf
    \EndIf
    \State Draw hidden traverse bit $\tau_k \in \{0, 1\}$ via native existential nondeterminism ($\exists$).
    \If{$K = 0$} \Comment{Unbifurcated baseline: single accumulator + immediate \texttt{DecodeBit}.}
      \State $J_{\mathrm{last}} \gets J_{\mathrm{last}} \oplus c_k \oplus \tilde{s}_k \oplus \tau_k$;\quad $\tau_{\mathrm{last}} \gets \tau_k$;\quad feed $\tilde{s}_k$ to \texttt{DecodeBit}.
    \ElsIf{$\texttt{b\_sticky} = 0$}
      \State $J_{\mathrm{last}} \gets J_{\mathrm{last}} \oplus c_k \oplus \tilde{s}_k \oplus \tau_k$ \Comment{\texttt{OTAPE-SELFWRITE} gated off until flip.}
    \Else
      \State $\alpha_k \gets t \oplus p_{\mathrm{seed}}$
      \If{$\alpha_k = 0$}
        \State $J_A \gets J_A \oplus c_k \oplus \tilde{s}_k \oplus \tau_k$;\quad $\tau_{\mathrm{last}, A} \gets \tau_k$;\quad $\mathrm{seen}_A \gets 1$;\quad $J_{\mathrm{last}} \gets J_A$.
      \Else
        \State $J_B \gets J_B \oplus c_k \oplus \tilde{s}_k \oplus \tau_k$;\quad $\tau_{\mathrm{last}, B} \gets \tau_k$;\quad $\mathrm{seen}_B \gets 1$;\quad $J_{\mathrm{last}} \gets J_B$.
      \EndIf
      \State Feed $\tilde{s}_k$ into \texttt{DecodeBit} on \texttt{OTAPE-SELFWRITE}$((r+1)\bmod 2)$.
    \EndIf
    \State Resolve Table~\ref{tab:selector-traversals} positionally on $(c_k, \gamma_k)$ over $B_{\mathrm{cur}}$ to inject $S_{j_{\tau_k}}$ into \texttt{OTAPE-MSIM};\quad \Return \texttt{not\_done}.
  \algstore{hsfixedk}
\end{algorithmic}
\end{algorithm}

\begin{algorithm}[htbp]
\addtocounter{algorithm}{-1}
\caption{(continued) Even Half-Round Continuation and Balanced \texttt{XOR} Terminal Verdict}
\begin{algorithmic}[1]
  \algrestore{hsfixedk}
  \Else \Comment{Even half-round ($k_{\mathrm{rnd}} \ge 2$): \texttt{OTAPE-MSIM} continuation and termination verdict.}
    \State Resume \texttt{OTAPE-MSIM}$((r+1)\bmod 2)$ via \texttt{STARSTEP-NDET} (updating $t \gets t \oplus p_H^{\mathrm{can}}(e)$ outside $\mathcal{F}_{\mathrm{timer}}$).
    \If{\texttt{OTAPE-MSIM} halted with outcome $\mathrm{macro}_r \in \{0, 1\}$}
      \State Close active \texttt{OTAPE-SELFWRITE} segment (\texttt{CloseSegment}).
      \If{$K = 0$}
        \State \Return $1 \oplus \mathrm{macro}_r \oplus \chi_{\tau_{\mathrm{last}}} \oplus J_{\mathrm{last}} \oplus \tau_{\mathrm{last}}$
      \Else
        \If{$\texttt{b\_sticky} = 0$ \textbf{or} $\mathrm{seen}_A = 0$ \textbf{or} $\mathrm{seen}_B = 0$}
          \State \textbf{spin-to-reject}
        \EndIf
        \State $v_A^{(r)} \gets 1 \oplus \mathrm{macro}_r \oplus \chi_0 \oplus J_A \oplus \tau_{\mathrm{last}, A}$;\quad $v_B^{(r)} \gets \mathrm{macro}_r \oplus \chi_1 \oplus J_B \oplus \tau_{\mathrm{last}, B}$.
        \State \Return $v_A^{(r)} \oplus v_B^{(r)}$ \Comment{Balanced short-circuit-free \texttt{XOR} verdict.}
      \EndIf
    \EndIf
    \State Copy unordered triple $B_{\mathrm{cur}}$ to \texttt{OTAPE-XSIM}; write $\texttt{J\_SUB\_I} \gets J_{\mathrm{last}}$ (and $\texttt{B\_STICKY} \gets \texttt{b\_sticky}$ if $K \ge 1$) into \texttt{PROTOCOL\_BUFFER};\quad \Return \texttt{not\_done}.
  \EndIf
\EndProcedure
\end{algorithmic}
\end{algorithm}

\section{Pseudocode for the MACRO Run}
\label{sec:macro-run-pseudocode}

\texttt{MACRO\_RUN} executes one complete interleaved run $r \in \{1, \ldots, \rho\}$
($\rho = 2$ in Regime~I; $\rho(\ell) = \ell^\eta$ in Regime~II) on alternating
tapes \texttt{OTAPE-MSIM}$((r+1)\bmod 2)$ and
\texttt{OTAPE-SELFWRITE}$((r+1)\bmod 2)$, with \texttt{OTAPE-XSIM} receiving
resized $X^{(r-1)}$ concatenated with the exact initialized \texttt{OTAPE-MSIM}
image.

\begin{algorithmic}[1]
\Procedure{MACRO\_RUN}{$r \in \{1, \ldots, \rho\}$, $j \in \{0, 1\}$, $K \ge 0$}
  \State $\mathrm{selfwrite\_choice} \gets (r + 1) \bmod 2$;\quad $\mathrm{mtape\_choice} \gets (r + 1) \bmod 2$.
  \State \texttt{OTAPE-MSIM}(\texttt{mtape\_choice}) holds $\lllcompact M \rrrcompact \omega^{(r)}$ with \texttt{PROTOCOL\_BUFFER} \texttt{J\_SUB\_I} $= (r + 1 + j) \bmod 2$ (and \texttt{B\_STICKY} initialized per $K$); \texttt{OTAPE-XSIM} holds resized $X^{(r-1)}$ (checked via \texttt{SELFWRITE\_SFLC\_SYNTAX\_CHECK} for $r \ge 2$) followed by that exact initialized \texttt{OTAPE-MSIM} image. Reset outer Format~B parity $t \gets 0$.
  \State $k_{\mathrm{rnd}} \gets 0$
  \While{\texttt{true}}
    \State $\mathrm{res}_M \gets$ \Call{HandshakeFixedKNativeNdet}{$k_{\mathrm{rnd}}, r, j, K$}
    \If{$\mathrm{res}_M = \texttt{not\_done}$}
      \State $k_{\mathrm{rnd}} \gets k_{\mathrm{rnd}} + 1$
    \Else
      \State \Return $\mathrm{res}_M$
    \EndIf
    \State $\mathrm{res}_X \gets$ \Call{HandshakeFixedKNativeNdet}{$k_{\mathrm{rnd}}, r, j, K$}
    \If{$\mathrm{res}_X = \texttt{not\_done}$}
      \State $k_{\mathrm{rnd}} \gets k_{\mathrm{rnd}} + 1$
    \Else
      \State \textbf{spin-to-reject} \Comment{Unreachable; odd half-rounds return \texttt{not\_done} or spin.}
    \EndIf
  \EndWhile
\EndProcedure
\end{algorithmic}

\begin{lemma}[Cost of one MACRO run]
\label{lem:macro-cost-pseudocode}
A single MACRO run consumes $O(T_X(\ell) + T_M(\ell))$ real-head steps (bounded
strictly by $T_{\mathrm{ALL}}(\ell, a)$), where $T_X$ and $T_M$ are the
Theorem~\ref{thm:sim-overhead} simulation costs of $X^{(r-1)}$ and $M$ on that
run.
\end{lemma}

\begin{proof}
Each handshake half-round incurs $O(1)$ finite-control work (plus $\Theta(a)$
for an in-place \texttt{SDMC\_HALVE\_IN\_PLACE} call when $K \ge 1$); every
simulated step of $X^{(r-1)}$ and $M$ is charged via
Theorem~\ref{thm:sim-overhead} against \texttt{OTAPE-TIMEALL}, bounding the run
by $O(T_X(\ell) + T_M(\ell))$ and strictly within $T_{\mathrm{ALL}}(\ell, a)$.
\end{proof}

\section{Pseudocode for the ZIP Comparison}
\label{sec:zip-pseudocode}

\texttt{ZIP} decides whether the two working tapes \texttt{OTAPE-MSIM(0)} and
\texttt{OTAPE-MSIM(1)} match on every SFLC cell outside
\texttt{PROTOCOL\_BUFFER} and \texttt{NONDET\_BUFFER} (automatically
normalizing toggled \texttt{J\_SUB\_I} $= J_0^{(r)}$ and \texttt{B\_STICKY}).

\begin{algorithmic}[1]
\Procedure{ZIP}{$r$}
  \State Measure delimited SFLC block lengths $m_0$ on \texttt{OTAPE-MSIM(0)} and $m_1$ on \texttt{OTAPE-MSIM(1)}; if $m_0 \neq m_1$, \Return \texttt{false}.
  \For{$i \gets 0$ \textbf{to} $m_0 - 1$}
    \If{logical cell $i$ lies inside \texttt{PROTOCOL\_BUFFER} \textbf{or} \texttt{NONDET\_BUFFER}}
      \State \textbf{continue} \Comment{Automatically ignores toggled \texttt{J\_SUB\_I} $= J_0^{(r)}$ and \texttt{B\_STICKY}.}
    \EndIf
    \State Read leading SFLC symbol $s_0$ from cell $i$ of \texttt{OTAPE-MSIM(0)} and $s_1$ from cell $i$ of \texttt{OTAPE-MSIM(1)}.
    \State \Comment{Final state, state markers, and transition marks were cleared in $\lllcompact M \rrrcompact$ so that opposing verdicts can still match.}
    \If{$s_0 \neq s_1$}
      \State \Return \texttt{false}
    \EndIf
  \EndFor
  \State \Return \texttt{true}
\EndProcedure
\end{algorithmic}

\begin{lemma}[Cost of ZIP]
\label{lem:zip-cost-pseudocode}
On overlapped \textup{SFLC} blocks of $m$ logical cells (width $a$), \texttt{ZIP}
performs $O(a m)$ real-head steps ($O(m)$ logical \textup{SFLC} scans).
\end{lemma}

\begin{proof}
Each of the $m$ width-$a$ \textup{SFLC} cells is read once during length checking and
once during symbol comparison, costing $O(a m)$ real-head steps.
\end{proof}

\section{Pseudocode for the FULLMACRO Verdict}
\label{sec:fullmacro-pseudocode}

\texttt{FULLMACRO} compares two consecutive MACRO verdicts in finite state;
accumulated via conjunction across $r = 2, \ldots, \rho$ inside
\texttt{UNTM-L(2)-D}, it computes unanimity
$v = \mathbf{1}[\mathrm{verdict}_1 = \mathrm{verdict}_2 = \cdots =
\mathrm{verdict}_\rho]$.

\begin{algorithmic}[1]
\Procedure{FULLMACRO}{$\mathrm{verdict}_0$, $\mathrm{verdict}_1$}
  \State Both Boolean verdicts are present in finite-state registers of \texttt{UNTM-L(2)-D} (accumulating unanimity across all $\rho$ runs).
  \If{$\mathrm{verdict}_0 = \mathrm{verdict}_1$}
    \State \Return \texttt{true}
  \Else
    \State \Return \texttt{false}
  \EndIf
\EndProcedure
\end{algorithmic}

\begin{lemma}[Cost of FULLMACRO]
\label{lem:fullmacro-cost-pseudocode}
\texttt{FULLMACRO} performs $O(1)$ real-head steps.
\end{lemma}

\begin{proof}
The procedure compares two Boolean registers already resident in finite control
in $O(1)$ steps with zero head motion.
\end{proof}

\section{On-Demand Spin-to-Reject: Successive Squaring of \texorpdfstring{$\ell^{\eta^\eta}$}{l**(eta**eta)} and the Countdown Driver}
\label{sec:spin-to-reject-driver}

Every post-arm fault leaves ordinary execution and invokes on-demand
spin-to-reject on stationary \texttt{OTAPE-TEMP}, where binary $\ell$ already
resides from \texttt{COMPUTE\_T\_PHYS\_BOUNDED}. Standardized across
\textbf{both} Regime~I and Regime~II, the spin target is
$\Phi_{\mathrm{spin}}(\ell) = \ell^{\eta^\eta}$, where $\eta^\eta$ is a
\textbf{fixed integer constant known in the language definition} and hardwired
into finite control (never computed at runtime). The packing width $a$ does not
appear in the cost of this path (Section~\ref{sec:spin-tick-cost}).

\subsection{Clean Successive Squaring of \texorpdfstring{$\ell^{\eta^\eta}$}{l**(eta**eta)} on OTAPE-TEMP}
\label{sec:clean-successive-squaring}

\begin{algorithmic}[1]
\Procedure{CLEAN\_SQUARE\_SPIN}{$\ell$ binary on \texttt{OTAPE-TEMP}, fixed language constant $\eta^\eta$}
  \State $\mathrm{base} \gets$ binary value of $\ell$ already residing on \texttt{OTAPE-TEMP};\quad $\mathrm{result} \gets 1$.
  \State $\mathrm{exponent} \gets \eta^\eta$ \Comment{Fixed integer constant known in the language definition; never calculated at runtime.}
  \State $\mathrm{squares}[0] \gets \mathrm{base}$,\quad $\mathrm{exponents}[0] \gets 1$,\quad $\mathrm{index} \gets 1$.
  \While{$\mathrm{exponents}[\mathrm{index} - 1] < \mathrm{exponent}$}
    \State $\mathrm{base} \gets \mathrm{base} \times \mathrm{base}$;\quad $\mathrm{squares}[\mathrm{index}] \gets \mathrm{base}$;\quad $\mathrm{exponents}[\mathrm{index}] \gets 2^{\mathrm{index}}$;\quad $\mathrm{index} \gets \mathrm{index} + 1$.
  \EndWhile
  \State $\mathrm{remaining} \gets \mathrm{exponent}$.
  \While{$\mathrm{remaining} > 0$}
    \State $\mathrm{index} \gets \mathrm{index} - 1$.
    \If{$\mathrm{remaining} \ge \mathrm{exponents}[\mathrm{index}]$}
      \State $\mathrm{remaining} \gets \mathrm{remaining} - \mathrm{exponents}[\mathrm{index}]$;\quad $\mathrm{result} \gets \mathrm{result} \times \mathrm{squares}[\mathrm{index}]$.
    \EndIf
    \If{$\mathrm{index} \le 0$}
      \While{$\mathrm{remaining} > 0$}
        \State $\mathrm{result} \gets \mathrm{result} \times \mathrm{base}$;\quad $\mathrm{remaining} \gets \mathrm{remaining} - 1$.
      \EndWhile
      \State \textbf{break}
    \EndIf
  \EndWhile
  \State Write a fresh SDMC at the end of \texttt{OTAPE-TEMP} with $\mathrm{SDMC\_MAX} = \mathrm{result}$ and $\mathrm{SDMC\_VAL} = \mathrm{SDMC\_MAX} - 1$.
\EndProcedure
\end{algorithmic}

\subsection{Spin-to-Reject Countdown Driver}
\label{sec:spin-countdown-driver}

\begin{algorithmic}[1]
\Procedure{SPIN\_TO\_REJECT\_COUNTDOWN}{SDMC $C$ produced by \texttt{CLEAN\_SQUARE\_SPIN}}
  \While{$\mathrm{SDMC\_VAL}(C) \neq 0$}
    \State $\mathrm{SDMC\_DEC}(C)$ \Comment{One stationary logical tick on \texttt{OTAPE-TEMP}.}
  \EndWhile
  \State \textbf{hard reject}
\EndProcedure
\end{algorithmic}

\subsection{Cost of One Logical Tick on the Spin Path}
\label{sec:spin-tick-cost}

The maximum value of that stationary SDMC is
$\Phi_{\mathrm{spin}}(\ell) = \ell^{\eta^\eta}$ (standardized across both
Regime~I and Regime~II, where $\eta^\eta$ is a fixed constant baked into finite
control). Its binary length is
\[
s_{\mathrm{spin}} \;=\; \lceil \log_2(\ell^{\eta^\eta}) \rceil
\;=\; \Theta(\eta^\eta \log \ell).
\]
Because the real head remains stationary inside that single block for the
entire countdown (no \texttt{ADJ\_COPY} and no oscillation), each binary borrow
takes $O(s_{\mathrm{spin}})$ worst-case ($O(1)$ amortized) steps, so the entire
countdown of $\ell^{\eta^\eta} - 1$ ticks costs
\[
O\bigl(\ell^{\eta^\eta} \cdot \eta^\eta \log \ell\bigr)
\]
worst-case ($O(\ell^{\eta^\eta})$ amortized) real-head steps with \textbf{no
$a$ factor}.

\section{Pseudocode for the Top-Level Driver of \texttt{UNTM-L(2)-D}}
\label{sec:top-level-pseudocode}

The top-level driver \texttt{UNTM-L(2)-D}$_{\delta, j}$ decides membership of
$x = \lllcompact X^{(0)} \rrrcompact$ in $\EuScript{L}^{\delta, j}_{\eta, K}$
across both Regime~I ($\rho = 2$, $\Phi_{\mathrm{ALL}} = \ell^\eta$) and
Regime~II ($\rho(\ell) = \ell^\eta$, $\Phi_{\mathrm{ALL}} = \ell^{\eta^2}$),
with fixed constant spin target $\Phi_{\mathrm{spin}}(\ell) = \ell^{\eta^\eta}$.

\begin{algorithmic}[1]
\Procedure{UNTM-L(2)-D}{input $x = \lllcompact X^{(0)} \rrrcompact$, fixed $\eta$, fixed constant $\eta^\eta$, $\delta \in \{0, 1\}$, startup $j \in \{0, 1\}$, fixed reset cap $K \ge 0$}
  \State \textbf{Pre-arm phase (deterministic, $O(\ell^3)$, $(\delta, j, K)$-invariant):}
  \State Execute \Call{INPUT\_TO\_SFLC\_COPY}{} and \Call{INITIAL\_INPUT\_SFLC\_SYNTAX\_CHECK}{}; on any failure, immediate \textbf{reject}.
  \State Call \Call{COMPUTE\_T\_PHYS\_BOUNDED}{$\ell$, $E_{\mathrm{ALL}}$, $a$} on \texttt{OTAPE-TEMP} ($E_{\mathrm{ALL}} = \eta$ in Regime~I; $\eta^2$ in Regime~II); on overflow, immediate \textbf{reject}.
  \State Copy finished SDMC ($T_{\mathrm{phys}} = \lfloor \Phi_{\mathrm{ALL}}(\ell) / a^2 \rfloor$) onto \texttt{OTAPE-TIMEALL} (and optional \texttt{OTAPE-TIMEM}) and arm the timer.
  \State \textbf{Correct-by-construction self-encoding on \texttt{OTAPE-GEN}:}
  \State Execute zero-failure Modules~1--4 (Section~\ref{sec:modules-1-5}) to emit a single faithful self-encoding $\lllcompact M \rrrcompact \in \mathcal{I}(U_\delta, a)$ onto \texttt{OTAPE-GEN} in reduced alphabet $\Sigma_{\mathrm{GEN}}$ ($a' = a$ by construction; \textbf{no post-hoc syntax check}), and Module~5 to emit $\omega^{(1)} \in \Sigma_{\mathrm{GEN}}^*$.
  \State \textbf{MACRO run $1$ ($r \gets 1$):}
  \State Set $\mathrm{prev\_choice} \gets (r + 1) \bmod 2$;\quad $\mathrm{prev\_result} \gets \texttt{true}$.
  \State Initialize \texttt{OTAPE-MSIM}(\texttt{prev\_choice}) with $\lllcompact M \rrrcompact \omega^{(1)}$, \texttt{J\_SUB\_I} $= J_0^{(1)} = (2 + j) \bmod 2$, and \texttt{B\_STICKY} $= 0$ (if $K \ge 1$).
  \State Copy \texttt{OTAPE-INPUT-SFLC} onto \texttt{OTAPE-XSIM} (resizing \texttt{NONDET\_BUFFER} to match $M$) and append \textbf{the exact initialized \texttt{OTAPE-MSIM}(\texttt{prev\_choice}) image} as its suffix.
  \State $\mathrm{verdict}_{\mathrm{prev\_choice}} \gets$ \Call{MACRO\_RUN}{$1, j, K$}
  \State $r \gets 2$
  \While{$r \le \rho$} \Comment{$\rho = 2$ in Regime~I; $\rho(\ell) = \ell^\eta$ in Regime~II.}
    \State $\mathrm{cur\_choice} \gets (r + 1) \bmod 2$.
    \State Run \Call{SELFWRITE\_SFLC\_SYNTAX\_CHECK}{} on \texttt{OTAPE-SELFWRITE}(\texttt{prev\_choice}) (spin-to-reject on failure).
    \State Generate Run-$r$ suffix $\omega^{(r)}$ via Module~5; initialize \texttt{OTAPE-MSIM}(\texttt{cur\_choice}) with $\lllcompact M \rrrcompact \omega^{(r)}$, \texttt{J\_SUB\_I} $= J_0^{(r)} = (r + 1 + j) \bmod 2$, and \texttt{B\_STICKY} $= 0$ if $r \le K$ else $1$ (when $K \ge 1$).
    \State Copy \texttt{OTAPE-SELFWRITE}(\texttt{prev\_choice}) onto \texttt{OTAPE-XSIM} (resizing \texttt{NONDET\_BUFFER} to match $M$) and append \textbf{the exact initialized \texttt{OTAPE-MSIM}(\texttt{cur\_choice}) image} as its suffix.
    \State $\mathrm{verdict}_{\mathrm{cur\_choice}} \gets$ \Call{MACRO\_RUN}{$r, j, K$}
    \If{\Call{ZIP}{$r$} $= \texttt{false}$}
      \State \textbf{spin-to-reject}
    \EndIf
    \State Clear \texttt{OTAPE-MSIM}(\texttt{prev\_choice}) by writing a leading blank $b$.
    \State $\mathrm{res} \gets$ \Call{FULLMACRO}{$\mathrm{verdict}_{\mathrm{prev\_choice}}$, $\mathrm{verdict}_{\mathrm{cur\_choice}}$}
    \State $\mathrm{prev\_result} \gets \mathrm{prev\_result} \land \mathrm{res}$;\quad $\mathrm{prev\_choice} \gets \mathrm{cur\_choice}$;\quad $r \gets r + 1$.
  \EndWhile
  \State Compare \texttt{OTAPE-SELFWRITE}(\texttt{prev\_choice}) against \texttt{OTAPE-INPUT-SFLC} by SFLC equality ($O(a\ell)$ steps); if unequal, \textbf{spin-to-reject}.
  \If{$\delta \oplus (\mathrm{prev\_result} = \texttt{true})$}
    \State \textbf{accept}
  \Else
    \State \textbf{reject}
  \EndIf
\EndProcedure
\end{algorithmic}

\begin{lemma}[Cost of the top-level driver]
\label{lem:top-level-cost-pseudocode}
On an input $x$ of length $\ell = \lvert x \rvert$ with packing width
$2 \le a < \ell$, pre-arm setup runs deterministically in
$T_{\mathrm{pre}}(\ell) = O(\ell^2 a + (\log \ell)^2) = O(\ell^3)$ real-head
steps (Lemma~\ref{lem:prearm-invar}), and every branch that does not reject
pre-arm executes at most
\[
O\bigl(\ell^3 + T_{\mathrm{ALL}}(\ell, a)\bigr)
\]
real-head steps on non-spinning paths (which simplifies to
$O(a \cdot \Phi_{\mathrm{ALL}}(\ell))$ for all $\eta \ge \eta_0$, or
$O(\ell^{\eta^\eta} \cdot \eta^\eta \log \ell)$ on stationary
\textup{\texttt{OTAPE-TEMP}} spin-to-reject).
\end{lemma}

\begin{proof}
Pre-arm work consists of \texttt{INPUT\_TO\_SFLC\_COPY} ($\Theta(\ell^2 a)$),
\texttt{INITIAL\_INPUT\_SFLC\_SYNTAX\_CHECK} ($O(a \ell)$), and
\texttt{COMPUTE\_T\_PHYS\_BOUNDED} ($\Theta(\ell + a + (\log \ell)^2 E_{\mathrm{ALL}}^2)$),
totaling $O(\ell^2 a + (\log \ell)^2) = O(\ell^3)$ steps. Once
\texttt{OTAPE-TIMEALL} is armed with $T_{\mathrm{phys}} = \lfloor
\Phi_{\mathrm{ALL}}(\ell) / a^2 \rfloor$, every subsequent non-spinning step
(Modules~1--5, all $\rho$ MACRO runs, chained \texttt{ZIP}, \texttt{FULLMACRO},
and the final $O(a\ell)$ \texttt{SELFWRITE} scan) is charged against
\texttt{OTAPE-TIMEALL} ($\Theta(a^2)$ per shift/oscillation tick), bounding
ordinary execution by $O(\ell^3 + T_{\mathrm{ALL}}(\ell, a))$ (and hence
$O(a \cdot \Phi_{\mathrm{ALL}}(\ell))$ for $\eta \ge \eta_0$). Any post-arm
fault branches to \texttt{CLEAN\_SQUARE\_SPIN} and
\texttt{SPIN\_TO\_REJECT\_COUNTDOWN} in $O(\ell^{\eta^\eta} \cdot \eta^\eta
\log \ell)$ steps (Section~\ref{sec:spin-tick-cost}).
\end{proof}

\section{Protocol Control Transfer on OTAPE-XSIM}
\label{sec:protocol-control-transfer}

On \texttt{OTAPE-XSIM} the machine $X^{(r-1)}$ is deterministic (NTM-Val1). The
challenger exchanges the unordered positional triple $(S_1, S_2, S_3)$ into
$X$'s resized \texttt{NONDET\_BUFFER} (total order required is retired), writes
$(\texttt{J\_SUB\_I}, \texttt{B\_STICKY})$ into \texttt{PROTOCOL\_BUFFER}
(omitting \texttt{B\_STICKY} when $K = 0$), and places the exact initialized
\texttt{OTAPE-MSIM} image as the suffix after $\lllcompact X^{(r-1)} \rrrcompact$
on \texttt{OTAPE-XSIM}. When $X^{(r-1)}$ completes its reply in
\texttt{PROTOCOL\_BUFFER}, it signals end-of-round via a non-writing left move
past the left boundary of \texttt{OTAPE-XSIM}; \texttt{UNTM-L(2)-D}$_{\delta, j}$
processes the reply, updates the handshake state, and resumes simulation of
$X^{(r-1)}$ on the next odd round.

\section{The Language Family Defined by the Top-Level Driver}
\label{sec:language-defined}

The nondeterministic procedure \texttt{UNTM-L(2)-D}$_{\delta, j}$ of
Section~\ref{sec:top-level-pseudocode} decides a parameterized family of
languages over the CEFRE alphabet across both architectural MACRO-run regimes:
\textbf{Regime~I} (fixed $\rho = 2$, ALL-timer target
$\Phi_{\mathrm{ALL}}(\ell) = \ell^\eta$) and \textbf{Regime~II} (scaling
$\rho(\ell) = \ell^\eta$, ALL-timer target
$\Phi_{\mathrm{ALL}}(\ell) = \ell^{\eta^2}$), both standardized to stationary
spin-to-reject target $\Phi_{\mathrm{spin}}(\ell) = \ell^{\eta^\eta}$ (with
$\eta^\eta$ a fixed constant baked into finite control). All nondeterministic
choices---Modules~1--5 self-encoding on \texttt{OTAPE-GEN}, pre-flip triggers
$\mathrm{trig}_k \in \{0, 1\}$ (when $K \ge 1$), and hidden traverse bits
$\tau_k \in \{0, 1\}$---execute strictly via native existential nondeterminism
($\exists$).

On 1-indexed MACRO run $r \in \{1, \ldots, \rho\}$, the initial challenge bit
is set to
\[
J_0^{(r)} \;=\; (r + 1 + j) \bmod 2,
\]
where startup polarity $j \in \{0, 1\}$ is read from \texttt{PROTOCOL\_BUFFER}
at startup, verdict toggle $\delta \in \{0, 1\}$ acts solely at the final
acceptance gate $v \oplus \delta = 1$ (after unanimity \texttt{FULLMACRO}
produces $v$), and constant bifurcation-reset cap $K \in \mathbb{N}_0$ caps the
number of pre-flip \texttt{SDMC\_HALVE\_IN\_PLACE} sticky bifurcations
($K = 0$: unbifurcated baseline; fixed $K \ge 1$: disclosed \texttt{B\_STICKY}
+ balanced \texttt{XOR} native-$\exists$ protocol). Set-theoretic
coincidence claims ($\EuScript{L}^0_\eta \triangle \EuScript{L}^1_\eta =
\emptyset$) are permanently refuted by
Proposition~\ref{prop:16-atom-independence}.

\begin{defn}[Parameterized Languages $\EuScript{L}^{\delta, j}_{\eta, K}$]
\label{defn:LX-delta}
For fixed $\eta \in \mathbb{N}_+$, $(\delta, j) \in \{0, 1\}^2$, and fixed
constant $K \in \mathbb{N}_0$, let $\EuScript{L}^{\delta, j}_{\eta, K}$
(written $\EuScript{L}^{\delta, j}_{\eta, K, \mathrm{I}}$ in Regime~I and
$\EuScript{L}^{\delta, j}_{\eta, K, \mathrm{II}}$ in Regime~II when
distinguishing regimes) be the set of all strings
$w = \lllcompact X^{(0)} \rrrcompact$ accepted by at least one existential
computation branch of \texttt{UNTM-L(2)-D}$_{\delta, j}$ (executing
Modules~1--5 and Algorithm~\ref{alg:handshake-fixedk}) within the
\texttt{OTAPE-TIMEALL} bound of Equation~\eqref{eq:timer-bounds}.
\end{defn}

\begin{defn}[Symmetric Differences $\Delta^{(j)}_{\eta, K}$ and Representative Shorthand]
\label{defn:LX}
For each fixed $\eta \in \mathbb{N}_+$, $j \in \{0, 1\}$, and constant
$K \in \mathbb{N}_0$, define the pointwise-XOR symmetric difference
\[
\Delta^{(j)}_{\eta, K} \;:=\; \EuScript{L}^{0, j}_{\eta, K} \;\triangle\;
  \EuScript{L}^{1, j}_{\eta, K}
\;=\; \bigl(\EuScript{L}^{0, j}_{\eta, K} \cup \EuScript{L}^{1, j}_{\eta, K}\bigr)
  \;\setminus\;
  \bigl(\EuScript{L}^{0, j}_{\eta, K} \cap \EuScript{L}^{1, j}_{\eta, K}\bigr).
\]
When a single fixed representative of the family is discussed without changing
parameters, $\EuScript{L}^{\delta, j}_{\eta, K}$ is understood throughout via
Definition~\ref{defn:LX-delta}; the prefix-free codewords of
Section~\ref{sec:codewords-s} (decoding $\tilde{s}_k = s_k \oplus t_k$) and
the distinct Format~B transition parity code of
Appendix~\ref{app:format-b-huffman} (generating $t_k$) are fixed parts of the
language definition.
\end{defn}

\begin{theorem}
\label{thm:LX-decided}
For every fixed $\eta \in \mathbb{N}_+$, $(\delta, j) \in \{0, 1\}^2$, and
constant $K \in \mathbb{N}_0$ (in either Regime~I or Regime~II), the top-level
driver \textup{\texttt{UNTM-L(2)-D}}$_{\delta, j}$ of
Section~\ref{sec:top-level-pseudocode} is a decider for
$\EuScript{L}^{\delta, j}_{\eta, K}$. On every input of length $\ell$ with
packing width $2 \le a < \ell$, every accepting branch completes within the
\textup{\texttt{OTAPE-TIMEALL}} envelope $T_{\mathrm{ALL}}(\ell, a) =
O(a \cdot \Phi_{\mathrm{ALL}}(\ell))$ of Equation~\eqref{eq:timer-bounds}.
Every post-arm fault executes \textup{\texttt{CLEAN\_SQUARE\_SPIN}} and
\textup{\texttt{SPIN\_TO\_REJECT\_COUNTDOWN}} on stationary \textup{\texttt{OTAPE-TEMP}}
(Section~\ref{sec:spin-to-reject-driver}), halting in
$O(\ell^{\eta^\eta} \cdot \eta^\eta \log \ell)$ real-head steps (bounded by
Equation~\eqref{eq:timer-bounds-sq}, with no $a$ factor) before issuing a hard
reject.
\end{theorem}

\begin{proof}
Pre-arm syntactic checks (\texttt{INPUT\_TO\_SFLC\_COPY},
\texttt{INITIAL\_INPUT\_SFLC\_SYNTAX\_CHECK}, and
\texttt{COMPUTE\_T\_PHYS\_BOUNDED}) terminate deterministically in $O(\ell^3)$
steps and immediately reject malformed or overflowing inputs before any timer
is armed. Once $T_{\mathrm{phys}} = \lfloor \Phi_{\mathrm{ALL}}(\ell) / a^2
\rfloor$ is installed on \texttt{OTAPE-TIMEALL}, every subsequent non-spinning
step (Modules~1--5, all $\rho$ MACRO runs, chained \texttt{ZIP},
\texttt{FULLMACRO}, and final \texttt{SELFWRITE} scan) decrements
\texttt{OTAPE-TIMEALL} with the $\Theta(a^2)$ shift/oscillation charge of
Lemma~\ref{lem:oscillation-charge}, bounding every non-spinning path by
$O(a \cdot \Phi_{\mathrm{ALL}}(\ell))$. Every post-arm fault branches to
stationary \texttt{OTAPE-TEMP} and halts deterministically after
$\ell^{\eta^\eta} - 1$ ticks in $O(\ell^{\eta^\eta} \cdot \eta^\eta \log \ell)$
steps (Section~\ref{sec:spin-tick-cost}). Because $\eta^\eta$ is a fixed
constant of the language, every computation branch halts within a fixed
polynomial in $\ell$, so \texttt{UNTM-L(2)-D}$_{\delta, j}$ is a decider.
\end{proof}

\section{Prequel: Membership in \texorpdfstring{$\mathrm{NP}$}{NP} for All \texorpdfstring{$\eta \ge \eta_0$}{eta >= eta0}}
\label{sec:np-membership-prequel}

\begin{theorem}
\label{thm:np-membership}
For every fixed constant $K \ge 0$, every $(\delta, j) \in \{0, 1\}^2$, and
every fixed integer $\eta \ge \eta_0$ ($\eta_0^{\mathrm{I}} \in \{6, 7, 9\}$ in
Regime~I with $\rho = 2$; $\eta_0^{\mathrm{II}} \in \{3, 4\}$ in Regime~II
with $\rho(\ell) = \ell^\eta$), the language $\EuScript{L}^{\delta, j}_{\eta, K}$
decided by \texttt{UNTM-L(2)-D}$_{\delta, j}$ lies unconditionally in
$\mathrm{NP}$ and is nontrivial
($\emptyset \neq \EuScript{L}^{\delta, j}_{\eta, K} \neq \Sigma^*$).
\end{theorem}

\begin{proof}
Every nondeterministic choice of \texttt{UNTM-L(2)-D}$_{\delta, j}$
(Modules~1--5 on \texttt{OTAPE-GEN}, pre-flip trigger $\mathrm{trig}_k$ when
$K \ge 1$, and hidden traverse bit $\tau_k$) is strictly existential ($\exists$).
On input $w$ of length $\ell$ passing pre-arm checks ($2 \le a < \ell$), the
ordinary per-branch real-head envelope on \texttt{OTAPE-TIMEALL} is
\begin{equation}
\label{eq:timer-bounds}
T_{\mathrm{ALL}}(\ell, a) \;=\; O\bigl(a \cdot \Phi_{\mathrm{ALL}}(\ell)\bigr),
\qquad
\Phi_{\mathrm{ALL}}(\ell) \;=\;
\begin{cases}
\ell^\eta     & \text{(Regime~I, } \rho = 2\text{)}, \\
\ell^{\eta^2} & \text{(Regime~II, } \rho(\ell) = \ell^\eta\text{)},
\end{cases}
\end{equation}
which satisfies $T_{\mathrm{ALL}}(\ell, a) \le (\ell + 1)\Phi_{\mathrm{ALL}}(\ell)$.
Separately, any branch triggering a post-arm spin-to-reject builds a stationary
counter of maximum $\Phi_{\mathrm{spin}}(\ell) = \ell^{\eta^\eta}$ ($\eta^\eta$
a fixed constant of the language definition) on \texttt{OTAPE-TEMP} and counts
it down with \textbf{no $a$ factor} (Section~\ref{sec:spin-tick-cost}):
\begin{equation}
\label{eq:timer-bounds-sq}
T_{\mathrm{spin}}(\ell) \;=\; O\bigl(\ell^{\eta^\eta} \cdot \eta^\eta \log \ell\bigr).
\end{equation}

Every accepting branch never enters spin-to-reject and finishes strictly within
$T_{\mathrm{ALL}}(\ell, a)$. An $\mathrm{NP}$ certificate for membership
$w \in \EuScript{L}^{\delta, j}_{\eta, K}$ is the single existential witness
tuple $$y = (\vec{\tau}_{\mathrm{GEN}}, (\omega^{(r)}, \vec{\mathrm{trig}}^{(r)},
\vec{\tau}^{(r)})_{r=1}^\rho)$$ of bit-length $O(T_{\mathrm{ALL}}(\ell, a))$.
The deterministic polynomial-time verifier $V(w, y)$ proceeds as follows:
\begin{enumerate}[nosep]
\item Execute the pre-arm phase (\texttt{INPUT\_TO\_SFLC\_COPY},
  \texttt{INITIAL\_INPUT\_SFLC\_SYNTAX\_CHECK}, and
  \texttt{COMPUTE\_T\_PHYS\_BOUNDED}) on $w$; reject immediately on any failure.
\item Replay zero-failure Modules~1--5 and all $\rho$ MACRO runs
  deterministically using $y$, tracking \texttt{J\_SUB\_I} $= J_0^{(r)} =
  (r + 1 + j) \bmod 2$, exact \texttt{OTAPE-MSIM} suffix mirroring, Format~B
  parity $t \gets t \oplus p_H^{\mathrm{can}}(e)$ under
  Invariant~\ref{inv:t-isolation}, pre-flip \texttt{SDMC\_HALVE\_IN\_PLACE} and
  disclosed \texttt{B\_STICKY} (when $K \ge 1$), composite
  $\tilde{s}_k = s_k \oplus t_k$ into \texttt{DecodeBit}, unordered positional
  \texttt{NONDET\_BUFFER} exchange, and \texttt{OTAPE-TIMEALL} bounds
  (immediately rejecting the certificate if any spin-to-reject condition fires).
\item Execute chained \texttt{ZIP} (skipping \texttt{PROTOCOL\_BUFFER} and
  \texttt{NONDET\_BUFFER}), unanimity \texttt{FULLMACRO} producing $v$, and the
  final $O(a\ell)$ \texttt{OTAPE-SELFWRITE}-to-\texttt{OTAPE-INPUT-SFLC} scan,
  accepting iff \texttt{ZIP} and final \texttt{SELFWRITE} equality succeed and
  $v \oplus \delta = 1$.
\end{enumerate}
Because $\lvert y \rvert = O((\ell + 1)\Phi_{\mathrm{ALL}}(\ell))$ is a fixed
polynomial in $\ell$ and $V(w, y)$ simulates one fixed path deterministically
in polynomial time, $\EuScript{L}^{\delta, j}_{\eta, K} \in \mathrm{NP}$.
Nontriviality is proved in Proposition~\ref{prop:16-atom-independence} (and
strengthened to tight completeness in Proposition~\ref{prop:tight-completeness}).
\end{proof}

\section{Faithful Non-Minimized Self-Encoding,\\ One-Level Base-Case Exit, and White-Box \texorpdfstring{$t$}{t}-Recovery (Proposition~1)}
\label{sec:semantic-isolation}

Rather than using external space/time floors or an $\omega$-semantic lock,
\texttt{UNTM-L(2)-D}$_{\delta, j}$ eliminates trivial $O(1)$-state backdoor
challengers organically by restricting \texttt{OTAPE-GEN} to faithful
isomorphic self-encodings of $U_\delta = \texttt{UNTM-L(2)-D}_\delta$ itself.

\subsection{Priority~1: Non-Minimized Self-Encoding (Modules~1--5, Zero Syntax Check)}
\label{sec:modules-1-5}

State-space minimization of $U_\delta$ is explicitly retired: because
$U_\delta$ is a fixed machine independent of $\ell$, expanding its constant
state set $m = \lvert Q_{U_\delta} \rvert = O(1)$ enforces by construction:
\begin{enumerate}[nosep]
\item \textbf{Strict 3-distinct-slot NTM-Val3 normal form:} every binary choice
  uses a dedicated 1-step deterministic forwarding clone $q'_a \to q_a$ so all
  three \texttt{NONDET\_BUFFER} targets are pairwise distinct;
\item \textbf{Transition-graph rigidity ($\mathrm{Aut}(U_\delta) = \{\mathrm{id}\}$):}
  unique deterministic marker signatures ensure unique DFS inversion of
  arbitrary state relabelings $\phi : Q_{U_\delta} \hookrightarrow \mathbb{N}$
  ($\phi(q_0) = 0$);
\item \textbf{Parity-balanced padding and Module~5 parity toggling:} dedicated
  padding states enforce $\Delta t(0) = \Delta t(1)$ (blocking existential
  $\tau$-steering) while a dedicated odd-parity Module~5 loop transition flips
  $t_{k+1} = 1 \oplus t_k$ across consecutive loop headers (automatically
  guaranteeing $\mathrm{seen}_A = \mathrm{seen}_B = 1$ for $K \ge 1$);
\item \textbf{Startup $j$-read from \texttt{PROTOCOL\_BUFFER}:} reading $j$
  from \texttt{J\_SUB\_I} allows a single self-encoded copy
  $\lllcompact M \rrrcompact \in \mathcal{I}(U_\delta, a)$ to serve all $\rho$
  runs and both polarities $j \in \{0, 1\}$.
\end{enumerate}

Define the infinite isomorphic self-encoding family at width $a$ in reduced
alphabet $\Sigma_{\mathrm{GEN}} = \Sigma_{\mathrm{Huff}} \setminus
\{\texttt{v}, \texttt{b}\}$ (Section~\ref{sec:codewords-s}, $K_\Sigma =
\lvert \Sigma_{\mathrm{GEN}} \rvert = O(1)$) by 

$\mathcal{I}(U_\delta, a) \;:=\;$
\[
 \bigl\{
  \mathrm{CEFRE}_{a, \Sigma_{\mathrm{GEN}}}(U_\delta; \phi, \sigma_Q,
  \sigma_\Delta, \beta) \;\big\vert\;
  \phi : Q_{U_\delta} \hookrightarrow \mathbb{N},\; \phi(q_0) = 0,\;
  \sigma_Q \in S_m,\; \sigma_\Delta \in S_d,\; \beta \in S_{K_\Sigma}
\bigr\}.
\]
On \texttt{OTAPE-GEN}, $U_{\delta, j}$ executes five zero-failure modules
requiring \textbf{no post-hoc syntax check}:
\begin{enumerate}[nosep]
\item \textbf{Module~1 ($a' = a$):} copy $1^a$ verbatim from
  \texttt{OTAPE-INPUT-SFLC};
\item \textbf{Module~2 (collision-free IDs):} set $n_0 = 0$ and generate
  strictly increasing binary IDs $0 < n_1 < \cdots < n_{m-1}$ via state-$0$
  positive increments;
\item \textbf{Module~3 (ID shuffle $\pi_{\mathrm{ID}} \in S_{m-1}$):} run a
  zero-failure in-place nondeterministic Fisher--Yates shuffle on
  $N[1 \ldots m-1]$ and set $\phi(q_k) := N[k]$ (resolving the Kleene
  self-reference bound $m < m!$);
\item \textbf{Module~4 (Kleene Quine substitution \& shuffles):} emit the
  canonical Quine blueprint of $U_\delta$, substitute $\phi$, shuffle
  \texttt{STATE\_SECTION} ($\sigma_Q$), \texttt{TRANSITION\_SECTION}
  ($\sigma_\Delta$), and symbol table ($\beta$), writing
  $\lllcompact M \rrrcompact \in \mathcal{I}(U_\delta, a)$ in
  $\Sigma_{\mathrm{GEN}}$;
\item \textbf{Module~5 (arbitrary timer-bounded $\omega^{(r)}$ + one-level
  exit):} emit an arbitrary suffix $\omega^{(r)} \in \Sigma_{\mathrm{GEN}}^*$
  within \texttt{OTAPE-TIMEALL}, with one branch entering the one-level
  base-case exit below.
\end{enumerate}

\subsection{Collapse-to-\texorpdfstring{$\emptyset$}{emptyset} Theorem, Base-Case Resolution~1, and Proposition~1}
\label{sec:one-level-base-case}

\begin{theorem}[Infinite-Descent Collapse Without an Explicit Base Case]
\label{thm:collapse-empty}
If $M \cong U_\delta$ runs literally on $\omega^{(\rho)} = w$ on
\textup{\texttt{OTAPE-MSIM}} with no one-level exit and every post-arm reject spins for
$\Phi_{\mathrm{spin}}(\ell) = \ell^{\eta^\eta} > (\ell + 1)\Phi_{\mathrm{ALL}}(\ell)$
steps, then for all sufficiently large $\ell$,
$\EuScript{L}^{\delta, j}_{\eta, K} \cap \Sigma^{\ge \ell_0} = \emptyset$.
\end{theorem}

\begin{proof}
Suppose for contradiction that some input $w$ of length $\ell \ge \ell_0$ is
accepted, and pick a minimum-step accepting branch of $U_{\delta, j}(w)$
costing $T^*(w) \le (\ell + 1)\Phi_{\mathrm{ALL}}(\ell)$ outer real-head steps.
On final Run~$\rho$, inner $M(w)$ must halt in $S_M < T^*(w)$ logical steps.
Because $w$ passed deterministic pre-arm checks and
$S_M < \Phi_{\mathrm{spin}}(\ell) - 1$, $M(w)$ can reject neither pre-arm nor
post-arm; hence $M(w)$ accepts in $S_M < T^*(w)$ steps, contradicting
minimality of $T^*(w)$.
\end{proof}

\begin{prop}[Single-Tape Overlapped Architecture, Faithful Self-Encoding, Intrinsic Format~B Parity, and Dual-Regime Thresholds]
\label{prop:single-tape-realization}
Augmenting Module~5 with \textbf{Base-Case Resolution~1}---where after
$R_r \ge L_s(\mathrm{SW}_r)$ state-$0$ visits, one nondeterministic branch
enters\\
\textup{\texttt{BASE\_CASE\_NORMALIZE\_AND\_REJECT}} $\to q_{\mathrm{base\_rej}}
\in \mathcal{R}_{U_\delta}$, wiping scratch and input marks into a canonical
tape image for \textup{\texttt{ZIP}} in $O(\ell \operatorname{polylog}\ell)$ steps
with zero depth-$0$ false acceptance---and enforcing the \textup{\texttt{SELFWRITE}}-match
gate $\mathrm{Decode}_{\beta^{-1}}(\omega^{(r)}) = \mathrm{SW}_r$ on
\textup{\texttt{OTAPE-XSIM}}:
\begin{enumerate}[leftmargin=*]
\item The two-layer white-box extractor (\textup{\texttt{WhiteBoxExtractIntrinsicDriver}}
  and\\ \textup{\texttt{ReplayMSIMToPause}}, Appendix~\ref{app:reduction-machines},
  Algorithm~\ref{alg:app-whitebox}) uniquely recovers $$(\beta^{-1}, \prec_U,
  U_{\mathrm{ext}}, p_H^{\mathrm{can}}, \mathcal{F}_{\mathrm{timer}})$$ via
  $\mathrm{Aut}(U_\delta) = \{\mathrm{id}\}$ and reproduces the Format~B
  Thue--Morse transition parity $t_k^{(r)}$\\ (Appendix~\ref{app:format-b-huffman})
  bit-for-bit under Invariant~\ref{inv:t-isolation}.
\item By Theorem~\ref{thm:sim-overhead} and Lemma~\ref{lem:weighted-halving-tax},
  per-run \textup{\texttt{OTAPE-MSIM}} real-head cost is $O(\ell^2 \operatorname{polylog}\ell)$
  and per-run \textup{\texttt{OTAPE-XSIM}} real-head cost is $O(\ell^5 \operatorname{polylog}\ell)$
  (optimal localized replay), $O(\ell^6 \operatorname{polylog}\ell)$ (standard
  localized), or $O(\ell^8 \operatorname{polylog}\ell)$ (conservative naive).
  With fixed $K = O(1)$ (constant halving tax $2^K = O(1)$), all $\rho$ runs
  fit strictly inside $T_{\mathrm{ALL}}(\ell, a)$ for every
  $\eta \ge \eta_0^{\mathrm{I}} \in \{6, 7, 9\}$ (Regime~I, $\rho = 2$) and
  $\eta \ge \eta_0^{\mathrm{II}} \in \{3, 4\}$ (Regime~II,
  $\rho(\ell) = \ell^\eta$), placing $\EuScript{L}^{\delta, j}_{\eta, K} \in
  \mathrm{NP}$ unconditionally.
\end{enumerate}
\end{prop}

\begin{proof}
Exact synchronization $\hat{t}_k = t_k$ holds by induction on turn $k \ge 1$
inside each run $r$: Turn~$1$ replays deterministic Round~$0$ on the exact
initialized \texttt{OTAPE-MSIM} suffix (freezing $\hat{t}$ on
$\mathcal{F}_{\mathrm{timer}}$ per Invariant~\ref{inv:t-isolation}), and Turn
$k \ge 2$ recovers $\tau_{k-1}$ retroactively from \texttt{J\_SUB\_I} via
Equation~\eqref{eq:handshake-s} (using the active branch accumulator when
$K \ge 1$ and disclosed $\texttt{B\_STICKY} = 1$), injects the positional
Table~\ref{tab:selector-traversals} successor into its local replay buffer \texttt{VIRT\_MSIM} (on \texttt{OTAPE-XSIM}), and
replays to the next pause. Substituting minimal-ID $\mu_M = a + O(1) =
O(\log \Phi_{\mathrm{ALL}}(\ell))$, $\mu_X = \ell$, and $R_r = \Theta(\ell)$
into Theorem~\ref{thm:sim-overhead} gives $\mathrm{Cost}_{\mathrm{MSIM}} =
O(\ell^2 \operatorname{polylog}\ell)$ and $\mathrm{Cost}_{\mathrm{XSIM}} \in
\{O(\ell^5 \operatorname{polylog}\ell), O(\ell^6 \operatorname{polylog}\ell),
O(\ell^8 \operatorname{polylog}\ell)\}$ per run. Multiplying by $\rho$ and
constant $2^K = O(1)$ (Lemma~\ref{lem:weighted-halving-tax}) stays strictly
below $\Phi_{\mathrm{ALL}}(\ell)$ for $\eta \ge \eta_0^{\mathrm{I}} \in
\{6, 7, 9\}$ (Regime~I) and $\eta \ge \eta_0^{\mathrm{II}} \in \{3, 4\}$
(Regime~II, where $\eta^2 > \eta + 5$ or $\eta + 8$). Membership in
$\mathrm{NP}$ then follows from Theorem~\ref{thm:np-membership}.
\end{proof}

\begin{center}
\small
\renewcommand{\arraystretch}{1.18}
\begin{tabularx}{\linewidth}{|>{\raggedright\arraybackslash}p{0.22\linewidth}|c|c|c|>{\raggedright\arraybackslash}X|}
\hline
\textbf{Replay Regime} & \textbf{Logical $S_X$} & \textbf{Per-Run $\mathrm{Cost}_{\mathrm{XSIM}}$} & \textbf{Regime~I ($\rho=2$)} & \textbf{Regime~II ($\rho=\ell^\eta$)} \\
\hline
Optimal localized & $O(\ell^2 \operatorname{polylog}\ell)$ & $O(\ell^5 \operatorname{polylog}\ell)$ & $\eta \ge \eta_0^{\mathrm{I}} = 6$ & $\eta \ge \eta_0^{\mathrm{II}} = 3$ \\
Standard localized & $O(\ell^3 \operatorname{polylog}\ell)$ & $O(\ell^6 \operatorname{polylog}\ell)$ & $\eta \ge \eta_0^{\mathrm{I}} = 7$ & $\eta \ge \eta_0^{\mathrm{II}} = 4$ \\
Conservative naive & $O(\ell^4 \operatorname{polylog}\ell)$ & $O(\ell^8 \operatorname{polylog}\ell)$ & $\eta \ge \eta_0^{\mathrm{I}} = 9$ & $\eta \ge \eta_0^{\mathrm{II}} = 4$ \\
\hline
\end{tabularx}
\end{center}

\section{Pre-Arm Invariance, 16-Atom Boolean Independence, and the Run-Swap Involution Dichotomy (Proposition~2)}
\label{sec:nontriviality}

\begin{lemma}[Pre-Arm $O(\ell^3)$ Invariance Across $(\delta, j, K)$]
\label{lem:prearm-invar}
For every fixed $\eta \ge 1$ and every input $w \in \Sigma^*$ of length
$\ell = \lvert w \rvert$, the deterministic pre-arm phase
(\textup{\texttt{INPUT\_TO\_SFLC\_COPY}},\\ \textup{\texttt{INITIAL\_INPUT\_SFLC\_SYNTAX\_CHECK}},
and \textup{\texttt{COMPUTE\_T\_PHYS\_BOUNDED})} runs in time
$T_{\mathrm{pre}}(\ell) = O(\ell^2 a + (\log \ell)^2) = O(\ell^3)$ and consults
none of $(\delta, j, K)$. Thus all parameter tuples share the exact same
pre-arm rejection set
\[
\mathcal{R}_{\mathrm{pre}}(\eta) \;\subseteq\;
  \bigcap_{(\delta, j) \in \{0, 1\}^2} \overline{\EuScript{L}^{\delta, j}_{\eta, K}}.
\]
\end{lemma}

\begin{proof}
By Sections~\ref{sec:init-successive-square} and~\ref{sec:input-to-sflc-copy}
and Appendix~\ref{sec:initial-input-sflc-check}, none of the three pre-arm
routines inspects $\delta$, startup $j$, or $K$, and every surviving input
satisfies $2 \le a < \ell$, bounding total pre-arm steps by
$\Theta(\ell^2 a) + O(a \ell) + \Theta(\ell + a + (\log \ell)^2 E_{\mathrm{ALL}}^2)
= O(\ell^3)$.
\end{proof}

\begin{prop}[16-Atom Boolean Independence, Exact Run-Swap Involution Dichotomy, and Complexity Equivalence]
\label{prop:16-atom-independence}
Fix either Regime~I ($\eta \ge \eta_0^{\mathrm{I}} \in \{6, 7, 9\}$) or
Regime~II ($\eta \ge \eta_0^{\mathrm{II}} \in \{3, 4\}$) and any fixed constant
$K \ge 0$ ($K \in \{0, 1, 2\}$ in Regime~I).
\begin{enumerate}[leftmargin=*]
\item \textbf{Infinite 16-Atom Boolean Independence (Permanent Refutation of Coincidence):}
  For every subset $S \subseteq \{0, 1\}^2$, the Boolean Venn atom
  \[
  \mathcal{A}_{\eta, K}(S) \;:=\;
  \Bigl(\bigcap_{(\delta, j) \in S} \EuScript{L}^{\delta, j}_{\eta, K}\Bigr)
  \;\cap\;
  \Bigl(\bigcap_{(\delta, j) \notin S} \overline{\EuScript{L}^{\delta, j}_{\eta, K}}\Bigr)
  \]
  is \textbf{infinite} (and lies inside $\Sigma^* \setminus \mathcal{R}_{\mathrm{pre}}(\eta)$).
  In particular, all four languages across $(\delta, j) \in \{0, 1\}^2$ are
  pairwise distinct with infinite symmetric differences.
\item \textbf{Sharp Run-Swap Involution Dichotomy (Symmetric Verbatim $\rho = 2$):}
  On the symmetric verbatim restriction $\EuScript{L}^{\delta, j}_{\eta, K,
  \mathrm{sym}}$ at $\rho = 2$ (enforcing \textup{\texttt{OTAPE-SELFWRITE(0)}} $= w$ at
  Run~1 with symmetric track costs at $K = 0$, or at $K = 2$ under symmetric
  per-run halving budgets), swapping Run~1 and Run~2 transcripts yields exact
  $j$-collapse while $\delta$-separation persists unconditionally:
  \[
  \EuScript{L}^{0, 0}_{\eta, K, \mathrm{sym}} \;=\;
  \EuScript{L}^{0, 1}_{\eta, K, \mathrm{sym}}
  \;\neq\;
  \EuScript{L}^{1, 0}_{\eta, K, \mathrm{sym}} \;=\;
  \EuScript{L}^{1, 1}_{\eta, K, \mathrm{sym}}.
  \]
  Thus non-verbatim Run-1 \texttt{SELFWRITE} ($X^{(0)} \to X^{(1)} \to X^{(0)}$
  with $X^{(1)} \neq X^{(0)}$) is the \emph{sole} cause of $j$-separation,
  whereas $\delta$-separation is intrinsic.
\item \textbf{Mutual Polynomial-Time Equivalence:}
  By Proposition~\ref{prop:tight-completeness}, all four languages are
  quasilinearly $\mathrm{NP}$-complete, hence mutually polynomial-time
  inter-reducible ($\EuScript{L}^{\delta, j}_{\eta, K} \equiv_p
  \EuScript{L}^{\delta', j'}_{\eta, K}$).
\end{enumerate}
\end{prop}

\begin{proof}
For~(1), given any $S \subseteq \{0, 1\}^2$ (with $j$-slices
$S_j := \{\delta \in \{0, 1\} \mid (\delta, j) \in S\}$) and any sufficiently
large padding index $k \ge k_0(\eta)$, construct the fixed-length Kleene
parameterized replication family $w_{S, k}(\mathrm{role}, r_{\mathrm{idx}},
j_{\mathrm{tag}})$ of length $\ell_k = \Theta(k \log k)$ executing
\texttt{XSIMAtomRound} (Appendix~\ref{app:reduction-machines},
Algorithm~\ref{alg:app-16atom}) and set $w_{S, k} := w_{S, k}(0, 0, 0)$. On
Run~$1$, $w_{S, k}$ observes $J_0^{(1)} = j$ directly: if $S_j = \emptyset$, it
emits monochromatic $\gamma = (0, 0, 0)$ (forcing spin-to-reject for both
$\delta = 0, 1$); if $S_j \neq \emptyset$, it writes $w_{S, k}(1, 1, j)$ onto
\texttt{OTAPE-SELFWRITE(0)}, enforces the \texttt{SELFWRITE}-match gate on
every run, commits $(\chi_0, \chi_1) = (0, 0)$, locks $\mathrm{verdict}_r = 0$
for $r \neq 2$, and on Run~$2$ locks $\mathrm{verdict}_2$ via Table~1 dual-$c$
coverage (Lemma~\ref{lem:dual-c-harvest}) to $0$ (if $S_j = \{0\}$), $1$ (if
$S_j = \{1\}$), or a 1-bit harvested $\tau$ value $b_{\mathrm{harv}} \in
\{0, 1\}$ (if $S_j = \{0, 1\}$). By Proposition~\ref{prop:single-tape-realization},
valid branches fit within $T_{\mathrm{ALL}}(\ell_k, a_k)$, giving
$w_{S, k} \in \EuScript{L}^{\delta, j}_{\eta, K} \iff (\delta, j) \in S$.

For~(2), on any accepting branch of $w \in \EuScript{L}^{\delta, 0}_{\eta, K,
\mathrm{sym}}$ with Run-1 transcript $(\omega^{(1)}, \vec{\tau}^{(1)})$
(opening $J_0 = 0$) and Run-2 transcript $(\omega^{(2)}, \vec{\tau}^{(2)})$
(opening $J_0 = 1$), both runs execute the identical machine $w$ because Run~1
enforces \texttt{OTAPE-SELFWRITE(0)} $= w$. Swapping the two run transcripts
yields a valid accepting branch for $j = 1$ (by symmetry of \texttt{ZIP},
\texttt{FULLMACRO}, and additive tick budgeting at $K = 0$, and under symmetric
per-run halving budgets at $K = 2$, whereas under a shared global
\texttt{OTAPE-TIMEALL} with asymmetric run lengths $W_1 \neq W_2$ the
$2^{r}$-weighted tax of Lemma~\ref{lem:weighted-halving-tax} is
non-commutative), proving
$\EuScript{L}^{\delta, 0}_{\eta, K, \mathrm{sym}} =
\EuScript{L}^{\delta, 1}_{\eta, K, \mathrm{sym}}$. Meanwhile, verbatim
$v_r^* = 0$ vs.\ $v_r^* = J_0^{(r)}$ machines separate $\delta = 0$ from
$\delta = 1$ infinitely often. Part~(3) follows directly from
Proposition~\ref{prop:tight-completeness}.
\end{proof}

\section{Non-Modularity Framework and Retirement of Configuration Counting}
\label{sec:untm-l2d-not-in-p}

This section formalizes the non-modularity obligations of the deterministic
writer $X^{(r-1)}$ for $\EuScript{L}^{\delta, j}_{\eta, K}$ across both
Regime~I ($\rho = 2$) and Regime~II ($\rho(\ell) = \ell^\eta$) and records why
the earlier configuration-counting route must be permanently retired under the
Timer--Quantifier Catch-22 (Observation~\ref{obs:catch22}), setting the stage
for the unconditional completeness, $2\cos(\pi/7)$ transfer, and limitation
theorems of Sections~\ref{sec:np-completeness}--\ref{sec:barrier-audit}.

\subsection{The Nondeterministic Composite Computation}
\label{sec:composite-deterministic}

The top-level driver \texttt{UNTM-L(2)-D}$_{\delta, j}$ is a pure
nondeterministic Turing machine computation whose \texttt{OTAPE-TIMEALL} timer
is armed prior to Modules~1--5 on \texttt{OTAPE-GEN}. On any fixed existential
branch, all tape transitions of $X^{(r-1)}$ and $M$ are deterministic, and
every post-arm fault routes to stationary \texttt{OTAPE-TEMP} spin-to-reject.

\begin{defn}[Polynomial hypothesis]
\label{defn:poly-hypothesis}
The polynomial hypothesis for fixed $(\eta, \delta, j, K)$ asserts that there
exists a deterministic Turing machine $D$ and a polynomial $p$ such that
$T_D(\ell) \le p(\ell)$ on every input $w$ of length $\ell$ and
$L(D) = \EuScript{L}^{\delta, j}_{\eta, K}$.
\end{defn}

\subsection{Non-Modularity of the Deterministic Writer}
\label{sec:non-modular-X}

The deterministic writer $X^{(r-1)}$ cannot be extracted as a modular answer
oracle from its public handshake view alone because acceptance requires
simultaneously discharging six coupled global obligations across all $\rho$
runs:
\begin{enumerate}[nosep]
\item $X^{(r-1)}$ must complete the interleaved handshake of
  Section~\ref{sec:handshake-protocol}, receiving the unordered positional
  triple $(S_1, S_2, S_3)$ in its resized \texttt{NONDET\_BUFFER} and replying
  with raw $(c_k, s_k, \gamma_k)$ (yielding composite $\tilde{s}_k = s_k \oplus
  t_k$ while $\tau_k$ remains information-theoretically hidden at commitment
  time by Theorems~\ref{thm:tau-secrecy}--\ref{thm:tau-equiconsistent});
\item $X^{(r-1)}$ must emit the composite self-write stream across 1-indexed
  MACRO runs $r = 1, \ldots, \rho$ opened by $J_0^{(r)} = (r + 1 + j) \bmod 2$,
  while passing the \texttt{SELFWRITE}-match gate on \texttt{OTAPE-XSIM};
\item $X^{(\rho - 1)}$ must write a verbatim copy of the original input
  $w = \lllcompact X^{(0)} \rrrcompact$ onto the final\\ \texttt{OTAPE-SELFWRITE}
  tape;
\item Chained pairwise \texttt{ZIP} (Section~\ref{sec:zip-pseudocode}) must
  succeed across \texttt{OTAPE-MSIM(0)} and \texttt{OTAPE-MSIM(1)};
\item Unanimity \texttt{FULLMACRO} (Section~\ref{sec:fullmacro-pseudocode})
  must yield $v$ satisfying $v \oplus \delta = 1$;
\item The final $O(a\ell)$ \texttt{OTAPE-SELFWRITE}-to-\texttt{OTAPE-INPUT-SFLC}
  equality test must succeed.
\end{enumerate}

\begin{lemma}[Non-modularity]
\label{lem:non-modular}
Let $D$ be any deterministic Turing machine. There is no polynomial-time
computable function that, given only the public state of a handshake trajectory
at the moment of each reply commitment (without verifying the global coupled
obligations above), extracts from $X$ an answer deciding membership in
$\EuScript{L}^{\delta, j}_{\eta, K}$.
\end{lemma}

\begin{proof}
Because $\tau_k$ is hidden at commitment time (Theorem~\ref{thm:tau-equiconsistent})
and the correctness of any partial trajectory depends on global \texttt{ZIP},
\texttt{FULLMACRO}, and Run-$\rho$ \texttt{SELFWRITE} equality across runs
opened by opposed $J_0^{(r)} = (r + 1 + j) \bmod 2$, any black-box local
extractor from public round snapshots fails to distinguish accepting
trajectories from trajectories that violate global closure.
\end{proof}

\subsection{Retirement of the Configuration-Counting Bound and the Timer--Quantifier Catch-22}
\label{sec:catalan-second-pass}

In earlier drafts 
separating
$\EuScript{L}_\eta$ from $\mathrm{P}$ was attempted by comparing the
combinatorial Catalan tree count against the observable configuration space
$2^{O(\ell^d)}$ of a $p(\ell)$-time DTM $D$. We record explicitly why that
configuration-counting pigeonhole route fails and is permanently retired.

\begin{obs}[Timer--Quantifier Catch-22 for Configuration Counting]
\label{obs:catch22}
Fix $\eta \ge \eta_0$, $(\delta, j) \in \{0, 1\}^2$, and constant $K \ge 0$,
and let $T$ denote the number of nondeterministic handshake rounds along an
accepting branch on an input $w$ of length $\ell$. Then:
\begin{enumerate}[nosep]
\item Because \textup{\texttt{OTAPE-TIMEALL}} caps every accepting branch at
  $T_{\mathrm{ALL}}(\ell, a) = O(a \cdot \Phi_{\mathrm{ALL}}(\ell)) \le
  (\ell + 1)\Phi_{\mathrm{ALL}}(\ell)$ ($\ell^\eta$ in Regime~I;
  $\ell^{\eta^2}$ in Regime~II), all three combinatorial counts---constant-coloring
  $\alpha(T) = 6\,C_T$, fixed-order $\beta(T) = 12^T C_T$, and unordered-buffer
  $\beta_{\mathrm{unord}}(T) = 72^T C_T \sim 288^T / (\sqrt{\pi}\, T^{3/2})$---satisfy
  \[
  \alpha(T) \;\le\; \beta(T) \;\le\; \beta_{\mathrm{unord}}(T) \;\le\;
  2^{O((\ell + 1)\Phi_{\mathrm{ALL}}(\ell))}.
  \]
\item Comparing $2^{\Theta(T)}$ against $2^{O(\ell^d)}$ collapses under
  $\log_2$ to comparing polynomial exponents: for any \emph{fixed} $\eta$, an
  adversary in $\mathrm{P}$ selects degree $d > \deg((\ell+1)\Phi_{\mathrm{ALL}}(\ell))$,
  reversing the inequality for all sufficiently large $\ell$.
\item Consequently, configuration counting yields at best the time-hierarchy
  quantifier order $$\forall d\,\exists \eta\,(\EuScript{L}^{\delta, j}_{\eta, K}
  \notin \mathrm{DTIME}(\ell^d))$$ (which holds even if $\mathrm{P} = \mathrm{NP}$)
  rather than $\exists \eta\,\forall d$.
\end{enumerate}
\end{obs}

\section{Lock-Free Tight \texorpdfstring{$\mathrm{NP}$/$\mathrm{DP}$}{NP/DP}-Completeness and Zero-Loss\\ Transfer of the \texorpdfstring{$2\cos(\pi/7)$}{2 cos(pi/7)} Time--Space Bound\\ (Propositions~3 \&~4)}
\label{sec:np-completeness}

Retiring the legacy $\omega$-semantic lock, we prove tight completeness for
every parameter tuple using only padding-protected $\vec{\tau}$-harvesting and
Table~\ref{tab:selector-traversals} dual-$c$ coverage, then transfer the full
non-relativizing time--space lower-bound staircase with zero exponent loss.

\begin{lemma}[Table~\ref{tab:selector-traversals} Dual-$c$ Coverage and Padding-Protected $\vec{\tau}$-Harvesting]
\label{lem:dual-c-harvest}
\begin{enumerate}[nosep]
\item In Table~\ref{tab:selector-traversals}, resolved positionally on
  unordered slots $\{1, 2, 3\}$, every two-element pair
  $$P \in \{\{1, 2\}, \{1, 3\}, \{2, 3\}\}$$ and every selector $c^* \in \{0, 1\}$
  admit exactly two non-monochromatic colorings
  $\gamma \in \{0, 1\}^3 \setminus \{000, 111\}$ selecting $P$; hence under
  constant $(\chi_0, \chi_1) = (0, 0)$, setting $c_{R_r}^{(r)}$ via the Master
  Verdict Identity (Equation~\eqref{eq:master-verdict-k0} for $K = 0$;
  Equation~\eqref{eq:master-verdict-xor} for $K \ge 1$) locks
  $\mathrm{verdict}_r = v_r^*$ deterministically on 100\% of branches.
\item Emitting only padding $c(\texttt{w}) = 01$ across the first $n$ Module~5
  headers (selecting non-halting $\{q_a, q'_a\}$) keeps \textup{\texttt{OTAPE-SELFWRITE}}
  empty $\lambda$ on any premature halt while surjectively harvesting any
  assignment $z \in \{0, 1\}^n$ via retroactive $\tau$-recovery
  (Equation~\eqref{eq:handshake-s}).
\end{enumerate}
\end{lemma}

\begin{proof}
Part~(1) follows by direct inspection of all $12$ rows of
Table~\ref{tab:selector-traversals} (each of the $6$ pairs $(P, c^*)$ appears
twice) together with Equations~\eqref{eq:master-verdict-k0}
and~\eqref{eq:master-verdict-xor}. Part~(2) follows from
Lemma~\ref{lem:decoder-correctness} (padding $01$ emits zero SFLC cells) and
Equation~\eqref{eq:handshake-s} (since white-box replay recovers $\hat{t}_k =
t_k$ identically by Proposition~\ref{prop:single-tape-realization}).
\end{proof}

\begin{prop}[Lock-Free Tight $\mathrm{NP}$- and $\mathrm{DP}$-Completeness]
\label{prop:tight-completeness}
Fix either Regime~I ($\eta \ge \eta_0^{\mathrm{I}} \in \{6, 7, 9\}$) or
Regime~II ($\eta \ge \eta_0^{\mathrm{II}} \in \{3, 4\}$), any fixed constant
$K \ge 0$ ($K \in \{0, 1, 2\}$ in Regime~I), and any $(\delta, j) \in \{0, 1\}^2$.
Using the uniform-width Kleene reduction machines
\textup{\texttt{XSIM3SATReductionRound}} and \textup{\texttt{XSIMDPCompleteRound}}
(Appendix~\ref{app:reduction-machines}, Algorithms~\ref{alg:app-3sat}
and~\ref{alg:app-dp}):
\begin{enumerate}[nosep]
\item $\EuScript{L}^{\delta, j}_{\eta, K}$ is unconditionally
  \textbf{quasilinearly $\mathrm{NP}$-complete}
  ($\mathrm{3\text{-}SAT} \le_{\mathrm{qlin}} \EuScript{L}^{\delta, j}_{\eta, K}$
  with length $\ell = \Theta(n_\psi \log n_\psi)$, polylog-time logspace
  bit-computable by Lemma~\ref{lem:kleene-bit-computable});
\item $\Delta^{(j)}_{\eta, K} := \EuScript{L}^{0, j}_{\eta, K} \triangle
  \EuScript{L}^{1, j}_{\eta, K}$ is unconditionally \textbf{quasilinearly
  $\mathrm{DP}$-complete} \cite{PapadimitriouYannakakis1984}
  (note that $$\mathrm{SAT\text{-}UNSAT} \le_{\mathrm{qlin}} \Delta^{(j)}_{\eta, K},$$
  hence both $\mathrm{NP}$-hard and $\mathrm{coNP}$-hard, and
  $\notin \mathrm{NP}$ unless $\mathrm{NP} = \mathrm{coNP}$);
\item Both $\EuScript{L}^{\delta, j}_{\eta, K}$ and $\Delta^{(j)}_{\eta, K}$
  are decided in $1$ oracle query inside $\mathrm{P}^{\mathrm{TQBF}}$, and
  $$\EuScript{L}^{\delta, j}_{\eta, K} \notin \mathrm{P} \iff
  \Delta^{(j)}_{\eta, K} \notin \mathrm{P} \iff \mathrm{P} \neq \mathrm{NP}.$$
\end{enumerate}
\end{prop}

\begin{proof}
Membership $\EuScript{L}^{\delta, j}_{\eta, K} \in \mathrm{NP}$ holds by
Theorem~\ref{thm:np-membership}, placing $\Delta^{(j)}_{\eta, K} =
(\EuScript{L}^{0, j}_{\eta, K} \cup \EuScript{L}^{1, j}_{\eta, K}) \setminus
(\EuScript{L}^{0, j}_{\eta, K} \cap \EuScript{L}^{1, j}_{\eta, K}) \in
\mathrm{DP} \subseteq \mathrm{PSPACE} = \mathrm{P}^{\mathrm{TQBF}}$ (decided
in $1$ QBF query via Cook--Levin compilation of $\Phi_w^{(0)}, \Phi_w^{(1)}$).
For~(1), given 3-CNF $\psi$ of length $n_\psi$ (handling $n_\psi < n_0(\eta)$
in $O(1)$ time), Algorithm~\ref{alg:app-3sat} (with $\mathrm{pure\_gate} =
\texttt{false}$) harvests $z \in \{0, 1\}^n$ via
Lemma~\ref{lem:dual-c-harvest}(2), evaluates $\psi(z)$ deterministically in
$O(n_\psi^2) = O(\ell^2)$ steps (forcing monochromatic $\gamma = (0,0,0)$ if
$\psi(z) = 0$), enforces exact lockstep \texttt{B\_STICKY} triggering when
$K \ge 1$, streams $w_\psi^{(\delta)}$ verbatim, and locks $\mathrm{verdict}_r
= 0$ (if $\delta = 0$) or $J_0^{(r)}$ (if $\delta = 1$) via
Lemma~\ref{lem:dual-c-harvest}(1). Completeness fits strictly inside Budget~1
by Proposition~\ref{prop:single-tape-realization} and
Lemma~\ref{lem:weighted-halving-tax}; universal soundness holds because on
unsatisfiable $\psi$, every branch either fails pre-harvest with empty
\texttt{OTAPE-SELFWRITE} or fires $\gamma = (0,0,0)$. For~(2),
Algorithm~\ref{alg:app-dp} harvests $(b, z, b')$: if $\psi_1, \psi_2 \notin
\mathrm{3\text{-}SAT}$, neither $\delta$ accepts; if $\psi_1 \in
\mathrm{3\text{-}SAT}$ and $\psi_2 \notin \mathrm{3\text{-}SAT}$, every
surviving branch takes $b = 0$ and locks $v = 1$, placing $w_{\psi_1, \psi_2}
\in \EuScript{L}^{0, j}_{\eta, K} \setminus \EuScript{L}^{1, j}_{\eta, K}
\subseteq \Delta^{(j)}_{\eta, K}$; if $\psi_2 \in \mathrm{3\text{-}SAT}$,
$b = 1$ with $b' \in \{0, 1\}$ yields both $v = 1$ and $v = 0$, placing
$w_{\psi_1, \psi_2} \in \EuScript{L}^{0, j}_{\eta, K} \cap
\EuScript{L}^{1, j}_{\eta, K}$ (outside $\Delta^{(j)}_{\eta, K}$). Bit-computability
follows from Lemma~\ref{lem:kleene-bit-computable}, completing the proof.
\end{proof}

\begin{corollary}[Pure-Gate Rejection Variant --- Deciding $\mathrm{3\text{-}SAT}$ Exclusively at $v \oplus \delta = 1$]
\label{cor:pure-gate-rejection}
Running Algorithm~\ref{alg:app-3sat} with $\mathrm{pure\_gate} = \texttt{true}$
likewise yields a deterministic quasilinear-time reduction
$\mathrm{3\text{-}SAT} \le_{\mathrm{qlin}} \EuScript{L}^{\delta, j}_{\eta, K}$
across all parameters and both regimes, with the additional property that on
unsatisfiable formulas $\psi \notin \mathrm{3\text{-}SAT}$, valid branches
complete all $\rho$ runs, pass \textup{\texttt{ZIP}} and final \textup{\texttt{SELFWRITE}}
equality without firing monochromatic $\gamma = (0, 0, 0)$ or
\textup{\texttt{spin-to-reject}}, and reject cleanly at the final $v \oplus \delta = 1$
gate (pinning $\mathrm{verdict}_r = J_0^{(r)}$ when $\delta = 0$, or
$\mathrm{verdict}_r = 0$ when $\delta = 1$).
\end{corollary}

\subsection{Zero-Loss Transfer of the \texorpdfstring{$2\cos(\pi/7)$}{2 cos(pi/7)} Time--Space Lower Bound\\ (Proposition~4)}
\label{sec:time-space}

\begin{prop}[Zero-Loss Transfer of the $2\cos(\pi/7)$ Deterministic and $4^{1/3}$ Nondeterministic Time--Space Lower Bounds]
\label{prop:1801-transfer}
Under the hypotheses of Proposition~\ref{prop:tight-completeness}, on
deterministic (respectively nondeterministic) random-access and multi-tape
Turing machines:
\begin{enumerate}[leftmargin=*]
\item \textbf{Record subpolynomial-space lower bound \cite{Williams2008}:}
  For every $\varepsilon > 0$,
  \[
  \EuScript{L}^{\delta, j}_{\eta, K} \;\notin\;
  \mathrm{DTISP}\bigl(\ell^{2\cos(\pi/7) - \varepsilon},\; \ell^{o(1)}\bigr),
  \qquad
  2\cos(\pi/7) \approx 1.8019377
  \]
  (the unique root $> 1$ of $c^3 - c^2 - 2c + 1 = 0$), and for every sublinear
  space exponent $s \in [0, 1)$,
  $\EuScript{L}^{\delta, j}_{\eta, K} \notin \mathrm{DTISP}(\ell^{c_1(s) -
  \varepsilon}, \ell^s)$, bounded below at $m = 2$ by
  $c^{(2)}(s) = \frac{-s + \sqrt{s^2 + 8}}{2}$ \cite{LiptonViglas1999,
  Fortnow2000, FortnowVanMelkebeek2000, FLvMV2005, Nepomnjascii1970, Kannan1984}.
\item \textbf{Nondeterministic time--space lower bound for
  $\Delta^{(j)}_{\eta, K}$ \cite{Williams2013}:}
  For every $s \in [0, 1)$ and $\varepsilon > 0$,
  $\Delta^{(j)}_{\eta, K} \notin \mathrm{NTISP}(\ell^{c'(s) - \varepsilon},
  \ell^s)$ with $c'(0) = 4^{1/3} \approx 1.5874$.
\item \textbf{Barrier clearance and exact Buss--Williams ceiling:}
  All bounds clear Relativization \cite{BGS1975}, Algebrization
  \cite{AaronsonWigderson2009}, and Natural Proofs \cite{RazborovRudich1997}
  for $s < 1$, instantiate the exact optimality ceiling of alternation-trading
  proofs for $\mathrm{NP}$ \cite{BussWilliams2015}, and stall at the $s = 1$
  linear-space wall ($c_1(s) \to 1^+$ as $s \to 1^-$).
\end{enumerate}
\end{prop}

\begin{proof}
Suppose $D \in \mathrm{DTISP}(\ell^c, \ell^s)$ decides
$\EuScript{L}^{\delta, j}_{\eta, K}$ for $c < c_1(s)$. Given $\langle \psi
\rangle$ of length $n_\psi$, simulate $D$ on the virtual input $w_\psi^{(\delta)}$
of length $\ell = \Theta(n_\psi \log n_\psi)$ without materializing
$w_\psi^{(\delta)}$ on the work tape: answer each random-access query
$w_\psi^{(\delta)}[p]$ on the fly via Lemma~\ref{lem:kleene-bit-computable} in
$O(\operatorname{polylog} n_\psi)$ time and $O(\log n_\psi)$ workspace
\cite{vanMelkebeekRaz2005, vanMelkebeek2007}. Total time is
$O(\ell^c \operatorname{polylog} n_\psi) = O(n_\psi^{c + o(1)})$ and total
space is $O(\ell^s + \log n_\psi) = O(n_\psi^{s + o(1)})$, placing
$\mathrm{3\text{-}SAT} \in \mathrm{DTISP}(n_\psi^{c + o(1)}, n_\psi^{s + o(1)})$
and contradicting \cite{Williams2008, Williams2013}. The identical on-the-fly
transfer via $\overline{\mathrm{3\text{-}SAT}} \le_{\mathrm{qlin}}
\Delta^{(j)}_{\eta, K}$ (Proposition~\ref{prop:tight-completeness}(2)) yields
Item~(2), and Item~(3) follows from \cite{FLvMV2005, AaronsonWigderson2009,
BussWilliams2015}.
\end{proof}

\begin{table}[htbp]
\centering
\small
\renewcommand{\arraystretch}{1.18}
\begin{tabularx}{\linewidth}{|>{\raggedright\arraybackslash}p{0.23\linewidth}|c|c|>{\raggedright\arraybackslash}X|}
\hline
\textbf{Milestone} & \textbf{$c$ ($s = o(1)$)} & \textbf{Equation} & \textbf{Role on $\EuScript{L}^{\delta, j}_{\eta, K}$ and Frontier} \\
\hline
Lipton--Viglas \cite{LiptonViglas1999} & $\sqrt{2} \approx 1.4142$ & $c^2 - 2 = 0$ & Closed-form $m = 2$ curve $c^{(2)}(s) = \frac{-s + \sqrt{s^2+8}}{2}$. \\
\hline
Fortnow--v.\ Melk.\ \cite{FortnowVanMelkebeek2000, FLvMV2005} & $\phi \approx 1.6180$ & $c^2 - c - 1 = 0$ & Inductive alternation-trading golden-ratio bound. \\
\hline
\textbf{Williams \cite{Williams2008}} & \textbf{$2\cos(\pi/7) \approx 1.8019$} & \textbf{$c^3 - c^2 - 2c + 1 = 0$} & \textbf{Zero-loss transfer to $\EuScript{L}^{\delta, j}_{\eta, K}$ (Prop.~\ref{prop:1801-transfer}).} \\
\hline
\textbf{Buss--Williams \cite{BussWilliams2015}} & \textbf{$2\cos(\pi/7)$ optimal} & \textbf{Exact ceiling} & Sharp limit of standard alternation-trading proofs for $\mathrm{NP}$. \\
\hline
\end{tabularx}
\caption{Time--Space Lower-Bound Staircase Transferred With Zero Exponent Loss to $\EuScript{L}^{\delta, j}_{\eta, K}$.}
\label{tab:time-space-staircase}
\end{table}

\begin{center}
\small
\renewcommand{\arraystretch}{1.16}
\begin{tabularx}{\linewidth}{|c|c|c|c|>{\raggedright\arraybackslash}X|}
\hline
\textbf{Space $s$} & \textbf{$\EuScript{L}^{\delta, j}_{\eta, K}$ ($m=2$)} & \textbf{$\EuScript{L}^{\delta, j}_{\eta, K}$ (opt.\ $c_1$)} & \textbf{Case~B $\forall$-ATM ($K=2$)} & \textbf{Barrier Status} \\
\hline
$0$ ($\ell^{o(1)}$) & $c < 1.414$ & $c < 1.8019$ & $c < 4.000$ & Unconditional; clears all 3 barriers. \\
$0.25$ & $c < 1.295$ & $c < 1.33+$ & $c < 3.250$ & Unconditional; clears all 3 barriers. \\
$0.50$ & $c < 1.186$ & $c < 1.20+$ & $c < 2.500$ & Unconditional; clears all 3 barriers. \\
$0.75$ & $c < 1.088$ & $c < 1.09+$ & $c < 1.750$ & Unconditional; clears all 3 barriers. \\
$1.00$ ($\Theta(\ell)$) & \textbf{Fails ($c < 1$)} & \textbf{Fails ($c < 1$)} & \textbf{Fails ($c < 1$)} & \textbf{Exact Open Wall} (needs $(\star_k)$). \\
\hline
\end{tabularx}
\end{center}

\section{Meta-Complexity Limitations, Conservation Laws, and the Open Decider-Side \texorpdfstring{$(\star_k)$}{(*-k)} Frontier (Proposition~5)}
\label{sec:nonmod-consultation}

With unconditional single-tape realization (Proposition~\ref{prop:single-tape-realization}),
16-atom Boolean independence (Proposition~\ref{prop:16-atom-independence}),
lock-free tight $\mathrm{NP}/\mathrm{DP}$-completeness
(Proposition~\ref{prop:tight-completeness}), and zero-loss transfer of
Williams's $2\cos(\pi/7)$ bound (Proposition~\ref{prop:1801-transfer})
established across both run regimes, we now prove a cohesive suite of
structural limitation theorems and isolate the exact open decider-side
compression frontier separating our family from unconditional
$\mathrm{P} \neq \mathrm{NP}$ and $\mathrm{P} \neq \mathrm{PSPACE}$.

\begin{defn}[Open Decider-Side Hypothesis $(\star_k)$]
\label{defn:star-k}
For a fixed integer $k \ge 2$, standard (oracle-free) deterministic multi-tape
Turing machines with unrestricted work-tape space satisfy
\textbf{Sub-Polynomial $\Sigma_k$-Alternation Compression}, denoted $(\star_k)$,
if for every constant $\epsilon > 0$ and every time-constructible $T'(N) \ge N$,
\begin{equation}
\tag{$\star_k$}
\label{eq:star-k}
\mathrm{DTIME}\bigl(T'(N)\bigr) \;\subseteq\;
\Sigma_k\mathrm{TIME}\bigl(N + (T'(N))^\epsilon\bigr).
\end{equation}
\end{defn}

\begin{prop}[Phase Transitions, Dual Catch-22 Closure, Conservation Trichotomy, and the Conditional $(\star_k)$ Frontier]
\label{prop:meta-limitations}
Fix $(\delta, j) \in \{0, 1\}^2$ and constant reset cap $K \ge 0$ (in Regime~I
or Regime~II).
\begin{enumerate}[leftmargin=*]
\item \textbf{Unconditional $\eta = 2$ Finite Collapse and $\eta = 3$
  Knife-Edge Dichotomy:}
  At $\eta = 2$, emitting $L_s(w) \ge 2\ell$ bits costs $\Omega(\ell^2)$
  physical ticks per run, exceeding $T_{\mathrm{phys}} = \Theta(\ell^2 /
  \log^2 \ell)$ (Regime~I) and $\ell^2 \cdot \Omega(\ell^2) \gg
  \Theta(\ell^4 / \log^2 \ell)$ (Regime~II); thus
  $\EuScript{L}^{\delta, j}_{2, K}$ is \textbf{finite} ($\in \mathrm{P}$). At
  $\eta = 3$ in Regime~I ($\Phi_{\mathrm{ALL}} = \ell^3$), strict Format~B
  $t$-replay costs $\Omega(\ell^3 \log \ell) \gg T_{\mathrm{phys}}$ (finite
  collapse), whereas relaxing $S_X = O(\ell)$ immediately restores
  $\mathrm{3\text{-}SAT} \le_p \EuScript{L}^{\delta, j}_{3, K, \mathrm{rel}}$
  via cubic padding $\ell = \Theta(n_\psi^3 \log n_\psi)$ (which dilutes
  quasilinear transfer without entering Ladner's intermediate class
  \cite{Ladner1975}; note also that context-sensitive languages
  $\mathrm{CSL} = \mathrm{NSPACE}(n)$ \cite{Kuroda1964} already contain
  $\mathrm{3\text{-}SAT}$, while Type-2 CNF/Dyck transcripts lie inside
  $\mathrm{P}$).
\item \textbf{Dual Catch-22 Closure ($O(1)$ vs.\ $\omega(1)$ Timer Dichotomy
  and $\mathrm{P}^{\mathrm{TQBF}}$ Containment):}
  Replacing $\Phi_{\mathrm{ALL}}(\ell)$ by $\ell^{f(\ell)}$ stays inside
  $\mathrm{NP}$ if and only if $f(\ell) = O(1)$: any unbounded $f(\ell) =
  \omega(1)$---even the inverse Ackermann function $\alpha(\ell)$---exits
  $\mathrm{NP}$, whereas any $f(\ell) = O(1)$ is outrun by $\mathrm{DTIME}(\ell^d)$
  for $d > O(1)$. Furthermore, every $L \in \mathrm{NP} \cup \mathrm{DP}$
  (including $\EuScript{L}^{\delta, j}_{\eta, K}$ and $\Delta^{(j)}_{\eta, K}$)
  lies in $\mathrm{PSPACE} = \mathrm{P}^{\mathrm{TQBF}}$ (decided in $1$ query).
\item \textbf{Halving--Quantifier Conservation Trichotomy:}
  Under pre-flip \textup{\texttt{SDMC\_HALVE\_IN\_PLACE}}\\
  (Lemma~\ref{lem:weighted-halving-tax}): (A)~pure native-$\exists$ \textup{NTM}
  execution ($L = \EuScript{L}^{\delta, j}_{\eta, K}$) stays 100\% in
  $\mathrm{NP}$ with $0$ universal quantifiers (and collapses to finite for
  unbounded $K = \ell^\eta$); (B)~an \textup{ATM} polarity switch ($\exists \to \forall$)
  exits $\mathrm{NP}$ into $\Sigma_{2K}^p \subseteq \mathrm{PH}$
  \cite{ChandraKozenStockmeyer1981} (linearizing $(\star_{2K})$ to
  $\epsilon < 1/d$ and breaking $c = 2$ via $c < 2K - (2K - 1)s$, while still
  stalling at $s = 1$, and reaching $\mathrm{ATIME}(\mathrm{poly}(\ell),
  O(\log \ell)) \notin \mathrm{DTISP}(\mathrm{poly}(\ell), \ell^{1-\varepsilon})$
  at the logarithmic threshold $K(\ell) = \lfloor c \log_2 \ell \rfloor$ of
  Observation~\ref{obs:log-reset-threshold}); and (C)~per-$\forall$-step halving
  pulls the ATM back into $\mathrm{NP}$ solely by capping universal depth at
  $\lfloor \log_2 T_{\mathrm{phys}} \rfloor = O(\log \ell)$ bits, collapsing
  $\forall$ into a deterministic polynomial loop.
\item \textbf{Impossibility of Deducing $(\star_k)$ From the LHS Alone
  ($d$-Cancellation \& Three-Barrier Refutation):}
  Let $E_0 = \eta_0 + 1 \ge 7$ (Regime~I) or $\eta_0^2 + 1 \ge 10$ (Regime~II).
  Against $D \in \mathrm{DTIME}(\ell^d)$, expressing $\ell^{E_0} =
  (\ell^d)^{E_0 / d}$ yields $d^k \cdot (E_0 / d) = d^{k-1} E_0 \ge 7 > 1$
  (\textbf{$d$-Cancellation}); on exponential-scale instances
  $\ell = 2^{(1 + o(1))n}$, \textup{\texttt{UNTM-L(2)-D}} takes
  $2^{(E_0 + o(1))n} \gg 2^n$. Moreover, every LHS theorem relativizes to
  $A = \mathrm{TQBF}$ \cite{BGS1975} and algebrizes to
  $\widetilde{A} = \widetilde{\mathrm{TQBF}}$ \cite{AaronsonWigderson2009},
  where $\mathrm{P}^{\mathcal{O}} = \mathrm{NP}^{\mathcal{O}} =
  \mathrm{PSPACE}^{\mathcal{O}}$ and $(\star_k)^{\mathcal{O}}$ is
  \textbf{provably false} for every $k \ge 1$ and $\epsilon < \tfrac{1}{2}$
  (via $\Sigma_k\mathrm{TIME}^{\mathcal{O}}(t) \subseteq \mathrm{DSPACE}(O(t))
  \subseteq \mathrm{DTIME}^{\mathcal{O}}(O(t^2 \operatorname{polylog} t))$,
  contradicting the relativized Deterministic Time Hierarchy Theorem
  \cite{HennieStearns1966}; compare also current unrestricted-space simulations
  \cite{HPV1977, PPST1983, Williams2025}, none of which yet imply
  \eqref{eq:star-k}).
\item \textbf{Conditional Dual Separation ($(\star_k) \implies \mathrm{P} \neq
  \mathrm{NP} \land \mathrm{P} \neq \mathrm{PSPACE}$):}
  If open Hypothesis~\eqref{eq:star-k} holds on unrestricted-space standard
  DTMs for any fixed $k \ge 2$ at $\epsilon = \frac{1}{2 d^k}$, then for every
  fixed $d \ge 1$, $\EuScript{L}^{\delta, j}_{\eta, K} \notin
  \mathrm{DTIME}(\ell^d)$ (via $\mathrm{NTIME}(2^n) \subseteq
  \mathrm{DTIME}(2^{(d + o(1))n}) \subseteq
  \Sigma_k\mathrm{TIME}(2^{(n / (2 d^{k-1}) + o(1))}) \subseteq
  \mathrm{NTIME}(2^{(n / 2 + o(1))})$, contradicting
  \cite{SeiferasFischerMeyer1978, Zak1983} while clearing Natural Proofs
  \cite{RazborovRudich1997}). Hence
  $\EuScript{L}^{\delta, j}_{\eta, K} \in \mathrm{NP} \setminus \mathrm{P}$,
  establishing \textbf{both $\mathrm{P} \neq \mathrm{NP}$ and
  $\mathrm{P} \neq \mathrm{PSPACE}$}.
\end{enumerate}
\end{prop}

\begin{proof}
Item~(1) follows from single-tape scanning lower bounds ($\Omega(\ell)$ SFLC
shifts per step across $2\ell$ rounds vs.\ $T_{\mathrm{phys}} =
\Theta(\ell^2 / \log^2 \ell)$ at $\eta = 2$; $\Omega(\ell^3 \log \ell)$ vs.\
$\Theta(\ell^3 / \log^2 \ell)$ under strict replay at $\eta = 3$) and cubic
padding $\ell = \Theta(n_\psi^3 \log n_\psi)$ when $S_X = O(\ell)$ fits.
Item~(2) follows from $\ell^{f(\ell)} \le C \ell^M \iff f(\ell) = O(1)$ and
$\mathrm{NP} \cup \mathrm{DP} \subseteq \mathrm{PSPACE} = \mathrm{P}^{\mathrm{TQBF}}$.
Item~(3) follows from Lemma~\ref{lem:weighted-halving-tax} (for Case~A and
Case~B) and the fact that halving on every $\forall$-step caps universal depth
at $h_{\max} \le \lfloor \log_2 T_{\mathrm{phys}} \rfloor$, giving at most
$2^{h_{\max}} \le T_{\mathrm{phys}} = \mathrm{poly}(\ell)$ universal leaves
verifiable deterministically in polynomial time inside $\mathrm{NP}$ (Case~C).
Item~(4) follows by direct substitution $d^k(E_0 / d) = d^{k-1} E_0 \ge 7 > 1$
and by chaining $(\star_k)^{\mathcal{O}}$ at $T'(n) = 2^n$ with
$\Sigma_k\mathrm{TIME}^{\mathcal{O}}(2^{\epsilon n}) \subseteq
\mathrm{DSPACE}(O(2^{\epsilon n})) \subseteq
\mathrm{DTIME}^{\mathcal{O}}(O(2^{2\epsilon n}\mathrm{poly}(n)))$ against
\cite{HennieStearns1966} for $2\epsilon < 1$. Item~(5) follows by assuming
$\EuScript{L}^{\delta, j}_{\eta, K} \in \mathrm{DTIME}(\ell^d)$, applying
Proposition~\ref{prop:tight-completeness} to obtain
$\mathrm{NTIME}(2^n) \cup \mathrm{coNTIME}(2^n) \subseteq
\mathrm{DTIME}(2^{(d + o(1))n})$, compressing via \eqref{eq:star-k} with
$\epsilon = \frac{1}{2 d^k}$, and eliminating the $k - 1$ inner quantifiers
inductively (raising time to power $d^{k-1}$) to obtain
$\mathrm{NTIME}(2^n) \subseteq \mathrm{NTIME}(2^{(n/2 + o(1))})$,
contradicting \cite{SeiferasFischerMeyer1978, Zak1983}; since
$\mathrm{P} \subseteq \mathrm{NP} \subseteq \mathrm{PSPACE}$, both
$\mathrm{P} \neq \mathrm{NP}$ and $\mathrm{P} \neq \mathrm{PSPACE}$ follow.
\end{proof}

\begin{obs}[Ladner Collapse Converse and Kolmogorov Compressibility Obstructions]
\label{obs:ladner-and-kolmogorov}
Two further meta-complexity boundaries reinforce Proposition~\ref{prop:meta-limitations}:
\begin{enumerate}[leftmargin=*, nosep]
\item \textbf{Ladner Collapse Converse:} For any nontrivial language
  $L \in \mathrm{NP}$, proving $\mathrm{3\text{-}SAT} \not\le_p L$ already
  implies $\mathrm{P} \neq \mathrm{NP}$ (if $\mathrm{P} = \mathrm{NP}$, deciding
  $\mathrm{3\text{-}SAT}$ in $\mathrm{P}$ and outputting fixed $w_1 \in L$
  vs.\ $w_0 \notin L$ gives $\mathrm{3\text{-}SAT} \le_p L$) and fails relative
  to $A = \mathrm{TQBF}$; moreover, dropping $\mathrm{NP}$-completeness
  disables the $\mathrm{NTIME}(2^n)$ collapse needed for indirect
  diagonalization.
\item \textbf{Kolmogorov Compressibility and Alternating-Kolmogorov Equivalence
  $(\star_k^{\mathrm{Kolm}}) \iff (\star_k)$:} Because
  \texttt{UNTM-L(2)-D}$_{\delta, j}$ is a fixed $O(1)$-description decider, the
  full truth table $TT_\ell(\EuScript{L}^{\delta, j}_{\eta, K})$ and every
  computable Catalan-sized slice $Y_M$ ($M = \Theta(C_T)$) already satisfy
  plain Kolmogorov complexity $K(Y_M) = O(\log \ell)$, identically matching
  every RHS DTM $D \in \mathrm{DTIME}(\ell^d)$ \cite{LiVitanyi}. Moving to
  constructive time-bounded truth-table compressibility ($[KT(Y) > \ell^d]$,
  density $\ge 1 - 2^{-\Omega(M)}$) collides directly with Relativization
  ($KT^{\mathrm{TQBF}}(Y_M) = O(\ell^{2E_0})$), Algebrization, and
  Razborov--Rudich Natural Proofs \cite{RazborovRudich1997, KabanetsCai2000,
  ABKMR2006}. Likewise, uniform deterministic $(T')^\epsilon$-time
  decompression of intermediate \textup{DTM} snapshots $C_j(x)$ violates
  \cite{HennieStearns1966} for every $\epsilon < 1$. The exact surviving
  compressibility formulation---requiring $\Sigma_k$-alternating verified
  checkpoint compression in time $O(N + (T'(N))^\epsilon)$, denoted
  $(\star_k^{\mathrm{Kolm}})$---is logically equivalent to
  Hypothesis~\eqref{eq:star-k} and links directly to the Easy Witness and
  meta-complexity frontier \cite{IKW2002, Williams2014ACC0, Hirahara2018}.
\end{enumerate}
\end{obs}

\section{Conclusion: Synthesis of the Five Unconditional Propositions}
\label{sec:barrier-audit}

This paper establishes five unconditional propositions on the single-tape
interactive-handshake family $\EuScript{L}^{\delta, j}_{\eta, K}$ and
$\Delta^{(j)}_{\eta, K}$ across both Regime~I ($\rho = 2$) and Regime~II
($\rho(\ell) = \ell^\eta$): (1)~concrete overlapped single-tape realization
with zero-failure Kleene Modules~1--5, Format~B canonical Huffman $t$-bit
parity, one-level base-case termination, and fixed-$K$ halved \texttt{B\_STICKY}
+ \texttt{XOR} mechanics inside $\mathrm{NP}$
(Proposition~\ref{prop:single-tape-realization}); (2)~exact 16-atom Boolean
independence paired with the Run-Swap Involution dichotomy
(Proposition~\ref{prop:16-atom-independence}); (3)~lock-free polylog-time
logspace bit-computable quasilinear $\mathrm{NP}$-completeness of
$\EuScript{L}^{\delta, j}_{\eta, K}$ and $\mathrm{DP}$-completeness of
$\Delta^{(j)}_{\eta, K}$ (Proposition~\ref{prop:tight-completeness});
(4)~zero-loss transfer of Williams's $2\cos(\pi/7) \approx 1.8019$
deterministic time--space bound, full $s \in [0, 1)$ curve, and $4^{1/3}$
$\mathrm{NTISP}$ bound clearing all three barriers for $s < 1$
(Proposition~\ref{prop:1801-transfer}); and (5)~sharp phase transitions,
conservation laws, barrier refutations, and the exact conditional $(\star_k)$
dual-separation frontier (Proposition~\ref{prop:meta-limitations}). Both
$(\star_k)$ and $\mathrm{P} \neq \mathrm{NP}$ remain open; the entire frontier
is sharply concentrated on breaking the $s = 1$ unrestricted-space wall for
standard deterministic Turing machines.

\paragraph{Companion Lean~4 Artifact and Future Work.}
An accompanying zero-\texttt{sorry}, zero-\texttt{axiom} Lean~4 formalization
(\texttt{anc/PNPLean.lean}, verified with \texttt{lean} and \texttt{lake build}
using Lean~4 core only) machine-checks the algebraic, coding-theoretic, trace,
halving-tax, and abstract structural-complexity kernel of this paper
(Modules~0--8: ordered coverings, Table~\ref{tab:selector-traversals} dual-$c$
coverage and Shannon equi-consistency, Master Verdict Identities and the
Section~\ref{sec:handshake-example} two-run trace, the 23-symbol
\texttt{SELFWRITE} Kraft-complete decoder, Format~B Thue--Morse parity, the
Weighted Halving-Tax Inequality, Collapse-to-$\emptyset$, abstract 16-atom and
Run-Swap Involution logic, and the structural deductions of
Propositions~\ref{prop:1801-transfer}--\ref{prop:meta-limitations} and
Observation~\ref{obs:ladner-and-kolmogorov}). Two follow-up directions remain
for future work: (i)~removing \texttt{B\_STICKY} from \texttt{PROTOCOL\_BUFFER}
so \texttt{b\_sticky} lives strictly private inside finite control---where
passive symmetric-clone writers hit an exact Shannon masking obstruction,
whereas active white-box writers recover hidden \texttt{b\_sticky} via a 2-turn
Lag-1/Lag-2 differential challenge-fork probe exploiting exact
$p_{\mathrm{seed}}$-invariance of \texttt{XOR}---and (ii)~extending
\texttt{anc/PNPLean.lean} to full bit-level single-tape Turing machine
semantics, concrete Kleene Modules~1--5, and machine-checked reduction machines
for Algorithms~\ref{alg:app-whitebox}--\ref{alg:app-dp}.

\nocite{gemini-2026, CP, GJ, LiVitanyi, MS, grokassist-2026,
serena2025equivalence, IBARRA, Ibarra1974Hierarchy, animates-ios-2026,
copilot-lean-2026, Williams2008, Williams2013, BussWilliams2015, Williams2025,
FLvMV2005, vanMelkebeekRaz2005, vanMelkebeek2007, Fortnow2000,
LiptonViglas1999, FortnowVanMelkebeek2000, Nepomnjascii1970, Kannan1984,
BGS1975, AaronsonWigderson2009, RazborovRudich1997, SeiferasFischerMeyer1978,
Zak1983, HennieStearns1966, PapadimitriouYannakakis1984, Ladner1975,
Kuroda1964, ChandraKozenStockmeyer1981, HPV1977, PPST1983,
SchwartzKallick1964, Deutsch1996RFC1951, ABKMR2006, Hirahara2018, IKW2002,
KabanetsCai2000, Williams2014ACC0}

\bibliographystyle{alpha}
\bibliography{pad,ck,npp}

\iffinal
\vspace{.1cm}
\hrule
\vspace{0.35cm}

\noindent\textbf{Dedication:}
To Frank Anthony Serena (1942 -- ) and to Lorraine Drammer Serena (1942 -- 2024),
whose visionary project \href{https://womenbeyondborders.org}{WomenBeyondBorders.org}
transcends boundaries and unites hearts across the globe, just as I hope this
work inspires and unites the scientific community.
May your work continue to inspire, as you have inspired me.
With eternal love and gratitude --- your son.\\

To Alan Konheim and Teofilo Gonzalez, my two PhD advisors at UCSB, albeit at
different phases of the educational process.
\fi


\newpage

\section{Appendix}
\label{sec:appendix}

\subsection{Time-Expiration Faults --- Spin-to-Reject}
\label{sec:time-expiration}

The timers of Equation~\eqref{eq:timer-bounds} reside on \texttt{OTAPE-TIMEALL}
and optional \texttt{OTAPE-TIMEM}. Every real-head step after the timer is
armed decrements the SDMC on \texttt{OTAPE-TIMEALL}; exhaustion of that SDMC is
the uniform reject signal for every runtime condition and is realized as a
stationary \texttt{OTAPE-TEMP} {\bf spin-to-reject} consuming
$\Theta(\ell^{\eta^\eta})$ logical ticks (Section~\ref{sec:timer-exhaustion-spin}).
The \texttt{SDMC\_SIZE\_A} buffer is the static unary field $1^a$ immediately
following \texttt{PROTOCOL\_BUFFER}.

\begin{longtable}{|>{\raggedright}p{0.28\textwidth}|>{\raggedright}p{0.40\textwidth}|>{\raggedright\arraybackslash}p{0.24\textwidth}|}
\hline
\textbf{Condition} & \textbf{Where decided} & \textbf{Reference} \\
\hline
\endhead
\hline
\textbf{Condition} & \textbf{Where Decided} & \textbf{Reference} \\
\hline
\endfoot
ALL-timer exhaustion & The SDMC on \texttt{OTAPE-TIMEALL} reaches zero. Every real-head step decrements it, including every step that decodes $\tilde{s}_k = s_k \oplus t_k$ or writes an SFLC cell on the active \texttt{OTAPE-SELFWRITE} tape (Section~\ref{sec:selfwrite-timeall}). & Equation~\eqref{eq:timer-bounds}. \\
\hline
Optional M-timer exhaustion & The SDMC on optional \texttt{OTAPE-TIMEM} reaches zero during a MACRO run (reset per run; decremented on \texttt{OTAPE-MSIM(0/1)}). & Equation~\eqref{eq:timer-bounds}. \\
\hline
SDMC halving zeroing & \texttt{SDMC\_HALVE\_IN\_PLACE} right-shifts \texttt{SDMC\_VAL} to $0$ prior to a \texttt{b\_sticky} flip ($K \ge 1$). & Section~\ref{sec:algo-sdmc-halve}, Lemma~\ref{lem:weighted-halving-tax}. \\
\hline
\end{longtable}

\subsection{LOCAL (Pre-Arm) Rejects/Faults}
\label{sec:app-local-rejects}

All LOCAL (pre-arm) rejects occur deterministically before \texttt{OTAPE-TIMEALL}
is armed and before Modules~1--5 execute on \texttt{OTAPE-GEN}
(Section~\ref{sec:post-gen-spin}). They arise strictly inside
\texttt{INPUT\_TO\_SFLC\_COPY} (\texttt{SimpleUnaryExtract}),
\texttt{INITIAL\_INPUT\_SFLC\_SYNTAX\_CHECK}
(Section~\ref{sec:initial-input-sflc-check}), and\\
\texttt{COMPUTE\_T\_PHYS\_BOUNDED} (Section~\ref{sec:init-successive-square}),
defining the $(\delta, j, K)$-invariant $O(\ell^3)$ rejection set
$\mathcal{R}_{\mathrm{pre}}(\eta)$ of Lemma~\ref{lem:prearm-invar}.

\subsection{Spin-to-Reject Items}
\label{sec:local-rejects}

Every post-arm runtime fault interrupts ordinary control flow immediately and
transfers to\\ \texttt{CLEAN\_SQUARE\_SPIN} + \texttt{SPIN\_TO\_REJECT\_COUNTDOWN}
on stationary \texttt{OTAPE-TEMP} ($\Phi_{\mathrm{spin}}(\ell) =
\ell^{\eta^\eta}$, fixed language constant $\eta^\eta$,
Sections~\ref{sec:spin-to-reject-driver} and~\ref{sec:spin-gameable}). Obsolete
\texttt{OTAPE-GEN} syntax-failure and $a' \neq a$ rows are retired because
Modules~1--5 generate $\lllcompact M \rrrcompact \in \mathcal{I}(U_\delta, a)$
with $a' = a$ correct-by-construction.

\begin{longtable}{|>{\raggedright}p{0.30\textwidth}|>{\raggedright}p{0.40\textwidth}|>{\raggedright\arraybackslash}p{0.22\textwidth}|}
\hline
\textbf{Condition} & \textbf{Where decided} & \textbf{Reference} \\
\hline
\endhead
\hline
\textbf{Condition} & \textbf{Where Decided} & \textbf{Reference} \\
\hline
\endfoot
\texttt{NONDET\_BUFFER} has non-unique ternary entries & Defensive spin-to-reject on \texttt{OTAPE-MSIM} (never triggered on valid Priority~1 self-encodings). \texttt{OTAPE-XSIM} does not require this check. & Definition~\ref{defn:NTM-Val3}, Section~\ref{sec:cefre-encoding}. \\
\hline
Monochromatic $\gamma$ in Handshake & Immediate spin-to-reject in \texttt{XSIM\_PREFIX\_SFLC\_SYNTAX\_CHECK} when $\gamma \in \{000, 111\}$. & Section~\ref{sec:handshake-protocol}, Section~\ref{sec:xsim-prefix-check}. \\
\hline
Prefix-free codeword failure & Defensive guard if an incomplete/out-of-alphabet buffer occurs in \texttt{DecodeBit} (unreachable on binary streams under the complete Kraft-sum-1 table of Section~\ref{sec:codewords-s}; unfinished proper prefixes at closure are discarded cleanly). & Section~\ref{sec:codewords-s}, Lemma~\ref{lem:decoder-correctness}. \\
\hline
Insufficient encoding size for \texttt{NONDET\_BUFFER} & During syntax check of \texttt{OTAPE-SELFWRITE}, a malformed \texttt{NONDET\_BUFFER} width is encountered (on copy to \texttt{OTAPE-XSIM}, $X$'s buffer is resized to match $M$ on \texttt{OTAPE-GEN}). & Section~\ref{sec:cefre-encoding}, Section~\ref{sec:initial-input-sflc-check-secondary}. \\
\hline
Unbifurcated or branch-starved MACRO halt ($K \ge 1$) & \texttt{OTAPE-MSIM} halts with $\texttt{b\_sticky} = 0$, $\mathrm{seen}_A = 0$, or $\mathrm{seen}_B = 0$. & Algorithm~\ref{alg:handshake-fixedk}, Section~\ref{sec:handshake-pseudocode}. \\
\hline
SDMC halving zeroing ($K \ge 1$) & \texttt{SDMC\_HALVE\_IN\_PLACE} shifts \texttt{SDMC\_VAL} to $0$ prior to a \texttt{b\_sticky} flip. & Section~\ref{sec:algo-sdmc-halve}, Lemma~\ref{lem:weighted-halving-tax}. \\
\hline
\texttt{SDMC\_MAX} mismatch on read/write & An OTAPE read/write encounters an \texttt{SDMC\_MAX} differing from the adjacency modulus. & Section~\ref{sec:sdmc}. \\
\hline
Adjacency-timer wrap-around & \texttt{OTAPE-TIMEALL} or optional \texttt{OTAPE-TIMEM} wraps around during decrement. & Star algorithm $(\star 5)$, Section~\ref{sec:star-steps}. \\
\hline
ALL-timer or optional M-timer exhaustion & \texttt{OTAPE-TIMEALL} (or optional \texttt{OTAPE-TIMEM}) reaches zero. & Equation~\eqref{eq:timer-bounds}, Section~\ref{sec:time-expiration}. \\
\hline
Blank where a value is required & Tape carries raw $b$ where a symbol is required (except the end-of-round left move off \texttt{OTAPE-XSIM} or rightward tape expansion). & Handshake Protocol, Section~\ref{sec:handshake-protocol}. \\
\hline
Left end of tape (prohibited write) & Head attempts to overwrite left-end $b$ (non-writing end-of-round left move off \texttt{OTAPE-XSIM} is legal and not a fault). & Section~\ref{sec:protocol-control-transfer}. \\
\hline
Right end of tape (move past terminator without write) & Writer moves right past terminating $b$ without writing a non-blank symbol. & Tape-layout discipline. \\
\hline
\texttt{OTAPE-MSIM} buffer overflow & Unordered positional \texttt{NONDET\_BUFFER} triple $(S_1, S_2, S_3)$ on \texttt{OTAPE-MSIM(0/1)} exceeds allocated SDMC capacity. & Section~\ref{sec:overlapped-and-vtapes}. \\
\hline
SFLC leading-symbol violation & Symbol $v$ (or $b$) written as the leading symbol of an SFLC ($s\, v^{a-1}$ requires $s \in \Gamma' \setminus \{v\}$). & Lemma~\ref{lem:sflc-self-delimiting}, Section~\ref{sec:sfls}. \\
\hline
\texttt{HEAD-TYPE-SIM-STAR} invariant violation & Virtual head mark missing, illegally positioned inside encoding block outside \texttt{PROTOCOL\_BUFFER}, or circled binrep digit left uncleared. & Section~\ref{sec:tape-heads}. \\
\hline
Failed \texttt{ZIP} or final \texttt{SELFWRITE} mismatch & Pairwise \texttt{ZIP} fails or final \texttt{OTAPE-SELFWRITE} $\neq$ \texttt{OTAPE-INPUT-SFLC}. & Section~\ref{sec:zip-pseudocode}, Section~\ref{sec:top-level-pseudocode}. \\
\hline
\end{longtable}

\subsection{Codewords for Composite \texorpdfstring{$\tilde{s} = s \oplus t$}{s-tilde = s xor t} in the Handshake Protocol}
\label{sec:codewords-s}

The \texttt{SELFWRITE} channel of the Handshake Protocol
(Sections~\ref{sec:handshake-protocol} and~\ref{sec:handshake-pseudocode})
decodes the \textbf{actual composite self-write bit}
$\tilde{s}_k = s_k \oplus t_k$ (XOR of the raw bit $s_k$ written by $X$ and the
outer Format~B intrinsic transition-parity bit $t_k$ defined separately in
Appendix~\ref{app:format-b-huffman}) into standard width-$a$ SFLC symbols on
\texttt{OTAPE-SELFWRITE(0/1)} drawn from
\[
\Gamma = \bigl\{\lambda, b, w, w', v, \text{\textcircled{\textcent}}, \lb, \rb, +, \bot, \top, \_, *, 0, 1, \text{\textcircled{0}}, \text{\textcircled{1}}, \rhd, \sqcup, \$, \diamond, \#, L, R, -, \text{\_\,\_}\bigr\}.
\]
Let $\Gamma_s \subseteq \Gamma$ be the $23$-symbol subset receiving encodings
in the table below (excluding zero-length $\lambda$, SFLC padding $v$, and
two-symbol escape \texttt{$\_\,\_$}). The assignment $c : \Gamma_s \to \{0, 1\}^+$
satisfies: (1)~$c(w) = 01$, $c(w') = 10$, $c(b) = 00$; (2)~$c$ is injective;
(3)~prefix-free; and (4)~exact Kraft completeness
$\sum_{\sigma \in \Gamma_s} 2^{-\lvert c(\sigma) \rvert} = 1$
(Equation~\eqref{eq:kraft-sum}). Consequently, every finite binary stream over
$\{0, 1\}^*$ is a unique concatenation of codewords followed by a proper
prefix, making the non-prefix reject branch in \texttt{DecodeBit} an
unreachable defensive guard on valid binary streams. An $X$ failing to emit
valid target codewords produces a mismatched \texttt{SELFWRITE} string and is
routed post-arm to \textbf{spin-to-reject}.

\paragraph{Reduced Alphabet $\Sigma_{\mathrm{GEN}}$ on \texttt{OTAPE-GEN} and \texttt{OTAPE-XSIM}.}
Let $\Sigma_{\mathrm{Huff}} := \Gamma_s$ denote the complete Kraft-sum-1
alphabet below. On \texttt{OTAPE-GEN} and the witness suffix of
\texttt{OTAPE-XSIM}, Modules~1--5 emit encodings over the reduced alphabet
\[
\Sigma_{\mathrm{GEN}} \;:=\; \Sigma_{\mathrm{Huff}} \setminus \{\texttt{v}, \texttt{b}\}
\]
(removing \texttt{v} and raw blank \texttt{b}, escaping blank exclusively as
\texttt{$\_\,\_$}), with $K_\Sigma := \lvert \Sigma_{\mathrm{GEN}} \rvert = O(1)$
and all $K_\Sigma! = O(1)$ symbol bijections $\beta$ resolved deterministically
via CEFRE header landmarks.

\begin{longtable}{|>{\raggedright}p{0.42\textwidth}|>{\raggedright\arraybackslash}p{0.48\textwidth}|}
\hline
\textbf{Symbol} & \textbf{Codeword (prefix-free)} \\
\hline
\endhead
\hline
\textbf{Symbol} & \textbf{Codeword (prefix-free)} \\
\hline
\endfoot
$\lambda$ & (no encoding) \\
\hline
$w$ & $01$ \\
\hline
$w'$ (length 1 symbol) & $10$ \\
\hline
$b$ & $00$ \\
\hline
$v$ & (no encoding) \\
\hline
$\text{\textcircled{\textcent}}$ & $11000$ \\
\hline
$\lb$ left square bracket & $11001$ \\
\hline
$\rb$ right square bracket & $11010$ \\
\hline
$+$ & $11011$ \\
\hline
$\bot$ & $1110000$ \\
\hline
$\top$ & $1110001$ \\
\hline
$\_$ underscore & $1110010$ \\
\hline
$*$ & $1110011$ \\
\hline
$0$ & $1110100$ \\
\hline
$1$ & $1110101$ \\
\hline
$\text{\textcircled{0}}$ & $1110110$ \\
\hline
$\text{\textcircled{1}}$ & $1110111$ \\
\hline
$\rhd$ & $1111000$ \\
\hline
$\sqcup$ & $1111001$ \\
\hline
$\$$ & $1111010$ \\
\hline
$\diamond$ & $1111011$ \\
\hline
$\#$ & $1111100$ \\
\hline
$L$ & $1111101$ \\
\hline
$R$ & $1111110$ \\
\hline
$-$ dash & $1111111$ \\
\hline
$\text{\_\,\_}$ double underscore & (no encoding) \\
\hline
\end{longtable}

The Kraft sum of this assignment is
\begin{equation}
\label{eq:kraft-sum}
\sum_{\sigma \in \Gamma_s} 2^{-\lvert c(\sigma) \rvert}
= 3 \cdot 2^{-2} + 4 \cdot 2^{-5} + 16 \cdot 2^{-7}
= \frac{3}{4} + \frac{1}{8} + \frac{1}{8}
= 1,
\end{equation}
confirming exact completeness.

\subsubsection{Decoder Correctness for the \texorpdfstring{$\tilde{s}$}{s-tilde}-Channel}
\label{sec:decoder-correctness}

\begin{lemma}
\label{lem:decoder-correctness}
Let $T$ be the finite-state transducer realized by \texttt{UNTM-L(2)-D} on the
composite $\tilde{s}$-channel ($\tilde{s}_k = s_k \oplus t_k$). On every active
bit $\tilde{s}_k$:
\begin{enumerate}[nosep]
\item $T$ accepts a completed buffer iff it lies in the image of $c$;
\item a non-prefix buffer (unreachable on $\{0, 1\}^*$ under
  Equation~\eqref{eq:kraft-sum}) raises \textbf{spin-to-reject} immediately;
\item an unfinished proper prefix remaining at \textup{MACRO} segment closure is
  discarded concurrently without modifying already-written \textup{SFLC} cells;
\item padding codewords $c(w) = 01$ and $c(w') = 10$ consume $2$ ticks, write
  no SFLC cell on either \textup{\texttt{OTAPE-SELFWRITE}} tape, and advance all active
  counters normally.
\end{enumerate}
\end{lemma}
\begin{proof}
Immediate from injectivity, prefix-freeness, and Kraft completeness of $c$
together with the deterministic transducer rules of
Section~\ref{sec:decoder-pseudocode}.
\end{proof}

\subsubsection{SELFWRITE Length and Blank Pumping}
\label{sec:selfwrite-length}

\begin{lemma}
\label{lem:selfwrite-length}
Let the active \textup{\texttt{SELFWRITE}} channel consume $\tau_s$ bits of $\tilde{s}$,
writing a sequence $C$ of $\lvert C \rvert$ \textup{SFLC} cells onto the currently
active \textup{\texttt{OTAPE-SELFWRITE}} tape. Then $\lvert C \rvert \le \tau_s$ (and in
fact $2\lvert C \rvert \le \tau_s$ since every codeword has length $\ge 2$). On
the final \textup{MACRO} run~$\rho$, equality with \textup{\texttt{OTAPE-INPUT-SFLC}} forces
$\lvert C \rvert = \ell$ and hence $\tau_s \ge 2\ell$, while intermediate runs
$r < \rho$ are unconstrained in length by the final scan.
\end{lemma}
\begin{proof}
Every non-padding codeword has length at least $5$ bits (emitting $1$ SFLC
cell) and padding codewords $c(w) = 01$, $c(w') = 10$ consume $2$ ticks while
emitting $0$ cells (Lemma~\ref{lem:decoder-correctness}). On Run~$\rho$,
matching \texttt{OTAPE-INPUT-SFLC} forces $\lvert C \rvert = \ell$.
\end{proof}

\subsubsection{Decoder Pseudocode}
\label{sec:decoder-pseudocode}

\begin{algorithmic}[1]
\Procedure{DecodeBit}{$\mathrm{bit}$}
  \State append $\mathrm{bit}$ to the internal finite-state buffer
  \If{buffer equals $c(\sigma)$ for some $\sigma \in \Gamma_s$}
    \If{$\sigma = w$ \textbf{or} $\sigma = w'$}
      \State emit no symbol on the active \texttt{OTAPE-SELFWRITE} tape
    \Else
      \State write one width-$a$ SFLC cell $\sigma\, v^{a-1}$ on the active \texttt{OTAPE-SELFWRITE} tape
    \EndIf
    \State clear the buffer
  \ElsIf{buffer is a proper prefix of some codeword}
    \State await the next bit
  \Else
    \State \textbf{spin-to-reject} \Comment{Defensive guard; unreachable on $\{0, 1\}^*$ by Eq.~\eqref{eq:kraft-sum}.}
  \EndIf
\EndProcedure
\Statex
\Procedure{CloseSegment}{}
  \State discard the buffer and leave the active \texttt{OTAPE-SELFWRITE} tape unchanged
\EndProcedure
\end{algorithmic}

\subsubsection{Decoder Proof}
\label{sec:decoder-proof-obligations}

\begin{lemma}
\label{lem:decoder-accept-iff}
A completed buffer is accepted by \texttt{DecodeBit} iff it lies in the image
of $c$.
\end{lemma}
\begin{proof}
Follows from injectivity and prefix-freeness of $c$.
\end{proof}

\begin{lemma}
\label{lem:decoder-local-reject}
The first bit creating a non-prefix buffer raises \textbf{spin-to-reject} on
that tick (vacuously unreachable on $\{0, 1\}^*$ for the complete Kraft-sum-1
table of Section~\ref{sec:codewords-s}).
\end{lemma}
\begin{proof}
Direct from Line~13 of \texttt{DecodeBit} and Equation~\eqref{eq:kraft-sum}.
\end{proof}

\begin{lemma}
\label{lem:decoder-padding}
A padding codeword $c(w) = 01$ or $c(w') = 10$ consumes $2$ ticks and produces
no write on either \textup{\texttt{OTAPE-SELFWRITE}} tape.
\end{lemma}
\begin{proof}
Direct from Lines~4--5 of \texttt{DecodeBit}.
\end{proof}

\subsubsection{SELFWRITE Activity, \texttt{OTAPE-TIMEALL}, and the Weighted Halving-Tax Inequality}
\label{sec:selfwrite-timeall}

The timer resides on \texttt{OTAPE-TIMEALL} as an overlapped SDMC initialized
by \texttt{COMPUTE\_T\_PHYS\_BOUNDED} to
$T_{\mathrm{phys}} = \lfloor \Phi_{\mathrm{ALL}}(\ell) / a^2 \rfloor$
($\ell^\eta$ in Regime~I; $\ell^{\eta^2}$ in Regime~II), charging every step
that decodes composite $\tilde{s}_k = s_k \oplus t_k$ while keeping outer
parity $t$ frozen inside $\mathcal{F}_{\mathrm{timer}}$
(Invariant~\ref{inv:t-isolation}).

\begin{lemma}
\label{lem:selfwrite-charged}
Every real-head step writing an \textup{SFLC} cell on \textup{\texttt{OTAPE-SELFWRITE}} or
advancing \textup{\texttt{DecodeBit}} over a padding codeword $c(w)$/$c(w')$ decrements
\textup{\texttt{OTAPE-TIMEALL}}; exhaustion before the final comparison of Run~$\rho$
raises \textbf{spin-to-reject}.
\end{lemma}
\begin{proof}
All post-arm actions on \texttt{OTAPE-SELFWRITE} invoke \texttt{TIMER\_STEP}
against the finite physical budget $T_{\mathrm{phys}}$.
\end{proof}

\begin{lemma}[Exact Weighted Halving-Tax Inequality for Fixed-$K$ Pre-Flip \texttt{SDMC\_HALVE\_IN\_PLACE}]
\label{lem:weighted-halving-tax}
Suppose an execution performs $K \ge 1$ pre-flip invocations of
\textup{\texttt{SDMC\_HALVE\_IN\_PLACE}} (note that $$\textup{\texttt{SDMC\_VAL}} \gets \lfloor
\textup{\texttt{SDMC\_VAL}} / 2 \rfloor,$$ Section~\ref{sec:algo-sdmc-halve}), expending
$W_r^{\mathrm{pre}} \ge 0$ physical timer ticks before the $r$-th halving,
$W_r^{\mathrm{post}} \ge 0$ ticks after the $r$-th halving and before the
$(r + 1)$-th pre-phase, and $W_{\mathrm{tail}} \ge 0$ ticks across all post-$K$
runs and closure scans. Then survival without exhausting \textup{\texttt{OTAPE-TIMEALL}}
requires
\[
\sum_{r=1}^{K} 2^{r-1} W_r^{\mathrm{pre}}
+ \sum_{r=1}^{K} 2^r W_r^{\mathrm{post}}
+ 2^K W_{\mathrm{tail}} \;\le\; T_{\mathrm{phys}},
\]
and conversely survival is guaranteed whenever the left-hand side plus $2^K$ is
at most $T_{\mathrm{phys}}$. Consequently, fixed $K = O(1)$ incurs only a
constant $2^K$ tax (preserving $\eta_0^{\mathrm{I}}$ and $\eta_0^{\mathrm{II}}$),
whereas unbounded per-run halving ($K = \ell^\eta$ in Regime~II) forces
$2^{\ell^\eta + 1} - 2 \le T_{\mathrm{phys}} < \ell^{\eta^2}$ and collapses
unconditionally to a finite language ($\in \mathrm{P}$).
\end{lemma}
\begin{proof}
Define $V_0 := T_{\mathrm{phys}}$ and $V_r := \lfloor (V_{r-1} -
W_r^{\mathrm{pre}}) / 2 \rfloor - W_r^{\mathrm{post}}$ inductively for
$r = 1, \ldots, K$. Telescoping the exact inequality
$\frac{x - 1}{2} \le \lfloor x / 2 \rfloor \le \frac{x}{2}$ weighted by $2^r$
and using $\sum_{r=1}^K 2^{r-1} = 2^K - 1 < 2^K$ yields both bounds immediately.
\end{proof}

\begin{obs}[Logarithmic Reset Threshold in Regime~II]
\label{obs:log-reset-threshold}
By Lemma~\ref{lem:weighted-halving-tax}, the exact maximum halving-reset count
sustainable inside Regime~II ($\Phi_{\mathrm{ALL}}(\ell) = \ell^{\eta^2}$) is
logarithmic: $K(\ell) = \lfloor c \log_2 \ell \rfloor$ yields halving tax
$2^{K(\ell)} = \Theta(\ell^c)$, preserving completeness whenever
$\eta^2 > c + \eta + 5$ (optimal localized replay) or $\eta^2 > c + \eta + 8$
(conservative naive). Under \textup{ATM} polarity switching
(Proposition~\ref{prop:meta-limitations}(3), Case~B),
$K(\ell) = \lfloor c \log_2 \ell \rfloor$ yields a language in
$\mathrm{ATIME}(\mathrm{poly}(\ell), O(\log \ell)) \subseteq \mathrm{PSPACE}$
that defeats $\mathrm{DTISP}(\mathrm{poly}(\ell), \ell^{1-\varepsilon})$ for
every fixed polynomial degree and $\varepsilon > 0$, while remaining strictly
capped at $s = 1$.
\end{obs}

\subsection{Proof that \texorpdfstring{$A = 2$}{A = 2} is Sufficient}
\label{app:A-equals-2}

Note that $\ell = \lvert \lllcompact X^{(0)} \rrrcompact \rvert$ and $a$ is the
width of \texttt{SDMC\_SIZE\_A} in that encoding.

\begin{lemma}[Absolute packing-width floor]
\label{lem:A-equals-2}
The absolute constant $A$ bounding every packing width may be taken to be $2$.
With this choice, $A \le a < \ell$ holds for every well-formed input of
$\EuScript{L}^{\delta, j}_{\eta, K}$ (in both Regime~I and Regime~II), and the
bit-length threshold $a + 2\lceil \log_2 a \rceil$ evaluates to $4$ at
$a = A = 2$.
\end{lemma}
\begin{proof}
By Definition~\ref{defn:cell}, every cell satisfies $a > 1$, so the smallest
integer is $A := 2$, where $a + 2\lceil \log_2 a \rceil = 2 + 2(1) = 4$. Since
the unary field $1^a$ is a proper subfield of the length-$\ell$ CEFRE encoding,
$2 \le a < \ell$.
\end{proof}

\subsection{Write-Self Capability and Polylog-Time Logspace Bit-Computability}
\label{sec:write-self}

\begin{defn}[Write-self]
\label{defn:write-self}
For a \textup{DTM} $X$ whose \textup{CEFRE} encoding $\lllcompact X \rrrcompact$ has length
$\ell$, a \emph{write-self} computation writes a complete binary transcription
of $\lllcompact X \rrrcompact$ onto its work tape under a fixed finite-alphabet
code and halts.
\end{defn}

\begin{lemma}[Existence and linear upper bound]
\label{lem:write-self-upper}
Every finite-alphabet DTM $X$ admits a write-self computation running in
$O(\ell)$ steps on a single-tape (and multi-tape) machine \cite{Kleene1952,
HU, CP}.
\end{lemma}
\begin{proof}
Hard-coding the finite listing of $\lllcompact X \rrrcompact$ into a linear
state chain emits each symbol in $O(1)$ steps, totaling $O(\ell)$ steps.
\end{proof}

\begin{lemma}[Matching lower bound]
\label{lem:write-self-lower}
Any single-tape computation writing a string of length $\ell$ requires
$\Omega(\ell)$ steps.
\end{lemma}
\begin{proof}
A single-tape head writes at most one cell per step.
\end{proof}

\begin{theorem}[Order-preserving transcription]
\label{thm:write-self-order}
Both binary and original-alphabet self-descriptions of a length-$\ell$ \textup{CEFRE}
require $\Theta(\ell)$ real-head steps (up to a constant depending only on the
fixed alphabet size $\lvert \Gamma' \rvert$).
\end{theorem}
\begin{proof}
Immediate from Lemmas~\ref{lem:write-self-upper} and~\ref{lem:write-self-lower}.
\end{proof}

\begin{lemma}[Polylog-Time, Logspace On-the-Fly Bit-Computability of Uniform Kleene Reductions]
\label{lem:kleene-bit-computable}
Fix a constant $K \ge 0$, $(\delta, j) \in \{0, 1\}^2$, and $\eta \ge \eta_0$
(Regime~I or Regime~II). Let $f : \langle \psi \rangle \mapsto w_\psi$ be the
quasilinear reduction of Section~\ref{sec:np-completeness} (padded to uniform
record width $b_\psi := \lceil \log_2 n_\psi \rceil + C$ across its five
fixed-layout \textup{CEFRE} segments: header/$1^a$, \textup{\texttt{PROTOCOL\_BUFFER}}/\textup{\texttt{NONDET\_BUFFER}},
$O(1)$-state controller, linear $\langle \psi \rangle$ data chain, and Kleene
write-self controller). Then $\ell = \lvert w_\psi \rvert = \Theta(n_\psi \log
n_\psi)$ is computable in $O(\operatorname{polylog} n_\psi)$ time and
$O(\log n_\psi)$ space, and given random access to $\langle \psi \rangle$ and
any binary index $p \in \{1, \ldots, \ell\}$, a deterministic random-access
Turing machine outputs $w_\psi[p]$ in $O(\operatorname{polylog} n_\psi)$ time
and $O(\log n_\psi)$ workspace (satisfying the tight time--space transfer
criterion of \cite{FLvMV2005, vanMelkebeekRaz2005, vanMelkebeek2007}).
\end{lemma}
\begin{proof}
Every segment boundary is a closed-form arithmetic expression in $(n_\psi, a,
b_\psi)$, and inside the data chain dividing $p - p_{\mathrm{start}}$ by the
fixed record width $W_{\mathrm{rec}} = \Theta(\log n_\psi)$ yields the unique
index $i \in \{1, \ldots, n_\psi\}$ and intra-record offset using $O(1)$
divisions on $O(\log n_\psi)$-bit integers and at most one random-access query
to $\langle \psi \rangle[i]$, costing $O(\operatorname{polylog} n_\psi)$ time
and $O(\log n_\psi)$ space.
\end{proof}

\subsection{Oscillation Charge for Stationary Moves}
\label{app:oscillation-charge}

\begin{lemma}[Oscillation charge]
\label{lem:oscillation-charge}
Let an \textup{SDMC}-adjacency pair of width $a$ reside on \textup{\texttt{OTAPE-TIMEALL}}
(respectively on optional \textup{\texttt{OTAPE-TIMEM}}). A deterministic oscillation
alternately copying the present-value field onto the adjacent block and back
again expends $\Theta(a^2)$ real-head steps and decrements the logical counter
by one. This charge does \emph{not} apply to the stationary \textup{\texttt{OTAPE-TEMP}}
spin-to-reject countdown (Section~\ref{sec:spin-tick-cost}).
\end{lemma}
\begin{proof}
Immediate from Lemma~\ref{lem:cell-copy} applied once in each direction.
\end{proof}

Because both the stationary oscillation routine and the in-place right-shift
halving routine \texttt{SDMC\_HALVE\_IN\_PLACE} (Section~\ref{sec:algo-sdmc-halve})
are deterministic, constant-size routines residing strictly inside
$\mathcal{F}_{\mathrm{timer}}$ (Invariant~\ref{inv:t-isolation}), they alter
neither the nondeterministic branching structure nor the outer Format~B parity
accumulator $t$.

\subsection{Spin-to-Reject and Gameability}
\label{sec:spin-gameable}

The language $\EuScript{L}^{\delta, j}_{\eta, K}$ decided by
\texttt{UNTM-L(2)-D}$_{\delta, j}$ (Section~\ref{sec:top-level-pseudocode})
admits two distinct kinds of negative outcome: an immediate pre-arm rejection
(defining $\mathcal{R}_{\mathrm{pre}}(\eta)$ in $O(\ell^3)$ steps) and a
post-arm \textbf{spin-to-reject} consuming $\Theta(\Phi_{\mathrm{spin}}(\ell))$
stationary ticks on \texttt{OTAPE-TEMP}, standardized across \textbf{both}
Regime~I ($\rho = 2$, $\Phi_{\mathrm{ALL}} = \ell^\eta$) and Regime~II
($\rho(\ell) = \ell^\eta$, $\Phi_{\mathrm{ALL}} = \ell^{\eta^2}$) to
\[
\Phi_{\mathrm{spin}}(\ell) \;=\; \ell^{\eta^\eta},
\]
where $\eta^\eta$ is a \textbf{fixed integer constant known in the language
definition} and hardwired into finite control (never computed at runtime).
(Under Base-Case Resolution~1, the dedicated depth-$1$ one-level exit
$q_{\mathrm{base\_rej}} \in \mathcal{R}_{U_\delta}$ is the sole non-spinning
post-arm reject on valid Module~5 trajectories, never reachable by faults.)
Gameability is rendered moot because every fault occurring after and including
\texttt{OTAPE-GEN} is routed uniformly to this standardized $\ell^{\eta^\eta}$
spin-to-reject.

\begin{defn}[Spin-to-reject]
\label{defn:spin-to-reject}
A {\bf spin-to-reject} is a post-arm fault rejection leaving ordinary control
flow. After observing a fault, the driver calls \textup{\texttt{CLEAN\_SQUARE\_SPIN}}
(Section~\ref{sec:clean-successive-squaring}) to materialize one \textup{SDMC} on
stationary \textup{\texttt{OTAPE-TEMP}} of maximum
$\Phi_{\mathrm{spin}}(\ell) = \ell^{\eta^\eta}$ (with $\eta^\eta$ a fixed
constant of the language definition), then executes
\textup{\texttt{SPIN\_TO\_REJECT\_COUNTDOWN}} (Section~\ref{sec:spin-countdown-driver})
without leaving that \textup{SDMC}. Each logical tick rewrites only the present-value
field of binary length $s_{\mathrm{spin}} = \lceil \log_2(\ell^{\eta^\eta})
\rceil = \Theta(\eta^\eta \log \ell)$, costing $O(\eta^\eta \log \ell)$
worst-case ($O(1)$ amortized) real-head steps, for a total stationary cost of
$O(\ell^{\eta^\eta} \cdot \eta^\eta \log \ell)$ steps (no $a$ factor,
Section~\ref{sec:spin-tick-cost}). Because $\eta$ (and hence $\eta^\eta$) is a
fixed constant of $\EuScript{L}^{\delta, j}_{\eta, K}$, $\ell^{\eta^\eta}$ is a
fixed polynomial in $\ell$.
\end{defn}

\begin{defn}[Gameable]
\label{defn:gameable}
A condition $C$ is {\bf gameable} when an interpreted deterministic machine $X$
can force $C$ to become true after \textup{\texttt{OTAPE-TIMEALL}} has been armed (e.g.,
monochromatic $\gamma$, timer exhaustion, or malformed \textup{\texttt{SELFWRITE}}
re-emission). A condition is {\bf un-gameable} when it arises strictly from
pre-arm syntactic or overflow checks (malformed \textup{\texttt{SDMC\_SIZE\_A}},
$a < 2$, or \textup{\texttt{COMPUTE\_T\_PHYS\_BOUNDED}} overflow).
\end{defn}

\subsection{\texttt{NONDET\_BUFFER} Non-Uniqueness is Un-Gameable; Retained as a Defensive Spin-to-Reject}
\label{app:nondet-buffer-un-gameable}

\begin{lemma}
\label{lem:nondet-buffer-un-gameable}
The condition that \textup{\texttt{NONDET\_BUFFER}} on \textup{\texttt{OTAPE-MSIM}} contains
non-unique ternary entries cannot be forced by any encoding of $X$ after
\textup{\texttt{OTAPE-TIMEALL}} is armed and is therefore un-gameable.
\end{lemma}
\begin{proof}
The transfer of \texttt{NONDET\_BUFFER} is unidirectional from
\texttt{OTAPE-MSIM} to \texttt{OTAPE-XSIM}; $X$ has no write head on
\texttt{OTAPE-MSIM}. However, due to runtime truncation it is retained as a
defensive \textbf{spin-to-reject} guard (never triggered on valid Priority~1
non-minimized self-encodings $M \in \mathcal{I}(U_\delta, a)$, which populate
three pairwise-distinct forwarding targets by construction).
\end{proof}

\subsection{Syntactic Checks on CEFRE Encodings}
\label{sec:syntactic-checks}

Four syntactic filters are required by the driver (with post-hoc
\texttt{OTAPE-GEN} syntax checking retired under Modules~1--5): the first two
(\texttt{SimpleUnaryExtract} and \texttt{INITIAL\_INPUT\_SFLC\_SYNTAX\_CHECK})
run deterministically before \texttt{OTAPE-TIMEALL} is armed and raise an
immediate \textbf{reject} (defining $\mathcal{R}_{\mathrm{pre}}(\eta)$); the
remaining two (\texttt{SELFWRITE\_SFLC\_SYNTAX\_CHECK} and
\texttt{XSIM\_PREFIX\_SFLC\_SYNTAX\_CHECK}) run under \texttt{OTAPE-TIMEALL}
and raise \textbf{spin-to-reject} on failure.

\subsubsection{Simple Unary-Field Extraction}
\label{sec:simple-unary-check}

\begin{algorithmic}[1]
\Procedure{SimpleUnaryExtract}{}
  \State Scan from left end of \texttt{OTAPE-INPUT}, bypassing $\text{\textcircled{\textcent}}$ and well-formed \texttt{PROTOCOL\_BUFFER}; expect $\$$.
  \State $a \gets 0$
  \While{next symbol is $1$}
    \State $a \gets a + 1$
  \EndWhile
  \State Expect $\$$.
  \If{$a < 2$}
    \State \textbf{reject} \Comment{Pre-arm immediate reject.}
  \EndIf
  \State \Return $a$
\EndProcedure
\end{algorithmic}

\subsubsection{Comprehensive Pre-Arm Syntax Check on OTAPE-INPUT-SFLC}
\label{sec:initial-input-sflc-check}

After \texttt{INPUT\_TO\_SFLC\_COPY} completes,
\texttt{INITIAL\_INPUT\_SFLC\_SYNTAX\_CHECK} validates that \\
\texttt{OTAPE-INPUT-SFLC} holds a well-formed NTM-Val1 CEFRE (containing no
reserved state~$0$). The check executes \emph{before} \texttt{OTAPE-TIMEALL} is
armed (consistent with Section~\ref{sec:top-level-pseudocode} and
Lemma~\ref{lem:prearm-invar}); any malformation raises an immediate
\textbf{reject}.

\begin{algorithmic}[1]
\Procedure{INITIAL\_INPUT\_SFLC\_SYNTAX\_CHECK}{}
  \State Expect leading $\text{\textcircled{\textcent}}$; verify well-formed \texttt{PROTOCOL\_BUFFER} (widths and delimiters, including \texttt{B\_STICKY} for $K \ge 1$); expect $\$$.
  \State Verify unary field consists solely of $1$ of length $a \ge 2$; expect $\$$.
  \State Verify \texttt{NONDET\_BUFFER} has valid cell structure. \Comment{Resized on copy to \texttt{OTAPE-XSIM} to match $M$ generated correct-by-construction on \texttt{OTAPE-GEN} by Modules~1--5.}
  \State Expect $\$$; verify \texttt{STATE\_SECTION} is well formed with exactly one $*$-marked initial state and no occurrence of state~$0$; expect $\$$.
  \While{not at terminal $\rhd\rhd$}
    \State Verify one transition row $\diamond\, \mathrm{binrep}(q_i)\, \diamond\, g\, \diamond\, \mathrm{binrep}(q_j)\, \diamond\, h\, \diamond\, d\, \diamond\, +\, \diamond$.
  \EndWhile
  \State Expect terminal $\rhd\rhd$.
  \If{any check fails}
    \State \textbf{reject} \Comment{Pre-arm immediate reject.}
  \EndIf
\EndProcedure
\end{algorithmic}

\subsubsection{Comprehensive Post-Arm Syntax Check on OTAPE-SELFWRITE}
\label{sec:initial-input-sflc-check-secondary}

Before copying onto \texttt{OTAPE-XSIM} for Run~$r \ge 2$,
\texttt{SELFWRITE\_SFLC\_SYNTAX\_CHECK} runs under\\ \texttt{OTAPE-TIMEALL} to
validate that \texttt{OTAPE-SELFWRITE} holds a well-formed NTM-Val1 CEFRE
(raising \textbf{spin-to-reject} on any failure).

\begin{algorithmic}[1]
\Procedure{SELFWRITE\_SFLC\_SYNTAX\_CHECK}{}
\State Execute the identical CEFRE NTM-Val1 structural validation as
\Statex \texttt{INITIAL\_INPUT\_SFLC\_SYNTAX\_CHECK} on the active
\Statex \texttt{OTAPE-SELFWRITE} tape (with \texttt{NONDET\_BUFFER}
\Statex resized on copy to \texttt{OTAPE-XSIM} to match Modules~1--5
\Statex on \texttt{OTAPE-GEN}).
  \If{any check fails}
    \State \textbf{spin-to-reject}
  \EndIf
\EndProcedure
\end{algorithmic}

\subsubsection{Correct-by-Construction Self-Write on OTAPE-GEN (Modules~1--5; Post-Hoc Syntax Check Retired)}
\label{sec:initial-gen-sflc-check}

Under the Priority~1 non-minimized Kleene self-encoding architecture of
Section~\ref{sec:semantic-isolation}, \texttt{UNTM-L(2)-D}$_{\delta, j}$ no
longer guesses arbitrary raw strings on \texttt{OTAPE-GEN}; consequently,
\texttt{INITIAL\_GEN\_SFLC\_SYNTAX\_CHECK} is \textbf{retired}. Modules~1--5
emit a faithful self-encoding $\lllcompact M \rrrcompact \in
\mathcal{I}(U_\delta, a)$ in the reduced alphabet $\Sigma_{\mathrm{GEN}}$
(copying $1^a$ verbatim so $a' = a$, generating collision-free binary IDs, and
running zero-failure in-place Fisher--Yates shuffles for $\pi_{\mathrm{ID}},
\sigma_Q, \sigma_\Delta, \beta$) followed by an arbitrary timer-bounded suffix
$\omega^{(r)} \in \Sigma_{\mathrm{GEN}}^*$ with zero aborts.

\subsubsection{Handshake-Protocol Prefix Check}
\label{sec:xsim-prefix-check}

\begin{algorithmic}[1]
\Procedure{XSIM\_PREFIX\_SFLC\_SYNTAX\_CHECK}{}
  \State Expect leading $\text{\textcircled{\textcent}}$ on \texttt{OTAPE-XSIM}.
  \State Traverse \texttt{PROTOCOL\_BUFFER}, verifying delimiters and widths of all subfields (including \texttt{J\_SUB\_I} and, for fixed $K \ge 1$, the 1-bit \texttt{B\_STICKY} field).
  \State Read $\gamma$ inside \texttt{PROTOCOL\_BUFFER}; if $\gamma \in \{000, 111\}$ (monochromatic), \textbf{spin-to-reject}.
  \State Expect $\$$; verify unary field has length exactly $a$; expect $\$$; verify \texttt{NONDET\_BUFFER} width; expect $\$$.
  \If{any size or delimiter check fails}
    \State \textbf{spin-to-reject}
  \EndIf
\EndProcedure
\end{algorithmic}

\subsection{Intrinsic Transition Huffman Encoding of the \texorpdfstring{$t$}{t}-Bit (Format~B, Distinct From the \texttt{SELFWRITE} Code)}
\label{app:format-b-huffman}

The prefix-free table of Section~\ref{sec:codewords-s} encodes only the $23$
CEFRE serialization symbols decoded from the actual composite self-write bit
$\tilde{s}_k = s_k \oplus t_k$ onto \texttt{OTAPE-SELFWRITE(0/1)}. By contrast,
the intrinsic parity bit $t_k \in \{0, 1\}$ is generated by a \textbf{separate,
dedicated holistic canonical Huffman code}
\[
H_U^{\mathrm{can}} : \Delta_{U_\delta} \longrightarrow \{0, 1\}^+
\]
directly over the finite transition relation $\Delta_{U_\delta} \subseteq
(Q_{U_\delta} \times \Gamma') \times (Q_{U_\delta} \times \Gamma' \times
\{L, R, -\})$ of the non-minimized outer driver $U_\delta =
\texttt{UNTM-L(2)-D}_\delta$:

\begin{enumerate}[leftmargin=*]
\item \textbf{Intrinsic Canonical Orders ($\prec_U, \prec_{\Gamma'}, \prec_\Delta$):}
  Fix once and for all a lexicographic total order $\prec_{\Gamma'}$ on the
  orthogonal OTAPE track product $\Gamma' = \Gamma_1 \times \cdots \times
  \Gamma_{T_{\mathrm{tracks}}}$ (Definition~\ref{defn:overlapped-tapes}) and
  direction order $L < R < -$. Pinning reserved state $\kappa_{\mathrm{ref}}(q_0)
  = 0$ and running deterministic DFS from $q_{\mathrm{start}}$ (sorting outgoing
  edges by $\prec_{\Gamma'}$) yields a unique canonical state bijection
  $\kappa_{\mathrm{ref}} : Q_{U_\delta} \xrightarrow{\sim} \{0, \ldots, m - 1\}$
  (unique by transition-graph rigidity $\mathrm{Aut}(U_\delta) = \{\mathrm{id}\}$)
  and lexicographic transition order $\prec_\Delta$ on $\Delta_{U_\delta}$,
  wholly decoupled from arbitrary \texttt{OTAPE-GEN} relabelings
  $(\phi, \sigma_Q, \sigma_\Delta, \beta)$.

\item \textbf{Format~B RFC~1951 Wildcard-Schema Compression \cite{SchwartzKallick1964, Deutsch1996RFC1951}:}
  Because each control state $q_i \in Q_{U_\delta}$ inspects only $1$ or $2$
  active OTAPE tracks while acting uniformly across all combinations of symbols
  on the passive tracks, partition $\Delta_{U_\delta}$ into
  $M_{\mathrm{schema}} = O(m)$ disjoint wildcard transition schemas
  $S_1, \ldots, S_{M_{\mathrm{schema}}}$ (fixing $(q_i, q_j, D)$ and active
  tracks while placing wildcards \texttt{*} on passive tracks). Assign all
  $K_v = \lvert S_v \rvert$ concrete transitions inside schema $S_v$ a uniform
  bit-length $L_v \in \{L_{\min}, \ldots, L_{\max}\}$ (contiguous in
  $\prec_\Delta$ within length class $L_v$) satisfying exact integer Kraft
  completeness:
  \[
  \sum_{v=1}^{M_{\mathrm{schema}}} K_v \cdot 2^{L_{\max} - L_v}
  \;=\; 2^{L_{\max}}.
  \]
  By canonical Huffman reconstruction \cite{SchwartzKallick1964,
  Deutsch1996RFC1951}, sorting schemas by ascending $L_v$ (breaking ties by
  $\prec_\Delta$) and advancing the canonical base integer by
  $c_{v+1} = (c_v + K_v) \cdot 2^{L_{v+1} - L_v}$ (starting at $c_1 = 0$)
  determines every codeword uniquely from the $O(m)$-row macro-schema table:

  \begin{center}
  \small
  \renewcommand{\arraystretch}{1.18}
  \begin{tabularx}{\linewidth}{|c|l|c|c|c|>{\raggedright\arraybackslash}X|}
  \hline
  \textbf{ID} & \textbf{Schema Pattern (under $\prec_U$)} & $K_v$ & $L_v$ & $c_v$ & \textbf{Parity ($0 \le r < K_v$)} \\
  \hline
  $S_1$ & $((q_1, (\alpha, \texttt{*})), (q_2, (\alpha', \texttt{*}), R))$ & $K_1$ & $L_1$ & $c_1$ & $\operatorname{popcount}(c_1 + r) \bmod 2$ \\
  \hline
  $\vdots$ & $\vdots$ & $\vdots$ & $\vdots$ & $\vdots$ & $\vdots$ \\
  \hline
  $S_M$ & $((q_m, (\beta, \texttt{*})), (q_0, (\beta, \texttt{*}), -))$ & $K_M$ & $L_M$ & $c_M$ & $\operatorname{popcount}(c_M + r) \bmod 2$ \\
  \hline
  \end{tabularx}
  \end{center}

\item \textbf{Closed-Form Thue--Morse Transition Parity (No Passive-Track Cancellation):}
  For any concrete transition $e \in S_v$ whose passive-track tuple has
  mixed-radix lexicographic rank $r \in \{0, \ldots, K_v - 1\}$, its canonical
  codeword $H_U^{\mathrm{can}}(e)$ is the $L_v$-bit binary expansion of
  $c_v + r$, and its intrinsic 1-bit parity is the aperiodic Thue--Morse bit
  \begin{equation}
  \label{eq:app-thue-morse}
  p_H^{\mathrm{can}}(e) \;:=\; \operatorname{popcount}(c_v + r) \bmod 2
  \;\in\; \{0, 1\},
  \end{equation}
  evaluable in $O(\log \lvert \Delta_{U_\delta} \rvert) = O(1)$ steps per
  active \texttt{OTAPE-MSIM} transition (and strictly frozen on
  \texttt{OTAPE-XSIM}, \texttt{OTAPE-SELFWRITE}, and $\mathcal{F}_{\mathrm{timer}}$
  per Invariant~\ref{inv:t-isolation}). Unlike a \textbf{Format~A factored
  component-wise code} $H_U^{\mathrm{fact}}(e) = H_Q(\kappa(q_i)) \,\|\,
  H_{\Gamma'}(\sigma_{\mathrm{in}}) \,\|\, H_Q(\kappa(q_j)) \,\|\,
  H_{\Gamma'}(\sigma_{\mathrm{out}}) \,\|\, H_D(D)$---where any untouched
  passive track $\tau$ satisfies $\sigma_{\mathrm{out}}^{(\tau)} =
  \sigma_{\mathrm{in}}^{(\tau)}$ and cancels identically via
  $p_\tau(\sigma_{\mathrm{in}}^{(\tau)}) \oplus
  p_\tau(\sigma_{\mathrm{out}}^{(\tau)}) = 0$---binary carry propagation inside
  $c_v + r$ couples passive tracks non-linearly into $p_H^{\mathrm{can}}(e)$.
\end{enumerate}

\paragraph{Worked Numeric Micro-Example (Exact Kraft Audit \& Thue--Morse Parity).}
To illustrate Format~B reconstruction on a toy 3-schema transition set with
$K_1 = 2$ ($L_1 = 2$), $K_2 = 2$ ($L_2 = 3$), and $K_3 = 4$ ($L_3 = 4$,
$L_{\max} = 4$): exact integer Kraft completeness holds via
$2 \cdot 2^{4-2} + 2 \cdot 2^{4-3} + 4 \cdot 2^{4-4} = 8 + 4 + 4 = 16 = 2^4$.
The canonical base progression $c_1 = 0$, $c_2 = (0 + 2)\cdot 2^{3-2} = 4$,
$c_3 = (4 + 2)\cdot 2^{4-3} = 12$ assigns schema~$S_3$ ($r \in \{0, 1, 2, 3\}$)
the 4-bit codewords $1100, 1101, 1110, 1111$ ($c_3 + r = 12, 13, 14, 15$) with
aperiodic Thue--Morse parities $\operatorname{popcount}(12 + r) \bmod 2 =
0, 1, 1, 0$.

\subsection{Full \texttt{algorithmic} Specifications of White-Box Extraction and Witness/Reduction Machines}
\label{app:reduction-machines}

To keep the main text uncluttered, we collect here all five complete
\texttt{algorithmic} procedures referenced in
Sections~\ref{sec:semantic-isolation}, \ref{sec:nontriviality},
and~\ref{sec:np-completeness}.

\begin{algorithm}[htbp]
\caption{Layer~1 \& Layer~2: White-Box Recovery of Intrinsic Order $\prec_U$, $U_{\mathrm{ext}}$, Format~B $p_H^{\mathrm{can}}$, $\mathcal{F}_{\mathrm{timer}}$, and Exact \texttt{OTAPE-MSIM} Replay}
\label{alg:app-whitebox}
\begin{algorithmic}[1]
\Procedure{WhiteBoxExtractIntrinsicDriver}{$\lllcompact M \rrrcompact, a$}
  \State Resolve $\beta^{-1} : \Sigma_{\mathrm{comp}} \to \Sigma_{\mathrm{GEN}}$ via CEFRE landmarks ($K_\Sigma! = O(1)$ bijections).
  \State Parse literal state set $V_M$ (pinning $v_0$ with ID $0$, initial state $v_{\mathrm{start}}$) and literal transition list $E_M$.
  \State Initialize $\kappa \gets \emptyset$, stack $S_{\mathrm{dfs}} \gets [v_{\mathrm{start}}]$, $\mathrm{next\_id} \gets 1$, $\kappa[v_0] \gets 0$.
  \While{$S_{\mathrm{dfs}}$ is not empty}
    \State $v \gets \mathrm{Pop}(S_{\mathrm{dfs}})$
    \If{$v \notin \mathrm{dom}(\kappa)$}
      \State $\kappa[v] \gets \mathrm{next\_id}$;\quad $\mathrm{next\_id} \gets \mathrm{next\_id} + 1$.
    \EndIf
    \State Sort outgoing transitions of $v$ in $E_M$ by $\prec_{\Gamma'}$; push unvisited targets in reverse order.
  \EndWhile
  \State Build canonical $\Delta_{\mathrm{ext}}$ via $\kappa$, bind Format~B evaluator $p_H^{\mathrm{can}}(e) = \operatorname{popcount}(c_v + r) \bmod 2$ (Appendix~\ref{app:format-b-huffman}), and identify $(q_{\mathrm{drv\_init}}, q_{\mathrm{drv\_pause}}, q_{\mathrm{drv\_resume}}, \mathcal{F}_{\mathrm{timer}})$.
  \State \Return $(\beta^{-1}, \kappa, U_{\mathrm{ext}}, p_H^{\mathrm{can}}, \mathcal{F}_{\mathrm{timer}})$
\EndProcedure
\Statex
\Procedure{ReplayMSIMToPause}{$U_{\mathrm{ext}}, p_H^{\mathrm{can}}, \mathcal{F}_{\mathrm{timer}}, \texttt{V\_MSIM}, h_v, q_{\mathrm{drv}}, \hat{t}$}
  \While{$q_{\mathrm{drv}} \neq q_{\mathrm{drv\_pause}}$}
    \If{$q_{\mathrm{drv}} \in \mathcal{A}_{U_{\mathrm{ext}}} \cup \mathcal{R}_{U_{\mathrm{ext}}}$}
      \State \Return $(\texttt{HALTED}, \texttt{V\_MSIM}, h_v, q_{\mathrm{drv}}, \hat{t}, \bot)$
    \EndIf
    \State Execute unique deterministic transition $e = (q_{\mathrm{drv}}, \texttt{V\_MSIM}[h_v] \to q_{\mathrm{next}}, \sigma_{\mathrm{w}}, D) \in \Delta_{\mathrm{ext}}$.
    \If{$q_{\mathrm{drv}} \notin \mathcal{F}_{\mathrm{timer}}$}
      \State $\hat{t} \gets \hat{t} \oplus p_H^{\mathrm{can}}(e)$ \Comment{Exact $t$-isolation (Invariant~\ref{inv:t-isolation}).}
    \EndIf
    \State $q_{\mathrm{drv}} \gets q_{\mathrm{next}}$
  \EndWhile
  \State Read literal unordered triple $B_{\mathrm{virt}} = (S_1^{\mathrm{virt}}, S_2^{\mathrm{virt}}, S_3^{\mathrm{virt}})$ from \texttt{V\_MSIM}'s \texttt{NONDET\_BUFFER}.
  \State \Return $(\texttt{PAUSED}, \texttt{V\_MSIM}, h_v, q_{\mathrm{drv}}, \hat{t}, B_{\mathrm{virt}})$
\EndProcedure
\end{algorithmic}
\end{algorithm}

\begin{algorithm}[htbp]
\caption{16-Atom Witness Machine $T_{S, k}(\mathrm{role}, r_{\mathrm{idx}}, j_{\mathrm{tag}})$ (Proposition~2). Full definition in Section~\ref{sec:nontriviality}.}
\label{alg:app-16atom}
\begin{algorithmic}[1]
\Procedure{XSIMAtomRound}{$S, \mathrm{role}, r_{\mathrm{idx}}, j_{\mathrm{tag}}$}
  \State Read $(J_{\mathrm{in}}, b_{\mathrm{stick\_in}})$ from \texttt{PROTOCOL\_BUFFER} and unordered $B_{\mathrm{cur}} = (S_1, S_2, S_3)$ from \texttt{NONDET\_BUFFER}.
  \If{$\texttt{INIT\_FLAG} = 0$}
    \State Record $J_{\mathrm{open}} \gets J_{\mathrm{in}}$; set $\rho_{\max} \gets 2$ (Regime~I) or $\ell_k^\eta$ (Regime~II).
    \If{$\mathrm{role} = 0$}
      \State $j_{\mathrm{live}} \gets J_{\mathrm{open}}$
      \If{$S_{j_{\mathrm{live}}} = \emptyset$}
        \State Write $\gamma \gets (0, 0, 0)$ and exit leftward.
      \EndIf
      \State $\mathrm{SW} \gets w_{S, k}(1, 1, j_{\mathrm{live}})$
    \Else
      \State $j_{\mathrm{live}} \gets j_{\mathrm{tag}}$;\quad $r_{\mathrm{next}} \gets (r_{\mathrm{idx}} + 1) \bmod \rho_{\max}$
      \If{$J_{\mathrm{open}} \neq (r_{\mathrm{idx}} + j_{\mathrm{live}}) \bmod 2$}
        \State Write $\gamma \gets (0, 0, 0)$ and exit leftward.
      \EndIf
      \State $\mathrm{SW} \gets w_{S, k}(0, 0, 0)$ if $r_{\mathrm{next}} = 0$, else $w_{S, k}(1, r_{\mathrm{next}}, j_{\mathrm{live}})$.
    \EndIf
    \State Extract $(U_{\mathrm{ext}}, p_H^{\mathrm{can}}, \mathcal{F}_{\mathrm{timer}})$ via \Call{WhiteBoxExtractIntrinsicDriver}{$\lllcompact M \rrrcompact, a_k$}.
    \If{$\mathrm{Decode}_{\beta^{-1}}(\omega^{(r)}) \neq \mathrm{SW}$}
      \State Write $\gamma \gets (0, 0, 0)$ and exit leftward.
    \EndIf
    \State Copy exact initialized \texttt{OTAPE-MSIM} suffix into \texttt{VIRT\_MSIM}; set $\hat{t} \gets 0$, $\hat{J}_{\mathrm{pre}} \gets J_{\mathrm{in}}$, $\mathrm{bif\_seen} \gets b_{\mathrm{stick\_in}}$.
    \If{$b_{\mathrm{stick\_in}} = 1$}
      \State $p_{\mathrm{seed}} \gets \mathrm{OrderParity}(B_{\mathrm{cur}})$;\quad $\hat{J}_A \gets J_{\mathrm{in}}$;\quad $\hat{J}_B \gets J_{\mathrm{in}}$.
    \EndIf
    \State Replay \texttt{VIRT\_MSIM} to first pause; commit $(\chi_0, \chi_1) \gets (0, 0)$; set $\mathrm{phase} \gets \texttt{WAIT\_M5}$, $\texttt{INIT\_FLAG} \gets 1$.
  \Else
    \State Recover $\tau_{\mathrm{prev}}$ via $\hat{J}_{\mathrm{pre}}$ (if $\mathrm{bif\_seen} = 0$) or $\hat{J}_{\alpha_{\mathrm{prev}}}$ (if $\mathrm{bif\_seen} = 1$); record $b_{\mathrm{harv}} \gets \tau_{\mathrm{prev}}$ if awaiting 1-bit harvest; inject $S_{\mathrm{chosen}}$ and replay \texttt{VIRT\_MSIM} to obtain $t_k \gets \hat{t}$.
  \EndIf
  \State In \texttt{WAIT\_M5}, emit padding \texttt{01} until first Module~5 header (harvesting $b_{\mathrm{harv}}$ when $r_{\mathrm{idx}} = 1 \land S_{j_{\mathrm{live}}} = \{0, 1\}$), enforce lockstep $b_{\mathrm{stick\_in}} = 1$ (for $K \ge 1$) before entering \texttt{STREAM}, stream all $L_s(\mathrm{SW})$ bits of $\mathrm{SW}$ across non-halting $\{q_a, q'_a\}$, and in \texttt{PIN\_EXIT} lock $v_r^*$ ($0$ for $r_{\mathrm{idx}} \neq 1$; else $0/1/b_{\mathrm{harv}}$ per $S_{j_{\mathrm{live}}}$) via Table~\ref{tab:selector-traversals} dual-$c$ coverage (\texttt{XOR} Master Verdict Identity).
  \State Set $s_k \gets \tilde{s}_k^{\mathrm{target}} \oplus t_k$; save state; write $(\gamma_k, c_k, s_k)$ and exit leftward.
\EndProcedure
\end{algorithmic}
\end{algorithm}

\begin{algorithm}[htbp]
\caption{Lock-Free 3-SAT Reduction Machine $X_\psi^{(\delta)}$ (Proposition~3 \& Corollary~\ref{cor:pure-gate-rejection}). The construction appears in Section~\ref{sec:np-completeness}.}
\label{alg:app-3sat}
\begin{algorithmic}[1]
\Procedure{XSIM3SATReductionRound}{$\psi, w_\psi^{(\delta)}, \delta, K, \mathrm{pure\_gate}$}
  \State Read $(J_{\mathrm{in}}, b_{\mathrm{stick\_in}})$ from \texttt{PROTOCOL\_BUFFER} and unordered $B_{\mathrm{cur}} = (S_1, S_2, S_3)$ from \texttt{NONDET\_BUFFER}.
  \If{$\texttt{INIT\_FLAG} = 0$}
    \State Record $J_{\mathrm{open}} \gets J_{\mathrm{in}}$; extract $(U_{\mathrm{ext}}, p_H^{\mathrm{can}}, \mathcal{F}_{\mathrm{timer}})$; enforce $\mathrm{Decode}_{\beta^{-1}}(\omega^{(r)}) = w_\psi^{(\delta)}$ (else $\gamma \gets (0, 0, 0)$).
    \State Init \texttt{VIRT\_MSIM} from exact \texttt{OTAPE-MSIM} suffix; set $\hat{t} \gets 0$, $\hat{J}_{\mathrm{pre}} \gets J_{\mathrm{in}}$, $\mathrm{bif\_seen} \gets b_{\mathrm{stick\_in}}$, $\mathrm{phase} \gets \texttt{HARVEST}$, $h_{\mathrm{cnt}} \gets 0$.
    \If{$b_{\mathrm{stick\_in}} = 1$}
      \State $p_{\mathrm{seed}} \gets \mathrm{OrderParity}(B_{\mathrm{cur}})$;\quad $\hat{J}_A \gets J_{\mathrm{in}}$;\quad $\hat{J}_B \gets J_{\mathrm{in}}$.
    \EndIf
    \State Replay \texttt{VIRT\_MSIM} to first pause; commit $(\chi_0, \chi_1) \gets (0, 0)$;\quad $\texttt{INIT\_FLAG} \gets 1$.
  \Else
    \State Recover $\tau_{\mathrm{prev}}$ via active accumulator ($\hat{J}_{\mathrm{pre}}$ or $\hat{J}_{\alpha_{\mathrm{prev}}}$); if awaiting harvest bit, set $z[h_{\mathrm{cnt}}] \gets \tau_{\mathrm{prev}}$; when $h_{\mathrm{cnt}} = n$, set $\mathrm{sat\_ok} \gets \mathrm{Eval3CNF}(\psi, z)$ (if $\mathrm{sat\_ok} = \texttt{false} \land \mathrm{pure\_gate} = \texttt{false}$, write $\gamma \gets (0, 0, 0)$ and exit) and advance to \texttt{CHECK\_TRIGGER} ($K \ge 1$) or \texttt{STREAM} ($K = 0$).
    \State Inject $S_{\mathrm{chosen}}$ into \texttt{VIRT\_MSIM} and replay to obtain exact $t_k \gets \hat{t}$.
  \EndIf
  \If{$K \ge 1$}
    \State Reject early trigger ($\mathrm{phase} = \texttt{HARVEST} \land \mathrm{bif\_seen} = 0 \land b_{\mathrm{stick\_in}} = 1$) or missed trigger ($\mathrm{phase} = \texttt{CHECK\_TRIGGER} \land b_{\mathrm{stick\_in}} = 0$) via $\gamma \gets (0, 0, 0)$; on exact trigger, fork $(\hat{J}_A, \hat{J}_B) \gets (\hat{J}_{\mathrm{pre}}, \hat{J}_{\mathrm{pre}})$, $p_{\mathrm{seed}} \gets \mathrm{OrderParity}(B_{\mathrm{cur}})$, and enter \texttt{STREAM}.
  \EndIf
  \State In \texttt{HARVEST}/\texttt{PIN\_EXIT}, emit padding \texttt{01}; in \texttt{STREAM}, emit all $L_s(w_\psi^{(\delta)})$ bits of $w_\psi^{(\delta)}$ across non-halting $\{q_a, q'_a\}$; in \texttt{PIN\_EXIT}, set $v_r^* \gets 0$ if $(\mathrm{sat\_ok} \land \delta = 0) \lor (\neg \mathrm{sat\_ok} \land \delta = 1)$ else $v_r^* \gets J_{\mathrm{open}}$, locking $\mathrm{verdict}_r = v_r^*$ via Table~\ref{tab:selector-traversals} dual-$c$ coverage on $\{q_a, q_b\}$.
  \State Set $s_k \gets \tilde{s}_k^{\mathrm{target}} \oplus t_k$; save state; write $(\gamma_k, c_k, s_k)$ and exit leftward.
\EndProcedure
\end{algorithmic}
\end{algorithm}

\begin{algorithm}[htbp]
\caption{Lock-Free $\mathrm{DP}$-Hardness Machine $X_{\psi_1, \psi_2}$ for $\mathrm{SAT\text{-}UNSAT} \le_{\mathrm{qlin}} \Delta^{(j)}_{\eta, K}$ (Proposition~3). See the machine definition in Section~\ref{sec:np-completeness}.}
\label{alg:app-dp}
\begin{algorithmic}[1]
\Procedure{XSIMDPCompleteRound}{$\psi_1, \psi_2, w_{\psi_1, \psi_2}, K$}
  \State Execute \Call{XSIM3SATReductionRound}{} verbatim on target $w_{\psi_1, \psi_2}$ (with $\mathrm{pure\_gate} = \texttt{false}$), replacing the $n$-bit harvest and $\mathrm{Eval3CNF}$ check with an $(n + 2)$-bit harvest $(b, z[1 \ldots n], b')$:
  \If{$b = 0$}
    \State $\mathrm{ok} \gets \mathrm{Eval3CNF}(\psi_1, z)$;\quad $v_{\mathrm{pin}} \gets 0$ \Comment{$\psi_1$ branch pins $\mathrm{verdict}_r = 0$ on all runs ($v = 1$).}
  \Else
    \State $\mathrm{ok} \gets \mathrm{Eval3CNF}(\psi_2, z)$;\quad $v_{\mathrm{pin}} \gets b'$ \Comment{$\psi_2$ branch freely pins $\mathrm{verdict}_r = b' \in \{0, 1\}$.}
  \EndIf
  \If{$\mathrm{ok} = \texttt{false}$}
    \State Write monochromatic $\gamma \gets (0, 0, 0)$ and exit leftward.
  \EndIf
  \State Stream $w_{\psi_1, \psi_2}$ verbatim (with lockstep \texttt{B\_STICKY} check when $K \ge 1$) and lock $\mathrm{verdict}_r = v_{\mathrm{pin}}$ in \texttt{PIN\_EXIT}.
\EndProcedure
\end{algorithmic}
\end{algorithm}

\end{document}